\documentclass[11pt,a4paper]{article}
\usepackage[T1]{fontenc}
\usepackage{lmodern}
\usepackage[a4paper,margin=1.05in,top=1.15in,includefoot]{geometry}
\usepackage[protrusion=false]{microtype}
\usepackage{amsmath,amssymb,amsthm,mathtools}
\usepackage{xcolor,float,algpseudocode}
\usepackage[colorlinks=true,linkcolor=blue!55!black,citecolor=blue!55!black,urlcolor=blue!55!black]{hyperref}
\newfloat{algorithm}{htbp}{loa}
\floatname{algorithm}{Algorithm}
\algrenewcommand\algorithmicrequire{\textbf{Input:}}
\algrenewcommand\algorithmicensure{\textbf{Output:}}
\algrenewcommand\alglinenumber[1]{\normalsize #1:}
\newcommand{\AlgPhase}[1]{\textbf{#1}}
\newtheorem{theorem}{Theorem}[section]
\newtheorem{lemma}[theorem]{Lemma}
\newtheorem{proposition}[theorem]{Proposition}
\newtheorem{corollary}[theorem]{Corollary}
\theoremstyle{definition}
\newtheorem{definition}[theorem]{Definition}
\newtheorem{example}[theorem]{Example}
\theoremstyle{remark}

\numberwithin{equation}{section}
\title{Two Disjoint Shortest Paths in Planar Digraphs}
\author{\begin{minipage}{\dimexpr\textwidth-2\tabcolsep\relax}\centering
  Ameer Najar\textsuperscript{1}\\[0.3em]
  Aryeh~Lev Zabokritskiy (Yohananov)\textsuperscript{2}\\[0.8em]
  {\small
  \textsuperscript{1}Technion -- Israel Institute of Technology, Haifa, Israel\\[0.3em]
  \textsuperscript{2}Department of Computer Science, MIGAL -- Galilee Research Institute/Tel-Hai University of Kiryat Shmona and the Galilee, Kiryat Shmona, Israel\\[0.6em]
  \textsuperscript{1}\href{mailto:ameer.najar@campus.technion.ac.il}{\texttt{ameer.najar@campus.technion.ac.il}};
  \textsuperscript{2}\href{mailto:yuhanalev@telhai.ac.il}{\texttt{yuhanalev@telhai.ac.il}}
  }
\end{minipage}}
\usepackage{accsupp,needspace}
\hypersetup{pdflang={en},pdftitle={Two Disjoint Shortest Paths in Planar Digraphs},
pdfauthor={Ameer Najar and Aryeh Lev Zabokritskiy (Yohananov)}}
\date{}
\newcommand{\DDG}{\mathrm{DDG}}
\newcommand{\Sec}{\mathrm{Sec}}
\newcommand{\Fan}{\mathrm{Fan}}
\newcommand{\inv}{\mathrm{inv}}
\newcommand{\buf}{\mathrm{buf}}
\newcommand{\lo}{\mathrm{lo}}
\newcommand{\hi}{\mathrm{hi}}
\newcommand{\rev}[1]{\overleftarrow{#1}}
\newcommand{\paGp}{G^{+}}
\newcommand{\paWp}{w^{+}}
\newcommand{\paTr}{\mathcal T}
\newcommand{\paVec}{\vec w}
\newcommand{\pbwind}{\operatorname{wind}}
\newcommand{\pbcr}{\operatorname{cr}}
\newcommand{\pbid}{\operatorname{id}}
\newcommand{\pbpr}{\operatorname{pr}}
\newcommand{\pbfr}{\operatorname{Fr}}
\newcommand{\pbkey}{\operatorname{key}}
\newcommand{\raO}{\mathcal{O}}
\newcommand{\raC}{\mathcal{C}}
\newcommand{\raXlo}{\underline{X}}
\newcommand{\raXhi}{\overline{X}}
\newcommand{\rahat}[1]{\widehat{#1}}
\newcommand{\rbF}{\mathcal{F}}
\newcommand{\rbC}{\mathcal{C}}
\newcommand{\rbE}{\mathcal{E}}
\newcommand{\rbU}{\mathcal{U}}
\newcommand{\rbPrec}{\sqsubset}
\newcommand{\rbver}{\operatorname{ver}}
\newcommand{\rbwest}{\operatorname{west}}
\newcommand{\rbeast}{\operatorname{east}}
\makeatletter
\newcommand{\extlabel}[2]{\expandafter\gdef\csname ext@#1\endcsname{#2}}
\newcommand{\extref}[1]{\ref{#1}}
\makeatother
\begin{document}
{\hypersetup{urlcolor=black}\maketitle}

\begin{abstract}
Let $G$ be an $n$-vertex digraph with real arc weights. Suppose that its underlying undirected graph is simple and planar and that every directed cycle has positive total weight. Given two prescribed source--sink pairs with four distinct endpoints anywhere in $G$, we find two vertex-disjoint paths, each a shortest path in $G$ from its source to its sink, or report that no such paths exist. Our deterministic algorithm runs in $O(n)$ time for nonnegative arc weights and in $O(n\log n)$ time for arbitrary real arc weights.
\end{abstract}

\section{Introduction}\label{sec:fr-intro}

\subsection{The problem}\label{sec:fr-problem}

Let $G=(V,A)$ be a directed graph with $n\coloneqq|V|$ vertices, let $w\colon A\to\mathbb R$ assign a real weight to every arc, and let $s_1,t_1,s_2,t_2$ be four distinct vertices, the \emph{terminals}; we call $(s_i,t_i)$ \emph{pair~$i$}. The weight of a directed path $P$ is $w(P)\coloneqq\sum_{e\in P}w(e)$. For vertices $x$ and $y$ we write $d_G(x,y)$ for the least weight of a directed $x$--$y$ path, with $d_G(x,y)\coloneqq+\infty$ if there is none, and we call an $x$--$y$ path of weight $d_G(x,y)$ a \emph{shortest} $x$--$y$ path. The \emph{two disjoint shortest paths problem} asks whether $G$ has vertex-disjoint paths $P_1,P_2$ such that $P_i$ is a shortest $s_i$--$t_i$ path for $i=1,2$, and asks for two such paths when they exist~\cite{BK,CKS,ET98}. Disjoint paths problems arise, for example, in routing in networks and in VLSI design~\cite[Section~1.1]{BK}.

Both distances are measured in $G$ before either path is chosen. If every shortest path for pair~2 uses a vertex $a$, a shortest path for pair~1 through $a$ cannot be used, even when another shortest path for pair~1 avoids $a$. The two paths must therefore be chosen jointly.

If all arcs have weight zero, every path is shortest. On unrestricted digraphs this gives the NP-hard directed two disjoint paths problem~\cite[Proposition~1]{BK}. For nonnegative weights with positive directed cycle totals, B\'erczi and Kobayashi gave a polynomial-time algorithm~\cite[Theorem~2]{BK}. We retain the cycle condition and allow arbitrary real arc weights.

\paragraph{Conventions.} The underlying undirected graph of $G$ is simple and planar: $G$ has no loops and at most one arc for each ordered pair of distinct vertices, and two opposite arcs $uv$ and $vu$ may both be present, in which case they form one edge. The underlying graph has at most $3n$ edges, each carrying at most two arcs, so $G$ has at most $6n$ arcs. The graph need not be connected, and no embedding of it is given. Inputs with loops or parallel arcs reduce to this setting in time linear in their size: a loop lies on no path, and keeping one lightest arc among parallel arcs from $u$ to $v$ changes neither the distances nor the vertex sequences of shortest paths. We count exact additions, subtractions and comparisons of reals derived from the weights, and standard word-RAM operations on integers of $O(\log(n+2))$ bits. This is an operation count; we make no claim about the bit complexity of the reals. Logarithms appear as $\log(n+2)$ so that every bound is meaningful for all $n\ge1$.

\paragraph{Price functions.} A function $\varphi\colon V\to\mathbb R$ is a \emph{feasible price function} for $w$ if the \emph{reduced weight}
\[
w_\varphi(uv)\coloneqq w(uv)+\varphi(u)-\varphi(v)
\]
is nonnegative for every arc $uv$. For every $x$--$y$ walk $W$, counting repeated arcs with multiplicity, $w_\varphi(W)=w(W)+\varphi(x)-\varphi(y)$. Thus reweighting preserves shortest paths and the totals of all closed walks, including cycles. A feasible price makes arc weights nonnegative; the zero function is feasible exactly when they already are. A feasible price exists if and only if no directed cycle has negative total weight~\cite[Section~2]{KS21}.

\subsection{Results}\label{sec:fr-results}

Under the positive cycle hypothesis, we show that a feasible price suffices for a deterministic linear-time algorithm. The terminals may lie anywhere in the graph. For nonnegative arc weights we can use the zero price.

\begin{theorem}[Linear time with nonnegative weights or a given price]\label{thm:fr-linear}
Let $G$ be a directed graph on $n$ vertices whose underlying undirected graph is simple and planar, let $w\colon A(G)\to\mathbb R$, and let $s_1,t_1,s_2,t_2$ be four distinct vertices of $G$. Suppose that every directed cycle of $G$ has positive total weight, and that $w(e)\ge 0$ for every arc $e$ or a feasible price function for $w$ is part of the input. There is a deterministic $O(n)$-time algorithm that decides whether $G$ has vertex-disjoint paths $P_1,P_2$ such that $P_i$ goes from $s_i$ to $t_i$ and $w(P_i)=d_G(s_i,t_i)$ for $i=1,2$, and that returns two such paths when they exist. The algorithm is not given an embedding, and the terminals may lie anywhere in $G$.
\end{theorem}

Henzinger, Klein, Rao and Subramanian compute single-source distances in linear time in planar digraphs with nonnegative arc weights~\cite[Corollary~3.24]{HKRS}. Under the additional hypothesis that every directed cycle has positive weight, we show in Theorem~\ref{thm:fr-linear} how to find two vertex-disjoint shortest paths for the prescribed pairs, or decide that none exist, in the same total time. This requires a joint choice: two independently chosen shortest paths can intersect even when a disjoint pair exists.

For nonnegative weights the cycle hypothesis excludes precisely the directed cycles of zero-weight arcs. For arbitrary real weights we prove the following bound, which includes the cost of finding a feasible price.

\begin{theorem}[Two disjoint shortest paths with arbitrary real weights]\label{thm:fr-main}
Let $G$ be a directed graph on $n$ vertices whose underlying undirected graph is simple and planar, let $w\colon A(G)\to\mathbb R$, and let $s_1,t_1,s_2,t_2$ be four distinct vertices of $G$. Suppose that every directed cycle of $G$ has positive total weight. There is a deterministic $O(n\log(n+2))$-time algorithm that decides whether $G$ has vertex-disjoint paths $P_1,P_2$ such that $P_i$ goes from $s_i$ to $t_i$ and $w(P_i)=d_G(s_i,t_i)$ for $i=1,2$, and that returns two such paths when they exist. The algorithm is given neither an embedding nor a feasible price function, and the terminals may lie anywhere in $G$.
\end{theorem}

We prove Theorem~\ref{thm:fr-main} by computing a feasible price and applying Theorem~\ref{thm:fr-linear}. The price computation takes deterministic $O(n\log(n+2))$ time and needs only nonnegative cycle totals. We state this price bound as Theorem~\ref{thm:fr-price} and prove it as Theorem~\extref{thm:sp-price} in the Supplementary Material.

\paragraph{Scope.} Individual arcs may have negative or zero weight, and shortest paths between distinct vertices may have weight zero: positivity is required only of directed cycles, including the cycle formed by two opposite arcs. Nonnegative arc weights supply the zero price, so Theorem~\ref{thm:fr-linear} applies without price computation. For a simple undirected planar graph with positive real edge weights, including unit weights, replace each edge by two opposite arcs of its weight. This preserves path weights, prescribed endpoints and vertex-disjointness, has linear size and positive cycle totals, and gives deterministic $O(n)$ time. A zero-weight undirected edge would create a zero-weight directed cycle, so this reduction does not cover such edges.

Table~\ref{tab:fr-promises} distinguishes the weight hypotheses. The price theorem allows zero-weight directed cycles; the two-path theorems exclude them. With nonnegative arc weights, planar instances containing such cycles remain polynomial-time solvable~\cite[Theorem~4]{BK}.

\begin{table}[H]
\centering\small
\begin{tabular}{@{}p{0.60\textwidth}p{0.33\textwidth}@{}}
\hline
Hypothesis on the weights & Statements that use it\\
\hline
Every directed cycle has positive total weight & Theorems~\ref{thm:fr-linear} and~\ref{thm:fr-main}\\
In addition, every arc weight is nonnegative, or a feasible price function is given & Theorem~\ref{thm:fr-linear}\\
Every directed cycle has nonnegative total weight & The price theorem\\
\hline
\end{tabular}
\caption{The three hypotheses on the weights.}\label{tab:fr-promises}
\end{table}

Theorems~\ref{thm:fr-linear}, \ref{thm:fr-main} and the price theorem are promise statements: they specify no output when their cycle hypotheses fail. A negative cycle precludes a feasible price. Section~\ref{sec:fr-signed} adds yes/no recognition of violating inputs within the same time bounds, without exhibiting a violating cycle.

\subsection{Previous work}\label{sec:fr-previous}

\paragraph{Disjoint shortest paths.} Eilam-Tzoreff~\cite[p.~113]{ET98} defined the problem and gave a polynomial algorithm for two pairs in undirected graphs with positive edge weights. B\'erczi and Kobayashi~\cite[Theorem~2]{BK} gave a polynomial algorithm for two pairs in directed graphs with nonnegative weights in which every directed cycle has positive total weight; it works with the set of all arcs on shortest paths of each pair and reverses the set of the second pair~\cite[Section~3]{BK}. For planar digraphs with nonnegative weights they solve the vertex-disjoint problem for every fixed number $k$ of pairs in polynomial time~\cite[Theorem~4]{BK}, by applying Schrijver's $|V|^{O(k)}$ algorithm for disjoint paths in planar digraphs to these arc sets~\cite[Section~5]{BK}. Their planar theorem allows directed cycles of weight zero, which Theorems~\ref{thm:fr-linear} and~\ref{thm:fr-main} exclude.

Choudhary, Kumar and Saggi~\cite[Theorem~1.1]{CKS} decide the problem for two pairs in directed graphs in which every directed cycle has positive total weight, in $O(mn\log n)$ time, where $m$ is the number of arcs, and report two paths in $O(mn^2\log n)$ time; their algorithms are randomized, and they ask whether deterministic algorithms can match these bounds in general digraphs~\cite[Open Problem~6.5]{CKS}. Cao, Qi and Wang~\cite[Theorem~6.8]{CQW} decide and report in expected $O(\min\{mn,n^{\omega+\varepsilon}\})$ time, for every fixed $\varepsilon>0$, by a randomized algorithm with one-sided error, in directed graphs with real weights in which every directed cycle has positive total weight; here $\omega$ is the exponent of matrix multiplication. On planar inputs, where $m=O(n)$, this is expected $O(n^2)$ time, and we are not aware of a smaller previous bound for planar digraphs.

Cao, Qi and Wang also give randomized algorithms that decide and report in expected linear time on directed acyclic graphs with real weights and on undirected graphs with positive integer weights bounded by a polynomial~\cite[Theorem~5.12]{CQW}. Akmal, Vassilevska Williams and Wein give randomized algorithms for undirected graphs with positive edge weights that decide in $O(m+n)$ time and report two paths in $O(mn)$ time~\cite[Theorems~1 and~3]{AVW24}. For the linear-time distance step in their proof, they invoke Thorup's algorithm for integer weights~\cite[proof of Proposition~10]{AVW24}. For simple undirected planar graphs with positive real weights, Theorem~\ref{thm:fr-linear} decides and reports deterministically in linear time, as the paragraph on scope in Section~\ref{sec:fr-results} explains.

For any fixed number $k$ of pairs in general digraphs with strictly positive arc lengths, Cao, Qi and Wang~\cite[Theorem~1.1]{CQWk} give deterministic time $n^{g(k)+O(1)}$. For unit arc lengths, Lochet, Ramanujan and Saurabh prove an $n^{O(k^2)}$ bound and sketch an improvement to $n^{O(k\log k)}$~\cite[Theorem~1 and Section~4]{LRS26}. They state that their algorithm extends to positive arc lengths. Amiri obtains $O(m+n\log n+f(k)n^{6k^2-4k-1})$~\cite[Theorem~1.1]{Ami26}.

For undirected planar graphs with positive edge weights, Pilipczuk, Stamoulis and W{\l}odarczyk~\cite[Theorem~1.1]{PSW25} show that the problem is fixed-parameter tractable in the number $k$ of pairs, with running time $2^{O(k\log k)}n^{O(1)}$. Colin de Verdi\`ere and Schrijver~\cite{CDVS} find, in a planar digraph with nonnegative weights, $k$ vertex-disjoint paths of least total weight for $k$ prescribed pairs when all sources lie on one face and all sinks on another, in $O(kn\log n)$ time. Two disjoint paths for our two pairs are both shortest exactly when their total weight is $d_G(s_1,t_1)+d_G(s_2,t_2)$, so this decides our problem for that placement of the terminals and nonnegative weights. Theorems~\ref{thm:fr-linear} and~\ref{thm:fr-main} hold for every placement of the terminals.

\paragraph{Price computation.} When no cycle has negative weight, we can compute a feasible price in deterministic $O(n\log^2 n/\log\log n)$ time and linear space by applying the single-source algorithm of Mozes and Wulff-Nilsen~\cite[Theorem~1]{MW} to the augmented graph in Section~\ref{sec:fr-closing}. With this price, Theorem~\ref{thm:fr-linear} would give the same time bound for two disjoint shortest paths. Mozes and Wulff-Nilsen asked whether $O(n\log n)$ time is possible for single-source distances~\cite[Section~5]{MW}. Our price computation gives this bound both for single-source distances when no directed cycle has negative weight (Corollary~\extref{cor:fr-sssp} of the Supplementary Material) and for two paths under the hypothesis of Theorem~\ref{thm:fr-main}. It uses $O(n\log n)$ space. For integer weights not smaller than $-C$, Karczmarz~\cite[Theorem~1.6]{Kar23} either detects a negative cycle or computes a feasible price function in deterministic $O(n\log(nC))$ time.

\subsection{Organization}\label{sec:fr-organization}

Section~\ref{sec:fr-overview} presents the top-level algorithm and its routing and price interfaces. The routing proof studies complete supports and their shared components (Section~\ref{sec:ra-supports}), treats the two end components (Section~\ref{sec:ra-ends}), sweeps the middle (Section~\ref{sec:rb-sweep}), and enforces the gate capacities to prove Theorem~\ref{thm:fr-linear} (Section~\ref{sec:ra-gates}). Section~\ref{sec:fr-signed} composes routing with the price theorem and treats violations of the hypotheses. Section~\ref{sec:fr-closing} gives further questions. Numbers with the prefix S refer to the Supplementary Material.

\section{The algorithm and its two interfaces}\label{sec:fr-overview}

Algorithm~\ref{alg:fr-twopaths} first obtains a feasible price, then computes the complete shortest-path supports (for each pair, all arcs on its shortest paths) and routes within them. We outline the routing algorithm of Theorem~\ref{thm:fr-route} in Section~\ref{sec:fr-route-interface} and prove its bound in Sections~\ref{sec:ra-supports}--\ref{sec:ra-gates} with Appendices~\extref{app:ra-heights} and~\extref{app:rb-frontier}. Section~\ref{sec:fr-price-interface} outlines the price computation of Theorem~\ref{thm:fr-price}, which we develop in the Supplementary Material. With a given price, only the linear-time steps remain.

\subsection{Conventions}\label{sec:fr-conventions}

\paragraph{Walks and embeddings.} A \emph{walk} is a sequence of arcs, each starting where the previous one ends; a \emph{path} is a walk that visits no vertex twice, possibly without arcs; a \emph{directed cycle} is a nonempty closed walk that visits no vertex twice apart from ending where it starts. Since $G$ has no loops, a directed cycle has at least two arcs, and the arcs of every nonempty closed walk can be partitioned into directed cycles. For a walk $W$, $w(W)\coloneqq\sum_{e\in W}w(e)$ counts repeated arcs with multiplicity; for vertices $u,v$ of a path $P$ in this order, $P[u,v]$ is its part from $u$ to $v$; the reversal $\rev{H}$ of a digraph $H$ has the arc $vu$ for every arc $uv$ of $H$. A plane embedding draws the underlying undirected graph without crossings. A \emph{dart} is an arc together with the drawing of its edge, and the two arcs of an edge are opposite darts on it. A \emph{corner} is an incidence of a vertex with a face; the boundary walk of a face may pass a vertex at several corners.

\paragraph{Prices and time.} For every price function $\varphi$ and every $x$--$y$ walk $W$ we have $w_\varphi(W)=w(W)+\varphi(x)-\varphi(y)$. If $\varphi$ is feasible, the distance from $x$ to $y$ with respect to $w_\varphi$ is therefore $d_G(x,y)+\varphi(x)-\varphi(y)$, and every directed cycle $C$ has $w(C)=w_\varphi(C)\ge0$. This sign convention is that of~\cite[Section~2]{MW} and~\cite[Section~2]{KS21}; Karczmarz~\cite[Section~2]{Kar23} uses the opposite sign. All algorithms are deterministic, and all time bounds are worst-case and count operations as in the conventions of Section~\ref{sec:fr-problem}.

\subsection{Complete shortest-path supports}\label{sec:fr-supports}

\begin{definition}[Complete shortest-path support]\label{def:fr-support}
Suppose every directed cycle of $G$ has positive total weight and $t_i$ is reachable from $s_i$. The \emph{complete shortest-path support} $H_i$ of pair~$i$ is the subgraph of $G$ consisting of all arcs that lie on at least one shortest $s_i$--$t_i$ path, together with their endpoints. Equivalently, $uv\in A(H_i)$ if and only if
\begin{equation}\label{eq:fr-support}
d_G(s_i,u)+w(uv)+d_G(v,t_i)=d_G(s_i,t_i),
\end{equation}
all three terms finite.
\end{definition}

We prove the equivalence in Lemma~\ref{lem:fr-support}. An arc $uv$ is \emph{tight} for pair~$i$ if $d_G(s_i,u)<\infty$ and $d_G(s_i,v)=d_G(s_i,u)+w(uv)$. A \emph{valid pair} is a pair $(P_1,P_2)$ of vertex-disjoint paths such that $P_i$ is a shortest $s_i$--$t_i$ path for $i=1,2$.

\begin{lemma}[Supports]\label{lem:fr-support}
Under the hypotheses of Definition~\ref{def:fr-support}: (a) $H_i$ is acyclic, and the $s_i$--$t_i$ paths of $H_i$ are exactly the shortest $s_i$--$t_i$ paths of $G$; (b) given a feasible price function for $w$, both supports can be computed in $O(n)$ time.
\end{lemma}

By part~(a), the valid pairs are exactly the pairs of vertex-disjoint paths $P_1,P_2$ such that $P_i$ is an $s_i$--$t_i$ path of $H_i$ for $i=1,2$. For nonnegative weights, part~(a) and the construction in part~(b) are due to B\'erczi and Kobayashi~\cite[Section~3 and Lemma~6]{BK}; the proof below allows arcs of negative weight.

\begin{proof}
Positive cycle totals give two facts: (F1) deleting a nonempty closed subwalk strictly decreases weight; (F2) every subpath of a shortest path is shortest, since a lighter replacement followed by deletions would improve the path. Thus an arc on a shortest path satisfies~\eqref{eq:fr-support} with finite terms. Conversely, that equality makes a shortest prefix, the arc and a shortest suffix a walk of weight $d_G(s_i,t_i)$; by~(F1) it is a path through the arc.

Fix $i$ and put $d(v)=d_G(s_i,v)$. Every arc $uv$ with $d(u)<\infty$ has finite $d(v)$ and nonnegative slack $d(u)+w(uv)-d(v)$, by~(F1). Slacks telescope, so the shortest paths from $s_i$ to any reachable vertex are exactly its paths in the graph $T_i$ of tight arcs. A cycle of $T_i$ would have weight zero, so $T_i$ is a directed acyclic graph (DAG). Consequently $H_i$ consists precisely of the arcs $uv\in T_i$ whose head reaches $t_i$ in $T_i$: the tail has a tight shortest prefix, and concatenating it with $uv$ and a tight suffix is a path in this DAG. This proves~(a) and the description of $H_i$ used in~(b).

For~(b), use the plane embedding computed at the start of Algorithm~\ref{alg:fr-twopaths}, or compute one in $O(n)$ time if needed~\cite[Theorem~1]{CNAO85}. Compute distances $\delta_i$ from $s_i$ under $w_\varphi\ge0$, using two calls in total, one per source, to the linear-time algorithm of Henzinger, Klein, Rao and Subramanian~\cite[Corollary~3.24]{HKRS}. Its restriction to reachable vertices and planar preprocessing to in-degree and out-degree at most two are given in the paragraph \emph{Single-source distances with nonnegative weights} of Supplementary Section~\extref{sec:sp-conventions}; they take $O(n)$ time and use no price computation. Set distances outside the reachable set to $+\infty$. Since $d(v)=\delta_i(v)-\varphi(s_i)+\varphi(v)$, scanning the original arcs tests tightness using $\delta_i(v)=\delta_i(u)+w_\varphi(uv)$ with $\delta_i(u)<\infty$. A backward search from $t_i$ in $T_i$ retains exactly the arcs specified above. The two distance searches, scans and backward searches together take $O(n)$ time.
\end{proof}

\subsection{The top-level algorithm}\label{sec:fr-driver}

Algorithm~\ref{alg:fr-twopaths} uses a linear-time embedding~\cite{HT1974,CNAO85}, the linear-time support construction of Lemma~\ref{lem:fr-support}(b), \textsc{Price} (Algorithm~\extref{alg:fr-price} of the Supplementary Material; interface in Section~\ref{sec:fr-price-interface}), and \textsc{Route} (Algorithm~\ref{alg:ra-route}). In Section~\ref{sec:ra-proofs} we prove the following bound for \textsc{Route}.

\begin{theorem}[Routing on complete supports]\label{thm:fr-route}
Let $G,w,s_1,t_1,s_2,t_2$ satisfy the hypotheses of Theorem~\ref{thm:fr-main}, and suppose $t_i$ is reachable from $s_i$ for $i=1,2$. Given a plane embedding of $G$ and the complete shortest-path supports $H_1,H_2$, one can, in deterministic $O(n)$ time, decide whether there are vertex-disjoint paths $P_1\subseteq H_1$ from $s_1$ to $t_1$ and $P_2\subseteq H_2$ from $s_2$ to $t_2$, and return two such paths when they exist.
\end{theorem}

\begin{algorithm}[H]
\caption{\textsc{TwoPaths}: two disjoint shortest paths}\label{alg:fr-twopaths}
\fbox{\begin{minipage}{\dimexpr\linewidth-2\fboxsep-2\fboxrule\relax}\small
\begin{algorithmic}[1]
\Require A directed graph $G$ whose underlying undirected graph is simple and planar; weights $w\colon A(G)\to\mathbb R$ such that every directed cycle has positive total weight; distinct vertices $s_1,t_1,s_2,t_2$; optionally a function $\varphi_0\colon V(G)\to\mathbb R$.
\Ensure A valid pair $(P_1,P_2)$, or the answer that no valid pair exists.
\Statex \AlgPhase{Prepare}
\State Compute a plane embedding of $G$\label{ln:fr-a1-embed} \Comment{\cite{HT1974,CNAO85}}
\If{$t_i$ is not reachable from $s_i$ for some $i\in\{1,2\}$}\label{ln:fr-a1-reach}
    \State \Return ``no valid pair''
\EndIf
\Statex \AlgPhase{Price}
\If{$\varphi_0$ is given and $w_{\varphi_0}(uv)\ge0$ for every arc $uv$}\label{ln:fr-a1-given}
    \State $\varphi\gets\varphi_0$
\ElsIf{$w(uv)\ge0$ for every arc $uv$}\label{ln:fr-a1-zero}
    \State $\varphi\gets0$
\Else
    \State $\varphi\gets\textsc{Price}(G,w)$\label{ln:fr-a1-price} \Comment{Theorem~\ref{thm:fr-price}; Algorithm~\extref{alg:fr-price} (Supplementary Material)}
\EndIf
\Statex \AlgPhase{Supports}
\For{$i=1,2$}
    \State Compute the distances from $s_i$ with respect to $w_\varphi$\label{ln:fr-a1-dist} \Comment{\cite[Cor.~3.24]{HKRS}; Lemma~\ref{lem:fr-support}(b)}
    \State $H_i\gets$ the tight arcs from which $t_i$ is reachable along tight arcs\label{ln:fr-a1-supp} \Comment{Lemma~\ref{lem:fr-support}(b)}
\EndFor
\Statex \AlgPhase{Route}
\State \Return $\textsc{Route}(G,H_1,H_2)$\label{ln:fr-a1-route} \Comment{Algorithm~\ref{alg:ra-route}; Theorem~\ref{thm:fr-route}}
\end{algorithmic}
\end{minipage}}
\end{algorithm}

\paragraph{Correctness and cost.} The embedding, reachability searches and price-feasibility scans take $O(n)$ time. An unreachable pair is correctly rejected; otherwise both supports are defined. If neither supplied nor zero price is feasible, Theorem~\ref{thm:fr-price} applies because positive cycle totals are nonnegative, and computes a price in $O(n\log(n+2))$ time. Lemma~\ref{lem:fr-support}(b) constructs both supports in $O(n)$ time; Theorem~\ref{thm:fr-route} routes in $O(n)$ time and returns paths exactly when they exist. By Lemma~\ref{lem:fr-support}(a), these are exactly the valid pairs. Thus every step except \textsc{Price} is linear, and that call is skipped for nonnegative weights or a supplied feasible price. Sections~\ref{sec:ra-proofs} and~\ref{sec:fr-signed} complete the two theorem proofs after establishing their subroutines.

For a disconnected $G$, the reachability test rejects an unreachable pair, components without terminals contribute no support arcs, and pairs in different components have disjoint supports (Lemma~\ref{lem:ra-base}). Only feasibility of the price is used. Any price algorithm taking time $T(n)$ therefore gives total time $T(n)+O(n)$; in particular, single-source distances~\cite[Theorem~1]{MW} from one vertex give $T(n)=O(n\log^2n/\log\log n)$, once the arcs added in Section~\ref{sec:fr-closing}, which keep the graph planar and create no negative cycle, have made every vertex reachable.

\subsection{The routing interface}\label{sec:fr-route-interface}

The supports in Theorem~\ref{thm:fr-route} come from one weight function with positive cycle totals, not from arbitrary acyclic subgraphs: Lemma~\ref{lem:ra-signed} uses their common origin. Arcs may be shared, and $H_1\cup H_2$ may contain directed cycles. We describe how Algorithm~\ref{alg:ra-route} exploits this structure.

\paragraph{The signed union.} We reverse every arc of $H_2$ and take the union $U\coloneqq H_1\cup\rev{H_2}$. The first path from $s_1$ to $t_1$ and the reversed second path from $t_2$ to $s_2$ visit the strong components of $U$ in a common topological order. By a lemma of B\'erczi and Kobayashi~\cite[Lemma~7]{BK}, used as Lemma~\ref{lem:ra-signed}(a), every directed cycle of $U$ comes from arcs common to both supports. Each nontrivial strong component therefore induces the same DAG in both supports. Example~\ref{ex:ra-select} illustrates this structure.

\paragraph{Base cases and ends.} If no vertex lies in both supports, any two paths of the supports are disjoint. If exactly one strong component of $U$ contains vertices of both supports, bypass tests and one instance of two vertex-disjoint paths with prescribed endpoints in a directed acyclic graph~\cite{Tholey12} decide the instance (Lemma~\ref{lem:ra-base}). Otherwise the first and the last such components are the two \emph{ends}. At each end the rest of the instance attaches to one face of the end graph, whose boundary consists of two directed chains (Section~\ref{sec:ra-faces}); the possible exits of the two routes are characterized by where they lie on these chains (Lemmas~\ref{lem:ra-generic} and~\ref{lem:ra-exceptional}). We replace each end by one of a constant number of planar gadgets. A vertex internal to both chains is a \emph{gate}. When the routes follow separate copies of the two chains, we mark each copy of a gate by a directed edge (a \emph{marker dart}). At most one of these two darts may be used if the routes are to be disjoint in the original graph (Lemma~\ref{lem:ra-gadgets}).

\paragraph{The sweep.} We process the strong components between the ends in topological order. At each step a closed curve crosses the arcs from the processed part to the unprocessed part once each (Lemma~\ref{lem:rb-cuts}). We call these arcs \emph{positions}. Ignoring the marker restrictions for now, we record which pairs of positions the two routes can reach disjointly from the first end. We show that the partners of each position form one interval in the cyclic order of the other route's positions that occur in some pair (Lemma~\ref{lem:rb-frontier}). Enforcing the marker restrictions during the sweep can destroy the closure property used to prove this fact (Example~\ref{ex:ra-nonlattice}). Each component changes the relation locally (Lemmas~\ref{lem:rb-sectors}, \ref{lem:rb-transits} and~\ref{lem:rb-projection}), and all changes together take $O(n)$ time (Lemma~\ref{lem:rb-maintenance}).

\paragraph{Enforcing gate capacity.} The sweep may return routes that use both copies of a gate. To search among all possible route pairs, we represent their flows by integer heights on faces, with auxiliary variables at vertices. We show how to encode the parity and capacity conditions by difference constraints on two coordinates per integer variable (Lemma~\ref{lem:ra-heights}). The sweep solution supplies a feasible potential for these constraints, so we can compute the required distances by Dijkstra's algorithm with integer buckets (Lemma~\ref{lem:ra-buckets}). We then test the marker restrictions using extreme solutions or a 2-SAT instance with only three possible values per coordinate (Lemma~\ref{lem:ra-window}). Finally we restore the contracted parts of the supports beyond the ends and reverse the second route to obtain the two paths in $G$.

\paragraph{Dependencies.} The routing construction uses Appendices~\extref{app:ra-heights} (end gadgets and heights) and~\extref{app:rb-frontier} (sweep proofs and implementation) of the Supplementary Material. Neither uses the pricing construction. Section~\ref{sec:ra-proofs} assembles the routing theorem from the signed-union and end lemmas, the sweep and the height system. The base case with one shared component and the exceptional choice $AB$ at an end use Tholey's linear-time DAG algorithm (Theorem~\ref{thm:ra-tholey}; Lemmas~\ref{lem:ra-base} and~\ref{lem:ra-exceptional}); the other choices at the ends need only a constant number of searches and scans. Linear sweep maintenance (Lemma~\ref{lem:rb-maintenance}) uses Gabow--Tarjan static tree set union~\cite{GT85}: each union links a position to its parent in one of four forests built before the sweep. Classical union--find instead gives $O(n\,\alpha(n))$ routing time, with $\alpha$ the inverse Ackermann function. This suffices for Theorem~\ref{thm:fr-main}. The linear bound of Theorem~\ref{thm:fr-linear} uses static tree set union.

\paragraph{Published ingredients.} We build the supports as in~\cite[Section~3, before Lemma~6]{BK}, using the single-source algorithm of~\cite[Corollary~3.24]{HKRS} on nonnegative reduced weights. The existence of a feasible price follows from~\cite[Section~2]{KS21}. Routing on the supports uses the directed-cycle lemma of~\cite[Lemma~7]{BK} and the algorithms of~\cite{Tholey12} and~\cite{GT85}. B\'erczi and Kobayashi solve the routing problem on complete shortest-path supports in polynomial time by searching pairs of exclusive arcs~\cite[Section~3, Lemma~8]{BK}. We give a linear-time routing algorithm for planar inputs with the complete supports supplied.

\subsection{The price interface}\label{sec:fr-price-interface}

\textsc{Price} receives the unembedded graph and its arc weights. If every directed cycle has nonnegative weight, it returns a feasible price in $O(n\log(n+2))$ time (Theorem~\ref{thm:fr-price}), using $O(n\log(n+2))$ space (Section~\extref{sec:sp-algorithm} of the Supplementary Material). The two-path algorithm calls it only when some arc weight is negative and no feasible price is supplied. Following the bottom-up approach of Fakcharoenphol and Rao~\cite{FR06}, we recursively divide the graph into pieces and combine tables of distances between boundary vertices. We show that merging two children takes time linear in the number of edges of their parent plus the square of the sum of their boundary sizes. These costs sum to $O(n\log(n+2))$. A top-down pass then extends the prices to all vertices (Algorithm~\extref{alg:fr-price} in the Supplementary Material). Section~\ref{sec:fr-signed} treats inputs that violate the cycle hypotheses.

\section{Complete supports and their shared components}\label{sec:ra-supports}

Throughout Sections~\ref{sec:ra-supports}--\ref{sec:ra-gates}, fix the embedded instance and complete supports of Theorem~\ref{thm:fr-route}. Both supports come from the same weight function, all cycle totals are positive, and both prescribed pairs are reachable. Lemma~\ref{lem:fr-support}(a) shows that each support is acyclic and identifies valid pairs with vertex-disjoint paths in the two supports. The weights enter once more in Lemma~\ref{lem:ra-signed}; afterwards only the supports and embedding matter. No weight is perturbed, and each support keeps every shortest path of its pair.

We use the directed-cycle lemma of B\'erczi and Kobayashi~\cite[Lemma~7]{BK} to show that the two supports coincide on each nontrivial strong component of their signed union (Section~\ref{sec:ra-signed}). We then illustrate why the supports must be complete (Section~\ref{sec:ra-example}) and give the routing algorithm (Section~\ref{sec:ra-driver}).

\subsection{The signed union}\label{sec:ra-signed}

Let $\rev{H_2}$ be the reversal of $H_2$. The \emph{signed union} $U\coloneqq H_1\cup\rev{H_2}$ is the digraph on $V(H_1)\cup V(H_2)$ with one arc $uv$ for every arc $uv$ of $H_1$ and one arc $vu$ for every arc $uv$ of $H_2$. An arc of $U$ \emph{belongs} to pair~1 or to pair~2 accordingly, and the arc of $G$ it comes from is its \emph{original arc}; two arcs of $U$ may join the same ordered pair of vertices, and are then drawn as two parallel curves next to their common edge of $G$. An arc of a support is \emph{common} if it lies in both supports and \emph{exclusive} otherwise; a common arc $uv$ gives the two opposite arcs $uv$ and $vu$ of $U$. A vertex of $V(H_1)\cap V(H_2)$ is \emph{shared}.

Every $s_1$--$t_1$ path of $H_1$ is a directed path of $U$, and so is the reversal of every $s_2$--$t_2$ path of $H_2$, which runs from $t_2$ to $s_2$. In $U$ both pairs therefore move forward, pair~2 against its original direction. A \emph{route of pair~1} is a directed path of $H_1$, and a \emph{route of pair~2} is the reversal of a directed path of $H_2$; both are directed paths of $U$. We fix one topological order of the condensation of $U$, the \emph{signed order}; ``before'' and ``after'' refer to it. A strong component of $U$ is \emph{shared} if it contains a shared vertex.

\begin{lemma}[The signed union]\label{lem:ra-signed}
Under the hypotheses of Theorem~\ref{thm:fr-route}:
\begin{enumerate}
\item[(a)] Every directed cycle of $U$ consists of arcs whose original arc belongs to both $H_1$ and $H_2$.
\item[(b)] Consequently every strong component $D$ of $U$ with at least two vertices consists of vertices of both supports and induces the same acyclic subgraph of $G$ in $H_1$ and in $H_2$, namely the subgraph of the common arcs with both ends in $D$. Two vertices lie in one strong component of $U$ if and only if an undirected path of common arcs joins them.
\item[(c)] Every $s_1$--$t_1$ path of $H_1$, as well as the reversal of every $s_2$--$t_2$ path of $H_2$, meets the strong components of $U$ in an order compatible with the signed order, and meets each of them in one subpath, possibly empty.
\end{enumerate}
\end{lemma}

For a strong component $D$ with at least two vertices we call the subgraph of (b) the \emph{common DAG} of $D$ and denote it by the same letter.

\begin{proof}
Write $d_i(v)\coloneqq d_G(s_i,v)$ and $d_i^*(v)\coloneqq d_G(v,t_i)$. The shortest-subpath argument of Lemma~\ref{lem:fr-support} gives
\begin{equation}\label{eq:ra-tight}
\begin{gathered}
d_i(v)=d_i(u)+w(uv)\quad\text{for every arc } uv\in A(H_i),\\
d_i(x)+d_i^*(x)=d_G(s_i,t_i)\quad\text{for every vertex } x\in V(H_i).
\end{gathered}
\end{equation}
Thus every $H_i$-path from $x$ to $y$ has weight $d_i(y)-d_i(x)$.

(a) Since all cycle totals are positive, a feasible price $\varphi$ exists (Section~\ref{sec:fr-problem}). Reweighting by $\varphi$ preserves both complete supports and every cycle total, and makes all arc weights nonnegative. B\'erczi and Kobayashi's lemma~\cite[Lemma~7]{BK} therefore applies to these same supports: every arc on a directed cycle of $H_1\cup\rev{H_2}$ comes from a common arc. The price is used only for this proof, not computed by the routing algorithm.

(b) Every arc internal to a nontrivial strong component lies on a directed cycle, so its original arc is common by~(a), and every vertex of the component is shared. Hence both supports induce exactly the common arcs there, an acyclic graph by Lemma~\ref{lem:fr-support}(a). These common arcs connect the component; conversely each common arc appears in both directions in $U$, so connected vertices belong to one strong component.

(c) The condensation of $U$ is acyclic. Any directed path therefore visits its strong components in topological order without returning to one, proving both assertions for pair~1 and the reversal of pair~2.
\end{proof}

Part~(a) is Lemma~7 of B\'erczi and Kobayashi; part~(b) is the observation behind their common-arc contraction~\cite[Section~3]{BK}. By \eqref{eq:ra-tight} and the triangle inequality, $d_1-d_2$ is nondecreasing along $H_1$-paths between shared vertices and nonincreasing along $H_2$-paths, as Cao, Qi and Wang show for the larger graphs of arcs tight for $d_1$ and for $d_2$~\cite[Lemma~6.2]{CQW}. Two hypotheses of Theorem~\ref{thm:fr-route} are essential to the proof of Lemma~\ref{lem:ra-signed}: positive cycle totals, and the origin of both supports in one weight function. Positive cycle totals ensure acyclic supports and permit the application in~(a); zero-weight cycles can destroy these conclusions. Common origin is also needed: for arbitrary acyclic sets $H_1=\{xy,zv\}$ and $H_2=\{zy,xv\}$, the signed union contains the cycle $x,y,z,v$ of exclusive arcs.

\subsection{Example: selecting from complete supports}\label{sec:ra-example}

The routing never fixes a shortest path of one pair in advance. The following example shows why it cannot; it is the running example of Sections~\ref{sec:ra-supports}--\ref{sec:rb-sweep}.

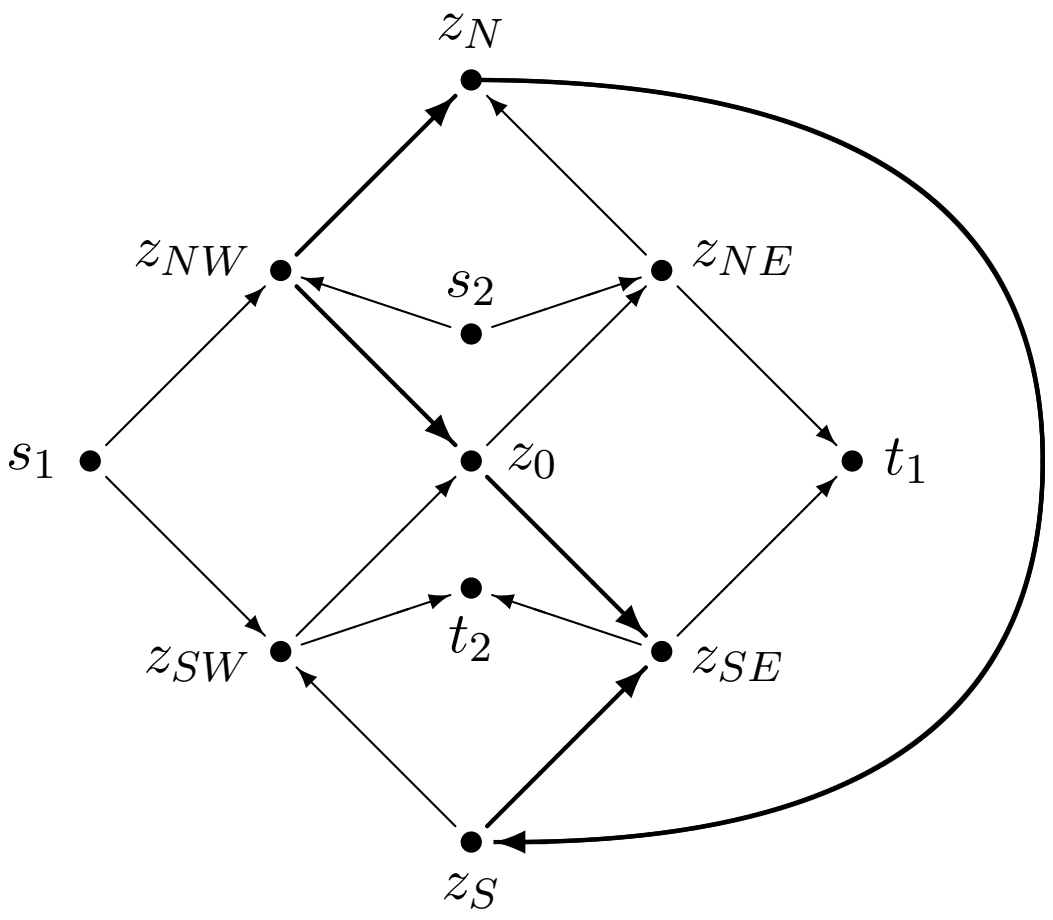
\begin{figure}[ht]
\centering
\BeginAccSupp{method=escape,Alt={Directed graph with five shortest paths for each pair. Only two pairings avoid a common vertex. The caption identifies the shared arcs.}}%
\setlength{\unitlength}{0.42cm}
\begin{picture}(19,15)(-8,-7.5)
\thicklines
\put(-2.75,2.75){\vector(1,-1){2.5}}
\put(0.25,-0.25){\vector(1,-1){2.5}}
\put(-2.75,3.25){\vector(1,1){2.5}}
\put(0.25,-5.75){\vector(1,1){2.5}}
\qbezier(0,6)(9,6)(9,0)
\qbezier(9,0)(9,-6)(0.6,-6)
\put(1.2,-6){\vector(-1,0){0.85}}
\thinlines
\put(-5.75,0.25){\vector(1,1){2.5}}
\put(-5.75,-0.25){\vector(1,-1){2.5}}
\put(3.25,2.75){\vector(1,-1){2.5}}
\put(3.25,-2.75){\vector(1,1){2.5}}
\put(-2.75,-2.75){\vector(1,1){2.5}}
\put(0.25,0.25){\vector(1,1){2.5}}
\put(-0.33,2.11){\vector(-3,1){2.34}}
\put(0.33,2.11){\vector(3,1){2.34}}
\put(2.75,3.25){\vector(-1,1){2.5}}
\put(-0.25,-5.75){\vector(-1,1){2.5}}
\put(-2.67,-2.89){\vector(3,1){2.34}}
\put(2.67,-2.89){\vector(-3,1){2.34}}
\put(-6,0){\circle*{0.3}}\put(6,0){\circle*{0.3}}\put(0,6){\circle*{0.3}}\put(0,-6){\circle*{0.3}}
\put(0,0){\circle*{0.3}}\put(0,2){\circle*{0.3}}\put(0,-2){\circle*{0.3}}
\put(-3,3){\circle*{0.3}}\put(3,3){\circle*{0.3}}\put(-3,-3){\circle*{0.3}}\put(3,-3){\circle*{0.3}}
\put(-6.5,0){\makebox(0,0)[r]{$s_1$}}
\put(6.5,0){\makebox(0,0)[l]{$t_1$}}
\put(0,6.5){\makebox(0,0)[b]{$z_N$}}
\put(0,-6.5){\makebox(0,0)[t]{$z_S$}}
\put(0.55,0){\makebox(0,0)[l]{$z_0$}}
\put(0,2.45){\makebox(0,0)[b]{$s_2$}}
\put(0,-2.45){\makebox(0,0)[t]{$t_2$}}
\put(-3.45,3.2){\makebox(0,0)[r]{$z_{NW}$}}
\put(3.45,3.2){\makebox(0,0)[l]{$z_{NE}$}}
\put(-3.45,-3.2){\makebox(0,0)[r]{$z_{SW}$}}
\put(3.45,-3.2){\makebox(0,0)[l]{$z_{SE}$}}
\end{picture}\EndAccSupp{}%
\caption{The graph of Example~\ref{ex:ra-select}. Thick arcs are common to both supports; they form the common DAG of the shared component $D=\{z_{NW},z_0,z_{SE},z_N,z_S\}$, and the curved one is $z_Nz_S$. The thin arcs incident with $s_1$, $t_1$ or $z_0$ belong to $H_1$ only, the other thin arcs to $H_2$ only. The four arcs at $z_0$ and the arc $z_Nz_S$ have weight~$2$, all others weight~$1$. Each pair has five shortest paths, but only two of the 25 combinations are disjoint, and each of the six remaining paths meets every path of the other pair.}\label{fig:ra-select}
\end{figure}

\begin{example}[Selecting from complete supports]\label{ex:ra-select}
The graph of Figure~\ref{fig:ra-select} has eleven vertices, placed at
\[
s_1=(-3,0),\ t_1=(3,0),\ z_N=(0,3),\ z_S=(0,-3),\ z_0=(0,0),\ s_2=(0,1),\ t_2=(0,-1),
\]
$z_{NW}=(-\tfrac32,\tfrac32)$, $z_{NE}=(\tfrac32,\tfrac32)$, $z_{SW}=(-\tfrac32,-\tfrac32)$ and $z_{SE}=(\tfrac32,-\tfrac32)$, and seventeen arcs. The five arcs $z_{NW}z_0$, $z_{SW}z_0$, $z_0z_{NE}$, $z_0z_{SE}$ and $z_Nz_S$ have weight~$2$; the twelve arcs $s_1z_{NW}$, $s_1z_{SW}$, $z_{NE}t_1$, $z_{SE}t_1$, $s_2z_{NW}$, $s_2z_{NE}$, $z_{NW}z_N$, $z_{NE}z_N$, $z_Sz_{SW}$, $z_Sz_{SE}$, $z_{SW}t_2$ and $z_{SE}t_2$ have weight~$1$. All arcs are straight except $z_Nz_S$, which is drawn outside the square $s_1,z_N,t_1,z_S$. The only directed cycle is $z_0,z_{NE},z_N,z_S,z_{SW},z_0$, of weight $2+1+2+1+2=8$.

\emph{Distances and supports.} The distances are
\begin{center}\small
\begin{tabular}{c|ccccccccccc}
$v$ & $s_1$ & $t_1$ & $s_2$ & $t_2$ & $z_N$ & $z_S$ & $z_0$ & $z_{NW}$ & $z_{NE}$ & $z_{SW}$ & $z_{SE}$\\ \hline
$d_G(s_1,v)$ & 0 & 6 & $\infty$ & 2 & 2 & 4 & 3 & 1 & 5 & 1 & 5\\
$d_G(v,t_1)$ & 6 & 0 & 2 & $\infty$ & 4 & 2 & 3 & 5 & 1 & 5 & 1\\
$d_G(s_2,v)$ & $\infty$ & 2 & 0 & 6 & 2 & 4 & 3 & 1 & 1 & 5 & 5\\
$d_G(v,t_2)$ & 2 & $\infty$ & 6 & 0 & 4 & 2 & 3 & 5 & 5 & 1 & 1
\end{tabular}
\end{center}
so $d_G(s_1,t_1)=d_G(s_2,t_2)=6$. By the formula of Definition~\ref{def:fr-support}, every arc lies in at least one support. The six arcs $s_1z_{NW}$, $s_1z_{SW}$, $z_{NE}t_1$, $z_{SE}t_1$, $z_{SW}z_0$, $z_0z_{NE}$ lie in $H_1$ only; the six arcs $s_2z_{NW}$, $s_2z_{NE}$, $z_{NE}z_N$, $z_Sz_{SW}$, $z_{SW}t_2$, $z_{SE}t_2$ lie in $H_2$ only; and the five arcs $z_{NW}z_0$, $z_0z_{SE}$, $z_{NW}z_N$, $z_Nz_S$, $z_Sz_{SE}$ are common. For instance $z_{NE}z_N$ is not in $H_1$, since $5+1+4=10\ne6$, but it is in $H_2$, since $1+1+4=6$.

\emph{Shortest paths.} Pair~1 has the five shortest paths
\[
s_1z_{NW}z_0z_{NE}t_1,\ \ s_1z_{NW}z_0z_{SE}t_1,\ \ s_1z_{NW}z_Nz_Sz_{SE}t_1,\ \ s_1z_{SW}z_0z_{NE}t_1,\ \ s_1z_{SW}z_0z_{SE}t_1,
\]
and pair~2 the five shortest paths
\[
s_2z_{NW}z_0z_{SE}t_2,\ \ s_2z_{NW}z_Nz_Sz_{SW}t_2,\ \ s_2z_{NW}z_Nz_Sz_{SE}t_2,\ \ s_2z_{NE}z_Nz_Sz_{SW}t_2,\ \ s_2z_{NE}z_Nz_Sz_{SE}t_2.
\]
Exactly two of the 25 combinations are disjoint:
\[
(s_1z_{NW}z_0z_{SE}t_1,\ s_2z_{NE}z_Nz_Sz_{SW}t_2)\quad\text{and}\quad(s_1z_{SW}z_0z_{NE}t_1,\ s_2z_{NW}z_Nz_Sz_{SE}t_2).
\]
Each of the other six shortest paths meets every shortest path of the other pair. Every path of pair~1 begins with $s_1z_{NW}$ or $s_1z_{SW}$ and ends with $z_{NE}t_1$ or $z_{SE}t_1$; every path of pair~2 begins with $s_2z_{NW}$ or $s_2z_{NE}z_N$ and ends with $z_{SW}t_2$ or $z_{SE}t_2$. So $s_1z_{NW}z_0z_{NE}t_1$ (through $z_{NW}$ and $z_{NE}$), $s_1z_{NW}z_Nz_Sz_{SE}t_1$ (through $z_{NW}$ and $z_N$) and $s_1z_{SW}z_0z_{SE}t_1$ (through $z_{SW}$ and $z_{SE}$) meet every path of pair~2; and $s_2z_{NW}z_Nz_Sz_{SW}t_2$ (through $z_{NW}$ and $z_{SW}$), $s_2z_{NE}z_Nz_Sz_{SE}t_2$ (through $z_{NE}$ and $z_{SE}$) and $s_2z_{NW}z_0z_{SE}t_2$ (through $z_{NW}$ and $z_0$, which every path of pair~1 not through $z_{NW}$ uses) meet every path of pair~1. A method that commits to one shortest path of a pair before looking at the other pair can therefore miss every valid pair.

\emph{Signed union.} The strong components of $U$ are $D\coloneqq\{z_{NW},z_0,z_{SE},z_N,z_S\}$, held together by the five common arcs, and six single vertices. The shared vertices are those of $D$, $z_{SW}$ and $z_{NE}$, so the shared components are $\{z_{SW}\}$, $D$ and $\{z_{NE}\}$, and one signed order is
\[
\{s_1\},\ \{t_2\},\ \{z_{SW}\},\ D,\ \{z_{NE}\},\ \{t_1\},\ \{s_2\}.
\]
The common DAG $D$ has the single source $z_{NW}$ and the single sink $z_{SE}$, joined by the two directed paths $z_{NW}z_Nz_Sz_{SE}$ and $z_{NW}z_0z_{SE}$.

\emph{Cuts.} Process the components in this order. After each shared component we list the arcs of $U$ from processed to unprocessed vertices (an arc of pair~2 is written in the direction of $U$, reversed with respect to $G$) and the \emph{compatible} pairs of such arcs, one of pair~1 and one of pair~2, that end routes of pair~1 from $s_1$ and of pair~2 from $t_2$ with no common vertex other than, possibly, their last vertices (the heads of the two arcs).
\begin{itemize}
\item After $\{s_1\},\{t_2\},\{z_{SW}\}$: pair~1 uses $s_1z_{NW}$ or $z_{SW}z_0$, pair~2 uses $t_2z_{SE}$ or $z_{SW}z_S$. Three of the four combinations are compatible; $(z_{SW}z_0,\,z_{SW}z_S)$ is not, since both routes would occupy $z_{SW}$.
\item After $D$: pair~1 uses $z_0z_{NE}$ or $z_{SE}t_1$, pair~2 uses $z_{NW}s_2$ or $z_Nz_{NE}$. The compatible pairs are $(z_{SE}t_1,\,z_Nz_{NE})$, with the transit $z_{NW}\to z_0\to z_{SE}$ of pair~1 and the transit $z_N\to z_S$ of pair~2 (in the direction of $G$); $(z_0z_{NE},\,z_{NW}s_2)$, where pair~1 enters $D$ at $z_0$ from $z_{SW}$ and leaves at once while pair~2 crosses $D$ on $z_{NW}\to z_N\to z_S\to z_{SE}$; and $(z_0z_{NE},\,z_Nz_{NE})$.
\item After $\{z_{NE}\}$: pair~1 uses $z_{NE}t_1$ or $z_{SE}t_1$, pair~2 uses $z_{NW}s_2$ or $z_{NE}s_2$. The pair $(z_0z_{NE},z_Nz_{NE})$ is no longer compatible, because both routes would enter $z_{NE}$. The two compatible pairs $(z_{SE}t_1,\,z_{NE}s_2)$ and $(z_{NE}t_1,\,z_{NW}s_2)$ are the last arcs of the routes of the two valid pairs above.
\end{itemize}
In the first compatible pair after $D$, the two transits lie on the two different directed source--sink paths of $D$, and the source $z_{NW}$ and the sink $z_{SE}$ of $D$, the endpoints of the transit of pair~1, do not lie on the transit of pair~2; Section~\ref{sec:rb-sectors} makes this test precise.
\end{example}

The example shows the decision being taken cut by cut on complete supports. Its first and last shared components are single vertices; Section~\ref{sec:ra-gadgets} returns to its first end, and Figure~\ref{fig:ra-ends} shows a larger end component.

\subsection{Base cases and the routing driver}\label{sec:ra-driver}

The base cases and one case of Section~\ref{sec:ra-exits} use a single external routine.

\begin{theorem}[Two disjoint paths in a DAG~\cite{Tholey12}]\label{thm:ra-tholey}
Let $D'$ be a directed acyclic graph and let $(x_1,y_1)$ and $(x_2,y_2)$ be two prescribed pairs of vertices of $D'$, the four vertices distinct. In $O(|V(D')|+|A(D')|)$ time one can either report vertex-disjoint directed paths of $D'$ from $x_1$ to $y_1$ and from $x_2$ to $y_2$, or determine that none exist.
\end{theorem}

Tholey's algorithm is used in this form by Cao, Qi and Wang~\cite[p.~24 and proof of Lemma~5.9]{CQW} and Bentert et al.~\cite[pp.~26:5 and~26:9]{BNRZ21}: both pairs use one DAG with distinct prescribed endpoints. We attach four new terminals to ensure distinct endpoints and to make a zero-length internal route occupy its vertex. Lemma~\ref{lem:ra-base}(b) is the strong-component form of the base case of~\cite[Lemma~5.9]{CQW}, in which the two paths can meet only where $d_1-d_2$ takes a single value.

\begin{lemma}[Base cases]\label{lem:ra-base}
Under the hypotheses of Theorem~\ref{thm:fr-route}:
\begin{enumerate}
\item[(a)] If no vertex is shared, then every $s_1$--$t_1$ path of $H_1$ and every $s_2$--$t_2$ path of $H_2$ are vertex-disjoint.
\item[(b)] If exactly one strong component $C$ of $U$ is shared, then one can, in $O(n)$ time, decide whether a valid pair exists, and return one if it does, by at most four searches and at most one call of Theorem~\ref{thm:ra-tholey} on the common DAG of $C$, or on the single vertex of $C$ if $C$ has only one, with four new terminals attached.
\end{enumerate}
\end{lemma}

\begin{proof}
(a) A common vertex of the two paths would lie in both supports.

(b) A vertex common to a path of $H_1$ and a path of $H_2$ is shared, and every shared vertex lies in $C$. Search $H_1-V(C)$ from $s_1$, taking the search to be empty if $s_1\in C$. If the search reaches $t_1$, find an $s_2$--$t_2$ path by one search in $H_2$ and return the two paths. They are disjoint because the first avoids $C$. If this bypass fails, try the symmetric test for pair~2. If neither pair can bypass $C$, every $s_i$--$t_i$ path of $H_i$ meets $C$, in one subpath by Lemma~\ref{lem:ra-signed}(c). The arcs of this subpath are arcs of $H_i$ with both ends in $C$, that is, arcs of the common DAG $D$ of $C$ by Lemma~\ref{lem:ra-signed}(b); if $C$ is a single vertex, $D$ has no arcs. Let $S_i$ be the set of vertices $x\in C$ such that some path of $H_i$ from $s_i$ to $x$ meets $C$ only in $x$, and $T_i$ the set of $y\in C$ such that some path of $H_i$ from $y$ to $t_i$ meets $C$ only in $y$. The search from $s_i$ in $H_i-V(C)$ above, followed by a scan of the arcs entering $C$, finds $S_i$ together with a search forest that stores one such path for each $x\in S_i$; if $s_i\in C$, then $S_i=\{s_i\}$. A reverse search from $t_i$ gives $T_i$ in the same way. Let $D'$ be $D$ together with four new vertices $s_1',t_1',s_2',t_2'$, the new terminals, and the arcs $s_i'x$ for $x\in S_i$ and $yt_i'$ for $y\in T_i$. Both pairs are routed in this one graph, and it is acyclic: $D$ is acyclic, the $s_i'$ are sources and the $t_i'$ are sinks. Call Theorem~\ref{thm:ra-tholey} on $D'$ with the pairs $(s_1',t_1')$ and $(s_2',t_2')$.

If $(P_1,P_2)$ is a valid pair, let $x_i$ and $y_i$ be the first and last vertices of $P_i$ in $C$; then $x_i\in S_i$, $y_i\in T_i$, and $s_i'$, the subpath of $P_i$ from $x_i$ to $y_i$ and $t_i'$ form two vertex-disjoint paths of $D'$. Conversely, let the routine return disjoint paths $s_i',x_i,\dots,y_i,t_i'$. Prefix the part from $x_i$ to $y_i$ by the stored path of $H_i$ from $s_i$ to $x_i$, and append the stored path from $y_i$ to $t_i$. The result is a walk in $H_i$ from $s_i$ to $t_i$, hence a path because $H_i$ is acyclic, hence a shortest path by Lemma~\ref{lem:fr-support}(a). The two parts inside $C$ are disjoint. The parts of the $i$th path outside $C$ consist of vertices of $H_i$ that are not shared, since every shared vertex is in $C$; so they meet neither $C$ nor the other path. Hence the two lifted paths are disjoint. Every step is a search or a scan of size $O(n)$, and the routine takes $O(|V(D')|+|A(D')|)=O(n)$ time.
\end{proof}

From now on we assume that $U$ has at least two shared components. Section~\ref{sec:ra-ends} treats the first and the last of them, Section~\ref{sec:rb-sweep} the components in between, and Section~\ref{sec:ra-gates} the vertices that the end gadgets duplicate. Algorithm~\ref{alg:ra-route} puts the pieces together. Besides linear-time strong components~\cite{Tarjan}, searches and Theorem~\ref{thm:ra-tholey}, it calls two subroutines. \textsc{Sweep} (Algorithm~\ref{alg:rb-sweep}) receives an opened instance $\raO_c$ (Definition~\ref{def:ra-opened}) with the relaxed relations of its end gadgets (Lemma~\ref{lem:ra-gadgets}(c)); in $O(n)$ time it decides whether $\raO_c$ has a solution, which may use both darts of a marker pair, and returns one (Section~\ref{sec:ra-proofs} states exactly what is used). \textsc{GateHeights} (Algorithm~\ref{alg:ra-gates}) receives $\raO_c$ and such a solution; in $O(n)$ time it returns a solution that respects all marker pairs, or reports that none exists (Lemmas~\ref{lem:ra-heights}--\ref{lem:ra-buckets}).

\begin{algorithm}[H]
\caption{\textsc{Route}: two disjoint paths in complete shortest-path supports}\label{alg:ra-route}
\fbox{\begin{minipage}{\dimexpr\linewidth-2\fboxsep-2\fboxrule\relax}\small
\begin{algorithmic}[1]
\Require a plane embedding of $G$ and the complete shortest-path supports $H_1,H_2$, under the hypotheses of Theorem~\ref{thm:fr-route}.
\Ensure vertex-disjoint paths $P_1\subseteq H_1$ from $s_1$ to $t_1$ and $P_2\subseteq H_2$ from $s_2$ to $t_2$, or the answer that none exist.
\Statex \AlgPhase{Condense}
\State Form $U$, its strong components and the signed order.\label{ln:ra-route-scc} \Comment{Lemma~\ref{lem:ra-signed}; \cite{Tarjan}}
\If{at most one strong component of $U$ is shared}\label{ln:ra-route-base}
  \State \Return the answer of Lemma~\ref{lem:ra-base}.
\EndIf
\Statex \AlgPhase{Ends}
\State Build the end graphs $E^-,E^+$, their active faces and their chains.\label{ln:ra-route-ends} \Comment{Lemmas~\ref{lem:ra-endgraphs}, \ref{lem:ra-faces}}
\State Find the admissible exits of the exceptional choices $A$, $B$ and $AB$ at each end (pair~2 at the source corner or pair~1 at the sink corner of the active face; pairs exchanged at $E^+$).\label{ln:ra-route-exc} \Comment{Lemma~\ref{lem:ra-exceptional}}
\State For every end choice $c$, build the opened instance $\raO_c$ with its marker pairs.\label{ln:ra-route-open} \Comment{Definition~\ref{def:ra-opened}}
\Statex \AlgPhase{Sweep}
\For{every end choice $c$}\label{ln:ra-route-sweep}
  \State Run \textsc{Sweep} on $\raO_c$; keep its solution, if any. \Comment{Algorithm~\ref{alg:rb-sweep}}
\EndFor
\Statex \AlgPhase{Gates and lift}
\For{every end choice $c$ with a solution}\label{ln:ra-route-gates}
  \State Run \textsc{GateHeights} on $\raO_c$ and this solution. \Comment{Algorithm~\ref{alg:ra-gates}}
  \If{it returns a solution of $\raO_c$ that respects the marker pairs}
    \State Lift it to $P_1\subseteq H_1$ and $P_2\subseteq H_2$, reversing pair~$2$, and \Return them.\label{ln:ra-route-lift} \Comment{Lemma~\ref{lem:ra-gadgets}(d)}
  \EndIf
\EndFor
\State \Return that no valid pair exists.\label{ln:ra-route-no}
\end{algorithmic}
\end{minipage}}
\end{algorithm}

\paragraph{Correctness and cost.} Lemma~\ref{lem:ra-base} settles the base cases. Otherwise Lemma~\ref{lem:ra-gadgets}(d) reduces the instance to at most $7\cdot7=49$ opened instances. Each is built, swept, tested for gate capacity and, when successful, lifted in $O(n)$ time. Section~\ref{sec:ra-proofs} proves that these steps retain every valid pair and gives their complete cost analysis.

\section{The two end components}\label{sec:ra-ends}

Let $D^-$ and $D^+$ be the first and the last shared component in the signed order; they are distinct, and either may be a single vertex. We replace each of them, together with the private part of the supports beyond it, by one of a constant number of planar gadgets. Let $V^-$ be the set of vertices of $U$ in components before $D^-$, $V^+$ the set in components after $D^+$, and $V^\circ$, the \emph{middle}, the set in components strictly between $D^-$ and $D^+$. Vertices of $V^-$ and $V^+$ are not shared, since $D^-$ and $D^+$ are the first and the last shared components. Put $V_i^\pm\coloneqq V^\pm\cap V(H_i)$; thus $V^\pm$ is the disjoint union of $V_1^\pm$ and $V_2^\pm$.

\subsection{End graphs and their faces}\label{sec:ra-faces}

Let $\widetilde G$ be the plane graph obtained from the drawing of $H_1\cup H_2$ in the embedding of $G$ by contracting each nonempty set among $V_1^-$, $V_2^-$, $V_1^+$, $V_2^+$ to a single vertex and deleting the loops that arise. These vertices are the \emph{contracted terminals} $\hat s_1,\hat t_2,\hat t_1,\hat s_2$ of $V_1^-,V_2^-,V_1^+,V_2^+$ respectively. By Lemma~\ref{lem:ra-endgraphs}(a) below each nonempty set is connected, so $\widetilde G$ is a plane graph. If $V_1^-$ is empty, then $s_1\in D^-$ (Lemma~\ref{lem:ra-endgraphs}(a)), and the contracted terminal $\hat s_1$ is a new vertex with the single arc $\hat s_1s_1$, drawn as a leaf in a corner of $s_1$ that is chosen at the end of Section~\ref{sec:ra-faces}. Empty sets $V_2^-$, $V_1^+$, $V_2^+$ are treated in the same way, with the arcs $t_2\hat t_2$, $t_1\hat t_1$ and $\hat s_2s_2$.

The \emph{first end graph} $E^-$ is the subgraph of $\widetilde G$ induced by $V(D^-)\cup\{\hat s_1,\hat t_2\}$, and the \emph{last end graph} $E^+$ the subgraph induced by $V(D^+)\cup\{\hat s_2,\hat t_1\}$; an end graph may have parallel arcs at its contracted terminals. The \emph{first cut} $C^-$ is the set of arcs of $U$ from $V^-\cup V(D^-)$ to the other vertices of $U$, and the \emph{last cut} $C^+$ the set of arcs of $U$ from the other vertices into $V(D^+)\cup V^+$. Their elements are \emph{positions}, of pair~1 or of pair~2 according to the arc of $U$. The \emph{attachment} of a position of $C^-$ is its end in $E^-$: its tail if the tail lies in $D^-$, and otherwise $\hat s_1$ for pair~1 and $\hat t_2$ for pair~2. Attachments at $E^+$ are defined in the same way. In the first end graph, pair~1 starts at $\hat s_1$ and leaves towards the middle; pair~2, in the direction of $G$, arrives from the middle and ends at $\hat t_2$.

We show that the rest of the graph attaches to a single face of each end graph. This lets us describe the choices at the end by the order of the attachments on that face.

\begin{lemma}[End graphs]\label{lem:ra-endgraphs}
Suppose $U$ has at least two shared components.
\begin{enumerate}
\item[(a)] If $V_1^-$ is nonempty, it contains $s_1$, and every vertex of $V_1^-$ is reachable from $s_1$ in $H_1[V_1^-]$; otherwise $s_1\in D^-$. If $V_2^-$ is nonempty, it contains $t_2$, and every vertex of $V_2^-$ reaches $t_2$ in $H_2[V_2^-]$; otherwise $t_2\in D^-$. No arc of $H_1\cup H_2$ joins $V_1^-$ and $V_2^-$, and the arcs of $H_1\cup H_2$ between $V^-$ and the other vertices of $U$ are the arcs of $H_1$ leaving $V_1^-$ and the arcs of $H_2$ entering $V_2^-$.
\item[(b)] $E^-$ is a connected plane acyclic digraph whose only source is $\hat s_1$ and whose only sink is $\hat t_2$. The vertices of $\widetilde G$ outside $E^-$ induce a connected subgraph; hence one face $f^\star$ of $E^-$, the \emph{active face}, contains all of them, and every position of $C^-$ leaves its attachment at a corner of $f^\star$.
\item[(c)] For every valid pair $(P_1,P_2)$, the path $P_1$ contains exactly one position $e_1$ of $C^-$, and the reversal of $P_2$ exactly one position $e_2$. The part of $P_1$ from $s_1$ to the tail of $e_1$, and the part of $P_2$ from the tail of $e_2$ to $t_2$, become in $E^-$ vertex-disjoint directed paths from $\hat s_1$ to the attachment $\xi_1$ of $e_1$ and from the attachment $\xi_2$ of $e_2$ to $\hat t_2$. Such a pair of paths is a pair of \emph{local routes} for $(e_1,e_2)$. Conversely, after a linear-time preprocessing, any local routes for positions $e_1,e_2$ give, in time linear in the length of the paths produced, vertex-disjoint paths of $H_1$ from $s_1$ to the tail of $e_1$ and of $H_2$ from the tail of $e_2$ to $t_2$, inside $V^-\cup V(D^-)$.
\end{enumerate}
The same holds at the last end, with $E^+$, $C^+$, the contracted terminals $\hat s_2,\hat t_1$ and the two pairs exchanged.
\end{lemma}

\begin{proof}
(a) Let $x\in V_1^-$. It lies on an $s_1$--$t_1$ path of $H_1$, whose part from $s_1$ to $x$ visits only components no later than that of $x$ (Lemma~\ref{lem:ra-signed}(c)), so it lies in $H_1[V_1^-]$. In particular $s_1\in V_1^-$. If $V_1^-$ is empty, $s_1$ lies in $D^-$ or before it, because $D^-$ contains a shared vertex, which lies on an $s_1$--$t_1$ path; hence $s_1\in D^-$. The statements for $V_2^-$ follow in the same way from the reversals of $s_2$--$t_2$ paths of $H_2$. An arc of $H_1$ ends in $V(H_1)$, which does not meet $V_2^-$, and an arc of $H_1$ from outside $V^-$ into $V_1^-$ would be an arc of $U$ from a later to an earlier component; similarly for $H_2$.

(b) $E^-$ is a subgraph of the plane graph $\widetilde G$. The subgraph induced by $D^-$ is a single vertex or the common DAG of $D^-$ (Lemma~\ref{lem:ra-signed}(b)), and is acyclic. By (a) the other arcs of $E^-$ leave $\hat s_1$ or enter $\hat t_2$, so $E^-$ is acyclic, $\hat s_1$ is a source and $\hat t_2$ a sink. Let $x$ be a vertex of $D^-$ without an entering arc in $D^-$. It is shared, so it lies on an $s_1$--$t_1$ path of $H_1$. If $x=s_1$, the arc $\hat s_1s_1$ is present. Otherwise the predecessor $u$ of $x$ on that path is not in $D^-$, by the choice of $x$, and it lies in an earlier component, so $u\in V_1^-$ and $\hat s_1x$ is an arc of $E^-$. Hence every vertex of $D^-$ is reachable from $\hat s_1$, and $\hat s_1$ is the only source; symmetrically every vertex reaches $\hat t_2$, which is the only sink. So $E^-$ is connected.

Let $F$ be the vertices of $\widetilde G$ outside $E^-$: those of $V^\circ$ and $D^+$ and the terminals $\hat s_2,\hat t_1$. A vertex in $F\cap V(H_1)$ has a suffix to $\hat t_1$ inside $F$, since signed order never decreases; a vertex in $F\cap V(H_2)$ is similarly joined to $\hat s_2$. A shared vertex in $D^+$ joins these two sets, so $\widetilde G[F]$ is connected and lies in one face $f^\star$ of $E^-$. Every position of $C^-$ joins its attachment to $F$ with interior disjoint from $E^-$, and hence leaves at a corner of $f^\star$.

(c) By Lemma~\ref{lem:ra-signed}(c), $P_1$ starts in $V^-\cup V(D^-)$, ends at $t_1$, which lies outside this set because the later shared component $D^+$ contains a vertex of an $s_1$--$t_1$ path, and never returns to the set once it has left it; so it contains exactly one position of $C^-$. The same holds for the reversal of $P_2$. Before $e_1$, the path $P_1$ first runs in $V_1^-$, possibly not at all, and then in $D^-$; contracting $V_1^-$ to $\hat s_1$ (or prefixing the arc $\hat s_1s_1$) gives a directed path of $E^-$ from $\hat s_1$ to $\xi_1$. The same argument for $P_2$ gives a path from $\xi_2$ to $\hat t_2$. These two paths are disjoint because $P_1$ and $P_2$ are, and because the contracted terminals represent disjoint sets.

For the converse, compute once a search forest of $H_1[V_1^-]$ from $s_1$ and a reverse search forest of $H_2[V_2^-]$ towards $t_2$; by (a) they span these sets. Let $\Upsilon_1$ be a local route from $\hat s_1$ to $\xi_1$. If $\Upsilon_1$ has a first arc $\hat s_1x$, it is the image of an arc $ux$ of $H_1$ with $u\in V_1^-$ (or it is $\hat s_1s_1$); replace it by the forest path from $s_1$ to $u$ followed by $ux$ (or by nothing). If $\Upsilon_1$ is the single vertex $\hat s_1$, the tail $u$ of $e_1$ lies in $V_1^-$, and we take the forest path from $s_1$ to $u$. The remaining arcs of $\Upsilon_1$ are arcs of $D^-$, which are common and hence arcs of $H_1$. The result is a walk in $H_1$, hence a path. The same construction for pair~2 uses the reverse forest. The two paths lie in $V_1^-\cup V(D^-)$ and $V_2^-\cup V(D^-)$, and inside $D^-$ they are the disjoint local routes, so they are disjoint.
\end{proof}

Recall that a corner is an incidence of a vertex with a face (Section~\ref{sec:fr-conventions}); a vertex of degree one has one corner. A corner is a \emph{source corner} if both darts that bound it leave its vertex, and a \emph{sink corner} if both enter it. Subpaths $Z[x,y]$ of a directed path are written as in Section~\ref{sec:fr-conventions}.

We prove the facial structure we need without requiring the source and sink to lie on a common face.

\begin{lemma}[Faces of a bipolar plane DAG]\label{lem:ra-faces}
Let $E$ be a connected plane acyclic digraph with at least one arc, possibly with parallel arcs, with exactly one source and exactly one sink. Then at every vertex other than the source and the sink, the entering darts are consecutive in the rotation. Every face $f$ of $E$ has exactly one source corner, at a vertex $\alpha_f$, and exactly one sink corner, at a vertex $\beta_f$; its boundary walk is the union of two directed paths from $\alpha_f$ to $\beta_f$, its \emph{chains}, and $\alpha_f$ and $\beta_f$ occur only once on it. A vertex other than $\alpha_f,\beta_f$ that occurs on both chains, a \emph{gate} of $f$, is a cut vertex of $E$ separating its source from its sink, and both chains meet the gates of $f$ in the same order.
\end{lemma}

When the source and the sink lie on a common face, the consecutive entering darts at the other vertices and the two directed chains of every face are classical properties of plane bipolar orientations~\cite[Section~5, Proposition~6, properties~(1$'$) and~(2$'$), p.~21]{FZ08}; the lemma does not assume this. Counting changes of dart direction around vertices and faces gives the two chains by Euler's formula. A vertex internal to both chains separates the source from the sink. The full argument opens Appendix~\extref{app:ra-heights}.

For the first end graph we write $f^\star$ for its active face, $\alpha\coloneqq\alpha_{f^\star}$ and $\beta\coloneqq\beta_{f^\star}$ (both corner and vertex, since each occurs once), and $Z_1,Z_2$ for the chains of $f^\star$. If pair~1 can bypass $D^-$, that is, some position of pair~1 is attached at $\hat s_1$, then $\hat s_1$ lies on $f^\star$ and, being a source, $\hat s_1=\alpha$. Likewise a bypass of pair~2 forces $\hat t_2=\beta$. Positions of pair~2 are never attached at $\hat s_1$, and positions of pair~1 never at $\hat t_2$. If $V_1^-$ is empty, the leaf $\hat s_1$ does not change which face contains the rest of the instance, so we may choose a corner of $s_1$ on the active face $f^\star$ whenever $s_1$ is incident with it; every statement of this section holds for every choice. With this choice $\hat s_1$ is the source corner of the active face and $s_1$ lies on both of its chains; pair~1 always occupies $s_1$, and an exit of pair~2 at $s_1$ is excluded by Lemma~\ref{lem:ra-generic}, by Lemma~\ref{lem:ra-exceptional}(b) because $s_1$ lies on both chains, and by the marker pair of $s_1$ in Definition~\ref{def:ra-opened}. Empty sets $V_2^-$, $V_1^+$, $V_2^+$ are treated in the same way.

\begin{figure}[ht]
\centering
\BeginAccSupp{method=escape,Alt={An end graph and its replacement. Two routes that need the same gate correspond to using both marked arcs. The caption lists the exit pairs.}}%
\setlength{\unitlength}{0.4cm}
\begin{picture}(16,10)(-2.5,-5)
\put(-2.5,4.2){\makebox(0,0)[l]{(a)}}
\thinlines
\put(1.65,0){\vector(-1,0){1.3}}
\put(2.157,0.313){\vector(1,2){0.687}}
\put(0.291,0.194){\vector(3,2){2.418}}
\put(0.291,-0.194){\vector(3,-2){2.418}}
\put(3.291,1.806){\vector(3,-2){2.418}}
\put(3.291,-1.806){\vector(3,2){2.418}}
\put(6.291,0.194){\vector(3,2){2.418}}
\put(6.291,-0.194){\vector(3,-2){2.418}}
\put(9.291,1.806){\vector(3,-2){2.418}}
\put(9.291,-1.806){\vector(3,2){2.418}}
\put(9.157,1.687){\vector(1,-2){0.687}}
\put(11.65,0){\vector(-1,0){1.3}}
\thicklines
\put(3,2.35){\vector(0,1){1.3}}
\put(9,2.35){\vector(0,1){1.3}}
\put(3,-3.65){\vector(0,1){1.3}}
\put(9,-3.65){\vector(0,1){1.3}}
\put(-1.65,0){\vector(1,0){1.3}}
\thinlines
\put(2,0){\circle*{0.3}}\put(0,0){\circle*{0.3}}\put(3,2){\circle*{0.3}}\put(3,-2){\circle*{0.3}}
\put(6,0){\circle*{0.3}}\put(9,2){\circle*{0.3}}\put(9,-2){\circle*{0.3}}\put(12,0){\circle*{0.3}}\put(10,0){\circle*{0.3}}
\put(2.5,-0.37){\makebox(0,0)[t]{$\hat s_1$}}
\put(9.5,-0.37){\makebox(0,0)[t]{$\hat t_2$}}
\put(-0.1,0.45){\makebox(0,0)[b]{$\alpha$}}
\put(12.4,0){\makebox(0,0)[l]{$\beta$}}
\put(6,0.5){\makebox(0,0)[b]{$z$}}
\put(2.6,2.5){\makebox(0,0)[r]{$x_1$}}
\put(8.6,2.5){\makebox(0,0)[r]{$x_2$}}
\put(2.6,-2.5){\makebox(0,0)[r]{$y_1$}}
\put(8.6,-2.5){\makebox(0,0)[r]{$y_2$}}
\put(3.3,3.6){\makebox(0,0)[l]{$1$}}
\put(9.3,3.6){\makebox(0,0)[l]{$1$}}
\put(3.3,-3.6){\makebox(0,0)[l]{$2$}}
\put(9.3,-3.6){\makebox(0,0)[l]{$2$}}
\put(-1.6,0.3){\makebox(0,0)[b]{$2$}}
\end{picture}
\qquad
\begin{picture}(14,10)(-1,-5)
\put(-1,4.2){\makebox(0,0)[l]{(b)}}
\thinlines
\put(5.65,0){\vector(-1,0){5.3}}
\put(6.35,0){\vector(1,0){5.3}}
\put(0.291,0.194){\vector(3,2){2.418}}
\put(3.35,2){\vector(1,0){1.3}}
\put(7.35,2){\vector(1,0){1.3}}
\put(8.65,-2){\vector(-1,0){1.3}}
\put(4.65,-2){\vector(-1,0){1.3}}
\put(11.709,-0.194){\vector(-3,-2){2.418}}
\multiput(9.3,1.8)(0.3,-0.2){9}{\circle*{0.08}}
\multiput(2.7,-1.8)(-0.3,0.2){9}{\circle*{0.08}}
\thicklines
\put(5.15,2){\vector(1,0){1.7}}
\put(6.85,-2){\vector(-1,0){1.7}}
\put(3,2.35){\vector(0,1){1.3}}
\put(9,2.35){\vector(0,1){1.3}}
\put(3,-2.35){\vector(0,-1){1.3}}
\put(9,-2.35){\vector(0,-1){1.3}}
\thinlines
\put(6,0){\circle*{0.3}}\put(0,0){\circle*{0.3}}\put(12,0){\circle*{0.3}}
\put(3,2){\circle*{0.3}}\put(5,2){\circle*{0.3}}\put(7,2){\circle*{0.3}}\put(9,2){\circle*{0.3}}
\put(3,-2){\circle*{0.3}}\put(5,-2){\circle*{0.3}}\put(7,-2){\circle*{0.3}}\put(9,-2){\circle*{0.3}}
\put(6,-0.45){\makebox(0,0)[t]{$S$}}
\put(-0.4,0){\makebox(0,0)[r]{$\rahat\alpha$}}
\put(12.4,0){\makebox(0,0)[l]{$\rahat\beta$}}
\put(6,2.4){\makebox(0,0)[b]{$m_1$}}
\put(6,-2.4){\makebox(0,0)[t]{$m_2$}}
\put(4.4,1.0){\makebox(0,0){$\omega_1$}}
\put(4.4,-1.0){\makebox(0,0){$\omega_2$}}
\put(2.6,2.5){\makebox(0,0)[r]{$x_1$}}
\put(8.6,2.5){\makebox(0,0)[r]{$x_2$}}
\put(2.6,-2.5){\makebox(0,0)[r]{$y_1$}}
\put(8.6,-2.5){\makebox(0,0)[r]{$y_2$}}
\put(3,0.25){\makebox(0,0)[b]{$1$}}
\put(9,0.25){\makebox(0,0)[b]{$2$}}
\end{picture}\EndAccSupp{}%
\caption{(a) A first end graph $E^-$ whose active face is the outer face, with source corner at $\alpha$, sink corner at $\beta$, chains $Z_1=\alpha x_1zx_2\beta$ (top) and $Z_2=\alpha y_1zy_2\beta$ (bottom), and the gate $z$; the contracted terminals $\hat s_1$ and $\hat t_2$ do not lie on the active face. Thick arrows are positions: pair~1 leaves at $x_1$ and $x_2$, pair~2 arrives at $y_1$, $y_2$ and $\alpha$. The generic exit pairs $(x_1,y_1)$, $(x_1,y_2)$, $(x_2,y_2)$ have local routes; $(x_2,y_1)$ has none, because both routes would need $z$ (Lemma~\ref{lem:ra-generic}). For the exceptional exit $\alpha$ of pair~2, deleting $Z_2$ leaves the path $\hat s_1x_1$, so $x_1$ is admissible, while $x_2$ is not (Lemma~\ref{lem:ra-exceptional}). (b) The gadget of choice $G_{12}$ (Definition~\ref{def:ra-opened}): the rails $\rahat Z_1$ (top, pair~1, from $\rahat\alpha$) and $\rahat Z_2$ (bottom, pair~2, from $\rahat\beta$) travel around the rim in the same direction; the dotted last rail darts have permission $\emptyset$; the two copies of $z$ are split by the marker darts $m_1$ and $m_2$, which form a marker pair; the spokes from $S$ bound the inner faces $\omega_1$ and $\omega_2$.}\label{fig:ra-ends}
\end{figure}
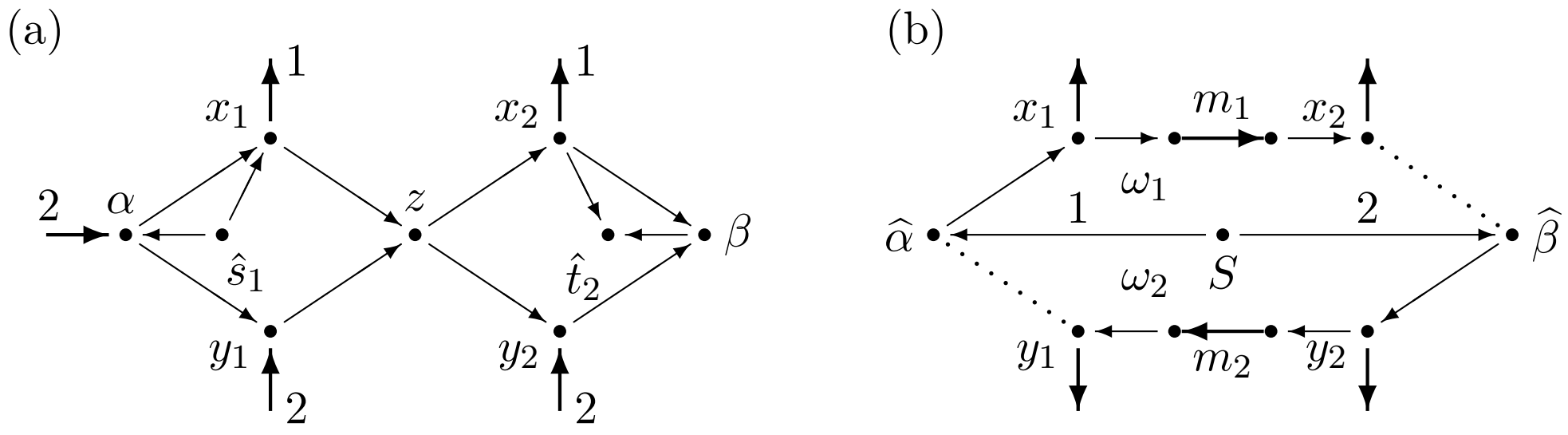

\subsection{Generic and exceptional exits}\label{sec:ra-exits}

The exits of the two pairs from $E^-$ are the attachments $\xi_1$ and $\xi_2$ of their positions. An exit pair is \emph{generic} if $\xi_1\ne\beta$ and $\xi_2\ne\alpha$, and \emph{exceptional} otherwise.

For generic exits we can decide whether local routes exist by inspecting the two chains. We first prove the criterion at the first end.

\begin{lemma}[Generic exits]\label{lem:ra-generic}
Let $e_1$ and $e_2$ be positions of $C^-$ of pairs~1 and~2 with attachments $\xi_1\ne\beta$ and $\xi_2\ne\alpha$. Let $Z_j$ be the chain containing the corner of $f^\star$ at which $e_1$ leaves $\xi_1$, and $Z_k$ the chain containing the corner at which $e_2$ leaves $\xi_2$; for $\xi_1=\alpha$ or $\xi_2=\beta$ either chain may be taken. Then $(e_1,e_2)$ has local routes if and only if $Z_j[\alpha,\xi_1]$ and $Z_k[\xi_2,\beta]$ are vertex-disjoint. If $j\ne k$, these two pieces can meet only at gates of $f^\star$; if $j=k$, they are disjoint if and only if $\xi_1$ comes strictly before $\xi_2$ on $Z_j$. If they are disjoint, a directed path from $\hat s_1$ to $\alpha$ followed by $Z_j[\alpha,\xi_1]$, and $Z_k[\xi_2,\beta]$ followed by a directed path from $\beta$ to $\hat t_2$, are local routes.
\end{lemma}

\begin{proof}
Fix a topological order of $E^-$ and write $x\prec y$ if $x$ comes before $y$ in it.

\emph{Sufficiency.} Choose paths $\Upsilon^-$ from $\hat s_1$ to $\alpha$ and $\Upsilon^+$ from $\beta$ to $\hat t_2$. Their concatenations with the two disjoint chain pieces are paths because $E^-$ is acyclic. In topological order, $\Upsilon^-$ ends at $\alpha\prec\xi_2$, so it misses $Z_k[\xi_2,\beta]$; similarly $\Upsilon^+$ starts at $\beta\succ\xi_1$ and misses $Z_j[\alpha,\xi_1]$. Also $\alpha\prec\beta$, so $\Upsilon^-$ and $\Upsilon^+$ are disjoint. Thus the concatenations are local routes.

\emph{The pieces.} If $j\ne k$, a common vertex $x$ of the two pieces lies on both chains. It is not $\alpha$, since $\alpha$ occurs on $Z_k$ only at its start and $\xi_2\ne\alpha$, and not $\beta$, since $\xi_1\ne\beta$; so it is a gate. If $j=k$, the pieces are a prefix and a suffix of one path, and they are disjoint exactly when $\xi_1$ comes strictly before $\xi_2$.

\emph{Necessity.} Let $\Upsilon_1,\Upsilon_2$ be local routes and suppose $x$ lies on both pieces.

Case $j\ne k$. The gate $x$ separates $\hat s_1$ from $\hat t_2$ (Lemma~\ref{lem:ra-faces}). If $\xi_2\ne x$, the path from $\hat s_1$ to $\alpha$ followed by $Z_k[\alpha,\xi_2]$ avoids $x$, since $x$ comes later. Thus $\xi_2$ is either $x$ or on its source side. Symmetrically $\xi_1$ is either $x$ or on its sink side. Both local routes must pass through $x$.

Case $j=k$. Equal attachments make the routes meet. Otherwise the distinct corners $\alpha,\xi_2,\xi_1,\beta$ occur in that order on $Z_j$. Choose paths $A$ from $\hat s_1$ to $\alpha$ and $B$ from $\beta$ to $\hat t_2$. In the topological order $A$ ends before $\xi_2$ and $B$ starts after $\xi_1$. Hence $A\cup\Upsilon_1$ and $\Upsilon_2\cup B$ are disjoint connected subgraphs. They contain undirected paths joining $\alpha$ to $\xi_1$ and $\xi_2$ to $\beta$, contradicting alternation on the face.

\emph{Alternation.} For four distinct vertices in cyclic corner order $y_1,y_2,y_3,y_4$ on a face, paths joining opposite pairs must meet. Draw four spokes from one interior point to the specified corners. A simple $y_1$--$y_3$ path and its two spokes form a Jordan curve; the other two spokes leave the center on opposite sides. A disjoint $y_2$--$y_4$ path would cross the curve.
\end{proof}

We now handle the exits at the two extreme vertices of the chains. If both attachments are exceptional, we use Tholey's algorithm once.

\begin{lemma}[Exceptional exits]\label{lem:ra-exceptional}
Let $e_1$ and $e_2$ be positions of $C^-$ of pairs~1 and~2 with attachments $\xi_1$ and $\xi_2$.
\begin{enumerate}
\item[(a)] If $\xi_2=\alpha$ and $\xi_1\ne\beta$, then $(e_1,e_2)$ has local routes if and only if, for some $j\in\{1,2\}$, the graph $E^--V(Z_j)$ contains a directed path from $\hat s_1$ to $\xi_1$. Such a path and $Z_j$ followed by a directed path from $\beta$ to $\hat t_2$ are local routes.
\item[(b)] If $\xi_1=\beta$ and $\xi_2\ne\alpha$, then $(e_1,e_2)$ has local routes if and only if, for some $j$, the graph $E^--V(Z_j)$ contains a directed path from $\xi_2$ to $\hat t_2$. Such a path and a directed path from $\hat s_1$ to $\alpha$ followed by $Z_j$ are local routes.
\item[(c)] If $\xi_1=\beta$ and $\xi_2=\alpha$, then $\alpha\ne\hat s_1$ and $\beta\ne\hat t_2$, and $(e_1,e_2)$ has local routes if and only if $E^-$ has vertex-disjoint directed paths from $\hat s_1$ to $\beta$ and from $\alpha$ to $\hat t_2$. One call of Theorem~\ref{thm:ra-tholey} decides this and returns such paths.
\end{enumerate}
All attachments $\xi_1$ admissible in (a) are found by two searches from $\hat s_1$, and all $\xi_2$ admissible in (b) by two reverse searches from $\hat t_2$; together with (c) this takes $O(|E^-|)$ time.
\end{lemma}

\begin{proof}
(a) Sufficiency: let $\Upsilon_1$ avoid $V(Z_j)$ and let $\Upsilon^+$ run from $\beta$ to $\hat t_2$. Then $\Upsilon_1$ misses $Z_j$, and a common vertex $x$ of $\Upsilon_1$ and $\Upsilon^+$ would give $\beta\rightsquigarrow x\rightsquigarrow\xi_1\rightsquigarrow\beta$, so $\xi_1=\beta$, which is excluded. Hence $\Upsilon_1$ and $Z_j\cdot\Upsilon^+$ are local routes.

\emph{Necessity.} Let $\Upsilon_1,\Upsilon_2$ be local routes with $\Upsilon_2$ starting at $\alpha$. Choose a directed path $B$ from $\beta$ to $\hat t_2$. Since $\xi_1\prec\beta$, $B$ misses $\Upsilon_1$. The connected subgraph $\Upsilon_2\cup B$ thus contains a simple undirected $\alpha$--$\beta$ path disjoint from $\Upsilon_1$. Close it by a curve $\gamma$ drawn inside $f^\star$ between the corners $\alpha$ and $\beta$. The two regions cut from $f^\star$ by $\gamma$, one along each chain, are on opposite sides of this Jordan curve. Each chain lies in the closure of its region. The connected route $\Upsilon_1$ avoids the curve, so it misses the chain on the other side.

(b) This is (a) for the digraph obtained by reversing all arcs and exchanging the two pairs: the face $f^\star$, its chains and its corners stay the same, and $\alpha$ and $\beta$ exchange roles.

(c) A position of pair~2 is never attached at $\hat s_1$ and one of pair~1 never at $\hat t_2$, so $\alpha=\xi_2\ne\hat s_1$ and $\beta=\xi_1\ne\hat t_2$; a choice in which a prescribed exit would coincide with the contracted terminal of the other pair has no positions and is rejected. The equivalence is the definition of local routes. To apply Theorem~\ref{thm:ra-tholey}, attach new terminals: vertices $s_1',t_1',s_2',t_2'$ with arcs $s_1'\hat s_1$, $\beta t_1'$, $s_2'\alpha$ and $\hat t_2t_2'$. Both pairs are routed in this one acyclic graph. Since $\hat s_1$ is a source and $\hat t_2$ a sink of $E^-$, a path from $\hat s_1$ to $\beta$ cannot pass through $\hat t_2$ and a path from $\alpha$ to $\hat t_2$ cannot pass through $\hat s_1$; so every path of the auxiliary graph from $s_1'$ to $t_1'$, and from $s_2'$ to $t_2'$, restricts to a local route.

Searches from $\hat s_1$ in $E^--V(Z_1)$ and in $E^--V(Z_2)$ find all $\xi_1$ admissible in (a), with search trees that give the routes; similarly for (b).
\end{proof}

Apart from case (c), the local routes are constructed directly by Lemmas~\ref{lem:ra-generic} and~\ref{lem:ra-exceptional}(a),(b), including routes of length zero at a contracted terminal.

\subsection{End disks, rails and markers}\label{sec:ra-gadgets}

\paragraph{End choices.} At the first end every pair of positions $(e_1,e_2)$ falls under one of seven \emph{choices}. For $j,k\in\{1,2\}$, choice $G_{jk}$ covers $\xi_1\ne\beta$ attached at a corner on $Z_j$ and $\xi_2\ne\alpha$ attached at a corner on $Z_k$; the corners $\alpha$ and $\beta$ lie on both chains. Choice $A$ covers $\xi_2=\alpha,\ \xi_1\ne\beta$; choice $B$ covers $\xi_1=\beta,\ \xi_2\ne\alpha$; and choice $AB$ covers $\xi_1=\beta,\ \xi_2=\alpha$. A choice \emph{permits} the positions attached as it states, except that $A$ permits only the positions of pair~1 whose attachments are admissible in Lemma~\ref{lem:ra-exceptional}(a), $B$ only the positions of pair~2 admissible in Lemma~\ref{lem:ra-exceptional}(b), and $AB$ is used only if Lemma~\ref{lem:ra-exceptional}(c) finds local routes. The last end has the same seven choices, with the roles of the pairs exchanged: there pair~2 starts at the contracted terminal $\hat s_2$ and pair~1 ends at the contracted terminal $\hat t_1$. An \emph{end choice} of the instance is a pair $c=(c^-,c^+)$ of choices at the two ends; there are at most $49$.

For each choice we replace the end by a small plane \emph{gadget}. Its paths from a new pole $S$ reach exactly the ports of the positions that the choice permits. In the gadgets with two rails, those of the choices $G_{jk}$ with $j\ne k$, a gate, which the two routes may not share, is split so that sharing it shows up as the use of both darts of a marker pair. The other gadgets have no marker pairs: in them, disjoint paths from $S$ reach the ports of a permitted position of each pair exactly when the two positions have local routes (Lemma~\ref{lem:ra-gadgets}(c)). The sweep of Section~\ref{sec:rb-sweep} ignores marker pairs, and Section~\ref{sec:ra-gates} imposes them.

\begin{definition}[Gadgets and the opened instance]\label{def:ra-opened}
Let $\Delta^-$ and $\Delta^+$ be closed disks as in Lemma~\ref{lem:ra-gadgets}(a) below. Each position of $C^\pm$ crosses $\partial\Delta^\pm$ in one point, its \emph{port}, and its part inside the disk is its \emph{stub}. For a choice $c^-$ at the first end, the \emph{gadget} of $c^-$ is the plane digraph in $\Delta^-$ described below; its vertices on $\partial\Delta^-$ are the ports. Each dart carries a \emph{permission} $\{1\}$, $\{2\}$ or $\emptyset$. The stub of a position permitted by $c^-$ has the permission of its pair, every other stub has $\emptyset$, and every stub is directed towards its port.
\begin{itemize}
\item \emph{Two rails} ($G_{jk}$ with $j\ne k$). A simple closed curve inside $\Delta^-$, the \emph{rim}, is the union of two directed paths, the \emph{rails}, which share only their ends $\rahat\alpha$ and $\rahat\beta$: $\rahat Z_j$ is a copy of $Z_j$ from $\rahat\alpha$ to $\rahat\beta$, and $\rahat Z_k$ is a copy of $Z_k$, reversed, from $\rahat\beta$ to $\rahat\alpha$. Each rail runs along the arc of $\partial\Delta^-$ that carries the ports of the corners of its chain. The darts of $\rahat Z_j$ have permission $\{1\}$ and those of $\rahat Z_k$ permission $\{2\}$, except the last dart of $\rahat Z_j$, into $\rahat\beta$, and the last dart of $\rahat Z_k$, into $\rahat\alpha$, which have $\emptyset$. The stub of a position attached at a corner on $Z_j$ (on $Z_k$) leaves the copy of that corner on $\rahat Z_j$ (on $\rahat Z_k$); stubs at $\alpha$ and $\beta$ leave $\rahat\alpha$ and $\rahat\beta$. A new vertex $S$ inside the rim has two darts, the \emph{spokes}, $S\rahat\alpha$ with $\{1\}$ and $S\rahat\beta$ with $\{2\}$. Finally, the copy of every gate $z$ of $f^\star$ on each rail is split into an \emph{arrival}, which receives the incoming rail dart, and a \emph{departure}, which sends the outgoing rail dart and all stubs of that copy; a \emph{marker} dart with the permission of its rail leads from the arrival to the departure. The two marker darts of $z$ form a \emph{marker pair}.
\item \emph{One shared rail} ($G_{jj}$). The rim consists of a copy $\rahat Z_j$ of $Z_j$ and a \emph{closing path} from $\rahat\alpha$ to $\rahat\beta$ with one vertex for each corner of $f^\star$ on $Z_{3-j}$ other than $\alpha,\beta$, whose darts have permission $\emptyset$. Each dart of $Z_j$ gives two parallel darts of $\rahat Z_j$, one in its direction with $\{1\}$ and one in the opposite direction with $\{2\}$, except that the dart into $\rahat\beta$ of the first kind and the dart into $\rahat\alpha$ of the second kind have $\emptyset$. Stubs leave the copies of their corners on $\rahat Z_j$ or on the closing path, and $S$ has the spokes $S\rahat\alpha$ with $\{1\}$ and $S\rahat\beta$ with $\{2\}$. There are no marker pairs.
\item \emph{A fixed corner and a fan} ($A$, $B$, $AB$). In choice $A$, a vertex $\rahat\alpha$ receives the stubs of the positions attached at $\alpha$, and a vertex $\varpi$ the stubs of all other positions; the spokes are $S\varpi$ with $\{1\}$ and $S\rahat\alpha$ with $\{2\}$. Choice $B$ is the same with $\beta$ in place of $\alpha$ and the spokes $S\rahat\beta$ with $\{1\}$ and $S\varpi$ with $\{2\}$. In choice $AB$, $\rahat\beta$ receives the stubs of the positions attached at $\beta$, and $\rahat\alpha$ the stubs of all other positions; the spokes are $S\rahat\beta$ with $\{1\}$ and $S\rahat\alpha$ with $\{2\}$. There are no marker pairs.
\end{itemize}
The gadget of a choice $c^+$ at the last end is built in the same way from $E^+$, its active face and its chains, with pair~2 in the role of pair~1 and conversely, and with every dart reversed; its pole is called $T$. The \emph{opened instance} $\raO_c$ of $c=(c^-,c^+)$ is the plane digraph formed by the gadget of $c^-$ in $\Delta^-$, the gadget of $c^+$ in $\Delta^+$, and, outside both disks, the vertices of $V^\circ$, the arcs of $U$ joining them, and the parts of the positions outside the disks; a position joining the two disks directly is one dart there, from its port on $\partial\Delta^-$ to its port on $\partial\Delta^+$, with the permission of its pair, and its two stubs have the permissions given by $c^-$ and by $c^+$. An arc of $U$ has the permission $\{1\}$ or $\{2\}$ of its pair, and arcs of $U$ with the same ends are drawn as parallel darts. A \emph{solution} of $\raO_c$ is a pair of directed paths from $S$ to $T$, the first using only darts with permission $\{1\}$ and the second only darts with permission $\{2\}$, with no common vertex besides $S$ and $T$. A solution \emph{respects the markers} if it does not use both darts of any marker pair.
\end{definition}

In the gadget of $G_{jk}$ with $j\ne k$, pair~1 travels from $\rahat\alpha$ along $\rahat Z_j$ and pair~2, in the direction of $U$, from $\rahat\beta$ along $\rahat Z_k$; both move in the same direction around the rim. This is why, at each end, all marker pairs give bounds of one type (Lemma~\ref{lem:ra-window}(a)). Figure~\ref{fig:ra-ends} shows an end graph and the gadget of one of its choices.

\begin{lemma}[End disks and gadgets]\label{lem:ra-gadgets}
Suppose $U$ has at least two shared components.
\begin{enumerate}
\item[(a)] There are disjoint closed disks $\Delta^-$ and $\Delta^+$ such that $\Delta^\pm$ contains $E^\pm$ in the drawing of $\widetilde G$, no vertex of $V^\circ$ lies in $\Delta^-\cup\Delta^+$, and every position of $C^\pm$ meets $\partial\Delta^\pm$ in exactly one point. Along $\partial\Delta^-$ these points appear in the order in which the boundary walk of $f^\star$ passes the corners of their attachments, positions at one corner in their rotation order; likewise at the last end.
\item[(b)] For every end choice $c$, the opened instance $\raO_c$ is a connected plane digraph with $O(n)$ vertices and darts; $S$ has exactly two incident darts, both leaving $S$, with permissions $\{1\}$ and $\{2\}$; $T$ has exactly two incident darts, both entering $T$, with permissions $\{1\}$ and $\{2\}$; and for $i=1,2$ the darts with permission $\{i\}$ form an acyclic digraph.
\item[(c)] Let $e_1$ and $e_2$ be positions of $C^-$ of pairs~1 and~2 permitted by $c^-$. The gadget of $c^-$ contains directed paths from $S$ to the ports of $e_1$ and of $e_2$, with permissions $\{1\}$ and $\{2\}$ respectively and no common vertex besides $S$, if and only if either $c^-\ne G_{jj}$, or $c^-=G_{jj}$ and the attachment of $e_1$ comes strictly before that of $e_2$ on $Z_j$. Such paths that in addition do not use both darts of a marker pair exist if and only if $(e_1,e_2)$ has local routes. The same holds at the last end with the pairs exchanged.
\item[(d)] A valid pair exists if and only if, for at least one of the at most $49$ end choices $c$, the instance $\raO_c$ has a solution that respects the markers. From such a solution a valid pair is obtained in $O(n)$ time.
\end{enumerate}
\end{lemma}

\begin{proof}
(a) The disks are thin neighborhoods of the end graphs with all faces other than the active face filled in; Appendix~\extref{app:ra-disks} gives the construction and proves all statements of~(a), including the order of the crossing points along $\partial\Delta^\pm$ and the disjointness of the two disks even when both end graphs see the rest of the instance from the same face.

(b) Appendix~\extref{app:ra-draw} shows that the gadgets are plane, that $\raO_c$ is connected and of size $O(n)$, and the statements on $S$, $T$ and acyclicity.

(c) In the gadget of $G_{jk}$ with $j\ne k$, the only paths from $S$ with permission $\{1\}$ start with $S\rahat\alpha$ and follow $\rahat Z_j$; the one to the port of $e_1$ passes the copies of all vertices of $Z_j[\alpha,\xi_1]$, including the marker darts of the gates among them, and the marker of $\xi_1$ itself if $\xi_1$ is a gate, because the stubs leave departures. It cannot use the last dart of $\rahat Z_j$. Likewise the path of pair~2 follows $\rahat Z_k$ from $\rahat\beta$ and passes the copies of all vertices of $Z_k[\xi_2,\beta]$, and never reaches $\rahat\alpha$. The two rails share only $\rahat\alpha$ and $\rahat\beta$, so the two paths always exist and are disjoint, and they use both darts of the marker pair of a gate $z$ exactly when $z\in Z_j[\alpha,\xi_1]\cap Z_k[\xi_2,\beta]$. By Lemma~\ref{lem:ra-generic} the two pieces can meet only at gates, and they are disjoint if and only if $(e_1,e_2)$ has local routes. In the gadget of $G_{jj}$ the two paths occupy the copies of $Z_j[\alpha,\xi_1]$ and of $Z_j[\xi_2,\beta]$; they are disjoint exactly when $\xi_1$ comes strictly before $\xi_2$, which is the criterion of Lemma~\ref{lem:ra-generic}. In the gadgets of $A$, $B$ and $AB$ the two paths use different spokes and different vertices and always exist, and by Lemma~\ref{lem:ra-exceptional} every pair of positions they permit has local routes. The last end is symmetric.

(d) Let $(P_1,P_2)$ be a valid pair. By Lemma~\ref{lem:ra-endgraphs}(c), $P_1$ and the reversal of $P_2$ contain positions $e_1,e_2$ of $C^-$ with local routes and positions $e_1',e_2'$ of $C^+$ with local routes at the last end. The pair $(e_1,e_2)$ falls under some choice $c^-$: under $G_{jk}$ with $Z_j,Z_k$ the chains of the corners at which $e_1$ and $e_2$ leave if the exits are generic, and under $A$, $B$ or $AB$ otherwise. This choice permits $e_1$ and $e_2$ by Lemma~\ref{lem:ra-exceptional}. Similarly $(e_1',e_2')$ falls under some $c^+$. By (c) the two gadgets contain paths from $S$ to the ports of $e_1,e_2$ and from the ports of $e_1',e_2'$ to $T$ that respect the markers. Between the cuts, $P_1$ and the reversal of $P_2$ run in $V^\circ$ along arcs of $U$ of their own pair. Together these give a solution of $\raO_c$ that respects the markers.

Conversely, let a solution of $\raO_c$ respect the markers. Its path of pair~1 leaves the first gadget through the port of a position $e_1$ permitted by $c^-$; it cannot return to the gadget, because the stubs are directed towards the ports and every arc of $U$ goes forward in the signed order. Then it runs along arcs of $U$ of pair~1 in $V^\circ$ and enters the last gadget through the port of a position $e_1'$. The same holds for pair~2 with $e_2,e_2'$. By (c) the pairs $(e_1,e_2)$ and $(e_1',e_2')$ have local routes; Lemmas~\ref{lem:ra-generic} and~\ref{lem:ra-exceptional} produce them, by searches or by the call of Theorem~\ref{thm:ra-tholey} in choice $AB$, and Lemma~\ref{lem:ra-endgraphs}(c) lifts them to paths of $H_1$ and $H_2$ inside $V^\pm\cup V(D^\pm)$. Concatenating these with the middle parts gives a walk of $H_1$ from $s_1$ to $t_1$ and, after reversal, a walk of $H_2$ from $s_2$ to $t_2$; both are paths, since the supports are acyclic. The parts in $V^-$, $D^-$, $V^\circ$, $D^+$ and $V^+$ are pairwise disjoint between the two pairs: in $V^\circ$ because the solution's paths are disjoint, in $D^\pm$ because local routes are, and in $V^\pm$ because $V_1^\pm\cap V_2^\pm=\emptyset$. So we obtain a valid pair, in $O(n)$ time.
\end{proof}

\paragraph{The relaxed relations.} For a choice $c^-$, let $\mathcal R^-_{c^-}$ contain the permitted position pairs reachable in the gadget with markers ignored (Lemma~\ref{lem:ra-gadgets}(c)). It is the full product except for $G_{jj}$, where the attachment of pair~1 must strictly precede that of pair~2 on $Z_j$. By Lemma~\ref{lem:ra-gadgets}(a), their port order follows $Z_j$ or its reverse. Thus the partners of each permitted position are the permitted positions of the other pair in one interval of the cyclic port order that does not contain the port of that position; for $G_{jj}$ they are those whose attachments lie strictly on the appropriate side of its attachment along $Z_j$. For $G_{jk}$, $j\ne k$, the two permitted sets occupy complementary arcs of $\partial\Delta^-$, so the relation is a product of those arcs. Define $\mathcal R^+_{c^+}$ symmetrically.

For $G_{jj}$, scan the ports along $Z_j$ and record, at every vertex, the first and last permitted port of each pair strictly before and after it. This takes $O(|Z_j|+|C^\pm|)$ time and gives each partner interval's ends in constant time. In the other choices every permitted position has all permitted positions of the other pair as partners. The sweep starts from $\mathcal R^-_{c^-}$ and intersects its final relation with $\mathcal R^+_{c^+}$. With gate capacity imposed, the pairs in the unrolled cyclic order need not be closed under coordinatewise minimum and maximum (Lemma~\ref{lem:rb-frontier}; Example~\ref{ex:ra-nonlattice} on Figure~\ref{fig:ra-ends}(a)), so marker pairs are imposed afterwards in Section~\ref{sec:ra-gates}.

In Example~\ref{ex:ra-select} the first end graph is the path $\hat s_1,z_{SW},\hat t_2$ with $\hat s_1$ the contracted terminal of $\{s_1\}$ and $\hat t_2$ that of $\{t_2\}$; its single face is active, $\alpha=\hat s_1$, $\beta=\hat t_2$, and $z_{SW}$ is a gate. The position $z_{SW}z_0$ of pair~1 leaves $z_{SW}$ at the corner on one chain, and the position $z_{SW}z_S$ of pair~2 at the corner on the other. For the corresponding two-rail choice the relaxed relation contains all four pairs of positions, and the marker pair of $z_{SW}$ removes exactly $(z_{SW}z_0,\,z_{SW}z_S)$, leaving the three compatible pairs listed in Example~\ref{ex:ra-select}.

\section{The sweep of the middle}\label{sec:rb-sweep}

We show how to decide in linear time whether the two routes can continue disjointly through the middle of the signed union, and how to find such continuations when they exist (Lemma~\ref{lem:rb-maintenance}). We keep the setting of Sections~\ref{sec:ra-supports} and~\ref{sec:ra-ends}; in particular $U$ has at least two shared components.

As in Section~\ref{sec:ra-supports}, pair~2 is traversed in reverse. We regard $U$ as a multigraph: an arc of $H_1$ and the reversal of an arc of $H_2$ are different arcs of $U$ even when they join the same ordered pair of vertices, and the embedding draws them as two parallel curves next to the common edge of $G$. Thus every arc of $U$ belongs to exactly one pair. By Lemma~\ref{lem:fr-support}(a) the arcs of one pair form an acyclic graph; this is where the hypothesis on the cycles enters this section, together with Lemma~\ref{lem:ra-signed}.

Fix the signed order of Section~\ref{sec:ra-signed}, the topological order of the condensation of $U$ used by Algorithm~\ref{alg:ra-route}, and let $D^-$ and $D^+$ be the first and the last shared component (Section~\ref{sec:ra-ends}). The strong components strictly between $D^-$ and $D^+$ in this order are the \emph{middle components} $D_1,\dots,D_N$, numbered in this order. Each of them is a single vertex or, by Lemma~\ref{lem:ra-signed}, a common DAG: its vertices are shared, and $H_1$ and $H_2$ induce the same acyclic subgraph of $G$ on it, which we also call $D_k$ and draw in its original orientation.

Section~\ref{sec:ra-ends} replaces the two ends by planar gadgets with a constant number of end choices (Lemma~\ref{lem:ra-gadgets}). For one end choice $c=(c^-,c^+)$ the first gadget supplies the \emph{initial relation} $\rbF_0$: the pairs (arc of pair~1, arc of pair~2) through which the two routes may leave the first end. The last gadget supplies the \emph{final relation} $\rbE$: the pairs through which they may enter the last end. Both relations are taken \emph{without} the marker exclusions of the gadgets, that is, without the capacity of the gates. For one end choice, Algorithm~\ref{alg:rb-sweep} decides whether there are routes of the two pairs that begin with a pair of $\rbF_0$, end with a pair of $\rbE$ and have no common vertex in $D_1\cup\dots\cup D_N$; it returns such routes when they exist, in $O(n)$ time with the static tree set union of Theorem~\ref{thm:rb-treeunion} (Lemma~\ref{lem:rb-maintenance}). Section~\ref{sec:ra-proofs} extends the returned routes inside the gadgets to a solution of $\raO_c$, and Section~\ref{sec:ra-gates} uses that solution only to obtain a feasible potential for the difference constraints of Section~\ref{sec:ra-heights} (Lemma~\ref{lem:ra-buckets}).

In the notation of Section~\ref{sec:ra-ends}, the initial relation $\rbF_0$ is the relaxed relation $\mathcal R^-_{c^-}$ and the final relation $\rbE$ is $\mathcal R^+_{c^+}$ (Section~\ref{sec:ra-gadgets}); the cut $\rbC_0$ defined below is the first cut $C^-$, and $\rbC_N$ is the last cut $C^+$. The past $V^-_0$ defined below is $V^-\cup V(D^-)$.

We first show that processing a component replaces a single block of consecutive positions in the cyclic order of the cut (Section~\ref{sec:rb-cuts}). For a nontrivial component we determine how two routes can cross it by dividing its common DAG into regions bounded by directed chains (Section~\ref{sec:rb-sectors}). The key to a linear sweep is that one interval per position suffices to record all its possible partners. We prove this by unrolling the cyclic order and taking coordinatewise minima and maxima of pairs (Section~\ref{sec:rb-frontier}). We compute the intervals of new positions in Section~\ref{sec:rb-projection} and show how to maintain the other intervals and recover both routes in linear total time in Section~\ref{sec:rb-events}. Example~\ref{ex:ra-select} runs through the section. There $D^-=\{z_{SW}\}$ and $D^+=\{z_{NE}\}$, and the middle consists of the single common DAG $D=\{z_{NW},z_0,z_N,z_S,z_{SE}\}$.

\subsection{Circular cuts and events}\label{sec:rb-cuts}

For $k=0,\dots,N$ the \emph{past} $V^-_k$ is the set of vertices of $U$ that lie in $D^-$, in $D_1,\dots,D_k$, or in a component before $D^-$; the \emph{future} $V^+_k$ is the set of the other vertices of $U$. The \emph{cut} $\rbC_k$ is the set of arcs of $U$ from $V^-_k$ to $V^+_k$. Its elements are positions, as in Section~\ref{sec:ra-faces}; a position of pair~$i$ is an \emph{$i$-position}. Arcs of $U$ between different components go forward in the topological order, so no arc of $U$ leads from $V^+_k$ to $V^-_k$, and a route with first vertex in $V^-_k$ and last vertex in $V^+_k$ uses exactly one position of $\rbC_k$.

Processing $D_k$ is \emph{event} $k$. Its \emph{input block} $I_k\subseteq\rbC_{k-1}$ consists of the positions with head in $D_k$, its \emph{output block} $O_k\subseteq\rbC_k$ of the positions with tail in $D_k$, and $I^\circ_k\coloneqq\rbC_{k-1}\setminus I_k$. Plainly $I^\circ_k=\rbC_k\setminus O_k$: these positions bypass $D_k$. When the event is fixed we drop the index~$k$.

\begin{lemma}[Circular cuts and events]\label{lem:rb-cuts}
Let $0\le k\le N$.
\begin{enumerate}
\item[(a)] The past $V^-_k$ and the future $V^+_k$ induce connected subgraphs of the underlying graph of $U$.
\item[(b)] There is a simple closed curve $\gamma_k$ that crosses every position of $\rbC_k$ exactly once and meets no other arc and no vertex of $U$. Traversing $\gamma_k$ with $V^-_k$ on its left orders $\rbC_k$ cyclically; this is the \emph{cyclic order} of $\rbC_k$.
\item[(c)] If $k\ge1$, the input block $I_k$ is consecutive in the cyclic order of $\rbC_{k-1}$, the output block $O_k$ is consecutive in that of $\rbC_k$, and the cyclic order of $\rbC_k$ arises from that of $\rbC_{k-1}$ by replacing the block $I_k$ by the block $O_k$; the positions of $I^\circ_k$ keep their cyclic order.
\end{enumerate}
\end{lemma}

\begin{proof}[Proof idea]
Every past vertex is joined to $s_1$ or $t_2$, and a shared vertex of $D^-$ joins these terminals inside the past; the future is connected symmetrically through $D^+$. The boundary of a thin neighbourhood of the past facing the connected future gives $\gamma_k$. For an event, contract the past and future to $X^-$ and $X^+$. The bypass arcs $I^\circ$ divide the sphere into regions; the connected graph $D$ lies in one, so its input and output arcs occupy the corresponding consecutive blocks. The full proof is in Appendix~\extref{app:rb-cuts-proof}.
\end{proof}

When $I^\circ_k=\emptyset$ we call event $k$ a \emph{whole-cut event}; otherwise the event is \emph{proper}. Appendix~\extref{sec:rb-app-orders} explains how the cyclic order of $\rbC_0$, the order of each output block and a static rank of every position are computed in $O(n)$ time in total; the ranks decide every cyclic comparison on every cut in constant time.

In Example~\ref{ex:ra-select} we use the topological order $s_1,t_2,z_{SW},D,z_{NE},t_1,s_2$ of the condensation, so $N=1$ and $D_1=D$. The first cut $\rbC_0$ consists, in cyclic order, of the 1-positions $z_{SW}z_0$ and $s_1z_{NW}$ and the 2-positions $z_{SW}z_S$ and $t_2z_{SE}$; the last two are the reversals of the arcs $z_Sz_{SW}$ and $z_{SE}t_2$ of $H_2$. All four positions have their heads in $D$, so event~1 is a whole-cut event with $I_1=\rbC_0$. The new cut $\rbC_1$ consists, in cyclic order, of $z_0z_{NE}$, $z_{NW}s_2$, $z_Nz_{NE}$ and $z_{SE}t_1$.

\subsection{Sectors and two transits}\label{sec:rb-sectors}

Fix an event with a component $D$ that is a common DAG, and let $\Gamma$ be the plane multigraph obtained from $U$ by contracting $V^-_{k-1}$ to a vertex $X^-$ and $V^+_k$ to a vertex $X^+$, as in the proof of Lemma~\ref{lem:rb-cuts}(c); its arcs are the positions of $I$, $O$ and $I^\circ$ and the arcs of $U$ inside $D$. The sources and the sinks of $D$ are its \emph{poles}; $\Pi_D$ denotes their set and $m\coloneqq|\Pi_D|$.

A \emph{transit} of pair~1 through $D$ is a directed path of $D$, possibly of length zero, from the head of a 1-position of $I$ to the tail of a 1-position of $O$. A transit of pair~2 is a directed path of $D$ from the tail of a 2-position of $O$ to the head of a 2-position of $I$; this is pair~2 in its original orientation. A route of pair~$i$ meets $D$ in a transit of pair $i$ or not at all, because it cannot return to $D$ after leaving it and because $H_1$ and $H_2$ both induce the subgraph $D$ on the vertices of $D$ (Lemma~\ref{lem:ra-signed}).

\begin{lemma}[Sectors of a common DAG]\label{lem:rb-sectors}
Let $D$ be a middle component with at least two vertices.
\begin{enumerate}
\item[(a)] $m\ge2$. Every source of $D$ is the head of a 1-position of $I$ and the tail of a 2-position of $O$; every sink of $D$ is the head of a 2-position of $I$ and the tail of a 1-position of $O$.
\item[(b)] Choose at every pole $\pi$ one position of $I$ with head $\pi$ and one position of $O$ with tail $\pi$, the \emph{spokes} of $\pi$. In $\Gamma$ the spokes form a plane $K_{2,m}$ with sides $\{X^-,X^+\}$ and $\Pi_D$. Its $m$ faces are the \emph{sectors}. Every arc of $D$ lies in exactly one sector, and two sectors have no common vertex of $D$ other than poles.
\item[(c)] Let $\sigma$ be a sector that contains an arc of $D$, and let $D_\sigma$ be the subgraph formed by the arcs of $D$ in $\sigma$. The two poles on the boundary of $\sigma$ are a source and a sink of $D$, and they are the only source and the only sink of the connected graph $D_\sigma$. The boundary of the face of $D_\sigma$ that contains the spokes consists of two directed paths $Z^-_\sigma$ and $Z^+_\sigma$ from the source pole to the sink pole; $Z^-_\sigma$ separates $D_\sigma$ from the side of $\sigma$ through $X^-$ (it faces the past) and $Z^+_\sigma$ from the side through $X^+$ (it faces the future); we write $\Omega^-_\sigma$ for the open region of $\sigma$ between $Z^-_\sigma$ and the side through $X^-$, and $\Omega^+_\sigma$ for the one between $Z^+_\sigma$ and the side through $X^+$. Every position of $I$ whose head is a vertex of $\sigma$ other than a pole has its head on $Z^-_\sigma$, and every position of $O$ whose tail is such a vertex has its tail on $Z^+_\sigma$.
\item[(d)] At most one sector contains no arc of $D$, and every position of $I^\circ$ lies in it.
\item[(e)] Number the poles $\pi_0,\dots,\pi_{m-1}$ in the cyclic order of their spokes on $\rbC_{k-1}$, and let $\sigma_j$ be the sector between $\pi_j$ and $\pi_{j+1}$ (indices modulo $m$). On each of the two cuts the positions incident to $D$ appear in the cyclic order: those at $\pi_0$, those at the vertices of $\sigma_0$ other than poles, those at $\pi_1$, those at the other vertices of $\sigma_1$, and so on. Inside $\sigma_j$ they are ordered along $Z^-_{\sigma_j}$ (on $\rbC_{k-1}$) or along $Z^+_{\sigma_j}$ (on $\rbC_k$) from the end at $\pi_j$ to the end at $\pi_{j+1}$, and the positions at one vertex are consecutive. If a sector $\sigma_e$ contains no arc of $D$, the positions of $I^\circ$ lie between those at $\pi_e$ and those at $\pi_{e+1}$.
\end{enumerate}
\end{lemma}

The proof uses the planarity of $\Gamma$, Lemmas~\ref{lem:ra-signed} and~\ref{lem:ra-faces}, Lemma~\ref{lem:ra-endgraphs}(a) for the placement of the terminals, and the argument of Lemma~\ref{lem:rb-cuts}(c); it is given in Appendix~\extref{sec:rb-app-sectors}.

For a component $D$ that is a single vertex $v$, the block $I$ consists of the positions with head $v$ and $O$ of those with tail $v$. In this case we put $m\coloneqq0$, and the only transit of either pair is the vertex $v$ itself.

\begin{lemma}[Two transits in one sector]\label{lem:rb-transits}
Let $\sigma$ be a sector of a middle component $D$, with chains $Z^-=Z^-_\sigma$ and $Z^+=Z^+_\sigma$, both directed from the source pole to the sink pole. Let $p_1,p_2\in Z^-$ and $q_1,q_2\in Z^+$ with $p_1\neq p_2$ and $q_1\ne q_2$, and suppose that $D_\sigma$ contains a directed path from $p_1$ to $q_1$ and one from $q_2$ to $p_2$. (Pair~1 enters at $p_1$ and leaves at $q_1$; pair~2, traversed in reverse, enters at $p_2$ and leaves at $q_2$.)
\begin{enumerate}
\item[(a)] If $q_1$ precedes $q_2$ on $Z^+$, or $p_2$ precedes $p_1$ on $Z^-$, then every directed $p_1$--$q_1$ path of $D_\sigma$ and every directed $q_2$--$p_2$ path of $D_\sigma$ are vertex-disjoint. The two conditions never hold at the same time.
\item[(b)] Otherwise every directed $p_1$--$q_1$ path of $D_\sigma$ meets every directed $q_2$--$p_2$ path of $D_\sigma$.
\end{enumerate}
Transits of the two pairs that lie in different sectors are vertex-disjoint if and only if no pole lies on both.
\end{lemma}

\begin{proof}
Write $u\preceq v$ if $D$ contains a directed path from $u$ to $v$; since $D$ is acyclic this is a partial order. (a) Suppose $q_1$ precedes $q_2$ on $Z^+$, so $q_1\preceq q_2$ and $q_1\neq q_2$. A common vertex $v$ of a $p_1$--$q_1$ path and a $q_2$--$p_2$ path satisfies $v\preceq q_1\preceq q_2\preceq v$, so $q_1=q_2$, a contradiction. If $p_2$ precedes $p_1$ on $Z^-$, a common vertex $v$ gives $p_1\preceq v\preceq p_2\preceq p_1$ and $p_1=p_2$, again a contradiction. If both conditions held, then $p_1\preceq q_1\preceq q_2\preceq p_2\preceq p_1$ would give $p_1=p_2$.

(b) Now $p_1$ precedes $p_2$ on $Z^-$ and $q_2$ precedes $q_1$ on $Z^+$. If an end of one transit equals an end of the other, they meet. If $p_1=q_1=z$, the strict orders exclude both poles. Thus $z$ is a gate of the face of $D_\sigma$ containing the spokes, and separates its source pole from its sink pole by Lemma~\ref{lem:ra-faces}. The prefix of $Z^+$ to $q_2$ and the suffix of $Z^-$ from $p_2$ avoid $z$, so every $q_2$--$p_2$ path meets $z$. The case $q_2=p_2$ is symmetric.

Otherwise all four ends are distinct. Their chosen corners, on $Z^-$ for $p_1,p_2$ and on $Z^+$ for $q_1,q_2$, occur in cyclic order $p_1,p_2,q_1,q_2$ on that face. The facial alternation argument in the proof of Lemma~\ref{lem:ra-generic} forces every $p_1$--$q_1$ path to meet every $q_2$--$p_2$ path. It applies to the specified corners even when the face walk repeats other vertices.

For the last statement, two sectors share no vertex other than poles (Lemma~\ref{lem:rb-sectors}(b)), so transits in different sectors can meet only at poles.
\end{proof}

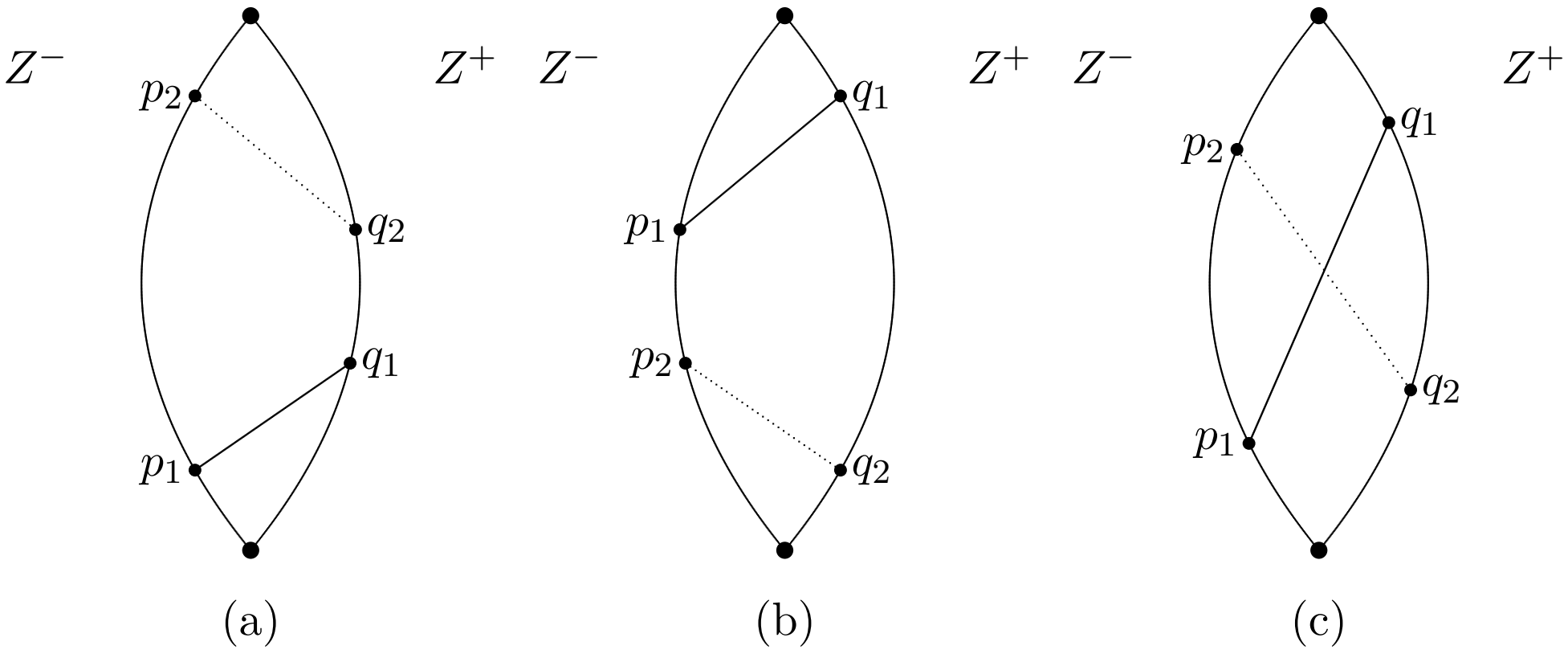
\begin{figure}[H]
\centering
\BeginAccSupp{method=escape,Alt={Three cases in one sector. Two boundary orders allow disjoint transits. Alternating endpoints force intersection. See the caption.}}%
\setlength{\unitlength}{1mm}
\begin{picture}(124,52)(0,-8)
\qbezier(18,0)(0,22)(18,44)
\qbezier(18,0)(36,22)(18,44)
\put(18,0){\circle*{1.4}}\put(18,44){\circle*{1.4}}
\put(3,40){\makebox(0,0)[r]{$Z^-$}}\put(33,40){\makebox(0,0)[l]{$Z^+$}}
\qbezier(62,0)(44,22)(62,44)
\qbezier(62,0)(80,22)(62,44)
\put(62,0){\circle*{1.4}}\put(62,44){\circle*{1.4}}
\put(47,40){\makebox(0,0)[r]{$Z^-$}}\put(77,40){\makebox(0,0)[l]{$Z^+$}}
\qbezier(106,0)(88,22)(106,44)
\qbezier(106,0)(124,22)(106,44)
\put(106,0){\circle*{1.4}}\put(106,44){\circle*{1.4}}
\put(91,40){\makebox(0,0)[r]{$Z^-$}}\put(121,40){\makebox(0,0)[l]{$Z^+$}}
\put(13.41,6.6){\circle*{1.2}}\put(12.51,6.6){\makebox(0,0)[r]{$p_1$}}
\put(26.19,15.4){\circle*{1.2}}\put(27.09,15.4){\makebox(0,0)[l]{$q_1$}}
\put(26.64,26.4){\circle*{1.2}}\put(27.54,26.4){\makebox(0,0)[l]{$q_2$}}
\put(13.41,37.4){\circle*{1.2}}\put(12.51,37.4){\makebox(0,0)[r]{$p_2$}}
\qbezier(13.41,6.6)(19.8,11.0)(26.19,15.4)
\qbezier[30](26.64,26.4)(20.02,31.9)(13.41,37.4)
\put(18,-6){\makebox(0,0){(a)}}
\put(53.36,26.4){\circle*{1.2}}\put(52.46,26.4){\makebox(0,0)[r]{$p_1$}}
\put(66.59,37.4){\circle*{1.2}}\put(67.49,37.4){\makebox(0,0)[l]{$q_1$}}
\put(66.59,6.6){\circle*{1.2}}\put(67.49,6.6){\makebox(0,0)[l]{$q_2$}}
\put(53.81,15.4){\circle*{1.2}}\put(52.91,15.4){\makebox(0,0)[r]{$p_2$}}
\qbezier(53.36,26.4)(59.98,31.9)(66.59,37.4)
\qbezier[30](66.59,6.6)(60.2,11.0)(53.81,15.4)
\put(62,-6){\makebox(0,0){(b)}}
\put(100.24,8.8){\circle*{1.2}}\put(99.34,8.8){\makebox(0,0)[r]{$p_1$}}
\put(111.76,35.2){\circle*{1.2}}\put(112.66,35.2){\makebox(0,0)[l]{$q_1$}}
\put(113.56,13.2){\circle*{1.2}}\put(114.46,13.2){\makebox(0,0)[l]{$q_2$}}
\put(99.25,33.0){\circle*{1.2}}\put(98.35,33.0){\makebox(0,0)[r]{$p_2$}}
\qbezier(100.24,8.8)(106.0,22.0)(111.76,35.2)
\qbezier[40](113.56,13.2)(106.41,23.1)(99.25,33.0)
\put(106,-6){\makebox(0,0){(c)}}
\end{picture}\EndAccSupp{}%
\caption{Lemma~\ref{lem:rb-transits} in one sector. The left boundary path $Z^-$ faces the past and the right boundary path $Z^+$ faces the future; both are directed upwards from the source pole (bottom) to the sink pole (top). Solid: a transit of pair~1 from $p_1$ to $q_1$. Dotted: a transit of pair~2 from $q_2$ to $p_2$, in the original orientation. In~(a) $q_1$ precedes $q_2$ on $Z^+$, and in~(b) $p_2$ precedes $p_1$ on $Z^-$; in both cases every two such transits are disjoint. In~(c) the four ends alternate around the sector, and every two such transits meet.}
\label{fig:rb-sector}
\end{figure}

A transit of positive length has every internal vertex outside $\Pi_D$, so it lies in a single sector and contains a pole only as an end; a transit of length zero at a pole lies in each of the two sectors at that pole. Figure~\ref{fig:rb-sector} shows the three configurations of Lemma~\ref{lem:rb-transits}.

In Example~\ref{ex:ra-select} the common DAG $D$ has one source $z_{NW}$ and one sink $z_{SE}$, so $m=2$. One sector contains the path $z_{NW}z_Nz_Sz_{SE}$ and the other the path $z_{NW}z_0z_{SE}$; in each sector $D_\sigma$ is a single path, so $Z^-_\sigma=Z^+_\sigma$. The pair of 1-position $s_1z_{NW}$ and 2-position $z_{SW}z_S$ of $\rbC_0$ continues to the pair $(z_{SE}t_1,z_Nz_{NE})$ of $\rbC_1$ by the transit $z_{NW}z_0z_{SE}$ of pair~1 and the transit $z_Nz_S$ of pair~2. They lie in different sectors and only the first contains poles, so they are disjoint. The same old pair cannot continue to $(z_{SE}t_1,z_{NW}s_2)$: the only transit of pair~2 from $z_{NW}$ to $z_S$ is $z_{NW}z_Nz_S$, and every transit of pair~1 from $z_{NW}$ contains the pole $z_{NW}$. The pair $(z_{SW}z_0,t_2z_{SE})$ continues to $(z_0z_{NE},z_{NW}s_2)$: pair~1 has the transit of length zero at $z_0$, which contains no pole, and pair~2 the transit $z_{NW}z_Nz_Sz_{SE}$ in the other sector.

\subsection{The frontier relation}\label{sec:rb-frontier}

Let $1\le k\le N$. For positions $z_0\in\rbC_0$ and $z\in\rbC_k$ that belong to the same pair~$i$, a \emph{middle route} from $z_0$ to $z$ is a route of pair~$i$ whose first arc is $z_0$ and whose last arc is $z$ (if $z=z_0$, it is this arc). Its vertices other than the tail of $z_0$ and the head of $z$ lie in $V^-_k\setminus V^-_0=D_1\cup\dots\cup D_k$. Two middle routes are \emph{disjoint} if no vertex of $D_1\cup\dots\cup D_k$ lies on both. The \emph{frontier relation} $\rbF_k$ is the set of pairs $(x,y)$ of a 1-position $x$ and a 2-position $y$ of $\rbC_k$ for which there are $(x_0,y_0)\in\rbF_0$ and disjoint middle routes from $x_0$ to $x$ and from $y_0$ to $y$. For $0\le k\le N$, including the initial cut, a position is \emph{live} at $\rbC_k$ if it occurs in a pair of $\rbF_k$. The heads of $x$ and $y$ may coincide; such a pair is removed at the event that processes this head if the head lies in the middle; if it lies in $D^+$, the pair is removed by the final relation or, at a gate of the last end, by its markers (Section~\ref{sec:ra-gates}).

\paragraph{Lifts.} To compare pairs across the starting point of a cyclic order, we unroll the cut into a line, repeating the order once per unit interval. For $0\le k\le N$, parametrize $\gamma_k$ by $\mathbb R/\mathbb Z$ increasing in the reading direction of Lemma~\ref{lem:rb-cuts}(b), and give each position the parameter of its crossing point. A \emph{lift} of a position $z$ is a real number $\tilde z\in z+\mathbb Z$. For a 1-position $x$ and a 2-position $y$, a \emph{lifted pair} is a pair $(\tilde x,\tilde y)$ of lifts with $\tilde x<\tilde y<\tilde x+1$. Let $\tilde\rbF_k$ be the set of lifted pairs of the elements of $\rbF_k$; it is invariant under $(\tilde x,\tilde y)\mapsto(\tilde x+1,\tilde y+1)$. We call $\rbF_k$ \emph{lattice-closed} if $\tilde\rbF_k$ is closed under coordinatewise minimum and maximum. The strip $\tilde x<\tilde y<\tilde x+1$ is itself closed under these operations, and only the cyclic order of $\rbC_k$ matters, so the notion does not depend on the parametrization.

\begin{lemma}[The frontier relation]\label{lem:rb-frontier}
If $\rbF_0$ is lattice-closed, then so is $\rbF_k$ for every $k=1,\dots,N$. Consequently, for every live 1-position $x$ of $\rbC_k$ and every lift $\tilde x$, the 2-positions $y$ with $(x,y)\in\rbF_k$ are exactly the live 2-positions with a lift in an interval $[\lo(\tilde x),\hi(\tilde x)]\subset(\tilde x,\tilde x+1)$ whose ends are lifts of live 2-positions (the \emph{row} of $x$). The maps $\lo$ and $\hi$ are nondecreasing on the lifts of live 1-positions and satisfy $\lo(\tilde x+1)=\lo(\tilde x)+1$ and $\hi(\tilde x+1)=\hi(\tilde x)+1$. Symmetrically, for every live 2-position $y$ the 1-positions $x$ with $(x,y)\in\rbF_k$ are the live 1-positions with a lift in an interval $[\lo(\tilde y),\hi(\tilde y)]\subset(\tilde y-1,\tilde y)$ (the \emph{column} of $y$), with nondecreasing ends.
\end{lemma}

\begin{proof}
Draw the middle routes as crosscuts of the annulus between $\gamma_0$ and $\gamma_k$, and lift it to a strip. Disjoint routes lift in the order $\tilde R_1,\tilde R_2,T\tilde R_1$, where $T$ translates by one turn. For two routes of the same pair, their common vertices occur in the same order, since that pair's graph is acyclic. Switching at these vertices constructs east and west envelopes, again routes of that pair.

Taking the east envelopes of two realizing pairs preserves disjointness: a putative intersection with any translated lift contradicts the east--west ordering of one of the original disjoint pairs. The new first and last positions are the coordinatewise maxima of the old ones. Lattice-closedness of $\rbF_0$ therefore gives the maximum at $\rbC_k$; west envelopes give the minimum. Appendix~\extref{app:rb-frontier-proof} proves the envelope and translation assertions in detail.

Finally, let $\lo(\tilde x)$ and $\hi(\tilde x)$ be the extreme partners of a live $\tilde x$. If a live $\tilde y$ lies between them, choose $(\tilde z,\tilde y)\in\tilde\rbF_k$. For $\tilde z\le\tilde x$, its maximum with $(\tilde x,\lo(\tilde x))$ is $(\tilde x,\tilde y)$; for $\tilde z\ge\tilde x$, use its minimum with $(\tilde x,\hi(\tilde x))$. Thus every live $\tilde y$ between $\lo(\tilde x)$ and $\hi(\tilde x)$ is a partner of $\tilde x$. For $\tilde x<\tilde x'$, the minimum of their lower-extreme pairs has second coordinate $\min\{\lo(\tilde x),\lo(\tilde x')\}$, so minimality gives $\lo(\tilde x)\le\lo(\tilde x')$. The maximum of the upper-extreme pairs similarly gives $\hi(\tilde x)\le\hi(\tilde x')$. Translation gives periodicity, and columns are symmetric.
\end{proof}

\paragraph{The initial relation.} By Lemma~\ref{lem:ra-gadgets}(c), the relaxed relation $\rbF_0=\mathcal R^-_{c^-}$ has two forms: (i) $A_0\times B_0$ in choices $G_{jk}$ with $j\ne k$, $A$, $B$ and $AB$; (ii) the pairs in $A_0\times B_0$ whose first attachment strictly precedes the second on $Z_j$, in choice $G_{jj}$. Here $A_0$ and $B_0$ are the permitted positions of the two pairs. Both are lattice-closed: the first is a product intersected with the strip $\tilde x<\tilde y<\tilde x+1$, and the second uses the monotone order of the attachments along one chain. The positions of $\rbC_0$ cross $\gamma_0$ in the port order of Lemma~\ref{lem:ra-gadgets}(a) or in its reverse (Appendix~\extref{app:ra-disks}), so those at corners on $Z_j$ are met along $\gamma_0$ in the order of their attachments on $Z_j$, from $\alpha$ to $\beta$ or from $\beta$ to $\alpha$, positions with the same attachment being consecutive and tied; which case occurs is fixed by the input and by $j$ (Lemma~\ref{lem:rb-cuts}(b)), and Appendix~\extref{app:rb-initial-lattice} checks the cyclic lifts in both cases.

The relation \emph{with} the capacity of the gates is in general not lattice-closed, and this is why the sweep starts from the relaxed relation of an end choice and the capacities are imposed afterwards (Section~\ref{sec:ra-gates}).

\begin{example}[The relation with gate capacity is not lattice-closed]\label{ex:ra-nonlattice}
In Figure~\ref{fig:ra-ends}(a) the active face has the gate $z$, the positions of pair~1 at $x_1$ and $x_2$ leave at corners on $Z_1$, and those of pair~2 at $y_1$ and $y_2$ leave at corners on $Z_2$, with $x_1$ before $z$ before $x_2$ on $Z_1$ and $y_1$ before $z$ before $y_2$ on $Z_2$. By Lemma~\ref{lem:ra-generic} the pairs $(x_1,y_1)$, $(x_1,y_2)$ and $(x_2,y_2)$ have local routes, but $(x_2,y_1)$ has none, because both pieces contain $z$. Start at $x_2$ and follow the reading direction of $\gamma_0$, keeping the initial disk on the left. The four ports occur as $x_2,x_1,y_1,y_2$. Choose representatives with $\tilde x_2<\tilde x_1<\tilde y_1<\tilde y_2<\tilde x_2+1$. Then the coordinatewise minimum of $(\tilde x_1,\tilde y_1)$ and $(\tilde x_2,\tilde y_2)$ represents the forbidden pair $(x_2,y_1)$. So the relation with gate capacity is not closed under this operation, whereas the relaxed relation of $G_{12}$, which contains all four pairs, is.

In Example~\ref{ex:ra-select}, the pairs of $\rbC_0$ that extend to vertex-disjoint routes from the terminals are $(s_1z_{NW},z_{SW}z_S)$, $(s_1z_{NW},t_2z_{SE})$ and $(z_{SW}z_0,t_2z_{SE})$; the pair $(z_{SW}z_0,z_{SW}z_S)$ fails because both routes would contain $z_{SW}$. With the parameters $0,\frac14,\frac12,\frac34$ of $z_{SW}z_0$, $s_1z_{NW}$, $z_{SW}z_S$, $t_2z_{SE}$, the lifted pairs $(\frac14,\frac12)$ and $(0,\frac34)$ of the first and the third pair have the minimum $(0,\frac12)$, which is the lifted pair of the failing one.
\end{example}

The first end is the single vertex $z_{SW}$, which lies on both chains of the active face of its end graph and is therefore a gate. In an end choice in which pair~1 leaves along the chain through the corner of $z_{SW}z_0$ and pair~2 along the chain through the corner of $z_{SW}z_S$, the relaxed relation is the product of $\{z_{SW}z_0,s_1z_{NW}\}$ and $\{z_{SW}z_S,t_2z_{SE}\}$, which has form~(i). The event at $D$ turns it into the product of $\{z_0z_{NE},z_{SE}t_1\}$ and $\{z_{NW}s_2,z_Nz_{NE}\}$: besides the two continuations described after Figure~\ref{fig:rb-sector}, the pair $(z_{SW}z_0,z_{SW}z_S)$ continues to $(z_{SE}t_1,z_{NW}s_2)$ by the transits $z_0z_{SE}$ and $z_{NW}z_Nz_S$, and to $(z_0z_{NE},z_Nz_{NE})$ by the transit of length zero at $z_0$ and the transit $z_Nz_S$. With the parameters $0,\frac14,\frac12,\frac34$ of $z_0z_{NE}$, $z_{NW}s_2$, $z_Nz_{NE}$, $z_{SE}t_1$ the rows are $[\frac14,\frac12]$ for the lift $0$ of $z_0z_{NE}$ and $[\frac54,\frac32]$ for the lift $\frac34$ of $z_{SE}t_1$. The pairs in which both routes use the gate $z_{SW}$ are excluded later by its markers.

\subsection{Local projection with witnesses}\label{sec:rb-projection}

Fix event $k$ with component $D$, and write $\rbF\coloneqq\rbF_{k-1}$ and $\rbF'\coloneqq\rbF_k$. We show how to compute the rows and columns of the positions of $O$ under $\rbF'$.

\begin{lemma}[Continuations through one component]\label{lem:rb-cases}
Let $x'$ be a 1-position and $y'$ a 2-position of $\rbC_k$. Then $(x',y')\in\rbF'$ if and only if one of the following holds:
\begin{enumerate}
\item[(a)] $x',y'\in I^\circ$ and $(x',y')\in\rbF$;
\item[(b)] $x'\in O$, $y'\in I^\circ$, and $(x,y')\in\rbF$ for a 1-position $x\in I$ such that $D$ has a transit of pair~1 from the head of $x$ to the tail of $x'$;
\item[(c)] $x'\in I^\circ$, $y'\in O$, and $(x',y)\in\rbF$ for a 2-position $y\in I$ such that $D$ has a transit of pair~2 from the tail of $y'$ to the head of $y$;
\item[(d)] $x',y'\in O$, and $(x,y)\in\rbF$ for some $x,y\in I$ such that $D$ has vertex-disjoint transits of pair~1 from the head of $x$ to the tail of $x'$ and of pair~2 from the tail of $y'$ to the head of $y$.
\end{enumerate}
Moreover: (e) for every $i$-position $z\in I$ there is a transit of pair~$i$ between $z$ and some $i$-position of $O$; (f) a position of $I^\circ$ is live at $\rbC_k$ if and only if it is live at $\rbC_{k-1}$.
\end{lemma}

\begin{proof}
A middle route of pair~$i$ ending at $z'\in I^\circ$ has no vertex in $D$, because all its vertices except the head of $z'$ lie in $V^-_{k-1}$; it is a middle route for $\rbC_{k-1}$ as well. A middle route ending at $z'\in O$ contains the tail of $z'$, which lies in $D$; it enters $D$ through a position $z\in I$, its part in $D$ is a transit of pair $i$ (it cannot return to $D$), and its part up to $z$ is a middle route for $\rbC_{k-1}$. Conversely, a middle route ending at $z\in I$, followed by a transit and by $z'$, is a directed walk in the acyclic graph of the arcs of pair~$i$, hence a middle route. Two such routes are disjoint exactly when their parts up to $\rbC_{k-1}$ are disjoint and their parts in $D$ are disjoint, and a route that bypasses $D$ has no vertex in $D$. This gives (a)--(d).

For (e), let $z\in I$ be a 1-position and $v$ its head. As $v$ is a vertex of $H_1$ other than $t_1$, a route of pair~1 continues from $v$; its part in $D$ is a transit, and its first arc leaving $D$ is a 1-position of $O$. For a 2-position $z$, use a route of pair~2 continuing from the head of $z$, which is not $s_2$. For (f), let $z\in I^\circ$ be a 1-position in a pair $(z,w)\in\rbF$. If $w\in I^\circ$, then $(z,w)\in\rbF'$ by~(a). If $w\in I$, take a transit from some $w'\in O$ to the head of $w$; then $(z,w')\in\rbF'$ by~(c). Conversely, a pair of $\rbF'$ that contains $z$ arises by~(a) or~(c) from a pair of $\rbF$ that contains $z$. The case of a 2-position $z\in I^\circ$ is symmetric.
\end{proof}

Part~(e), and through it part~(f), uses that the sweep runs on all of $U$ between the two ends: no arc of a middle component and no position is removed, and the positions of $\rbC_N$ that the last choice does not permit are outputs like all others; the final relation is applied only in line~\ref{ln:rb-sweep-final} of Algorithm~\ref{alg:rb-sweep}. The union graphs of Lemma~\ref{lem:rb-hosts} rely on this.

Cases~(b) and~(c) move one pair through $D$ while the other bypasses it; Lemma~\extref{lem:rb-wait} in Appendix~\extref{app:rb-projection-details} shows how to read them off the old rows. Case~(d) moves both pairs through $D$ and occurs only for a common DAG. We next assign lifts and sector codes to the positions and describe the compatible transits. In these coordinates case~(d) becomes a constant-size system of monotone bounds, (\extref{eq:rb-b1})--(\extref{eq:rb-b4}). Appendix~\extref{app:rb-projection-details} gives that system and Algorithm~\extref{alg:rb-project}, which reads the new row and column ends from its least and greatest solutions in linear time.

\paragraph{Event coordinates.} If $D$ is a single vertex $v$, cut the cyclic orders of $\rbC_{k-1}$ and $\rbC_k$ just before the blocks $I$ and $O$. If $D$ is a common DAG, number its poles and sectors as in Lemma~\ref{lem:rb-sectors}(e) such that the sector without arcs of $D$, if there is one, is $\sigma_{m-1}$, and cut both cyclic orders just before the positions at $\pi_0$. For $z\in I\cup O$ let $\rbver(z)$ be its end in $D$, that is, its head if $z\in I$ and its tail if $z\in O$. The \emph{sector code} of $z$ is $\omega(z)\coloneqq 2j$ if $\rbver(z)=\pi_j$, and $\omega(z)\coloneqq 2j+1$ if $\rbver(z)$ is a vertex of $\sigma_j$ other than a pole; for $z\in I^\circ$ put $\omega(z)\coloneqq 2m-1$. In both cases the lifts of a position $z$ are the pairs $\tilde z=(z,\ell)$ with $\ell\in\mathbb Z$, ordered first by $\ell$ and then by the cut order, with $\tilde z+1\coloneqq(z,\ell+1)$ and, for a common DAG, $\tilde\omega(z,\ell)\coloneqq\omega(z)+2m\ell$. By Lemma~\ref{lem:rb-cuts}(c) and Lemma~\ref{lem:rb-sectors}(e), each copy of the old cut consists of the block $I$ followed by $I^\circ$, each copy of the new cut of $O$ followed by $I^\circ$, the lifts of the positions at one vertex are consecutive in each copy, and $\tilde\omega$ is nondecreasing along both lifted cuts. We identify the lifts of a position of $I^\circ$ on the two cuts. Up to a common translation on each cut, these are the lifts of Section~\ref{sec:rb-frontier}, and we read $\tilde\rbF$ and $\tilde\rbF'$ in them.

For $i\in\{1,2\}$, a \emph{transition} of pair~$i$ is a pair $(\tilde z,\tilde z')$ of lifts of $i$-positions $z\in I$ and $z'\in O$ such that $D$ has a transit of pair~$i$ between $\rbver(z)$ and $\rbver(z')$ that is compatible with the lifts. If $D$ is a single vertex, this means that $\tilde z$ and $\tilde z'$ lie in the same copy. If $D$ is a common DAG, it means that for some integer $a$ we have $\tilde\omega(\tilde z),\tilde\omega(\tilde z')\in\{2a,2a+1,2a+2\}$ and the transit lies in $D_{\sigma_{a\bmod m}}$; we say that the transition \emph{runs in the lifted sector}~$a$. Only a transit of length zero at a pole runs in two lifted sectors.

\begin{lemma}[One-pair reach]\label{lem:rb-reach}
Let $i\in\{1,2\}$ and let $\tilde z$ be a lift of an $i$-position $z\in I$. The lifts $\tilde z'$ for which $(\tilde z,\tilde z')$ is a transition of pair~$i$ are exactly the lifts of $i$-positions of $O$ between two such lifts $\theta_i^-(\tilde z)\le\theta_i^+(\tilde z)$, and there is at least one. The maps $\theta_i^\pm$ are nondecreasing and satisfy $\theta_i^\pm(\tilde z+1)=\theta_i^\pm(\tilde z)+1$. For one event they are computed in $O(|I|+|O|+|D|)$ time.
\end{lemma}

For a single vertex, $\theta_i^-(\tilde z)$ and $\theta_i^+(\tilde z)$ are the first and the last $i$-position of $O$ in the copy of $\tilde z$. For a common DAG, a transit of pair~1 from a vertex $v$ of $Z^-_\sigma$ reaches exactly the vertices of $Z^+_\sigma$ from the first one reachable from $v$ up to the sink pole, because one may continue along $Z^+_\sigma$; for pair~2 one obtains an initial part of $Z^+_\sigma$. The proof in Appendix~\extref{sec:rb-app-reach} adds the poles, where a transit can turn into either adjacent sector, and checks monotonicity across them.

\begin{lemma}[Two transitions]\label{lem:rb-transition}
Let $D$ be a common DAG, and for $u,v\in\mathbb Z$ write $u\rbPrec v$ if $u<v$, or $u=v$ and $u$ is odd.
\begin{enumerate}
\item[(a)] Let $x,y\in I$ be a 1-position and a 2-position with lifts $\tilde x<\tilde y<\tilde x+1$, and let $(\tilde x,\tilde x')$ and $(\tilde y,\tilde y')$ be transitions of pairs~1 and~2 that run in the lifted sectors $a$ and $b$. There are vertex-disjoint transits from $\rbver(x)$ to $\rbver(x')$ in $D_{\sigma_{a\bmod m}}$ and from $\rbver(y')$ to $\rbver(y)$ in $D_{\sigma_{b\bmod m}}$ if and only if
 \begin{enumerate}
 \item[(i)] $\rbver(x)\neq\rbver(y)$ and $\rbver(x')\neq\rbver(y')$;
 \item[(ii)] $\tilde x'<\tilde y'<\tilde x'+1$;
 \item[(iii)] $\tilde\omega(\tilde x)\rbPrec\tilde\omega(\tilde y')\rbPrec\tilde\omega(\tilde x)+2m$ and $\tilde\omega(\tilde x')\rbPrec\tilde\omega(\tilde y)\rbPrec\tilde\omega(\tilde x')+2m$.
 \end{enumerate}
 In this case every two such transits are disjoint.
\item[(b)] Let $x',y'\in O$ satisfy Lemma~\ref{lem:rb-cases}(d) with $(x,y)$. For every lift $\tilde x$ of $x$ and the lift $\tilde y$ of $y$ in $(\tilde x,\tilde x+1)$ there are transitions $(\tilde x,\tilde x')$ and $(\tilde y,\tilde y')$ satisfying (i)--(iii), and $(\tilde x',\tilde y')$ is then a lifted pair of $(x',y')$.
\end{enumerate}
\end{lemma}

Conditions (i) and (ii) say that the two pairs keep a strict cyclic order at both cuts; (iii) excludes the two remaining collisions, where one pair uses a pole as its entry and the other the same pole as its exit. The proof, in Appendix~\extref{sec:rb-app-transition}, distinguishes whether the two transits run in the same sector, in the same sector one turn apart, or in different sectors; in the first two cases it applies Lemma~\ref{lem:rb-transits}, and in the third it compares the sector codes of the poles.

The local computation has two parts. If both pairs enter $D$, the old row, the one-pair reach intervals and the collision criterion of Lemma~\ref{lem:rb-transition} form a constant-size system of monotone bounds on the two input and two output lifts. Its least and greatest solutions give the extreme output partners. Each run for least solutions only raises coordinates and crosses each domain once; the runs for greatest solutions are symmetric. If only one pair enters $D$, the lifts of the live positions of $I$ of that pair with a transition to a given lift of a position of $O$ form an interval $[\alpha_1,\alpha_2]$, whose extreme rows give the partners in $I^\circ$ of that position; if there is no such lift, that position has no partner in $I^\circ$.

\begin{lemma}[Local projection]\label{lem:rb-projection}
For event $k$, suppose the ends of the rows and columns under $\rbF_{k-1}$ of the live positions of $I$ are given, together with the first and the last live position of each pair in $I^\circ$ (if $I^\circ\ne\emptyset$). Then Algorithm~\extref{alg:rb-project} computes which positions of $O$ are live under $\rbF_k$, their rows and columns, a witness for every end, and, for every position $z$ of $O$, when such partners exist, its least and greatest partners within $O$ in the interval $(\tilde z,\tilde z+1)$ of its lift $\tilde z$ in copy~$0$, with a witness for each, in $O(|I|+|O|+|D|)$ time. The witness of an end in $O$, and of each of these partners, is a solution of~(\extref{eq:rb-b1})--(\extref{eq:rb-b4}); the witness of an end in $I^\circ$ is the pair $\alpha_1,\alpha_2$ of Lemma~\extref{lem:rb-wait}.
\end{lemma}

The explicit system (\extref{eq:rb-b1})--(\extref{eq:rb-b4}), Lemma~\extref{lem:rb-monotone} on monotone systems, Algorithm~\extref{alg:rb-project} and its correctness and cost proof are in Appendix~\extref{app:rb-projection-details}. During backward recovery we use the stored witnesses to choose compatible transits.

\subsection{Proper events in linear total time}\label{sec:rb-events}

Algorithm~\extref{alg:rb-project} touches only the positions incident to $D$. The rows and columns of the positions of $I^\circ$, which may be far more numerous, change in a uniform way, and a union--find structure applies these changes without visiting them.

\begin{lemma}[Positions outside an event]\label{lem:rb-outside}
Let $x\in I^\circ$ be a live 1-position with a lift $\tilde x$, and let $\lo,\hi$ and $\lo',\hi'$ be the ends of its row under $\rbF$ and under $\rbF'$. Then $\lo'(\tilde x)=\lo(\tilde x)$ if $\lo(\tilde x)$ is a lift of a position of $I^\circ$, and $\lo'(\tilde x)=\theta_2^-(\lo(\tilde x))$ if it is a lift of a position of $I$; likewise $\hi'(\tilde x)$ equals $\hi(\tilde x)$ or $\theta_2^+(\hi(\tilde x))$. The ends of the column of a live 2-position of $I^\circ$ change in the same way, with $\theta_1^\pm$.
\end{lemma}

\begin{proof}
In the interval $(\tilde x,\tilde x+1)$ the lifts of the positions of $I$ form one run $J$, and on the new cut the lifts of the positions of $O$ form a run at the same place, between the same lifts of positions of $I^\circ$. By Lemma~\ref{lem:rb-cases}, the partners of $x$ under $\rbF'$ are its old partners in $I^\circ$ together with all 2-positions of $O$ reached by a transition from an old partner in $J$; by Lemma~\ref{lem:rb-reach} the latter are the lifts between $\theta_2^-(\tilde y)$ and $\theta_2^+(\tilde y)$ for the old partners $\tilde y\in J$. If $\lo(\tilde x)\in J$, all old partners are $\ge\lo(\tilde x)$, those in $I^\circ$ lie after $J$, and the least new partner is $\theta_2^-(\lo(\tilde x))$ because $\theta_2^-$ is nondecreasing. If $\lo(\tilde x)$ lies before $J$, it stays the least partner. If it lies after $J$, the row of $x$ does not meet $J$, no partner in $O$ arises, and again $\lo'(\tilde x)=\lo(\tilde x)$. The upper end and the columns are symmetric.
\end{proof}

\paragraph{Representation.} For each pair, the live positions of the current cut are kept in a doubly linked circular list in cyclic order; each position has a flag telling whether it is live. A position \emph{retires} at the event that processes the component of its head; from then on it is no longer on the cut. A live 1-position $x$ stores two \emph{handles} $\iota^-(x)$ and $\iota^+(x)$, which are 2-positions, possibly retired ones, and a live 2-position stores two handles which are 1-positions. For each pair $i$ and each sign $\delta\in\{-,+\}$ there is a union--find structure $\rbU_i^\delta$ whose elements are $i$-positions, and an array $\mathrm{name}$ that assigns to the representative of each set of $\rbU_i^\delta$ one $i$-position, the \emph{name} of the set; the name is kept apart from the representative chosen by the structure. The invariant is:
\begin{itemize}
\item[(H)] for every live 1-position $x$, the names of the sets of $\iota^-(x)$ in $\rbU_2^-$ and of $\iota^+(x)$ in $\rbU_2^+$ are the positions whose lifts in $(\tilde x,\tilde x+1)$ are the ends $\lo(\tilde x)$ and $\hi(\tilde x)$ of its row; symmetrically for every live 2-position, with $\rbU_1^\pm$.
\end{itemize}

\paragraph{Updates at an event.} At event $k$, after Algorithm~\extref{alg:rb-project}, the sweep unites in $\rbU_i^-$ the sets of $j$ and of $\theta_i^-(j)$ and in $\rbU_i^+$ the sets of $j$ and of $\theta_i^+(j)$, for every $i$-position $j\in I$, and gives the united set the name $\theta_i^-(j)$, respectively $\theta_i^+(j)$; here $\theta_i^\pm(j)$ denotes the position of $\theta_i^\pm(\tilde j)$, which does not depend on the lift. The new positions of $O$ receive their own ends as handles. Before an event, every set contains exactly one position that is not yet retired, namely its name: initially all sets are singletons, and the union at event $k$ merges the set named $j$, whose other elements are retired, into the set named $\theta_i^\pm(j)$, whose other elements are retired or retire at event~$k$. Hence the names after the unions are the composed images under $\theta_i^\pm$, and Lemma~\ref{lem:rb-outside} shows that~(H) is preserved for the positions of $I^\circ$; for the positions of $O$ it holds by construction. No position of $I^\circ$ changes its liveness (Lemma~\ref{lem:rb-cases}(f)), so nothing has to be deleted outside the blocks.

To apply the static tree set union algorithm of Gabow and Tarjan~\cite{GT85}, we must know the possible links before the sweep starts. We show that they form four forests that we can construct in advance.

\begin{lemma}[Union graphs]\label{lem:rb-hosts}
For $i\in\{1,2\}$ and $\delta\in\{-,+\}$ let $\Phi_i^\delta$ be the graph whose edges are the pairs $\{j,\theta_i^\delta(j)\}$, one for every event $k$ and every $i$-position $j\in I_k$, and whose vertices are the ends of these edges.
\begin{enumerate}
\item[(a)] $\Phi_i^\delta$ is a forest. In particular it is planar and simple and has no loops and no isolated vertices. Directing every edge $\{j,\theta_i^\delta(j)\}$ from $j$ to $\theta_i^\delta(j)$ makes it a rooted forest in which $\theta_i^\delta(j)$ is the parent of $j$; its roots are its vertices that lie in no input block.
\item[(b)] The four graphs can be listed before the sweep, in $O(n)$ time in total, and $|V(\Phi_i^\delta)|+|E(\Phi_i^\delta)|\le 3\sum_k|I_k|=O(n)$.
\item[(c)] On $\rbU_i^\delta$ the sweep performs exactly one union for every edge $\{j,\theta_i^\delta(j)\}$ of $\Phi_i^\delta$, specified by this edge, at the event at which $j$ retires, that is, whose input block contains $j$; the two ends of the edge lie in different sets at that time. Hence every set is a single position or the vertex set of a subtree of the rooted forest $\Phi_i^\delta$; before every event and after the last one, the topmost vertex of every set is its only position that has not retired; and the number of unions equals the number of forest edges, strictly less than $|V(\Phi_i^\delta)|$ when the forest is nonempty.
\item[(d)] The sweep, including the recovery of the routes, performs $O(n)$ finds on $\rbU_i^\delta$.
\end{enumerate}
\end{lemma}

\begin{proof}[Proof idea]
Every forest edge joins a retiring position to a newly created one, and each position retires once. Thus the earliest-created vertex of a cycle would have two parent edges, which is impossible. The parent maps depend only on the components, so all four forests are known before the sweep. Linking a retiring vertex to its parent preserves the invariant that a set's topmost vertex is its sole unretired position. There are only linearly many links and finds; recovery uses archived positions. Appendix~\extref{app:rb-union-proof} gives the operation count and all parts of the lemma.
\end{proof}

A position that is not a vertex of $\Phi_i^\delta$ is never united; a find on it returns the position itself. We use the following theorem on the \emph{static tree set union problem}. A rooted tree with $N$ nodes is fixed and known in advance, and initially every node is a component by itself. For a node $v$ other than the root whose edge to its parent $p(v)$ joins two different components, $\mathrm{link}(v)$ unites these two components, and the united component keeps the name of the component of $p(v)$, also when $p(v)$ has already been linked to its own parent; $\mathrm{find}(v)$ returns the name of the component of $v$, which is its topmost node, the node of the component nearest to the root. Links and finds may be interleaved online. A rooted forest becomes such a tree when a dummy root is made the parent of all its roots; these roots are then never linked.

\begin{theorem}[Gabow and Tarjan {\cite[Section~1, p.~210; Section~2, p.~212, and Theorem~1, p.~215]{GT85}}]\label{thm:rb-treeunion}
On a unit-cost RAM with words of $O(\log N)$ bits, every sequence of $M$ links and finds on a rooted tree with $N$ nodes is executed in $O(N+M)$ time, including $O(N)$ time of preprocessing, and in $O(N)$ space.
\end{theorem}

Apply Theorem~\ref{thm:rb-treeunion} to each forest $\Phi_i^\delta$, adding a dummy root. The parent of a retiring position $j$ is $\theta_i^\delta(j)$, computed before the sweep. Its update is a link to that parent, and a find returns the topmost, hence unique unretired, position required by~(H). Lemma~\ref{lem:rb-hosts} bounds the nodes and operations by $O(n)$, so all union--find work takes $O(n)$ time on the stated RAM. Appendix~\extref{app:rb-treeunion-application} checks the exact operation and word-size conventions. It also records the alternative application of Gustedt's graphical union--find theorem~\cite{Gustedt98}. Classical union by rank and path compression~\cite{Tarjan75}, with the separate name array, gives $O(n\,\alpha(n))$ instead. No restart at whole-cut events is needed: every input position reaches an output (Lemma~\ref{lem:rb-cases}(e)), so every union on $\rbU_i^\delta$, at a whole-cut event as at any other, follows an edge of the forest $\Phi_i^\delta$ fixed before the sweep (Lemma~\ref{lem:rb-hosts}).

\paragraph{Recovering the routes.} Before each event's unions, archive the resolved row and column ends and the witnesses of Lemma~\ref{lem:rb-projection}; handles are unsuitable because their meanings change. From a final pair, process events backwards. A pair bypassing $D_k$ stays unchanged; if one route enters $D_k$, scan the relevant archived rows for an input partner; if both enter, coordinatewise minimum and maximum combine the stored extreme witnesses into a solution for the required output pair. Lemma~\ref{lem:rb-transition}(a) then allows any transits in its specified sectors. The transits are disjoint within each event and lie in different components across events. Appendix~\extref{app:rb-recovery} gives the witness formula and the $O(|I_k|+|O_k|+|D_k|)$ recovery bound per event.

\begin{lemma}[Linear maintenance]\label{lem:rb-maintenance}
For one end choice of Lemma~\ref{lem:ra-gadgets}, Algorithm~\ref{alg:rb-sweep} decides whether some pair of $\rbF_N$ belongs to the final relation $\rbE$, and if so it returns such a pair $(x_N,y_N)$, a pair $(x_0,y_0)\in\rbF_0$ and disjoint middle routes from $x_0$ to $x_N$ and from $y_0$ to $y_N$. All events of the sweep, including the update of the rows and columns of the positions outside the events, the removal of the retired positions and the union--find operations, take $O(n)$ time in total, and the routes are recovered in $O(n)$ time. With the classical union--find structure in place of Theorem~\ref{thm:rb-treeunion}, the bound is $O(n\,\alpha(n))$.
\end{lemma}

The last cut is treated with the form of $\rbE$ given by the paragraph on relaxed relations in Section~\ref{sec:ra-gadgets}: there are sets $A'$ of 1-positions and $B'$ of 2-positions of $\rbC_N$ such that $(x,y)\in\rbE$ if and only if $x\in A'$, $y\in B'$ and the lift of $y$ in $(\tilde x,\tilde x+1)$ lies in $J(\tilde x)$, a possibly empty interval computed in constant time from $\tilde x$ (Appendix~\extref{app:ra-disks}).

\begin{algorithm}[H]
\caption{\textsc{Sweep}: the middle components of one end choice}\label{alg:rb-sweep}
\fbox{\begin{minipage}{\dimexpr\linewidth-2\fboxsep-2\fboxrule\relax}\small
\begin{algorithmic}[1]
\Require the plane graph $U$; the middle components $D_1,\dots,D_N$ in the fixed topological order; for one end choice of Lemma~\ref{lem:ra-gadgets} the initial relation $\rbF_0$ and the final relation $\rbE$, both without marker exclusions
\Ensure NO if $\rbF_N\cap\rbE=\emptyset$; otherwise $(x_0,y_0)\in\rbF_0$, $(x_N,y_N)\in\rbF_N\cap\rbE$ and disjoint middle routes from $x_0$ to $x_N$ and from $y_0$ to $y_N$; marker exclusions are not imposed
\Statex \AlgPhase{Prepare}
\State compute the cyclic order of $\rbC_0$, the blocks $I_k,O_k$ with their orders, and static ranks of all positions \label{ln:rb-sweep-orders} \Comment{Lemma~\ref{lem:rb-cuts}, App.~\extref{sec:rb-app-orders}}
\State for every component: poles, spokes, sectors, chains and the maps $\theta_1^\pm,\theta_2^\pm$ \label{ln:rb-sweep-local} \Comment{Lemmas~\ref{lem:rb-sectors}, \ref{lem:rb-reach}}
\State list the forests $\Phi_i^\delta$, rooted by the parents $\theta_i^\delta(j)$ and a dummy root, and initialize the structures $\rbU_i^\delta$ \label{ln:rb-sweep-uf} \Comment{Lemma~\ref{lem:rb-hosts}, Thm.~\ref{thm:rb-treeunion}}
\State store the rows and columns of $\rbF_0$ with handles, and the live lists \label{ln:rb-sweep-init} \Comment{App.~\extref{sec:rb-app-orders}}
\Statex \AlgPhase{Events}
\For{$k=1,\dots,N$} \label{ln:rb-sweep-loop}
\State resolve and archive the rows and columns of the live positions of $I_k$ \label{ln:rb-sweep-archive} \Comment{(H)}
\State compute the rows, columns and liveness of the positions of $O_k$, and give each live position of $O_k$ the ends of its row or column as handles \label{ln:rb-sweep-project} \Comment{Algorithm~\extref{alg:rb-project}}
\State for every $i$-position $j\in I_k$, unite $j$ with $\theta_i^-(j)$ in $\rbU_i^-$ and with $\theta_i^+(j)$ in $\rbU_i^+$, and name the united sets $\theta_i^-(j)$ and $\theta_i^+(j)$ \label{ln:rb-sweep-unions} \Comment{Lemmas~\ref{lem:rb-outside}, \ref{lem:rb-hosts}}
\State replace $I_k$ by the live positions of $O_k$ in the live lists \label{ln:rb-sweep-splice} \Comment{Lemma~\ref{lem:rb-cuts}(c)}
\If{a live list is empty} \label{ln:rb-sweep-empty}
\State \Return NO
\EndIf
\EndFor
\Statex \AlgPhase{Finish}
\State find a live $x\in A'$ whose row meets $B'\cap J(\tilde x)$ in a live position; if there is none, \Return NO \label{ln:rb-sweep-final} \Statex \hfill\(\triangleright\) form of $\rbE$ above; Lemma~\ref{lem:rb-frontier}
\State recover $(x_0,y_0)$ and the routes backwards from the pair found \label{ln:rb-sweep-recover} \Comment{recovery, Section~\ref{sec:rb-events}}
\State \Return the two pairs and the two middle routes
\end{algorithmic}
\end{minipage}}
\end{algorithm}

\paragraph{Correctness and cost of Algorithm~\ref{alg:rb-sweep} (proof of Lemma~\ref{lem:rb-maintenance}).} The preprocessing and initial rows take $O(n)$ time by Lemmas~\ref{lem:rb-cuts}, \ref{lem:rb-sectors}, \ref{lem:rb-reach}, \ref{lem:rb-hosts} and Appendix~\extref{sec:rb-app-orders}. Inductively the live lists and invariant~(H) describe $\rbF_{k-1}$. Resolve and archive the input ends; Lemma~\ref{lem:rb-projection} computes the output rows, using the live neighbours of $I_k$ as the extreme outside positions. Lemma~\ref{lem:rb-outside} updates the outside handles, and replacing $I_k$ by the live outputs completes $\rbF_k$, since outside liveness is unchanged. An empty live list means the relation, and every later relation, is empty.

At the last cut, a table of the next live position of $B'$ in cyclic order tests the interval $J(\tilde x)$ against a row in constant time, so the final test is linear. The archived witnesses recover routes as above. All event and recovery costs sum to $O(n)$ because $\sum_k(|I_k|+|O_k|+|D_k|)\le2|A(U)|+|V(U)|$. The union--find work is $O(n)$ by Lemma~\ref{lem:rb-hosts} and Theorem~\ref{thm:rb-treeunion}, or $O(n\,\alpha(n))$ with the classical structure. \qed

\section{Gates and the proofs of the linear-time results}\label{sec:ra-gates}

For each end choice $c$, the sweep in Section~\ref{sec:rb-sweep} either rules out a solution of the opened instance $\raO_c$ or returns one. We must still decide whether \emph{some} solution respects every marker pair. We encode all solutions by integer face heights and auxiliary vertex variables, then express their constraints as bounds on differences of threshold coordinates (Section~\ref{sec:ra-heights}). Once we fix the relative height of the two ends, each marker pair bounds the sum of two threshold coordinates. At each end these bounds are either all upper bounds or all lower bounds (Section~\ref{sec:ra-window}). The sweep solution gives us a feasible potential for the difference constraints, so we can solve the required shortest-path problems in linear time (Section~\ref{sec:ra-buckets}). We use these bounds to prove Theorems~\ref{thm:fr-route} and~\ref{thm:fr-linear} in Section~\ref{sec:ra-proofs}, then derive Theorem~\ref{thm:fr-main} in Section~\ref{sec:fr-signed}.

\subsection{Face heights}\label{sec:ra-heights}

In this subsection $\raO$ is a \emph{two-pole instance}: a connected plane digraph without loops, possibly with parallel darts, with two vertices $S\ne T$, such that $S$ has exactly two incident darts, both leaving $S$, one with permission $\{1\}$ and one with $\{2\}$; $T$ has exactly two incident darts, both entering $T$, one with each of these permissions; every other dart has a permission $\{1\}$, $\{2\}$ or $\emptyset$; and for $i=1,2$ the darts with permission $\{i\}$ form an acyclic digraph. By Lemma~\ref{lem:ra-gadgets}(b) every opened instance is a two-pole instance. Solutions are defined as in Definition~\ref{def:ra-opened}. A vertex other than $S$ and $T$ is \emph{inner}. For a dart $e$ let $f_L(e)$ and $f_R(e)$ be the faces on its left and on its right.

Both routes run from $S$ to $T$, so together they carry two units of flow. Subtracting a reference flow of the same value leaves a circulation. In a plane graph we can record this circulation by differences of heights on adjacent faces.

Fix a simple path $\pi$ from $S$ to $T$ in the underlying undirected graph of $\raO$, and define the \emph{reference flow} $\tau_e\coloneqq2$ if $\pi$ traverses $e$ in its direction, $\tau_e\coloneqq-2$ if $\pi$ traverses it against its direction, and $\tau_e\coloneqq0$ otherwise. For integer \emph{heights} $h$ on the faces put
\begin{equation}\label{eq:ra-flow}
x_e\coloneqq\tau_e+h(f_R(e))-h(f_L(e)).
\end{equation}
At an inner vertex $v$, list its corners counterclockwise as $\sigma_0,\dots,\sigma_{\deg(v)-1}$, so that the dart $e_i$ lies between $\sigma_i$ and $\sigma_{i+1}$, with indices modulo $\deg(v)$. The \emph{offsets} are $\epsilon_{\sigma_0}\coloneqq0$ and $\epsilon_{\sigma_{i+1}}\coloneqq\epsilon_{\sigma_i}+\tau_{e_i}$ if $e_i$ enters $v$, and $\epsilon_{\sigma_{i+1}}\coloneqq\epsilon_{\sigma_i}-\tau_{e_i}$ if $e_i$ leaves $v$. They are well defined because $\tau$ has zero net flow at $v$, and they lie in $\{-2,0,2\}$ because $\pi$ passes $v$ at most once. Write $f_\sigma$ for the face of the corner $\sigma$. The \emph{height system} of $\raO$ asks for integers $h(f)$, one for each face, and $y_v$, one for each inner vertex, such that
\begin{enumerate}
\item[(H1)] $0\le x_e\le1$ for every dart $e$;
\item[(H2)] if $x_e=1$, then $e$ has permission $\{1\}$ if $h(f_L(e))$ is even and permission $\{2\}$ if it is odd;
\item[(H3)] $y_v\le h(f_\sigma)+\epsilon_\sigma\le y_v+1$ for every corner $\sigma$ of every inner vertex $v$.
\end{enumerate}
By~\eqref{eq:ra-flow}, $x$ is a flow of value $2$ from $S$ to $T$ for any heights; (H1) makes its values $0$ and $1$; (H2) requires every used dart to carry the permission of the pair given by the parity of the height on its left; and (H3) keeps the corrected heights $h(f_\sigma)+\epsilon_\sigma$ around an inner vertex within two consecutive values, so that, with (H2), all used darts at that vertex belong to one pair (Lemma~\ref{lem:ra-heights}). Condition (H2) depends on parities and is not a difference constraint in the heights. Combined with the bound $x_e\le1$ of (H1), however, every condition of the system has the form $b\le\Psi(a)$ with $\Psi$ nondecreasing and $\Psi(z+2)=\Psi(z)+2$, and such a bound becomes two difference constraints in the following coordinates (Lemma~\ref{lem:ra-heights}(c)).
Every integer variable $a$ of the system (a height or a $y_v$) is represented by its two \emph{threshold coordinates} $a^{(p)}\coloneqq\lfloor(a-p)/2\rfloor$, $p\in\{0,1\}$. Conversely $a=a^{(0)}+a^{(1)}+1$, and a pair of integers arises in this way if and only if $a^{(0)}-1\le a^{(1)}\le a^{(0)}$.

\begin{lemma}[Face heights]\label{lem:ra-heights}
Let $\raO$ be a two-pole instance with reference flow $\tau$.
\begin{enumerate}
\item[(a)] For every solution $(P_1,P_2)$ of $\raO$, the height system has an integer solution $(h,y)$ with $x_e=1$ exactly on the darts of $P_1$ and $P_2$, and with even left heights on $P_1$ and odd left heights on $P_2$.
\item[(b)] For every integer solution $(h,y)$ of the height system, the darts with $x_e=1$ and even left height form a directed $S$--$T$ path with permission $\{1\}$, those with $x_e=1$ and odd left height form one with permission $\{2\}$, and the two paths form a solution of $\raO$.
\item[(c)] The height system is equivalent to a system of difference constraints $X_v-X_u\le c_{uv}$ between threshold coordinates, with integers $|c_{uv}|\le2$, including $a^{(0)}-1\le a^{(1)}\le a^{(0)}$ for every variable $a$. The system has $O(|\raO|)$ constraints and is built in $O(|\raO|)$ time.
\end{enumerate}
\end{lemma}

\begin{proof}[Proof idea]
The full proof is in Appendix~\extref{app:ra-heightproof}. In (a), the flow of the two paths minus $\tau$ is integrated to heights; since $\tau$ is even, the parity of $h$ changes exactly across the closed curve $P_1\cup P_2$, whose two sides are the left sides of $P_1$ and of $P_2$. In (b), (H3) forces all used darts at an inner vertex to have left heights of one parity, so each pair is conserved separately and forms a single path. In (c), every condition has the form $b\le\Psi(a)$ with $\Psi$ nondecreasing and $\Psi(z+2)=\Psi(z)+2$, and such a bound is equivalent to two difference constraints between threshold coordinates.
\end{proof}

\subsection{Gate constraints and the three-value window}\label{sec:ra-window}

\paragraph{Anchors and gauge.} Fix an end choice $c$ for which $\raO_c$ has a solution. Let $\raC_c$ be its \emph{ordinary constraint graph}: one node for each threshold coordinate of its height system, and for each difference constraint $X_v-X_u\le c_{uv}$ of Lemma~\ref{lem:ra-heights}(c) an arc $uv$ of weight $c_{uv}$. Let $\omega^-$ be the face on the left of the spoke of pair~1 at $S$, and $\omega^+$ the face on the left of the spoke of pair~1 at $T$; these two faces are the \emph{anchors}. In every solution of the height system both darts at $S$ are used, because $x$ has net flow $2$ out of $S$ and $S$ has only two darts; the one of pair~1 has permission $\{1\}$ only, so by (H2) its left height is even. The same holds at $T$. So $h(\omega^-)$ and $h(\omega^+)$ are even in every solution, and we add the constraints $h^{(1)}(\omega^\pm)=h^{(0)}(\omega^\pm)-1$, which express this, to $\raC_c$. Adding $2$ to every height and every $y_v$ maps solutions to solutions, so we normalize $X_S\coloneqq h^{(0)}(\omega^-)=0$. The remaining free parameter $\kappa\coloneqq X_T\coloneqq h^{(0)}(\omega^+)$ is the \emph{gauge}. Let $d(\cdot,\cdot)$ denote distances in $\raC_c$. An \emph{ordinary solution} is an integer vector $X$ satisfying all constraints of $\raC_c$ with $X_S=0$. Each marker pair is added as a \emph{gate constraint} on two threshold coordinates (Lemma~\ref{lem:ra-window}(a)).

\begin{lemma}[Gate constraints and the three-value window]\label{lem:ra-window}
Let $c$ be an end choice for which $\raO_c$ has a solution.
\begin{enumerate}
\item[(a)] Each end is of \emph{upper type} or of \emph{lower type}. The flow~\eqref{eq:ra-flow} of an ordinary solution has $x_m+x_{m'}\le1$ for a marker pair $\{m,m'\}$ at the first end if and only if $X_u+X_v\le c_{mm'}$ for upper type, $X_u+X_v\ge c_{mm'}$ for lower type; at the last end the same holds with $X_u+X_v-2\kappa$ in place of $X_u+X_v$. Here $X_u$ and $X_v$ are threshold coordinates of the faces outside $m$ and $m'$, and $c_{mm'}$ is an integer. For a fixed gauge, each such coordinate takes one of two consecutive values in all ordinary solutions.
\item[(b)] Ordinary solutions with gauge $\kappa$ exist if and only if $-d(T,S)\le\kappa\le d(S,T)$, and their coordinatewise least and greatest elements are
\begin{equation}\label{eq:ra-extremal}
\raXlo_i(\kappa)=\max\{-d(i,S),\ \kappa-d(i,T)\},\qquad \raXhi_i(\kappa)=\min\{d(S,i),\ \kappa+d(T,i)\}.
\end{equation}
\item[(c)] Suppose both ends are of upper type. An ordinary solution with gauge $\kappa$ satisfying all gate constraints exists if and only if $\raXlo(\kappa)$ satisfies all gate constraints, and the gauges with this property form an interval of integers. If both ends are of lower type, the same holds with $\raXhi(\kappa)$.
\item[(d)] Suppose the two ends are of different types, and put $\kappa_0\coloneqq-d(T,S)$ if the first end is of upper type and $\kappa_0\coloneqq d(S,T)$ otherwise. An ordinary solution satisfying all gate constraints exists if and only if one with gauge $\kappa_0$ exists, and, for any ordinary solution $Z$ with gauge $\kappa_0$, if and only if one with $Z-1\le X\le Z+1$ exists. The last question is a 2-SAT instance with $O(|\raC_c|)$ clauses.
\end{enumerate}
An end without marker pairs is given the type of the other end. Given the four arrays $d(S,\cdot)$, $d(\cdot,S)$, $d(T,\cdot)$ and $d(\cdot,T)$, in $O(|\raO_c|)$ time one decides whether $\raO_c$ has a solution that respects the markers, and finds one.
\end{lemma}

\begin{proof}[Proof idea]
The ordinary constraint graph is strongly connected and a solution of $\raO_c$ supplies an ordinary solution, so its distances are finite. Each marker dart has one of two possible flows, determined by one outside-face threshold coordinate. The common orientation of the rails makes all gate constraints at an end upper bounds or all lower bounds. Appendix~\extref{app:ra-window-proof} derives their constants and two-value ranges.

Shortest-path inequalities give the two extremal vectors in~\eqref{eq:ra-extremal}. They satisfy the difference constraints by the triangle inequality and closure under coordinatewise minimum and maximum. For equal end types it suffices to test the appropriate extremal vector. Each gate constraint then reduces to constantly many affine bounds on $\kappa$, whose intersection is an integer interval.

For opposite types, suppose the first end is upper and the last lower. Given an ordinary solution $X$ at gauge $\kappa$ that satisfies all gate constraints, and any ordinary solution $Y$ at $\kappa_0=-d(T,S)$, put $\delta=\kappa-\kappa_0$ and
\[
 X'=\max\{X-\delta,\min\{Y,X\}\}.
\]
Difference constraints are preserved, the gauge becomes $\kappa_0$, and $X-\delta\le X'\le X$ preserves the upper gate constraints of the first end and the lower gate constraints of the last end after the gauge shift. The other orientation is symmetric. At this gauge, for any ordinary solution $Z$, clipping an ordinary solution that satisfies all gate constraints to $[Z-1,Z+1]$ again preserves the difference constraints. Every coordinate occurring in a gate constraint already lies in that window, by (a), so every gate constraint still holds.

Each coordinate now has three values. Two Boolean variables per coordinate encode the difference constraints and the upper or lower gate constraints by constantly many 2-SAT clauses. Thus all steps are linear, including 2-SAT~\cite{APT79} and decoding by Lemma~\ref{lem:ra-heights}(b). The full derivation and encoding are in Appendix~\extref{app:ra-window-proof}.
\end{proof}

\subsection{Distances from the sweep's solution and the gate algorithm}\label{sec:ra-buckets}

The ordinary constraint graph may have negative arcs. We show how to use the solution returned by the sweep to reweight them before running Dijkstra's algorithm.

\begin{lemma}[Distances from a solution]\label{lem:ra-buckets}
Let $(P_1^\circ,P_2^\circ)$ be a solution of $\raO_c$. The threshold coordinates $X^\circ$ of the heights given by Lemma~\ref{lem:ra-heights}(a), normalized by $h(\omega^-)=0$, form a feasible potential for $\raC_c$: $c_{uv}+X_u^\circ-X_v^\circ\ge0$ for every arc $uv$. With it, the four arrays $d(S,\cdot)$, $d(\cdot,S)$, $d(T,\cdot)$ and $d(\cdot,T)$ are computed in $O(|\raO_c|)$ time by Dijkstra's algorithm with directly addressed integer buckets.
\end{lemma}

\begin{proof}
By Lemma~\ref{lem:ra-heights}(a),(c), $X^\circ$ satisfies every constraint $X_v-X_u\le c_{uv}$, which is the feasibility of the potential. Integrating the flow of $(P_1^\circ,P_2^\circ)$ along a spanning tree of the dual, normalizing, choosing $y_v$ as the least corrected height at $v$ and computing the threshold coordinates take linear time.

Write $N,M$ for the numbers of nodes and arcs of $\raC_c$, both $O(|\raO_c|)$. Strong connectivity, integer weights of absolute value at most $2$ (Lemma~\ref{lem:ra-heights}(c) and Appendix~\extref{app:ra-constraint}) and the feasible potential give $|d(u,v)|\le2(N-1)$ by a simple shortest path. The reduced distance from $S$ to $v$ is $d(S,v)+X_S^\circ-X_v^\circ\le d(S,v)+d(v,S)\le4(N-1)$. Run Dijkstra on the nonnegative reduced integer weights with buckets $0,\ldots,4(N-1)$~\cite{Dial69}. Discard larger tentative keys: every shortest reduced path has all prefix weights within this bound. Each node is settled once, each arc relaxed once and each bucket scanned once, giving $O(N+M)$ time. Add $X_v^\circ-X_S^\circ$ to recover $d(S,v)$. Repeat from $T$, and from $S$ and $T$ on the reversed graph with potential $-X^\circ$.
\end{proof}

Algorithm~\ref{alg:ra-gates} carries out Lemma~\ref{lem:ra-window} with the distances of Lemma~\ref{lem:ra-buckets} and linear-time 2-SAT~\cite{APT79}.

\begin{algorithm}[H]
\caption{\textsc{GateHeights}: imposing the marker pairs}\label{alg:ra-gates}
\fbox{\begin{minipage}{\dimexpr\linewidth-2\fboxsep-2\fboxrule\relax}\small
\begin{algorithmic}[1]
\Require an end choice $c$; the opened instance $\raO_c$ with its marker pairs; a solution $(P_1^\circ,P_2^\circ)$ of $\raO_c$.
\Ensure a solution of $\raO_c$ that respects all marker pairs, or the answer that none exists.
\Statex \AlgPhase{Ordinary system}
\State Build $\raC_c$ with the anchor constraints at $\omega^-,\omega^+$.\label{ln:ra-gates-build} \Comment{Lemma~\ref{lem:ra-heights}(c); Section~\ref{sec:ra-window}}
\State Integrate $(P_1^\circ,P_2^\circ)$ to heights $h^\circ$ with $h^\circ(\omega^-)=0$; let $X^\circ$ be their coordinates.\label{ln:ra-gates-price} \Comment{Lemma~\ref{lem:ra-buckets}}
\State Compute $d(S,\cdot)$, $d(\cdot,S)$, $d(T,\cdot)$, $d(\cdot,T)$ by bucket Dijkstra with the potential $X^\circ$.\label{ln:ra-gates-dist} \Comment{Lemma~\ref{lem:ra-buckets}}
\Statex \AlgPhase{Gauge}
\State Write every marker pair as a gate constraint and find the types of the two ends.\label{ln:ra-gates-rows} \Comment{Lemma~\ref{lem:ra-window}(a)}
\If{both ends have the same type}\label{ln:ra-gates-same}
  \State Find the interval of gauges whose extremal vector satisfies all gate constraints. \Statex \hfill\(\triangleright\) Lemma~\ref{lem:ra-window}(b),(c)
  \If{it is empty} \Return that no solution respects the markers. \EndIf
  \State Choose $\kappa$ in it; $X\gets\raXlo(\kappa)$ for upper type, $X\gets\raXhi(\kappa)$ for lower type.
\Else\label{ln:ra-gates-opp}
  \State $\kappa_0\gets$ the extreme gauge; $Z\gets\raXlo(\kappa_0)$. \Comment{Lemma~\ref{lem:ra-window}(d)}
  \State Solve the 2-SAT instance on the window of $Z$.
  \If{it is unsatisfiable} \Return that no solution respects the markers. \EndIf
  \State $X\gets$ the vector given by the satisfying assignment.
\EndIf
\Statex \AlgPhase{Decode}
\State Decode $X$ into heights, the flow $x$ and the two paths.\label{ln:ra-gates-decode} \Comment{Lemma~\ref{lem:ra-heights}(b)}
\State \Return the two paths.
\end{algorithmic}
\end{minipage}}
\end{algorithm}

\paragraph{Correctness and cost.} Lemma~\ref{lem:ra-heights}(c) builds the ordinary constraints, and Lemma~\ref{lem:ra-buckets} supplies all four distance arrays, in linear time. Lemma~\ref{lem:ra-window} then decides the gate constraints: use an extremal vector for equal end types and the three-value 2-SAT window otherwise. Lemma~\ref{lem:ra-heights}(b) decodes the resulting vector into paths. Every stage is linear, and a returned pair respects the markers exactly because all gate constraints hold.

\subsection{Proofs of the linear-time results}\label{sec:ra-proofs}

\paragraph{What the sweep delivers.} For an end choice $c$, Lemma~\ref{lem:rb-maintenance} decides in $O(n)$ time whether disjoint middle routes join a pair of $\mathcal R^-_{c^-}$ to one of $\mathcal R^+_{c^+}$, and returns them when they exist. These relations omit the markers. By Lemma~\ref{lem:ra-gadgets}(c), the routes extend along the gadget rails or fans to a solution of $\raO_c$, and every solution restricts to such routes. Thus the sweep decides whether $\raO_c$ has a solution and returns one.

\begin{proof}[Proof of Theorem~\ref{thm:fr-route}]
We run Algorithm~\ref{alg:ra-route}. Forming $U$, its strong components and the signed order takes $O(n)$ time~\cite{Tarjan}. If at most one strong component of $U$ is shared, Lemma~\ref{lem:ra-base} decides the instance and returns a valid pair if one exists, in $O(n)$ time. Otherwise the end graphs, their active faces and chains, the admissible attachments of the exceptional choices and the corner tests take $O(n)$ time (Lemmas~\ref{lem:ra-endgraphs}--\ref{lem:ra-exceptional}), and each of the at most $49$ opened instances has size $O(n)$ (Lemma~\ref{lem:ra-gadgets}(b)).

By Lemma~\ref{lem:ra-gadgets}(d), a valid pair exists exactly when some $\raO_c$ admits a solution respecting its markers. In particular, such an instance admits a solution, which the sweep supplies. Starting with any such solution, \textsc{GateHeights} decides whether $\raO_c$ has a solution that respects the markers and returns one if it does (Lemmas~\ref{lem:ra-heights}--\ref{lem:ra-buckets}). Line~\ref{ln:ra-route-lift} of Algorithm~\ref{alg:ra-route} lifts the returned solution to the prescribed paths. Testing every end choice therefore decides the problem, with at most $49$ linear-time calls each to \textsc{Sweep} and \textsc{GateHeights} and one linear-time lift. Routing is deterministic and uses the weights only through the given supports.
\end{proof}

\paragraph{Dependence on earlier results.} Besides~\cite[Lemma~7]{BK} and the existence of a feasible price~\cite[Section~2]{KS21}, both used in Lemma~\ref{lem:ra-signed}(a), and textbook linear-time routines, two cited results enter. Theorem~\ref{thm:ra-tholey}, Tholey's algorithm~\cite{Tholey12}, is used in Lemma~\ref{lem:ra-base} and in choice $AB$ of Lemma~\ref{lem:ra-exceptional}, each time on one acyclic graph that carries both pairs. The static tree set union of Gabow and Tarjan~\cite[Theorem~1, p.~215]{GT85}, stated as Theorem~\ref{thm:rb-treeunion} and applied in Section~\ref{sec:rb-events}, enters through Lemma~\ref{lem:rb-maintenance} only; Gustedt's more general union--find along the edges of a planar graph given in advance~\cite[Main Theorem~(iii), p.~124]{Gustedt98} can take its place. With the classical union--find structure in place of either, the same operations cost $O(n\,\alpha(n))$, so Theorem~\ref{thm:fr-route} holds with the bound $O(n\,\alpha(n))$ without either theorem. This weaker bound suffices for Theorem~\ref{thm:fr-main}; the linear bound of Theorem~\ref{thm:fr-linear} depends on Theorem~\ref{thm:rb-treeunion}, or on Gustedt's theorem in its place.

\begin{proof}[Proof of Theorem~\ref{thm:fr-linear}]
We follow Algorithm~\ref{alg:fr-twopaths}. If $w(e)\ge0$ for every arc, the zero function is a feasible price function; if a feasible price function $\varphi$ is given, we use it, and checking $w_\varphi\ge0$ takes one scan. Lemma~\ref{lem:fr-support}(b) then computes both supports in $O(n)$ time, using two runs of the linear-time algorithm of Henzinger, Klein, Rao and Subramanian for nonnegative weights~\cite[Corollary~3.24]{HKRS}. The embedding takes $O(n)$ time~\cite{HT1974,CNAO85}, and Theorem~\ref{thm:fr-route} takes $O(n)$ time. Theorem~\ref{thm:fr-route} applies because every directed cycle has positive total weight. The total is $O(n)$, deterministic.
\end{proof}

\section{Two disjoint shortest paths with arbitrary real weights}\label{sec:fr-signed}

We now combine Theorem~\ref{thm:fr-linear} with the feasible-price construction of the Supplementary Material, then add recognition of inputs that violate the cycle hypotheses.

\begin{theorem}[Feasible prices]\label{thm:fr-price}
Let $G$ be a directed graph on $n$ vertices whose underlying undirected graph is simple and planar, and let $w\colon A(G)\to\mathbb R$ be such that every directed cycle of $G$ has nonnegative total weight. A feasible price function for $w$ can be computed deterministically in $O(n\log(n+2))$ time.
\end{theorem}

The algorithm of Theorem~\ref{thm:fr-price} receives only $G$ and $w$. The Supplementary Material states Theorem~\ref{thm:fr-price} as Theorem~\extref{thm:sp-price}, gives Algorithm~\extref{alg:fr-price}, and proves the theorem in Sections~\extref{sec:pa-pieces}--\extref{sec:pb-price} and Appendices~\extref{app:pa-geometry}--\extref{app:pb-loops}; Section~\ref{sec:fr-price-interface} summarizes the interface. Under the same nonnegative-cycle hypothesis the construction also gives single-source distances with real weights in the same time bound (Corollary~\extref{cor:fr-sssp} there).

\begin{proof}[Proof of Theorem~\ref{thm:fr-main}]
Positive cycle totals are nonnegative, so Theorem~\ref{thm:fr-price} computes a feasible price in $O(n\log(n+2))$ time. Applying Theorem~\ref{thm:fr-linear} to the same graph, weights and prescribed pairs then decides the instance and reports a valid pair, if one exists, in $O(n)$ additional time. Its cycle hypothesis is unchanged, and reweighting preserves all shortest paths (Section~\ref{sec:fr-problem}). The total is deterministic $O(n\log(n+2))$, with neither embedding nor price supplied and with arbitrary placement of the terminals. Even the $O(n\,\alpha(n))$ routing implementation using classical union--find (Section~\ref{sec:ra-proofs}) stays within this bound.
\end{proof}

\paragraph{Inputs that violate the hypotheses.} Like~\cite[Theorem~1]{MW}, Theorem~\ref{thm:fr-price} specifies no output on inputs with a negative cycle. A bounded execution of \textsc{Price} followed by testing $w(uv)+\varphi(u)-\varphi(v)\ge0$ on every arc decides whether a negative cycle exists within the same time bound (Supplementary Proposition~\extref{prop:sp-negcycle}); the test does not exhibit a cycle. An infeasible supplied $\varphi_0$ fails line~\ref{ln:fr-a1-given}, and Algorithm~\ref{alg:fr-twopaths} then proceeds without it, within the bound of Theorem~\ref{thm:fr-main} on inputs satisfying its cycle hypothesis.

To recognize violations of the positive-cycle hypothesis, obtain or check the price before testing reachability (Algorithm~\ref{alg:fr-twopaths}, lines~\ref{ln:fr-a1-given}--\ref{ln:fr-a1-price}). If the bounded price computation reports that a negative cycle exists, the hypothesis fails. Otherwise $\varphi$ is feasible and $w(C)=w_\varphi(C)$ on every directed cycle. Thus a cycle has weight zero exactly when every one of its arcs has reduced weight zero. A topological sort on these arcs detects that case in $O(n)$ time. The resulting test reports a violation exactly when some directed cycle has weight at most zero. Its total time is $O(n)$ for nonnegative weights or a supplied feasible price, and $O(n\log(n+2))$ otherwise, including when a supplied price fails and some arc weight is negative. Both tests give a decision without exhibiting a cycle. When testing the cycle hypothesis, check each loop against that hypothesis before discarding it.

\section{Further questions}\label{sec:fr-closing}

We have shown how to find two vertex-disjoint shortest paths, or decide that none exist, in planar digraphs with positive cycle totals. Our deterministic algorithm runs in $O(n)$ time with nonnegative weights or a given feasible price, and in $O(n\log n)$ time otherwise. The difference is the price computation. It needs only nonnegative cycle totals, whereas routing needs positive cycle totals for acyclic supports and for the structure of their signed union (Lemmas~\ref{lem:fr-support} and~\ref{lem:ra-signed}).

\paragraph{Linear time without a price.} Can Theorem~\ref{thm:fr-main} be improved to $O(n)$? This would also report a shortest $s$--$t$ path in linear time for real-weighted planar digraphs with positive cycle totals and distinct $s,t$. Add a disjoint unit-weight arc $uv$ on two new vertices and use pairs $(s,t)$ and $(u,v)$. Disconnected inputs are allowed; planarity, simplicity and all cycle totals are unchanged. Every valid pair is exactly a shortest $s$--$t$ path together with $uv$, so it exists precisely when $t$ is reachable from $s$. We do not know a linear-time reporting algorithm when weights may be negative.

\paragraph{The cost of a price function.} Can a feasible price function be computed in $o(n\log n)$ time, or even in $O(n)$ time, for planar digraphs whose directed cycles have nonnegative total weight? As in the proof of Corollary~\extref{cor:fr-sssp} of the Supplementary Material, this would give single-source distances in the same time plus $O(n)$. Conversely, single-source distances give a price function. Add new edges that join the components of $G$ into one connected plane graph with a simple underlying graph, choose a spanning tree of it, add every missing direction of its edges, and give every new arc the weight $\Omega=1+2\sum_{e\in A}|w(e)|$. A simple directed cycle through a new arc has weight at least $\Omega-\sum_{e\in A}|w(e)|>0$, so the new graph has no negative cycle; the distances $\varphi(x)$ from a fixed vertex are finite, because the tree carries both directions, and they satisfy $\varphi(v)\le\varphi(u)+w(uv)$ for every arc $uv$ of $G$, so $\varphi$ is feasible. The two problems are therefore equivalent up to linear time. Mozes and Wulff-Nilsen asked whether single-source distances can be computed in $O(n\log n)$ time~\cite[Section~5]{MW}; Theorem~\ref{thm:fr-price} and Corollary~\extref{cor:fr-sssp} attain this bound when no directed cycle has negative weight, and a smaller time bound is left open. Two further questions concern Theorem~\ref{thm:fr-price} itself: can its time bound be achieved in linear space, as~\cite[Theorem~1]{MW} achieves its own bound, and can we also exhibit a negative cycle within the same time when the promise fails?

\paragraph{More pairs and cycles of weight zero.} For planar digraphs with nonnegative weights, the problem with any fixed number $k$ of pairs can be solved in polynomial time~\cite[Theorem~4]{BK}, and in general digraphs with positive arc lengths it can be solved in polynomial time for every fixed $k$~\cite{CQWk,Ami26}. Is near-linear time possible for three pairs in planar digraphs with real arc weights and positive directed cycle totals? For two pairs, planar instances with nonnegative weights and directed cycles of total weight zero are covered by~\cite[Theorem~4]{BK} but not by Theorems~\ref{thm:fr-linear} and~\ref{thm:fr-main}; do they admit a near-linear algorithm?

\clearpage
\setcounter{section}{0}
\renewcommand{\thesection}{S\arabic{section}}
\renewcommand{\theHsection}{supplement.\arabic{section}}
\counterwithin{algorithm}{section}
\counterwithin{figure}{section}
\counterwithin{table}{section}
\renewcommand{\theHalgorithm}{\theHsection.\arabic{algorithm}}
\renewcommand{\theHfigure}{\theHsection.\arabic{figure}}
\renewcommand{\theHtable}{\theHsection.\arabic{table}}
\pdfbookmark[0]{Supplementary Material}{supplement}
\section*{Supplementary Material}
\begin{center}
\large Feasible Prices and Routing Proofs
\end{center}

\begin{abstract}
In a planar digraph with simple underlying graph, real arc weights and no negative directed cycle, we compute a feasible price deterministically in $O(n\log n)$ time. A further linear-time computation gives single-source distances. Sections~\ref{sec:sp-plan}--\ref{sec:sp-negcycle} and Appendices~\ref{app:pa-geometry}--\ref{app:pb-loops} give the construction and its proof. Appendices~\ref{app:ra-heights} and~\ref{app:rb-frontier} supply the arguments on the end gadgets, the height system and the sweep used in the article's two-path algorithm.
\end{abstract}

\section{The result and the plan}\label{sec:sp-plan}

The article applies Theorem~\ref{thm:sp-price} before its linear-time routing step (Section~\extref{sec:fr-signed} of the article). We recall the relevant prior work, conventions and definitions here so that the price construction can be read independently of the article. Unprefixed section, theorem, equation and algorithm numbers refer to the article.

\subsection{The two statements}\label{sec:sp-statements}

We prove the price bound stated as Theorem~\extref{thm:fr-price} in the article and derive its single-source consequence. A price $\varphi$ assigns a real number to each vertex. It is \emph{feasible} if $w(uv)+\varphi(u)-\varphi(v)\ge0$ for every arc $uv$.

\begin{theorem}[Feasible prices]\label{thm:sp-price}
Let $G$ be a directed graph on $n$ vertices whose underlying undirected graph is simple and planar, and let $w\colon A(G)\to\mathbb R$ be such that every directed cycle of $G$ has nonnegative total weight. A feasible price function for $w$ can be computed deterministically in $O(n\log(n+2))$ time.
\end{theorem}

\begin{corollary}[Single-source distances]\label{cor:fr-sssp}
Under the hypotheses of Theorem~\ref{thm:sp-price}, for a given vertex $s$ of $G$ the distances $d_G(s,v)$ for all $v\in V(G)$, and a tree of shortest paths from $s$ to all vertices reachable from $s$, can be computed deterministically in $O(n\log(n+2))$ time.
\end{corollary}

\subsection{Previous work}\label{sec:sp-previous}

\paragraph{Single-source shortest paths in planar digraphs.} For nonnegative real weights, Henzinger, Klein, Rao and Subramanian compute single-source distances in linear time~\cite[Corollary~3.24]{HKRS}. For real weights without negative cycles, Fakcharoenphol and Rao introduced dense distance graphs and obtained $O(n\log^3 n)$ time~\cite{FR06}; Klein, Mozes and Weimann~\cite{KMW} reduced this to $O(n\log^2 n)$ time and linear space, and Mozes and Wulff-Nilsen~\cite[Theorem~1]{MW} to $O(n\log^2 n/\log\log n)$ time and linear space (we follow the account in~\cite[Section~1]{MW}). Mozes and Wulff-Nilsen ask whether $O(n\log n)$ time is achievable~\cite[Section~5]{MW}. These algorithms are deterministic and strongly polynomial. In 2023 Karczmarz~\cite[Section~1.1.2]{Kar23} still describes the bound of~\cite{MW} as the strongly polynomial state of the art, and we are not aware of a later improvement for real weights (a 2026 account~\cite[Section~1.3]{GSW26} also names the bound of~\cite{MW} as the fastest).

Theorem~\ref{thm:sp-price} and Corollary~\ref{cor:fr-sssp} give $O(n\log n)$ time under the promise of~\cite[Theorem~1]{MW}, namely that no directed cycle has negative total weight. The algorithm of~\cite{MW} uses linear space, whereas ours stores distance tables of total size $O(n\log(n+2))$ and uses $O(n\log(n+2))$ space. The algorithms of~\cite{FR06}, in the form presented in~\cite[Section~4.1]{KS21}, and of~\cite[Theorem~1.6]{Kar23} detect a negative cycle when there is one, that is, report that one exists, whereas Theorem~\ref{thm:sp-price} is a promise statement. Proposition~\ref{prop:sp-negcycle} shows that its algorithm can be made to decide whether a negative cycle exists, without exhibiting one.

For integer weights, Henzinger et al.\ give a bound that depends on the magnitude of the negative weights~\cite[Theorem~5.2]{HKRS}, and Karczmarz~\cite[Theorem~1.6]{Kar23} either detects a negative cycle or computes a feasible price function in deterministic $O(n\log(nC))$ time when all weights are integers not smaller than $-C$. For $C$ bounded by a polynomial in $n$ this is $O(n\log n)$, the bound of Theorem~\ref{thm:sp-price}, which needs neither integrality nor a bound on the weights. For general digraphs with $m$ arcs, randomized algorithms for real weights have recently gone below $O(mn)$ time (see the account in~\cite[Section~1]{CQW}); they are not specific to planar graphs.

\subsection{Conventions}\label{sec:sp-conventions}

Let $G=(V,A)$ be a directed graph with $n\coloneqq|V|$ vertices, and let $w\colon A\to\mathbb R$ assign a real weight to every arc. The weight of a directed path $P$ is $w(P)\coloneqq\sum_{e\in P}w(e)$. For vertices $x$ and $y$ we write $d_G(x,y)$ for the least weight of a directed $x$--$y$ path, with $d_G(x,y)\coloneqq+\infty$ if there is none, and we call an $x$--$y$ path of weight $d_G(x,y)$ a \emph{shortest} $x$--$y$ path.

\paragraph{Conventions.} The underlying undirected graph of $G$ is simple and planar: $G$ has no loops and at most one arc for each ordered pair of distinct vertices, and two opposite arcs $uv$ and $vu$ may both be present, in which case they form one edge. The underlying graph has at most $3n$ edges, each carrying at most two arcs, so $G$ has at most $6n$ arcs. The graph need not be connected, and no embedding of it is given. Inputs with loops or parallel arcs reduce to this setting in time linear in their size: a loop lies on no path, and keeping one lightest arc among parallel arcs from $u$ to $v$ changes neither the distances nor the vertex sequences of shortest paths. When testing the cycle hypothesis, check each loop against that hypothesis before discarding it. We count exact additions, subtractions and comparisons of reals derived from the weights, and standard word-RAM operations on integers of $O(\log(n+2))$ bits. This is an operation count; we make no claim about the bit complexity of the reals. Logarithms appear as $\log(n+2)$ so that every bound is meaningful for all $n\ge1$.

\paragraph{Price functions.} A function $\varphi\colon V\to\mathbb R$ is a \emph{feasible price function} for $w$ if the \emph{reduced weight}
\[
w_\varphi(uv)\coloneqq w(uv)+\varphi(u)-\varphi(v)
\]
is nonnegative for every arc $uv$. For every $x$--$y$ walk $W$, the price terms telescope: $w_\varphi(W)=w(W)+\varphi(x)-\varphi(y)$. Thus reweighting preserves shortest paths and closed-walk weights; feasible prices make all arc weights nonnegative. The zero function is feasible exactly when all arc weights are nonnegative, and some feasible price exists exactly when no directed cycle has negative total weight~\cite[Section~2]{KS21}.

\paragraph{Walks and embeddings.} A \emph{walk} is a sequence of arcs, each starting where the previous one ends; a \emph{path} is a walk that visits no vertex twice, possibly without arcs; a \emph{directed cycle} is a nonempty closed walk that visits no vertex twice apart from ending where it starts. Since $G$ has no loops, a directed cycle has at least two arcs, and the arcs of every nonempty closed walk can be partitioned into directed cycles. For a walk $W$, $w(W)\coloneqq\sum_{e\in W}w(e)$ counts repeated arcs with multiplicity; for vertices $u,v$ of a path $P$ in this order, $P[u,v]$ is its part from $u$ to $v$; the reversal $\rev{H}$ of a digraph $H$ has the arc $vu$ for every arc $uv$ of $H$. A plane embedding draws the underlying undirected graph without crossings. A \emph{dart} is an arc together with the drawing of its edge, and the two arcs of an edge are opposite darts on it. A \emph{corner} is an incidence of a vertex with a face; the boundary walk of a face may pass a vertex at several corners.

\paragraph{Prices, tuples and time.} The sign convention of the reduced weight $w_\varphi$ is that of~\cite[Section~2]{MW} and~\cite[Section~2]{KS21}; Karczmarz~\cite[Section~2]{Kar23} uses the opposite sign. The price computation compares, in lexicographic order, tuples whose first entry is a real weight and whose other entries are integers bounded in absolute value by a polynomial in $n$ (Section~\ref{sec:pa-preferred}); adding, subtracting or comparing two tuples costs $O(1)$ operations. All algorithms are deterministic, and all time bounds are worst-case and count operations as in the paragraph on conventions above.

\paragraph{Single-source distances with nonnegative weights.} If every arc weight is nonnegative and $G$ is planar, the distances from a source $s$ are computed in $O(n)$ time by the algorithm of Henzinger, Klein, Rao and Subramanian~\cite[Corollary~3.24]{HKRS}, which adds and compares weights only. Its description assumes, without loss of generality, that every vertex has in-degree and out-degree at most two and is reachable from the source~\cite[Section~3.2]{HKRS}. We arrange this in linear time: we restrict the computation to the vertices reachable from $s$, and we replace every vertex with at least three incident edges by a directed cycle of arcs of weight zero that has one vertex for each incident edge, in the cyclic order of an embedding; each cycle vertex receives the arcs of its edge. The graph stays planar, and distances between original vertices do not change when a replaced vertex is represented by any vertex of its cycle, since the new arcs have weight zero and each new cycle is strongly connected. This preprocessing uses no price computation, serves the proof of Corollary~\ref{cor:fr-sssp} and also prepares the single-source computations with nonnegative weights in Lemma~\extref{lem:fr-support}(b) of the article.

\subsection{The price algorithm}\label{sec:sp-algorithm}

Algorithm~\extref{alg:fr-twopaths} calls \textsc{Price} when some arc weight is negative and no feasible price is supplied. In the bottom-up framework of Fakcharoenphol and Rao~\cite{FR06}, as presented by Karczmarz and Sankowski~\cite[Section~4.1]{KS21}, each piece first prices the union of its two child tables and then computes its boundary rows by Dijkstra's algorithm with reduced weights.

\paragraph{The augmented hierarchy.} Lemma~\ref{lem:pa-hierarchy} builds a simple connected plane triangulation $G^+\supseteq G$, which joins the weak components of $G$ and has both directions present on every edge; every added arc has weight $\Omega\coloneqq1+2\sum_{e\in A}|w(e)|$. Directed cycles through added arcs have positive weight, so $G^+$ with its weights $w^+$ satisfies the hypothesis of Theorem~\ref{thm:sp-price} when $G$ does, and every feasible price function for $w^+$ restricts to one for $w$. Lemma~\ref{lem:pa-hierarchy} also builds a binary decomposition tree $\mathcal T$ of $G^+$, by a modification of~\cite[Algorithm~1]{KMS13} (inclusive children and a separator-weight rule, Section~\ref{sec:pa-hierarchy}), run with explicit pieces in $O(n\log(n+2))$ time. Its nodes are connected subgraphs of $G^+$, called \emph{pieces}, each with at most twelve \emph{holes}, that is, faces that are not faces of $G^+$~\cite[Lemmas~5 and~6]{KMS13}; the root is $G^+$, and an internal node $R$ has two children $R_1,R_2$ with $R=R_1\cup R_2$; $|R|$ is the number of edges of $R$. The \emph{boundary} $\partial R$ is the set of vertices of $R$ that lie on its holes (Section~\ref{sec:pa-hierarchy}). For the pieces of $\mathcal T$ these are exactly the vertices that $R$ shares with pieces that are neither ancestors nor descendants of $R$ (Lemma~\ref{lem:pa-hierarchy}(c) and the inclusive rule). We use the definition by holes also at leaves. Karczmarz and Sankowski count every vertex of a leaf as a boundary vertex~\cite[Section~4.1]{KS21}. For an internal node $R$ we put
\[
B_R\coloneqq\partial R_1\cup\partial R_2,\qquad b_R\coloneqq|\partial R_1|+|\partial R_2|.
\]
Put $b_R=0$ at leaves. At an internal node $R$, our merge takes $O(|R|+b_R^2)$ time (Section~\ref{sec:fr-outline}). The quantitative basis of Theorem~\ref{thm:sp-price} is $\sum_{R\in\mathcal T}(|R|+b_R^2)=O(n\log(n+2))$ (Lemma~\ref{lem:pa-hierarchy}(d)).

\paragraph{Preferred paths.} The preferred path $\rho_R(x,y)$ minimizes $(w^+(W),|W|,\chi(W))$ lexicographically, where $|W|$ counts arcs and $\chi(W)$ sums a fixed integer weight $\chi(e)$ over the darts $e$ of $W$, counting repetitions. This order is the genus-zero specialization of the perturbation of Erickson, Fox and Lkhamsuren~\cite[Section~3 and Corollary~3.5]{EFL18}. Lemma~\ref{lem:pa-preferred} proves that for reachable $x,y$ it is the unique least walk in $R$. Its tuple weight $d_R(x,y)$ has the ordinary distance as first coordinate; the restriction of $d_R$ to $\partial R\times\partial R$ is the \emph{table} of $R$.

\paragraph{Summaries.} The \emph{summary} $\mathcal S_R$ contains the table; $O(|\partial R|^2)$ preferred-path data (crossings with fixed dual paths, last boundary predecessors, trees at boundary vertices and bands between distinct holes); and $O(|R|)$ descriptions of the distinguished faces (the holes) and dual paths. For the top-down phase we also store at each internal node a single price $\psi_R$ on $B_R$ feasible for both child tables. We call it a \emph{common price}. It occupies $O(b_R)$ space. Definition~\ref{def:fr-summary} in Section~\ref{sec:pa-fans} lists these items once they are defined.

\paragraph{One merge.} In Lemma~\ref{lem:pb-merge} we show how to compute the common price $\psi_R$ and the summary $\mathcal S_R$ in $O(|R|+b_R^2)$ time from the summaries of the two children of $R$. \textsc{CommonPrice} (Algorithm~\ref{alg:pb-priceseam}) computes $\psi_R$ from the two child tables alone; \textsc{MergeRows} (Algorithm~\ref{alg:pa-mergerows}) then computes under $\psi_R$, for every hole of $R$ and in both orientations (with the arcs as given and with every arc reversed), the rows of the table of $R$ from the boundary vertices on that hole, from which $\mathcal S_R$ is assembled (Lemmas~\ref{lem:pa-bands}--\ref{lem:pa-fans}).

\begin{algorithm}[H]
\caption{\textsc{Price}: a feasible price function}\label{alg:fr-price}
\fbox{\begin{minipage}{\dimexpr\linewidth-2\fboxsep-2\fboxrule\relax}\small
\begin{algorithmic}[1]
\Require A directed graph $G$ whose underlying undirected graph is simple and planar; weights $w$ such that every directed cycle has nonnegative total weight.
\Ensure A feasible price function $\varphi\colon V(G)\to\mathbb R$ for $w$.
\Statex \AlgPhase{Augment and decompose}
\State Build $G^+$ and $w^+$\label{ln:fr-a2-augment} \Comment{Lemma~\ref{lem:pa-hierarchy}(a)}
\State Build the decomposition tree $\mathcal T$ of $G^+$\label{ln:fr-a2-tree} \Comment{Lemma~\ref{lem:pa-hierarchy}(b); a modification of \cite[Alg.~1]{KMS13}}
\State Fix $\chi$ and the tuple order\label{ln:fr-a2-ties} \Comment{Lemma~\ref{lem:pa-preferred}}
\Statex \AlgPhase{Bottom-up}
\For{every leaf $R$ of $\mathcal T$}
    \State Compute $\mathcal S_R$ directly\label{ln:fr-a2-leaf} \Comment{$R$ has constant size}
\EndFor
\For{every internal node $R$ of $\mathcal T$, in postorder}
    \State $\psi_R\gets\textsc{CommonPrice}(\mathcal S_{R_1},\mathcal S_{R_2})$\label{ln:fr-a2-seam} \Comment{Algorithm~\ref{alg:pb-priceseam}; Lemma~\ref{lem:pb-merge}}
    \State Compute $\mathcal S_R$ with \textsc{MergeRows} under $\psi_R$ on every hole of $R$\label{ln:fr-a2-rows} \Comment{Algorithm~\ref{alg:pa-mergerows}; Lemma~\ref{lem:pb-merge}}
\EndFor
\Statex \AlgPhase{Top-down}
\State Start with $\varphi$ defined on the empty boundary of the root\label{ln:fr-a2-root}
\For{every internal node $R$ of $\mathcal T$, in preorder}
    \State Extend $\varphi$ from $\partial R$ to $B_R$\label{ln:fr-a2-down} \Comment{Lemma~\ref{lem:pb-extend}}
\EndFor
\For{every leaf $R$ of $\mathcal T$}
    \State Extend $\varphi$ from $\partial R$ to $V(R)$\label{ln:fr-a2-leafdown} \Comment{Lemma~\ref{lem:pb-extend}}
\EndFor
\State \Return the restriction of $\varphi$ to $V(G)$\label{ln:fr-a2-return} \Comment{Lemma~\ref{lem:pa-hierarchy}(a)}
\end{algorithmic}
\end{minipage}}
\end{algorithm}

\paragraph{Correctness and cost.} Lemma~\ref{lem:pb-merge} computes each summary from the completed child summaries, in $O(|R|+b_R^2)$ time. The top-down invariant is
\[
\varphi(y)\le\varphi(x)+d_R(x,y)\qquad(x,y\in\partial R),
\]
where $d_R$ denotes the first coordinate of the tuple weight. It is vacuous at the root; Lemma~\ref{lem:pb-extend} preserves it for both children and gives feasible prices on leaf arcs. Boundary inheritance keeps previously assigned values fixed, and every arc lies in a leaf (Lemma~\ref{lem:pa-hierarchy}(c)). Section~\ref{sec:pb-global} completes this proof. The hierarchy bound gives total time $O(n\log(n+2))$. The retained summaries occupy $O(\sum_R(|R|+|\partial R|^2+b_R))=O(n\log(n+2))$ space, since $|\partial R_1|^2+|\partial R_2|^2\le b_R^2$; one merge needs $O(|R|+b_R^2)$ working space. The order of the calls inside \textsc{CommonPrice} is verified in Section~\ref{sec:pb-nested}.

\paragraph{Inputs that violate the hypotheses.} Theorem~\ref{thm:sp-price} is a promise statement, and Algorithm~\ref{alg:fr-price} as displayed does not test its hypothesis; Section~\ref{sec:sp-negcycle} shows how it can recognize violating inputs within the same time bound, with a yes/no answer.

\subsection{Outline of the proofs}\label{sec:fr-outline}

\paragraph{The price.} By Algorithm~\ref{alg:fr-price}, Theorem~\ref{thm:sp-price} reduces to Lemma~\ref{lem:pb-merge}: one merge at a node $R$ takes $O(|R|+b^2)$ time, where $b\coloneqq b_R$. A merge computes the price $\psi_R$ and then the rows of the table of $R$. We assign each boundary vertex to one incident hole by choosing a corner (Section~\ref{sec:pa-tables}). For a hole $F$ we call the $N_F$ vertices assigned to it its \emph{roots}. Dijkstra's algorithm run separately from each root costs $\Theta(b^2)$ per root if it reads every arc of the union of the child tables, and $O(b\log^2n/\log^2\log n)$ per root with the implementation of~\cite[Lemma~19]{KS21}; for $N_F=\Theta(b)$ roots the totals are $\Theta(b^3)$ and $O(b^2\log^2n/\log^2\log n)$, neither of which is $O(b^2)$. We compute all $N_F$ rows in $O(b^2)$ time altogether (Lemma~\ref{lem:pa-rows}). The roots are processed by bisection along the hole: two roots are searched directly, by Dijkstra's algorithm with an array in place of a heap, and at every depth each gap between consecutive processed roots is split at a midpoint (Section~\ref{sec:pa-anchors}). At a depth with $k$ gaps, we must limit both the edges examined by the $k$ searches and the work done by their priority queues. We do this in three steps.
\begin{enumerate}
\item \emph{Angular sectors} (Lemma~\ref{lem:pa-sectors}). The least-path trees of the two anchors of a gap, its two ends, confine, for every target, the last primitive edge of a least path from any root in the gap to a sector of the fan of that target; over one depth the retained edges number $O(b^2+kb)$, but they are read only through the matrices of item~2. Here a \emph{primitive edge} into a vertex $x$ is an entry of a child table whose preferred path has no boundary vertex of either child in its interior, and the \emph{fan} of $x$ is the set of these edges in the order of their paths around $x$ in the trees of preferred paths into $x$, the \emph{contour order} (Section~\ref{sec:pa-fans}).
\item \emph{Short Monge rectangles} (Lemmas~\ref{lem:pa-rectangles} and~\ref{lem:pa-delivery}). We group the retained edges into distance matrices, with tails as rows and heads as columns. In each rectangle the sum on the main diagonal of any $2\times2$ submatrix is at most the sum on the other diagonal (the \emph{Monge} property, Section~\ref{sec:pa-tables}). We cover the retained edges by such full matrices with at most $\lambda\coloneqq\lceil b/k\rceil$ rows and columns and total perimeter $O(kb\log(2+\lambda))$. For each matrix we maintain the closest-pair structure of Karczmarz~\cite[Lemma~5.1 and its proof in Section~5]{Kar23}, whose cost depends only on the dimensions of the matrix when it uses the dynamic, deterministic structure of~\cite[Lemma~1]{MNW18}; the current minimum entry of the matrix is offered to the head of its edge, and these offers always contain the true next vertex of Dijkstra's algorithm (Lemma~\ref{lem:pa-delivery}).
\item \emph{The certified queue} (Section~\ref{sec:pb-rank}). A target $v$ enters the heap of the run from the midpoint $m$ only at extraction step $\ell(v)\le r_m(v)$, where the \emph{settlement rank} $r_m(v)$ is the position of $v$ in the order in which Dijkstra's algorithm settles the vertices from $m$. The bound $\ell(v)$ is computed from the settlement orders of the anchors $a,a'$ and from a loop count $\nu(v)$ defined in Section~\ref{sec:pb-loops-bound} (Lemmas~\ref{lem:pb-cells}--\ref{lem:pb-rank}, Figure~\ref{fig:pb-queue}); the counts of a gap take $O(b)$ time (Lemma~\ref{lem:pb-loops}). The excess $\sum_v(r_m(v)-\ell(v))$ is at most $3\,\inv(r_a,r_{a'})+\sum_v\nu(v)$, where $\inv(r_a,r_{a'})$ is the number of pairs of targets that $a$ and $a'$ settle in different orders; summed over the gaps of a depth, the excess is $O(b^2)$ (Lemmas~\ref{lem:pb-cells}, \ref{lem:pb-partition} and~\ref{lem:pb-rank}); so a depth costs $O(kb\log(2+b/k))$ heap work and all depths of a balanced bisection cost $O(b^2)$ (Lemma~\ref{lem:pb-queue-cost}). Example~\ref{ex:pb-queue} runs the queue by hand.
\end{enumerate}
The price $\psi_R$ is obtained by nested identifications (Section~\ref{sec:pb-price}). Draw the two children apart along the separator and join the two copies of each separator vertex by a \emph{connector}, two opposite arcs of weight zero. After a first connector, the remaining identifications are nested along one face. Algorithm~\ref{alg:pb-priceseam} enables them half by half: it prices the first half recursively, extends that price, computes the table of the second half with Algorithm~\ref{alg:pa-mergerows} under the extended price, and recurses (Lemma~\ref{lem:pb-nested}). Every call of Algorithm~\ref{alg:pa-mergerows} in this recursion receives a price computed earlier in the same recursive call, so the construction is not circular, and it takes time quadratic in the number of separator vertices. The downward extension of Lemma~\ref{lem:pb-extend} completes Theorem~\ref{thm:sp-price}, and one further single-source computation with nonnegative weights~\cite[Corollary~3.24]{HKRS} gives Corollary~\ref{cor:fr-sssp} (Section~\ref{sec:pb-global}).

\paragraph{Published ingredients.} We replace both merge steps of the bottom-up framework of~\cite{FR06,KS21}. Our decomposition modifies that of Klein, Mozes and Sommer~\cite[Algorithm~1, Lemmas~5 and~6]{KMS13} by inclusive children and a separator-weight rule. The hierarchy bound asserted in~\cite[Section~4.1]{KS21} is proved for our recurrences~\eqref{eq:pa-rec} in Lemma~\ref{lem:pa-sum}, grouping three levels as in~\cite[proof of Lemma~8]{KMS13}. We use the perturbation of~\cite[Section~3]{EFL18}, the closest-pair structure of~\cite[Lemma~5.1 and its proof in Section~5]{Kar23} with the dynamic structure of~\cite[Lemma~1]{MNW18}, and source bisection with restricted searches following Das, Kipouridis, Probst Gutenberg and Wulff-Nilsen~\cite[Section~3 and Algorithm~1]{DKPW22}. We apply their rotation test to fans to obtain angular sectors (Section~\ref{sec:pa-anchors}). We develop the certified queue and its loop counts in Section~\ref{sec:pb-rank} and the pricing procedure by nested identifications in Section~\ref{sec:pb-price}.

\section{Pieces, boundary tables and summaries}\label{sec:pa-pieces}

We first construct the data needed for one merge, namely the augmented hierarchy, preferred paths, boundary tables and their contour order. Section~\ref{sec:pa-merge} computes rows from a given price, Section~\ref{sec:pb-rank} bounds its queue work, and Section~\ref{sec:pb-price} supplies the common and global prices. Throughout, directed cycles may have weight zero.

\subsection{The augmented hierarchy}\label{sec:pa-hierarchy}

\paragraph{A simple triangulation.} Embed every weak component of $G$ in the plane~\cite{HT1974,CNAO85}. Add two new vertices $x_0,x_0'$, the edge $x_0x_0'$, and one edge from $x_0$ to a vertex of each weak component, drawn in a common face. The result $G_1$ is a connected simple plane graph on $n+2\ge3$ vertices, so every facial walk of $G_1$ has length at least three. Into every face of $G_1$ whose walk $(v_1,\dots,v_L)$ has length $L\ge4$ insert new vertices $y_1,\dots,y_L,z$ and the edges $y_iv_i$, $y_iv_{i+1}$, $y_iy_{i+1}$ and $zy_i$ (indices modulo $L$), drawn so that the faces created are the triangles $v_iv_{i+1}y_i$, $y_iv_{i+1}y_{i+1}$ and $zy_iy_{i+1}$. Call the result $\paGp$, with $n^+\coloneqq|V(\paGp)|$, and give every edge of $\paGp$ both directions.

\paragraph{Weights.} Put $\Omega\coloneqq1+2\sum_{e\in A}|w(e)|$. Every arc of $G$ keeps its weight; every other arc of $\paGp$ (the reversal of a one-way arc of $G$, or a direction of a new edge) is an \emph{added arc} of weight $\Omega$. This weighting is used only for computing prices.

\paragraph{Regions, holes and the decomposition.} A \emph{region} is an edge-induced subgraph of $\paGp$. A face of a region $R$ is \emph{natural} if it is a face of $\paGp$ and a \emph{hole} otherwise~\cite[Definition~5]{KMS13}. Let $R'$ be $R$ with every hole triangulated by an artificial vertex (its \emph{centre}) joined by artificial edges to every occurrence of a vertex on the walk of the hole~\cite[Algorithm~1, line~6]{KMS13}. We run the recursion of~\cite[Algorithm~1]{KMS13} from $R=\paGp$ at depth $\ell=0$, with two modifications.
\begin{itemize}
\item \emph{Separator.} Put $c\coloneqq4\sqrt3$ and $s\coloneqq400c^2$. If $|V(R)|\le s$, the node is a leaf. Otherwise $\gamma_R$ is a simple cycle of $R'$ with at most $c\sqrt{|V(R)|}$ natural vertices such that each side carries at most three quarters of a face weight~\cite[Algorithm~1, line~7, and Lemma~15]{KMS13}; $R'$ is biconnected because $R$ is connected~\cite[Lemma~3]{KMS13}. This $s$ meets the hypothesis $s\ge400c^2$ of Lemma~\ref{lem:pa-sum}, and every internal node has $|V(R)|>12$ and $c\sqrt{|V(R)|}\ge3$, as the proof of Lemma~\ref{lem:pa-hierarchy} requires. The weight counts vertices~\cite[Section~3.2]{KMS13} if $\ell\equiv0\pmod 3$; boundary vertices (each assigns its weight to one incident face of $R'$) if $\ell\equiv1$ and every face of $R'$ carries less than a quarter of their number; holes~\cite[Section~3.1]{KMS13} if $\ell\equiv2$ and $R$ has at least ten holes; and vertices in the two remaining cases.
\item \emph{Children.} For $i=1,2$ the child $R_i$ consists of the natural edges of $R'$ that are incident to at least one face of $R'$ on side $i$ of $\gamma_R$ (the inclusive rule of the proof of~\cite[Lemma~5]{KMS13} and of~\cite[Figure~1(c),(d)]{KMS13}). Line~10 of~\cite[Algorithm~1]{KMS13} omits natural edges both of whose faces in $R'$ are artificial; we keep them.
\end{itemize}
Cycling through the three weights controls three quantities, as~\eqref{eq:pa-rec} and the proof of Lemma~\ref{lem:pa-hierarchy} record: after a split at a depth $\ell\equiv0$ each child has at most $\frac34|V(R)|+c\sqrt{|V(R)|}$ vertices; after a split at a depth $\ell\equiv1$ each child has at most $\frac34|\partial R|+2c\sqrt{|V(R)|}$ boundary vertices; and a split at a depth $\ell\equiv2$ leaves each child at most ten holes, and since a child has at most one hole more than the holes of $R$ that lie fully on its side~\cite[Lemma~5]{KMS13}, no piece has more than twelve. The boundary count does not shrink along a path in general: it is $0$ at the root and may grow by up to $2c\sqrt{|V(R)|}$ at every split. Lemma~\ref{lem:pa-sum} shows that these recurrences still give the bound on $\sum_R(|R|+b_R^2)$. The inclusive rule, together with the edges that we keep, gives $R=R_1\cup R_2$, so that every arc of $\paGp$ lies in some leaf, and puts every natural edge of $\gamma_R$ into both children (Lemma~\ref{lem:pa-hierarchy}(c)).
The \emph{boundary} $\partial R$ of a region $R$ is the set of vertices of $R$ that lie on a hole of $R$. For an internal node $R$ with children $R_1,R_2$ put $B_R\coloneqq\partial R_1\cup\partial R_2$ and $b_R\coloneqq|\partial R_1|+|\partial R_2|$; a vertex of both boundaries is counted twice in $b_R$. A vertex of $\gamma_R$ that belongs to both children is a \emph{separator vertex} of $R$.

We need a decomposition that controls the sum of the \emph{squares} of the boundary sizes, since each merge can read a full table. Part~(d) gives the bound we use.

\begin{lemma}[Augmented hierarchy]\label{lem:pa-hierarchy}
Let $G$ and $w$ be as in Theorem~\ref{thm:sp-price}. In $O(n\log(n+2))$ time one can compute the following.
\begin{enumerate}
\item[(a)] The plane graph $\paGp\supseteq G$: it is simple, connected and triangulated, has $n^+\le9n+2$ vertices and both directions on every edge; every directed cycle of $\paGp$ through an added arc has positive weight, so every directed cycle of $\paGp$ has nonnegative weight; every feasible price function for $\paWp$ restricts to a feasible price function for $w$.
\item[(b)] The binary tree $\paTr$ of pieces described above, with all pieces, holes, hole walks and boundaries. Every piece is connected and has at most twelve holes; the root has empty boundary and every leaf has at most $s$ vertices.
\item[(c)] For every internal node, $R=R_1\cup R_2$, each child $R_i$ lies in the closed side $i$ of $\gamma_R$, the natural edges of $\gamma_R$ lie in both children, $\gamma_R$ passes through the centre of each hole of $R$ at most once and then along two artificial edges, every vertex of $R_1\cap R_2$ is a natural vertex of $\gamma_R$ and lies in $\partial R_1\cap\partial R_2$, and $\partial R\cap V(R_i)\subseteq\partial R_i\subseteq(\partial R\cap V(R_i))\cup V(\gamma_R)$ for $i=1,2$.
\item[(d)] The walks of the holes of a piece $R$ have total length at most $6|\partial R|$, and
\[\sum_{R\in\paTr}\bigl(|R|+b_R^2\bigr)=O(n\log(n+2)).\]
\item[(e)] All distances inside a piece between its vertices are finite.
\end{enumerate}
\end{lemma}

\begin{proof}
(a) Every edge inserted into a face of $G_1$ has an endpoint inserted with it, and the edges at $x_0$ go to distinct vertices, so no edge is doubled; each $y_i$ has the five distinct neighbours $v_i,v_{i+1},y_{i-1},y_{i+1},z$. Thus $\paGp$ is simple, and its facial walks are triangles. A cut vertex would occur twice on some facial walk, impossible on a three-edge walk without loops; hence $\paGp$ is biconnected, as~\cite[Theorem~2 and Algorithm~1]{KMS13} require. Since $G_1$ has at most $3n$ edges and $2n$ faces, at most $8n$ vertices are inserted. A directed cycle with $k\ge1$ added arcs weighs at least $k\Omega-\sum_{e\in A}|w(e)|>0$; other cycles and all original arc weights are unchanged. This also proves the restriction property.

(b)--(e) \emph{Holes.} The proof of~\cite[Lemma~5]{KMS13} is written for the inclusive children, so it applies verbatim. In~\cite[Lemma~6]{KMS13} the step from depth $\ell\equiv2$ to $\ell+1$ needs that at most nine holes lie fully on one side of $\gamma_R$; this holds by balance when the hole weight is used, since $R$ has at most twelve holes by induction on the depth, and trivially when $R$ has at most nine holes. Hence every piece has at most twelve holes.

\emph{Cover and separator vertices.} Each natural edge has an incident face on some side, so $R=R_1\cup R_2$; an edge of $R_i$ off $\gamma_R$ has both faces on side $i$, and a natural edge of $\gamma_R$ has one face on each side. As $\gamma_R$ is a simple cycle of $R'$, it visits a centre at most once. All faces of $R'$ at a natural vertex $v$ off $\gamma_R$ lie on one side, hence all edges of $R$ at $v$ lie in one child. Let $v$ be a vertex of both children, so $v\in\gamma_R$, and let $W$ be the wedge at $v$ between the two edges of $\gamma_R$ on side $j$. No edge of $R_i$, $i\ne j$, enters $W$, so $W$ lies in one face $f'$ of $R_i$. If $f'$ were a face of $\paGp$, it would be a natural face $t$ of $R$ on side $j$ whose three edges lie in $R_i$, hence on $\gamma_R$; then $\gamma_R$ bounds $t$ and side $j$ consists of $t$ alone. That side would carry less than a quarter of the weight in use: a face carries at most $3<|V(R)|/4$ vertices, less than a quarter of the boundary vertices when that weight is used, and no hole weight. So $f'$ is a hole of $R_i$ and $v\in\partial R_i$.

\emph{Inheritance.} If $v\in\partial R\cap V(R_i)$ lies on a hole $h$ of $R$, the face of $R_i$ containing $h$ is not a face of $\paGp$ and has $v$ on its boundary, so $v\in\partial R_i$. Conversely, if $v\in V(R_i)$ is off $\gamma_R$, all edges of $R$ at $v$ lie in $R_i$, so every corner of $R_i$ at $v$ is a corner of $R$ at $v$; a natural face of $R$ at such a corner keeps its three edges in $R_i$ and is a natural face of $R_i$, so if $v$ lies on a hole of $R_i$, the face of $R$ at that corner is a hole of $R$.

\emph{Connectivity.} The edges of $R'$ incident to faces on side $i$ form a connected graph, because the faces on one side of a simple cycle are connected through edges not on the cycle. Two artificial edges $x_hu,x_hu'$ consecutive at a centre bound an artificial triangle whose third edge $uu'$ is a natural edge of the walk of $h$; the side-$i$ triangles at $x_h$ form a cyclic or (if $x_h\in\gamma_R$) linear sequence, and their natural edges join all their corners. Replacing every passage through a centre by these edges shows that $R_i$ is connected (it has an edge, because every face has a natural edge).

\emph{Recurrences.} Write $n_x\coloneqq|V(R_x)|$, $b_x\coloneqq|\partial R_x|$ for a node $x$ with children $x_1,x_2$, so that $b_{R_x}=b_{x_1}+b_{x_2}$. By the statements on separator vertices and inheritance and the balance of the separators, as in~\cite[Section~3.2, (1)--(4)]{KMS13},
\begin{equation}\label{eq:pa-rec}
\begin{aligned}
&n_{x_1}+n_{x_2}\le n_x+c\sqrt{n_x},\qquad b_{x_1}+b_{x_2}\le b_x+2c\sqrt{n_x},\\
&\max_in_{x_i}\le\tfrac34n_x+c\sqrt{n_x}\ \text{ if }\ell(x)\equiv0,\qquad \max_ib_{x_i}\le\tfrac34b_x+2c\sqrt{n_x}\ \text{ if }\ell(x)\equiv1 \pmod 3.
\end{aligned}
\end{equation}
The factor $2$ appears because a separator vertex is a boundary vertex of both children. When the boundary weight is not used at $\ell(x)\equiv1$, some face carries at least $b_x/4$ boundary vertices, so $b_x\le12$ and $\max_ib_{x_i}\le b_x+c\sqrt{n_x}\le\frac34b_x+2c\sqrt{n_x}$ once $c\sqrt{n_x}\ge3$. Also $n_{x_i}\le n_x$, $b_x\le n_x$ and $b_x=0$ at the root. Lemma~\ref{lem:pa-sum} in Appendix~\ref{app:pa-geometry} derives $\sum_x(n_x+b_x^2)=O(n^+\log(n^++2))$ from these facts alone; $|E(R)|\le3|V(R)|$ and $b_R^2\le2|\partial R_1|^2+2|\partial R_2|^2$, where each node is a child of at most one parent, give the displayed sum.

\emph{Hole walks.} An edge on the walk of a hole has both ends on that hole, hence in $\partial R$. These edges form a simple plane graph on at most $|\partial R|$ vertices, with at most $3|\partial R|$ edges, each traversed at most twice.

\emph{Time and finiteness.} With all pieces stored explicitly, one node costs $O(|R|)$: $R'$ has $O(|R|)$ edges, the separator is found in linear time~\cite[Section~4.5, first paragraph, and Lemmas~15 and~16]{KMS13}, and the children, holes and boundaries are read off by one traversal. The total is $O(\sum_R|R|)=O(n\log(n+2))$. A piece is connected and contains both directions of each of its edges, and by (a) it has no negative cycle, so its internal distances are finite.
\end{proof}

A hole of $R$ that $\gamma_R$ splits is crossed through its centre along two artificial edges whose natural ends are distinct occurrences, possibly of one vertex; then the separator vertices of $R$ may reduce to a single vertex. The separator $\gamma_R$, its centres and its separator vertices are used again in the loop counts of Section~\ref{sec:pb-loops}.
\subsection{Preferred paths}\label{sec:pa-preferred}

Every edge of $\paGp$ has two darts; $\overline e$ is the reversal of a dart $e$, and $\mathrm{left}(e)$, $\mathrm{right}(e)$ are the faces on its two sides. The plane carries its counterclockwise orientation, and the \emph{walk} of a face $f$ is traversed with $f$ on the left, so that it consists of the darts $e$ with $\mathrm{left}(e)=f$. The \emph{circulation} of a dart function $\chi$ around $f$ is $\sum_{\mathrm{left}(e)=f}\chi(e)$.

\paragraph{The secondary weight.} Fix a face $r$ of $\paGp$ and a spanning tree $T^*$ of the dual graph rooted at $r$. For a dual tree edge joining a face $p$ to its parent, let $e$ be the dart of that edge with $\mathrm{left}(e)=p$ and put $\chi(e)\coloneqq|T^*_p|$, the number of faces in the subtree of $p$, and $\chi(\overline e)\coloneqq-\chi(e)$; put $\chi\coloneqq0$ on the darts of the other edges. The circulation of $\chi$ around a face $q\ne r$ is $|T^*_q|-\sum_{p}|T^*_p|=1$, the sum over the children $p$ of $q$; around $r$ it is $1-F^+$, where $F^+\le2n^+$ is the number of faces. This is the drainage of~\cite[Section~3]{EFL18} with sink $r$, up to the orientation convention, and it is computed in $O(n^+)$ time.

For a walk $W$ in $\paGp$ let $|W|$ be its number of darts, added arcs included, and define its \emph{tuple weight}
\[\paVec(W)\coloneqq\bigl(\paWp(W),\ |W|,\ \chi(W)\bigr)\in\mathbb R\times\mathbb Z\times\mathbb Z,\]
compared lexicographically by $\prec$. For a price function $\psi$ on a vertex set containing the ends $x,y$ of $W$, the \emph{reduced tuple} is $\paVec_\psi(W)\coloneqq\paVec(W)+(\psi(x)-\psi(y),0,0)$; prices are always extended by zeros on the last two coordinates. More generally, for a digraph whose arcs carry tuple weights, a \emph{tuple potential} is a function $\pi$ that assigns to every vertex a tuple of the same length. It is \emph{feasible} if $c+\pi(u)-\pi(v)\succeq0$ for every arc $u\to v$ of tuple weight $c$, the sign convention of feasible price functions, and an arc is \emph{tight} for a feasible tuple potential $\pi$ if equality holds.

\begin{lemma}[Preferred paths]\label{lem:pa-preferred}
Let every directed cycle of $G$ have nonnegative total weight. For every subgraph $R$ of $\paGp$, in particular for every piece, and all vertices $x,y$ of $R$ such that $y$ is reachable from $x$ in $R$, there is a unique $\prec$-least $x$--$y$ walk $\rho_R(x,y)$ in $R$. It is a path, and its first coordinate is the distance from $x$ to $y$ in $R$ under $\paWp$. Every subwalk of a least walk is least. Reversing every dart together with its tuple reverses least walks. For every feasible price function $\psi$ for $\paWp$ on $R$, every nonempty walk in $R$ has lexicographically positive reduced tuple.
\end{lemma}

We call $\rho_R(x,y)$ the \emph{preferred path} and write $d_R(x,y)\coloneqq\paVec(\rho_R(x,y))$ for the \emph{tuple distance}.

\begin{proof}
Every nonempty closed walk $Z$ has $|Z|>0$ and, by Lemma~\ref{lem:pa-hierarchy}(a), $\paWp(Z)\ge0$; hence $\paVec(Z)\succ0$. Removing closed subwalks strictly decreases the tuple. A least walk therefore exists among the finitely many paths and has first coordinate equal to the ordinary distance. Replacing any subwalk by a smaller one would decrease the whole tuple, so subwalks are least.

If distinct least paths $P,P'$ existed, take their first divergence $x'$ and their first reunion $y'$ along $P$. The two internally disjoint $x'$--$y'$ subpaths $Q,Q'$ are least, hence have equal tuples. Following $Q$ and then $Q'$ backwards forms a simple cycle $K$ with $\chi(K)=0$; since $\paGp$ is simple, $K$ has at least three edges. With the side on the left of $K$ as its interior, cancellation of internal darts gives $\chi(K)=f$ if $r$ is outside and $f-F^+$ if $r$ is inside, where $f$ counts the enclosed faces. Both sides contain a face, so $0<f<F^+$ and neither value is zero. This proves uniqueness.

Reversing darts with their tuples is a bijection from $x$--$y$ walks to $y$--$x$ walks that preserves tuples. Under a feasible price, a nonempty walk has nonnegative reduced first coordinate and positive second coordinate $|W|$, proving the last assertion.
\end{proof}

The argument is the genus-zero case of the perturbation of Erickson, Fox and Lkhamsuren~\cite[Section~3, Theorem~3.4 and Corollary~3.5]{EFL18}; we write it out because we use it in every subgraph and with reduced tuples. The integer coordinates of a path are bounded by $n^+$ and $2(n^+)^2$ in absolute value, so a tuple occupies one real and two words, and adding or comparing two tuples costs $O(1)$ operations of the model. The two integer coordinates serve only the computation of prices and boundary tables; distances are read from the first coordinate.
\subsection{Tables on several holes}\label{sec:pa-tables}

The boundary table splits into two Monge triangles on one hole and at most three Monge bands between different holes (Lemma~\ref{lem:pa-bands}). Stored cut coordinates distinguish the bands and let a parent evaluate its cuts on child paths (Lemma~\ref{lem:pa-cuts}).

\paragraph{Distinguished faces and chosen occurrences.} The \emph{distinguished faces} of a piece $R$ are its holes; their number $\eta_R$ is at most $12$. Every $x\in\partial R$ receives one \emph{chosen occurrence}, a corner of $x$ on one hole of $R$; a vertex on several holes is still one boundary vertex. On each hole fix a starting corner; the chosen occurrences on it are then linearly ordered along its walk. The \emph{table} of $R$ is $d_R$ on $\partial R\times\partial R$, the dense distance graph $\DDG(R)$ of~\cite{FR06} (see~\cite[Section~4.1]{KS21}) with tuple weights. For holes $f,f'$ of $R$, the matrix $M_{f,f'}$ has the vertices chosen on $f$ as rows and those chosen on $f'$ as columns, in walk order, with entries $d_R(x,y)$.

A matrix with linearly ordered rows and columns, some entries possibly undefined, is \emph{Monge} if $M(u,y)+M(u',y')\preceq M(u,y')+M(u',y)$ whenever $u<u'$, $y<y'$ and the four entries are defined, and \emph{full} if all its entries are defined. Sums and comparisons are those of tuples.

\Needspace{5\baselineskip}
\begin{lemma}[Winding bands]\label{lem:pa-bands}
Let $R$ be a piece and $f,f'$ holes of $R$.
\begin{enumerate}
\item[(a)] If $f=f'$, the entries $(x,y)$ of $M_{f,f}$ with $x$ before $y$ satisfy the Monge inequality whenever the four entries of a rectangle lie among them, after the order of the columns is reversed; so do the entries with $x$ after $y$.
\item[(b)] If $f\ne f'$, then, with the rows in reverse walk order and the columns in walk order, there is an integer \emph{sheet} $k(x,y)$ for every entry, computable in $O(1)$ time per entry from the stored cut coordinates after $O(|R|)$ preprocessing, such that $k$ takes at most three consecutive values, $k(x,y')-k(x,y)\in\{-1,0\}$ for $y<y'$, and $k(x',y)-k(x,y)\in\{0,1\}$ for $x<x'$. Hence the entries of one sheet (a \emph{band}) form an interval in every row and every column, and the endpoints of these intervals are nondecreasing. Every rectangle whose four entries lie in one band satisfies the Monge inequality.
\end{enumerate}
\end{lemma}

Part~(a) is the observation of Fakcharoenphol and Rao~\cite{FR06}: with private stubs from the chosen corners to a circle in $f$ (Appendix~\ref{app:pa-geometry}), preferred paths between interleaved occurrences meet and can exchange their suffixes. Mozes and Wulff-Nilsen~\cite[Section~4.4, Lemmas~4 and~5]{MW} recover each distance between two holes as the smaller of the distances in two graphs, each cut open along a shortest path and with a Monge table of boundary distances in that graph's own order. For distinct holes Karczmarz represents distances using a bounded range of crossing numbers and partial Monge matrices for the lifted distances~\cite[Section~6.6, Lemmas~6.14 and~6.15, and Section~6.6.2]{Kar23}. Here each entry is assigned the sheet of its preferred path. At most three consecutive sheets occur; the stored cut coordinates give the assignment in constant time per entry after $O(|R|)$ preprocessing, and the bands have nondecreasing endpoints in the stated orders. The proof of part~(b) lifts the preferred paths to the universal cover of the annulus obtained by capping the other holes; the lift of the tree of preferred paths from one row is disjoint from its translates, which bounds the spread of the sheets; inside one sheet the exchange argument of (a) applies in the strip. The proof is in Appendix~\ref{app:pa-geometry}.

\paragraph{Crossings and periods.} A \emph{cut} of a piece $R$ is a walk $\kappa$ in the dual of $R$, from a face $p$ to a face $q$ of $R$. We fix one sign convention for the whole paper:
\begin{equation}\label{eq:pa-sign}
z_\kappa(e)\coloneqq N^+_\kappa(e)-N^-_\kappa(e)
\end{equation}
for every dart $e$ of $R$, where $N^+_\kappa(e)$ is the number of passages of $\kappa$ across $e$ from $\mathrm{right}(e)$ to $\mathrm{left}(e)$ and $N^-_\kappa(e)$ the number of passages from $\mathrm{left}(e)$ to $\mathrm{right}(e)$; a dart crossed from its right to its left counts $+1$. Since $\overline e$ has the sides of $e$ exchanged, $z_\kappa(\overline e)=-z_\kappa(e)$. For a walk $W$ put $z_\kappa(W)\coloneqq\sum_{e\in W}z_\kappa(e)$. The \emph{period} of a dart function around a face $F$ is its circulation along the full walk of $F$ (counterclockwise, a bridge traversed twice). Every passage of $\kappa$ into a face adds $+1$ to its period and every passage out of it adds $-1$, so
\begin{equation}\label{eq:pa-period}
\text{the period of }z_\kappa\text{ around a face }F\text{ of }R\text{ is }[q=F]-[p=F].
\end{equation}
For every piece with a hole we fix a base distinguished face $D_0$ and \emph{basis cuts} $\kappa_1,\dots,\kappa_{\eta_R-1}$, chosen as paths in a spanning tree of the dual of $R$, from $D_0$ to the other distinguished faces $D_1,\dots,D_{\eta_R-1}$. The \emph{cut coordinates} of the table entry $(x,y)$ are $\zeta_q(x,y)\coloneqq z_{\kappa_q}(\rho_R(x,y))$, $1\le q<\eta_R$.

When we merge two pieces, the parent uses different cuts from its children. We show how to recover the crossing count for a parent cut from the stored child coordinates and a correction at the two endpoints.

\begin{lemma}[Cut coordinates]\label{lem:pa-cuts}
Let $R$ be an internal node of $\paTr$, $R_i$ one of its children with distinguished faces $D'_0,\dots,D'_{\eta'-1}$, basis cuts $\kappa'_q$ and cut coordinates $\zeta'_q$, and let $\kappa$ be a cut of $R$ from $p$ to $q$. Let $z$ be the restriction of $z_\kappa$ to the darts of $R_i$, and assume:
\begin{enumerate}
\item[(i)] $R_i$ is connected;
\item[(ii)] periods are taken along the full walks of the faces of $R_i$;
\item[(iii)] $p$ and $q$ lie in holes of $R_i$.
\end{enumerate}
Put $a_j\in\{-1,0,1\}$ equal to the period of $z$ around $D'_j$ for $1\le j<\eta'$. There is $g\colon V(R_i)\to\mathbb Z$ such that for every walk $\pi$ in $R_i$ from $u$ to $v$
\begin{equation}\label{eq:pa-restrict}
z_\kappa(\pi)=g(v)-g(u)+\sum_{1\le j<\eta'}a_j\,z_{\kappa'_j}(\pi);\quad\text{in particular } z_\kappa(\rho_{R_i}(x,y))=g(y)-g(x)+\sum_ja_j\zeta'_j(x,y).
\end{equation}
The numbers $a_j$ and the function $g$ are computed in $O(|R|)$ time for a cut that crosses $O(|R|)$ edges. Conditions (i)--(iii) hold whenever $p$ and $q$ are distinguished faces of $R$.
\end{lemma}

\begin{proof}
A face $F$ of $R_i$ is a union of parent faces and omitted edges, whose opposite darts cancel. Thus~\eqref{eq:pa-period} gives period $[q\subseteq F]-[p\subseteq F]$. Only distinguished faces can have nonzero period, by~(iii). Subtracting $\sum_j a_jz_{\kappa'_j}$ cancels the periods at $D'_1,\dots,D'_{\eta'-1}$; it also cancels the period at $D'_0$, since all face periods of an antisymmetric dart function sum to zero. Hence $z'\coloneqq z-\sum_j a_jz_{\kappa'_j}$ has zero period at every face.

Integrate $z'$ from a root along a spanning tree of the connected child. Each non-tree dart closes a fundamental cycle, whose $z'$-sum is the sum, up to sign, of the enclosed face periods and is zero. Thus $z'(uv)=g(v)-g(u)$ on every dart, giving~\eqref{eq:pa-restrict}. One pass along $\kappa$, one along the full face walks and one tree traversal compute the data in $O(|R|)$ time.

A parent hole lies in a child hole. Therefore distinguished endpoints satisfy~(iii); connectivity gives~(i), and the full-walk convention gives~(ii).
\end{proof}

A cut that ends in a natural face of the child violates~(iii), and then~\eqref{eq:pa-restrict} fails in general: the function $z'$ of the proof has a nonzero period around that face. A cut that is restricted to a child must therefore end in distinguished faces of the parent, or in the region of the other child, which lies in a hole of the child; this holds for the basis cuts and for every cut used in Section~\ref{sec:pb-loops}. The sheets of Lemma~\ref{lem:pa-bands}(b) are cut coordinates of this kind: for $f=D_j$ and $f'=D_{j'}$, the function $z_{\kappa}$ of the cut $\kappa$ from $f$ to $f'$ fixed in Appendix~\ref{app:pa-geometry} differs from $z_{\kappa_{j'}}-z_{\kappa_j}$ (with $z_{\kappa_0}\coloneqq0$) by a dart function with zero periods, hence by a gradient.
\subsection{Primitive fans and contour order}\label{sec:pa-fans}

Section~\ref{sec:pa-sectors} confines the last edge of a least path from an inner root of a gap to an interval of the primitive edges that enter its target, in the cyclic order defined here; this subsection defines that order and shows how a merge obtains it from the summaries of the children.

Let $R$ be an internal node with children $R_1,R_2$. A \emph{table edge} of $R_i$ is a pair $x\to y$ of distinct vertices of $\partial R_i$ with tuple weight $d_{R_i}(x,y)$; it stands for its \emph{expansion} $\rho_{R_i}(x,y)$. A vertex of $B_R$ that lies in $R_i$ lies in $\partial R_i$ (Lemma~\ref{lem:pa-hierarchy}(c)), so the vertices of $B_R$ on an expansion are boundary vertices of its own child. A table edge is \emph{primitive} if its expansion has no vertex of $B_R$ in its interior. A dart of a separator edge lies in both children; its two primitive copies are identified, and a fixed child owns it.

For $x\in B_R$ and a child $R_i$ containing $x$, the preferred paths $\rho_{R_i}(y,x)$, $y\in\partial R_i$, form an in-tree to $x$ by Lemma~\ref{lem:pa-preferred}; truncate every branch at its first vertex of $B_R\setminus\{x\}$. The truncated branches end exactly at the tails of the primitive edges of $R_i$ into $x$. The union of the two truncated trees of $R_1$ and $R_2$ at $x$, with each branch shortened by a small open end at its tail, is the \emph{fan tree} of $x$; so distinct primitive edges, even of the two children from one tail, have distinct \emph{tips}. $\Fan(x)$ is the set of primitive edges into $x$, each with its first dart (at its tail) and last dart (at $x$), in the cyclic order of their tips around the fan tree, its \emph{contour order}. Edges with the same last dart are consecutive in it. The outgoing fan of $x$ is defined in the reversed graph. For $v\in\partial R$, the \emph{marked reverse tree} $Y_v$ is the union of the preferred paths $\rho_R(y,v)$, $y\in\partial R$, with every vertex of degree two that is not in $\partial R$ suppressed; each of its edges keeps its first and last dart, and the edges at each of its vertices keep their rotation order. The \emph{marked forward tree} is defined in the same way from the paths $\rho_R(v,y)$. Both have $O(|\partial R|)$ vertices.

We use these trees to list the possible last edges of a preferred path in their order around its target.

\begin{lemma}[Primitive fans and contour order]\label{lem:pa-fans}
Let $R$ be an internal node with children $R_1,R_2$, and let every directed cycle of $G$ have nonnegative total weight.
\begin{enumerate}
\item[(a)] For $x,y\in B_R$, the vertices of $B_R$ on $\rho_R(x,y)$ split it into the expansions of primitive edges; the resulting walk of primitive edges is the only walk of primitive edges whose expansion is a least $x$--$y$ walk of $R$.
\item[(b)] For every target $v$ and every set of sources in $R$, the union of their preferred paths to $v$ is a plane tree. At every $x\in B_R$ on it, the subtrees attached to $x$ through primitive edges into $x$ appear around $x$ in the contour order of these edges in $\Fan(x)$.
\item[(c)] From the summaries of $R_1$ and $R_2$ the fans of all $x\in B_R$, with contour order and end darts, are computed in $O(|R|+b_R^2)$ time. From these and the least-path trees of all vertices of $\partial R$ in $R$ in both orientations (the output of Lemma~\ref{lem:pa-rows}), the marked reverse and forward trees of $R$ at all $v\in\partial R$ are computed in $O(|R|+b_R^2)$ time.
\end{enumerate}
\end{lemma}

The geometric content of (b) is that two primitive edges into $x$ with different last darts cannot share interior vertices, by uniqueness of the onward preferred path within a child and because the two children share only vertices of $B_R$, while primitive edges with a common last dart share a final segment and are separated in a thin neighbourhood of that segment in the order of the fan tree. Part~(c) sorts all selected tree edges of one target by stable counting passes on keys of size $O(b_R)$. The proof is in Appendix~\ref{app:pa-geometry}.

\begin{definition}[Summary of a piece]\label{def:fr-summary}
For a piece $R$ of $\mathcal T$ with boundary $\partial R$, the \emph{summary} $\mathcal S_R$ consists of:
\begin{enumerate}
\item[(a)] the table: the tuple distances $d_R(x,y)$ for all ordered pairs $x,y\in\partial R$;
\item[(b)] for every such pair, the cut coordinates $\zeta_q(x,y)$ of the preferred path $\rho_R(x,y)$, and, for $x\ne y$, its \emph{last boundary predecessor} $\mathrm{pred}_R(x,y)$, the last vertex of $\partial R\setminus\{y\}$ on $\rho_R(x,y)$;
\item[(c)] no separate fans: the fans needed at the merge at $R$ are computed there from the marked trees of the children, by Lemma~\ref{lem:pa-fans}(c);
\item[(d)] for every $v\in\partial R$, the marked reverse tree $Y_v$ and the marked forward tree, with the end darts of their edges and their rotation orders;
\item[(e)] for every two distinct holes of $R$, the sheets of their table and the endpoints of the band intervals in every row and column;
\item[(f)] if $R$ is not a leaf, the common price $\psi_R$ on $B_R$ (Section~\ref{sec:pb-price});
\item[(g)] the distinguished faces of $R$ with their full walks, the chosen occurrence of every boundary vertex, the starting corner of every hole and the darts of the basis cuts.
\end{enumerate}
Items (a)--(e) have size $O(|\partial R|^2)$, item (f) has size $O(b_R)$ and item (g) has size $O(|R|)$.
\end{definition}

All summaries together have size $O(n\log(n+2))$ by Lemma~\ref{lem:pa-hierarchy}(d), and at a leaf all items are computed directly in constant time.
\section{One merge: angular sectors and Monge rectangles}\label{sec:pa-merge}

In Lemma~\ref{lem:pa-rows} we show that, after preprocessing, a feasible price lets us search from all roots on one query face in $O(b^2)$ total time. Definition~\ref{def:pa-admissible} covers both child merges and the disk tables used in Section~\ref{sec:pb-price}. Angular sectors and Monge rectangles use only that definition; the certified-queue bounds invoked here are proved for both instances in Section~\ref{sec:pb-rank}.

\subsection{Query circle, anchors and bisection}\label{sec:pa-anchors}

\begin{definition}[Admissible merge instance]\label{def:pa-admissible}
An \emph{admissible merge instance} on $b$ vertices consists of a set $B$ of at most $b$ vertices with distinct integer identifiers; a directed graph $\widehat G$ on $B$ whose edges carry tuple weights and are partitioned into $O(1)$ \emph{blocks}, some edges being \emph{primitive}; a price $\psi\colon B\to\mathbb R$; and a \emph{query disk}: a closed disk $\Delta$ bounded by the \emph{query circle} $\Gamma$, with \emph{roots} $o_1,\dots,o_{N_F}\in B$ ($N_F\le b$), each joined by a private \emph{stub} to a \emph{tip} on $\Gamma$, the tips lying on $\Gamma$ counterclockwise in this order. Drawings lie on the sphere; orientations, counterclockwise orders and winding numbers are taken in the plane obtained from the sphere by deleting a point beyond $\Gamma$, in which $\Delta$ is bounded and lies on the left of $\Gamma$. For every $x\in B$, the set $\Fan(x)$ of primitive edges into $x$, together with the stub of $x$ if $x$ is a root, carries a cyclic \emph{contour order}, and every primitive edge leaving $x$ has a \emph{position}, a place between two cyclically consecutive edges of $\Fan(x)$. The following hold.
\begin{enumerate}
\item[(i)] Every edge $e=u\to v$ has positive reduced tuple $\paVec_\psi(e)=\paVec(e)+(\psi(u)-\psi(v),0,\dots,0)\succ0$. For a root $o$, $\delta_o(v)$ is the least reduced tuple of an $o$--$v$ walk, and vertices are compared by the \emph{key} $(\delta_o(v),\text{identifier of }v)$.
\item[(ii)] Every vertex is reachable from every root, and for every root $o$ and every $v\in B$ a least $o$--$v$ walk $\pi_o(v)$ of primitive edges is designated. Two designated walks to the same target that meet in a vertex coincide from that vertex on. For $v\ne o$, let $e_o(v)$ be the last edge $u\to v$ of $\pi_o(v)$. Deleting it leaves $\pi_o(u)$. The walk $\pi_o(o)$ is empty. In contour and sector comparisons set $e_o(o)$ equal to the stub of $o$.
\item[(iii)] For every target $v$, the tree $T^v$ formed by the stubs and the edges of all $\pi_o(v)$ has a plane embedding in $\Delta$ in which the tips lie on $\Gamma$ in their cyclic order, everything else lies in the interior of $\Delta$, and at every vertex $x$ the edges of $T^v$ entering $x$ and the edge leaving $x$ appear in the cyclic order given by $\Fan(x)$ and the position.
\item[(iv)] Every block is a partial matrix whose rows (tails) and columns (heads) are linearly ordered sets of vertices and whose entries are the edges of the block; in every column the entries form at most three intervals, each in one \emph{band}; the lower and the upper endpoints of the intervals of a band are monotone along the columns, and they are given; every rectangle with its four entries in one band satisfies the Monge inequality for reduced tuples, and no vertex is both a row and a column of the same entry.
\item[(v)] For every vertex $v$ and every block, the tails of the primitive edges of the block into $v$, read in the contour order of $\Fan(v)$, occur in the cyclic order of the rows of the block, or in its reverse, the same for all $v$.
\item[(vi)] Every edge $e$ carries an integer \emph{tail priority} $\varpi(e)$, which depends only on its block and its row, and a primitive edge $\epsilon(e)$ into its head, readable in $O(1)$ time. Call $e=u\to v$ \emph{tight} for a root $o$ if $\delta_o(u)+\paVec_\psi(e)=\delta_o(v)$. For every root $o$ and every $v\ne o$, the edge $e_o(v)$ has the least tail priority among the edges into $v$ tight for $o$, and every tight edge $e$ of that priority satisfies $\epsilon(e)=e_o(v)$.
\end{enumerate}
\end{definition}

Condition~(i) makes Dijkstra's algorithm with reduced tuples valid, and the algorithm settles the tail of every edge that is tight for the root (condition~(vi)), in particular of every edge of a designated walk, before its head; (ii) and~(iii) give the angular sectors of Section~\ref{sec:pa-sectors}; (iv) and~(v) turn these sectors into short full Monge rectangles (Section~\ref{sec:pa-rectangles}); and~(vi) lets the winning offer of a nonroot vertex identify its designated last edge (Section~\ref{sec:pa-delivery}).

Two instances are used. In both, $\Gamma$ and the stubs lie in a face $F$ of the drawing of the instance, the \emph{query face}, and $\Delta$ is the side of $\Gamma$ that contains this drawing. The \emph{child merge} at an internal node $R$ of $\paTr$: $B=B_R$; $\widehat G$ consists of all table edges of $R_1$ and $R_2$; the primitive edges, fans and contour orders are those of Section~\ref{sec:pa-fans}, a stub entering its fan at the rotation position of its chosen corner, and the position of a primitive edge leaving $x$ is the place of its first dart among the last darts of $\Fan(x)$ in the rotation at $x$, taken immediately after the group of edges of $\Fan(x)$ whose last dart is the reversal of that first dart, if there is such a group; the blocks are the matrices $M_{f,f'}$ of each child $R_i$, with the bands of Lemma~\ref{lem:pa-bands} (for $f=f'$, the two triangles, with the column order reversed; for $f\ne f'$, with the row order reversed); $\psi=\psi_R$ is feasible for both child tables; and the query face is a hole $F$ of $R$, with roots the vertices of $\partial R$ chosen on $F$, stubs drawn in $F$ from their chosen corners, and $\Gamma$ a circle in $F$, close to its boundary, around the closure of the rest of the plane; every tail priority is $0$, and $\epsilon(x\to y)$ is the primitive edge from $\mathrm{pred}_{R_i}(x,y)$ to $y$ of the child $R_i$ of the edge (Section~\ref{sec:pa-fans}). In the reverse orientation, $\epsilon$ of the reversed table edge $y\to x$ of $R_i$ is the reversal of the primitive edge of $R_i$ from $x$ to $\mathrm{succ}_{R_i}(x,y)$, the \emph{first boundary successor}, that is, the first vertex of $\partial R_i\setminus\{x\}$ on $\rho_{R_i}(x,y)$. It is computed when needed: one traversal of the marked forward tree of $R_i$ at $x$ (item~(d) of the summary), which keeps every vertex of $\partial R_i$, passes the first boundary vertex below $x$ to its descendants and gives $\mathrm{succ}_{R_i}(x,\cdot)$ in $O(|\partial R_i|)$ time.

We first verify that the union of the two child tables meets the conditions of Definition~\ref{def:pa-admissible}.

\begin{lemma}\label{lem:pa-childmerge}
Let $R$ be an internal node of $\paTr$, let every directed cycle of $G$ have nonnegative total weight, and let $\psi$ be a price on $B_R$ under which the reduced first coordinates of all table edges of $R_1$ and $R_2$ are nonnegative. Then the child merge at $R$ with any hole of $R$ as query face is an admissible merge instance on $b_R$ vertices in both orientations, and for all roots $o$ and $v\in B_R$ the least tuple of an $o$--$v$ walk in $\widehat G$ is $d_R(o,v)$ (in the reverse orientation, with the price $-\psi$, the least tuple of a walk from $o$ to $v$ is $d_R(v,o)$).
\end{lemma}

\begin{proof}
(i) The reduced tuple of a table edge is that of its expansion, a nonempty walk, whose first coordinate is nonnegative and whose second is positive. Every walk of $\widehat G$ expands to a walk of $R$ with the same tuple, and $\rho_R(o,v)$ splits into table edges at its vertices in $B_R$, because $R=R_1\cup R_2$ and a path changes from one child to the other only at vertices of both, which lie in $B_R$ (Lemma~\ref{lem:pa-hierarchy}(c)); so the least tuple is $d_R(o,v)$. (ii) Let $\pi_o(v)$ be the walk of primitive edges given by Lemma~\ref{lem:pa-fans}(a); the two consistency properties follow from those of preferred paths (Lemma~\ref{lem:pa-preferred}). (iii) The union of the preferred paths to $v$ is a plane tree by Lemma~\ref{lem:pa-fans}(b); add the stubs, which lie in the open face $F$ apart from their roots, and separate primitive edges with a common final segment in a thin neighbourhood of it in contour order. The first dart of the edge of $T^v$ leaving $x$ is not the reversal of the last dart of an edge of $T^v$ entering $x$, because the expanded paths are simple. So a group of $\Fan(x)$ whose last dart is its reversal contains no edge of $T^v$, and the position, taken immediately after that group, gives the order of the edges of $T^v$ at $x$. (iv) This is Lemma~\ref{lem:pa-bands}; a column $y$ meets the entries of a same-hole block in the rows before $y$ and the rows after $y$, and those of a cross-hole block in at most three bands. There are at most $2\cdot12^2$ blocks, and no entry has equal ends. (v) For a child $R_i$ and a hole $f$ of $R_i$, the truncated preferred paths of $R_i$ from the tails chosen on $f$ to $v$, with private stubs from their chosen corners to a small circle in $f$, form a plane tree whose leaves meet that circle in the walk order of $f$; walking around this tree meets the tips in the contour order. The orientation depends only on $f$. (vi) If $x\to v$ is a table edge of $R_i$ tight for $o$, then $\rho_R(o,x)$ followed by $\rho_{R_i}(x,v)$ is a least $o$--$v$ walk in $R$, hence equal to $\rho_R(o,v)$ by Lemma~\ref{lem:pa-preferred}. So $\rho_{R_i}(x,v)$ is a suffix of $\rho_R(o,v)$, its vertices in $B_R$ lie in $\partial R_i$, and its last one before $v$ is $\mathrm{pred}_{R_i}(x,v)$; the segment from there to $v$ is the expansion of $e_o(v)$. In the reverse orientation, (i)--(v) follow in the same way from the reversed preferred paths (Lemma~\ref{lem:pa-preferred}), the transposed blocks with the stored band endpoints of their rows, and the outgoing fans. For (vi), if the reversed edge $y\to x$ of $R_i$ is tight for $o$, then $\rho_{R_i}(x,y)$ followed by $\rho_R(y,o)$ is a least $x$--$o$ walk, hence equal to $\rho_R(x,o)$; so the first vertex of $B_R$ after $x$ on $\rho_R(x,o)$ is $\mathrm{succ}_{R_i}(x,y)$, and the reversal of the primitive edge from $x$ to it is the last edge of the designated walk to $x$ of the reversed instance.
\end{proof}

\paragraph{Disk tables in Sections~\ref{sec:pa-merge} and~\ref{sec:pb-rank}.} The disk table with nested connectors is defined in Section~\ref{sec:pb-nested}. The arguments here, in Section~\ref{sec:pb-rank} and in Appendix~\ref{app:pb-disk}, use the following facts. The $N$ vertices of the table lie on the boundary of a disk $\Delta_0$; every ordered pair of distinct vertices has one chord, drawn straight inside $\Delta_0$. The connectors are disjoint arcs outside $\Delta_0$, each vertex incident with at most one, so connectors meet other edges only at common ends. The roots lie on the boundary of a face $F$ outside $\Delta_0$ in the drawing formed by $\partial\Delta_0$ and the connectors. Pairwise disjoint private stubs in $F$ join them to a query circle $\Gamma\subset F$, meeting $\Gamma$ only at their tips. The query circle avoids the drawing and stays a positive distance from $\partial\Delta_0$. All distances are finite; by Lemma~\ref{lem:pb-disk}, least walks are unique paths with least subpaths, and chords tight for one feasible tuple potential do not cross. In particular, the least paths to any target, with their stubs, form a plane tree. The instance is admissible, every edge is primitive, and the tail priority is $0$ for a connector and, for a chord from $x$, the number $\iota(x)$ of $x$ when the vertices are numbered $1,\dots,N$ counterclockwise around $\partial\Delta_0$ from a fixed vertex. The proof of Lemma~\ref{lem:pb-disk} uses from these sections only Definition~\ref{def:pa-admissible}.

\paragraph{Anchors, gaps and depths.} Let the roots $o_1,\dots,o_{N_F}$ of the query face be numbered counterclockwise (Definition~\ref{def:pa-admissible}). If $N_F\le2$, each root is searched directly. Otherwise $o_1$ and $o_{\lfloor N_F/2\rfloor+1}$ are searched directly, and they split the cyclic sequence of roots into two \emph{gaps}: a gap $(a,a')$ is a pair of cyclically consecutive searched roots, its \emph{anchors}, together with the roots strictly between them in the cyclic order from $a$ to $a'$. At depth $j=1,2,\dots$, every gap with a root strictly inside receives the \emph{midpoint} $m$, its middle inner root, and after its search is replaced by $(a,m)$ and $(m,a')$. Every root is searched once, a gap of depth $j$ has at most $N_F/2^{j}$ inner roots, there are $O(\log(N_F+2))$ depths, depth $j$ has $k_j\le\min(2^j,N_F)$ gaps with an inner root, and none remains once $2^j>N_F$. A \emph{direct search} is Dijkstra's algorithm on $\widehat G$ with reduced tuples and an array in place of a heap, in $O(b^2)$ time; it returns all keys, the settlement order, the designated last edges (Definition~\ref{def:pa-admissible}(vi); proof of Lemma~\ref{lem:pa-rows}) and the least-path tree. This bisection of the roots of one face, in which the trees of the two ends of a gap restrict the search from its midpoint, follows the divide-and-conquer algorithm for multiple-source shortest paths of~\cite[Section~3 and Algorithm~1]{DKPW22}. There the restriction contracts those common subtrees of the two end trees that a rotation test at their roots places on the side away from the interval of roots; here it is the angular sector of Lemma~\ref{lem:pa-sectors}, on boundary tables, whose fork rule applies the same rotation test.

\paragraph{Subroutines.} Algorithm~\ref{alg:pa-mergerows} uses three procedures specified later. The closest-pair structure of Lemma~\ref{lem:pa-heap}, built on a full Monge matrix with $r$ rows and $c$ columns, activates a row with an offset, deletes a column, and after each operation reports a minimum entry over the active rows and live columns, in $O((r+c)\log^3(2+r+c))$ total time. \textsc{LoopCounts} (Algorithm~\ref{alg:pb-loopcounts}) takes a gap and the settlement ranks and least-path trees of its two ends and returns, for every target $v$, a lower bound $\ell(v)$ on the rank at which the midpoint settles $v$, in $O(b)$ time per gap after preprocessing per query face and orientation (Lemmas~\ref{lem:pb-rank} and~\ref{lem:pb-loops}). \textsc{CertifiedDijkstra} (Algorithm~\ref{alg:pb-certified}) runs Dijkstra's algorithm from the midpoint on the rectangles of its gap, admitting $v$ to its heap only immediately before extraction $\ell(v)$, and returns the settlement order with the keys and the winning offers for vertices other than $m$ (Lemma~\ref{lem:pb-queue-correct}); the heaps of one depth cost $O(kb\log(2+b/k))$ in total (Lemma~\ref{lem:pb-queue-cost}).

\begin{algorithm}[H]
\caption{\textsc{MergeRows}: all roots of one query face}\label{alg:pa-mergerows}
\fbox{\begin{minipage}{\dimexpr\linewidth-2\fboxsep-2\fboxrule\relax}\small
\begin{algorithmic}[1]
\Require An admissible merge instance (Definition~\ref{def:pa-admissible}) on $b$ vertices with price $\psi$, roots $o_1,\dots,o_{N_F}$ numbered counterclockwise; for the child merge, the summaries of the two children.
\Ensure For every root: the keys of all vertices, the settlement order, the last primitive edges $e_o(v)$ for $v\ne o$, and the least-path tree.
\Statex \AlgPhase{Anchors}
\State Fix the stubs, the tips and the identifiers.\label{ln:pa-a3-stubs}
\If{$N_F\le2$} search every root directly and \textbf{return}.\label{ln:pa-a3-small}
\EndIf
\State Search $o_1$ and $o_{\lfloor N_F/2\rfloor+1}$ directly.\label{ln:pa-a3-anchors}\Comment{dense Dijkstra}
\Statex \AlgPhase{Bisection}
\For{$j=1,2,\dots$ while some gap has an inner root}\label{ln:pa-a3-depth}
\For{every gap $(a,a')$ with an inner root, with midpoint $m$}\label{ln:pa-a3-gap}
\State Compute the sector of every target from the trees of $a$ and $a'$.\label{ln:pa-a3-sectors}\Comment{Lemma~\ref{lem:pa-sectors}}
\State Pad the sectors to row intervals and split them by blocks and bands.\label{ln:pa-a3-pad}\Comment{Lemma~\ref{lem:pa-rectangles}}
\EndFor
\State Build the rectangles of depth $j$ and their closest-pair structures.\label{ln:pa-a3-rect}\Comment{Lemmas~\ref{lem:pa-rectangles}, \ref{lem:pa-heap}}
\For{every gap $(a,a')$ of depth $j$, with midpoint $m$}
\State Compute $\nu(\cdot)$ and $\ell(\cdot)$ by Algorithm~\ref{alg:pb-loopcounts} (for a disk table, $\nu$ by Section~\ref{app:pb-disk}).\label{ln:pa-a3-loops} \Statex \hfill\(\triangleright\) Lemmas~\ref{lem:pb-rank}, \ref{lem:pb-loops}
\State Run Algorithm~\ref{alg:pb-certified} from $m$ on the rectangles of its gap.\label{ln:pa-a3-certified}\Comment{Lemmas~\ref{lem:pa-delivery}, \ref{lem:pb-queue-correct}}
\State Record the keys, order, last primitive edges for $v\ne m$, and tree of $m$.\label{ln:pa-a3-record}\Comment{Lemma~\ref{lem:pa-delivery}}
\State Replace $(a,a')$ by $(a,m)$ and $(m,a')$.\label{ln:pa-a3-split}
\EndFor
\EndFor
\State \Return the recorded data of all roots.\label{ln:pa-a3-output}
\end{algorithmic}
\end{minipage}}
\end{algorithm}

The merge at $R$ runs Algorithm~\ref{alg:pa-mergerows} on every hole of $R$ that carries boundary vertices of $R$, in both orientations. In the \emph{reverse orientation} every edge is reversed and keeps its tuple, the price is $-\psi$, and $\Fan(x)$ is the outgoing fan of $x$ (Section~\ref{sec:pa-fans}); it is again an admissible merge instance (Lemma~\ref{lem:pa-childmerge}), with the readout of the reverse orientation defined in the description of the child merge. Its trees $T^v$ lie in the same drawing, so the stubs, the counterclockwise numbering of the roots and the counterclockwise orientation of $\Gamma$ and of all contour orders are those of the forward orientation. Its correctness and cost are proved in Section~\ref{sec:pa-merge-cost}, after the three ingredients of the bisection.
\subsection{Angular sectors}\label{sec:pa-sectors}

Fix an admissible merge instance and orient the query circle and all contour orders counterclockwise in the embeddings of Definition~\ref{def:pa-admissible}(iii). A gap $(a,a')$ consists of the roots met counterclockwise from $a$ to $a'$; its \emph{gap arc} $\gamma\subseteq\Gamma$ runs counterclockwise from the tip of $a$ to the tip of $a'$, and it contains the tips of the inner roots and no other tip of a searched root. For a target $v$, the closed counterclockwise interval of $\Fan(v)$ from $e_a(v)$ to $e_{a'}(v)$ is denoted $[e_a(v),e_{a'}(v)]$.

\paragraph{The fork rule.} Let $\Phi$ be the forest on $B$ in which $u$ is the parent of $v$ whenever $e_a(v)=e_{a'}(v)$ and $u$ is the tail of this edge. It is a subforest of the least-path tree of $a$. A vertex $v$ with $e_a(v)=e_{a'}(v)$ lies in a component of $\Phi$ whose root $w$ has $e_a(w)\ne e_{a'}(w)$. Let $w\to x$ be the first edge of the path of $\Phi$ from $w$ to $v$, and call $v$ \emph{open} for the gap if the position of $w\to x$ lies inside $[e_a(w),e_{a'}(w)]$. The \emph{sector} of $v$ for the gap is
\[
\Sec_v(a,a')\coloneqq
\begin{cases}
[e_a(v),e_{a'}(v)] & \text{if } e_a(v)\ne e_{a'}(v),\\
\Fan(v)\quad\text{(a \emph{full turn})} & \text{if } e_a(v)=e_{a'}(v)\text{ and }v\text{ is open},\\
\{e_a(v)\}\quad\text{(a \emph{singleton})} & \text{otherwise.}
\end{cases}
\]

\begin{figure}[ht]
\centering
\BeginAccSupp{method=escape,Alt={A fork in the paths to a common target. The two outer roots use the same last edge, but an inner root can enter elsewhere. See the caption.}}%
\setlength{\unitlength}{1mm}
\begin{picture}(110,52)
\qbezier(5,45)(55,62)(105,45)
\put(54,55){\makebox(0,0){$\gamma\subseteq\Gamma$}}
\put(15,46){\circle*{1.6}}\put(95,46){\circle*{1.6}}\put(55,51){\circle*{1.6}}
\put(15,51){\makebox(0,0){$a'$}}\put(95,51){\makebox(0,0){$a$}}\put(58,50){\makebox(0,0)[l]{$o$}}
\put(15,46){\line(2,-3){20}}\put(95,46){\line(-2,-3){20}}
\put(35,16){\line(1,0){40}}
\put(55,16){\circle*{1.6}}\put(55,12.5){\makebox(0,0){$w$}}
\put(35,16){\circle*{1.2}}\put(75,16){\circle*{1.2}}
\put(55,16){\line(0,1){14}}\put(55,30){\circle*{1.6}}\put(58,30){\makebox(0,0)[l]{$x=v$}}
\put(55,51){\line(0,-1){21}}
\put(20,8){\makebox(0,0)[l]{\small the arc $A$ runs from $a$ through $w$ to $a'$; $v$ lies on the gap side}}
\end{picture}\EndAccSupp{}%
\caption{A full turn. The two ends $a,a'$ of the gap reach $v$ through the common edge $w\to v$, but $v$ lies between the arc $A$ and the gap arc $\gamma$, so the inner root $o$ reaches $v$ by another primitive edge. The fork rule detects this from the position of $w\to v$ between the two edges entering $w$.}\label{fig:pa-sector}
\end{figure}
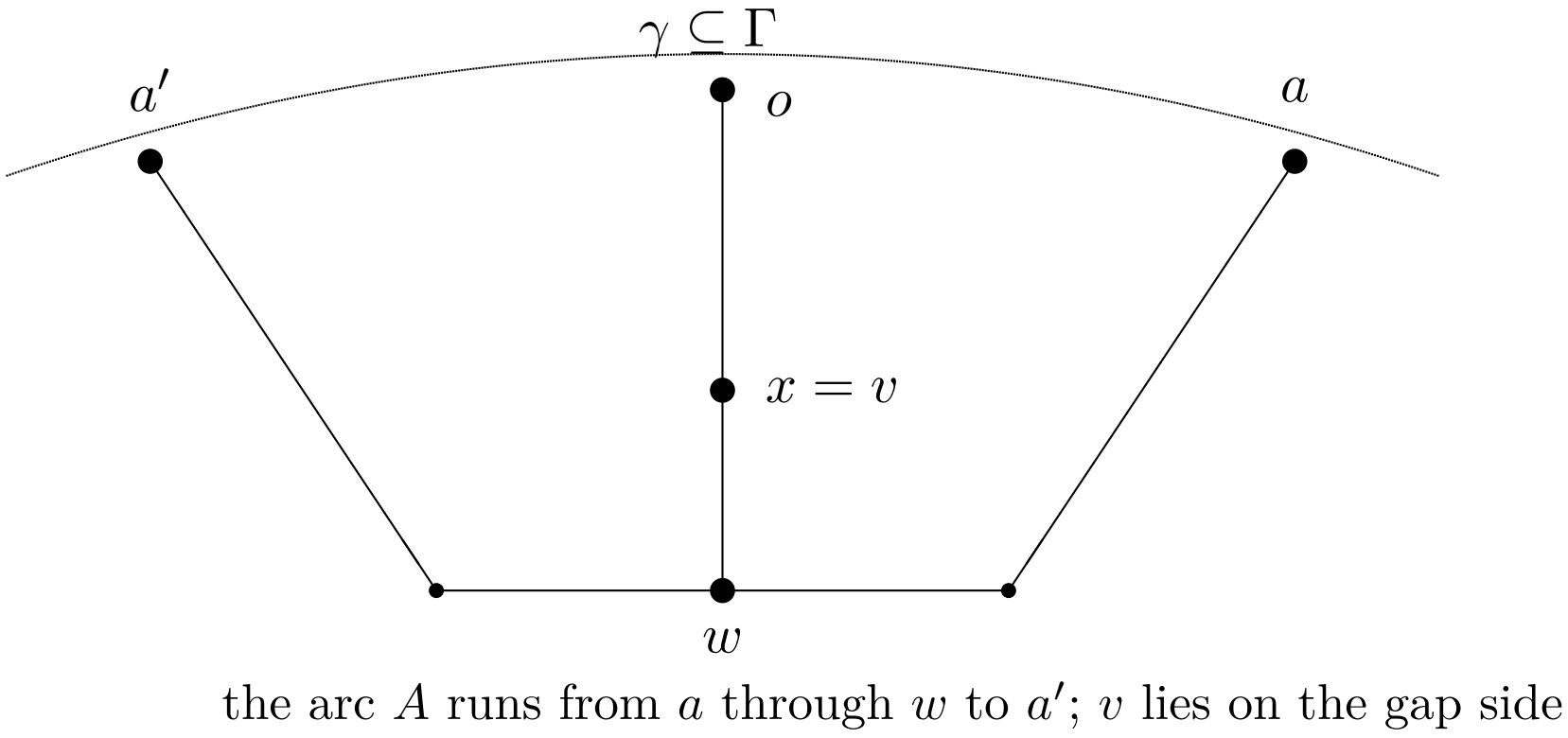

The full turn is needed. If $e_a(v)=e_{a'}(v)$, the designated walks $\pi_a(w)$ and $\pi_{a'}(w)$ to the root $w$ of the component of $v$ in $\Phi$ form, with the two stubs, an arc $A$ from the tip of $a$ to the tip of $a'$ (proof of Lemma~\ref{lem:pa-sectors}). A target on the gap side of $A$, the part of $\Delta$ between $A$ and the gap arc $\gamma$, may be reached from inner roots through other primitive edges (Figure~\ref{fig:pa-sector}), so retaining $\{e_a(v)\}$ would be wrong there; the fork rule decides the side of $A$ from the position of $w\to x$ at $w$. A full turn costs one fan, and it is the only way in which a sector wraps around its head.

\begin{lemma}[Angular sectors]\label{lem:pa-sectors}
In an admissible merge instance on $b$ vertices, let $(a,a')$ be a gap whose two ends have been searched.
\begin{enumerate}
\item[(a)] For every target $v$ and every inner root $o$ of the gap, $e_o(v)\in\Sec_v(a,a')$; in the singleton case $e_o(v)=e_a(v)$.
\item[(b)] Given the designated last edges of $a$ and $a'$, the sectors of all targets are computed in $O(b)$ time, after $O(b^2)$ preprocessing per instance.
\item[(c)] Let the cyclic sequence of searched roots be partitioned into $k\ge2$ consecutive gaps. Every target receives a full turn in at most one of them, and the total number of retained incidences is $\sum_{\text{gaps}}\sum_v|\Sec_v|\le2\sum_v|\Fan(v)|+2kb=O(b^2+kb)$.
\end{enumerate}
\end{lemma}

\begin{proof}
Fix a target $v$ and the embedding of $T^v$ given by Definition~\ref{def:pa-admissible}(iii); $v$ is the root of this tree. Removing a vertex $x$ of $T^v$ separates it into one component for each edge at $x$, and the tips in the component of an edge form its \emph{tip set}. Because $T^v$ is a plane tree in $\Delta$ with its leaves on $\Gamma$, every tip set is the set of tips on one arc of $\Gamma$, and the tip sets of the edges at $x$ follow each other counterclockwise on $\Gamma$ in the counterclockwise order of these edges at $x$.

\emph{Distinct last edges.} Apply this at $x=v$. The tip of $a$ lies in the tip set of $e_a(v)$ and the tip of $a'$ in that of $e_{a'}(v)$, and these tip sets differ. The arc $\gamma$ starts in the first and ends in the second, so the tips on it lie in the tip sets of the edges of $[e_a(v),e_{a'}(v)]$. The tip of an inner root $o$ lies in the tip set of $e_o(v)$, which is therefore in this interval.

\emph{Equal last edges.} Let $e_a(v)=e_{a'}(v)=e$, and let $w$ and $w\to x$ be as in the fork rule. By Definition~\ref{def:pa-admissible}(ii), $\pi_a(v)$ and $\pi_{a'}(v)$ consist of $\pi_a(w)$, respectively $\pi_{a'}(w)$, followed by the common path of $\Phi$ from $w$ to $v$. The walks $\pi_a(w)$ and $\pi_{a'}(w)$ have no common vertex before $w$, since otherwise they would coincide from it on and end with the same edge. So the tree path $A$ of $T^v$ from the tip of $a$ through $w$ to the tip of $a'$ is a simple arc in $\Delta$ with its ends on $\Gamma$; it splits $\Delta$ into the region $\Delta_\gamma$ bounded by $A$ and $\gamma$ (the \emph{gap side}) and the region bounded by $A$ and $\Gamma\setminus\gamma$ (the \emph{far side}). The path of $T^v$ from $w$ to $v$ meets $A$ only at $w$, so $v$ and this path lie on one side.

If $v$ is on the far side, consider an inner root $o$. Its tip lies on $\gamma$, so the path of $T^v$ from it to $v$ meets $A$, in a vertex $y$. From $y$, the tree path to $v$ runs along $A$ to $w$ and then along the common path, so $e_o(v)=e$. If $v$ is on the gap side, the full fan contains $e_o(v)$. It remains to show that the fork rule detects the side. Near $w$, the arc $A$ consists of the edges $e_a(w)$ and $e_{a'}(w)$. The two edges of $A$ at $w$ bound two corners at $w$. Since $\Delta_\gamma$ lies on the left of its boundary, traversed along $\gamma$ and then along $A$ from the tip of $a'$ back to the tip of $a$, the corner swept counterclockwise from $e_a(w)$ to $e_{a'}(w)$ lies in $\Delta_\gamma$; so an edge at $w$ strictly between $e_a(w)$ and $e_{a'}(w)$ counterclockwise leaves $w$ into the gap side, and every other edge into the far side. The edge of $T^v$ leaving $w$ is $w\to x$, at its position. Hence $v$ is on the gap side if and only if the position of $w\to x$ lies inside $[e_a(w),e_{a'}(w)]$, which proves (a).

(b) Store with every primitive edge its rank in the fan of its head and the rank of its position in the fan of its tail; this costs $O(b^2)$, because there are $O(b^2)$ primitive edges. Process the vertices in the settlement order of $a$, so that the tail of $e_a(v)$ precedes $v$. For each $v$ decide in $O(1)$ whether $e_a(v)=e_{a'}(v)$; if so, either its tail $u$ is the root $w$ of its component, and then $w\to x=u\to v$ and the rule is evaluated by comparing ranks, or $v$ inherits the decision of $u$. The interval case needs only the two ranks.

(c) Fix $v$ and write $a_1,\dots,a_k$ for the searched roots in cyclic order, with indices modulo $k$. Their tips lie in the tip sets of the edges at $v$ in cyclic order, so the edges $e_{a_i}(v)$ go around $\Fan(v)$ at most once. Thus sectors with distinct last edges traverse each pair of cyclically consecutive elements of $\Fan(v)$, in this order, at most once and have total size at most $|\Fan(v)|+k$; singleton sectors contribute at most $k$.

To count full turns, let $P_i$ be the path in the embedded tree $T^v$ from the tip of $a_i$ to $v$, including its stub, and let $\gamma_i$ be the gap arc to the tip of $a_{i+1}$. We add oriented arcs with multiplicity, counting a traversal in the opposite direction with a minus sign. In the resulting formal sum, called a $1$-chain, the common suffix cancels. Thus $Z_i\coloneqq\gamma_i+P_{i+1}-P_i$ is a positively oriented simple loop. It bounds the gap side described in~(a) when $e_{a_i}(v)=e_{a_{i+1}}(v)$. Also $\sum_i Z_i=\Gamma$. Choose a point $p$ off these loops sufficiently near $v$ that it lies on the same side as $v$ of every loop avoiding $v$. For a full turn the two last edges agree, so its loop avoids $v$, and the fork rule puts $v$, hence $p$, on its gap side. The winding number of $Z_i$ at $p$ is $1$ inside the loop and $0$ outside. Winding numbers add, so their sum is the winding number $1$ of $\Gamma$ at $p$. Hence at most one gap gives a full turn. Consequently $\sum_{\text{gaps}}|\Sec_v|\le2|\Fan(v)|+2k$. Summing over targets gives $O(b^2+kb)$.
\end{proof}

\subsection{Short full Monge rectangles}\label{sec:pa-rectangles}

Fix a depth $j$ with $k$ gaps and put $\lambda\coloneqq\lceil b/k\rceil$. For a gap $(a,a')$, a target $v$ and a block $\beta$ with $f_\beta$ rows, the primitive edges of $\beta$ in $\Sec_v(a,a')$ have their tails on a cyclic interval of the rows of $\beta$, by Definition~\ref{def:pa-admissible}(v), because the sector is a cyclic interval of $\Fan(v)$. The \emph{padded interval} of $(a,a',v,\beta)$ is empty if there is no such edge; all rows of $\beta$ for a full turn; and otherwise the cyclic interval of rows from the first to the last selected tail, in the order induced by the sector. It is split into at most two linear row intervals and then intersected with the at most three band intervals of column $v$ of $\beta$. The cells of $\beta$ in column $v$ with rows in the resulting segments are the \emph{retained cells} of the gap. When the sector selects all primitive tails of $\beta$, the induced order starts at the first tail after the opening of the sector, so the padding omits exactly the rows between the last and the first tail.

\begin{lemma}[Short full Monge rectangles]\label{lem:pa-rectangles}
In an admissible merge instance on $b$ vertices, at a depth with $k$ gaps:
\begin{enumerate}
\item[(a)] the retained cells of all gaps number $E=O(b^2+kb)$;
\item[(b)] the retained cells of each gap are partitioned into full Monge matrices, each inside one band of one block, with at most $\lambda$ rows and at most $\lambda$ columns, and of total perimeter $O(kb\log(2+\lambda))$ over the depth; the partition is computed within this time after $O(b^2)$ preprocessing per instance;
\item[(c)] every retained cell is an edge of $\widehat G$, and for the midpoint $m$ of each gap, every edge of every designated walk $\pi_m(v)$ is a retained cell of that gap.
\end{enumerate}
\end{lemma}

\begin{proof}
(a) Fix a target $v$ and a block $\beta$, and let $y_1,\dots,y_g$ be the tails of its primitive edges into $v$ in cyclic row order. A padded interval from $y_s$ to $y_t$ has $1+\sum_{i=s}^{t-1}\delta_i$ rows, where $\delta_i$ is the number of row steps from $y_i$ to $y_{i+1}$; we say that it \emph{traverses} the pairs $(y_i,y_{i+1})$, $s\le i<t$. A pair is traversed only if the part of $\Fan(v)$ strictly between the two edges lies in the sector. By the proof of Lemma~\ref{lem:pa-sectors}(c), every pair of cyclically consecutive elements of $\Fan(v)$ lies, in this order, inside at most one sector that is not a full turn, singletons traverse nothing, and at most one gap has a full turn at $v$, costing $f_\beta$ rows. So over the $k$ gaps the padded intervals have at most $k+\sum_i\delta_i+f_\beta\le k+2f_\beta$ rows. There are $O(1)$ blocks, each with at most $b$ rows, so summing over the blocks and the at most $b$ targets gives $E=O(b^2+kb)$.

(b) For every block $\beta$ and every band $\kappa$ of $\beta$ we build a separate family; keying by band is necessary, because two cells of one column in different bands need not satisfy the Monge inequality with other cells. Cut the rows of $\beta$ into consecutive \emph{slabs} of $\lambda$ rows and build over each slab a balanced binary tree whose nodes are intervals of consecutive rows. A retained segment of length $\ell$ in column $v$ meets at most $2+\ell/\lambda$ slabs. Inside each slab it is the disjoint union of $O(\log(2+\lambda))$ maximal tree nodes. For a gap, a band $\kappa$ and a node $\nu$ with row set $R_\nu$, let $C_\nu$ be the columns, in their order, whose retained segments in $\kappa$ use $\nu$. Every cell of $R_\nu\times C_\nu$ is a retained cell of band $\kappa$, so the matrix $R_\nu\times C_\nu$ is full, and by Definition~\ref{def:pa-admissible}(iv) it is Monge, because every rectangle in it has its four entries in $\kappa$. Split $C_\nu$ into $\lceil|C_\nu|/\lambda\rceil$ groups of at most $\lambda$ consecutive columns. The resulting \emph{rectangles} partition the retained cells of the gap, because the segments of one column are disjoint and decompose into disjoint nodes.

There are $O(kb)$ retained segments at the depth: $O(1)$ per gap, target and block. Hence the number of pairs (segment, slab) is $O(kb+E/\lambda)=O(kb+k^2)=O(kb)$, using $\lambda\ge b/k$ and $k\le b$, and $\sum_\nu|C_\nu|=O(kb\log(2+\lambda))$. For one gap and one block, every row lies in at most one node per level of its slab tree, so $\sum_\nu|R_\nu|=O(f_\beta\log(2+\lambda))$; over the $O(1)$ blocks and bands and the $k$ gaps this is $O(kb\log(2+\lambda))$. A node with $|R_\nu|\le\lambda$ rows gives rectangles of total perimeter at most $|R_\nu|\lceil|C_\nu|/\lambda\rceil+|C_\nu|\le|R_\nu|+2|C_\nu|$. The preprocessing stores, for every target $v$, block $\beta$ and position in $\Fan(v)$, the next and the previous primitive edge of $\beta$ in contour order, and the band endpoints of every column, in $O(b^2)$ time. Then every padded interval and every segment costs $O(1)$, and one scan of the columns in order, appending each column to the lists of the nodes it uses, builds all rectangles in time proportional to their perimeter.

(c) A retained cell is an entry of a block, that is, an edge of $\widehat G$. Let $m$ be the midpoint of $(a,a')$ and $u\to v$ an edge of $\pi_m(v')$ for some $v'$; it is $e_m(v)$ by Definition~\ref{def:pa-admissible}(ii). By Lemma~\ref{lem:pa-sectors}(a) it lies in $\Sec_v(a,a')$, so its tail $u$ is a selected tail of its block, lies in the padded interval, and the cell $(u,v)$ lies in one band of column $v$; hence it is retained.
\end{proof}

Consequently Dijkstra's algorithm from $m$ restricted to the retained cells of its gap computes the keys of $m$ in the whole instance: the restricted graph is a subgraph of $\widehat G$, so no key is too small, and it contains every designated walk from $m$, so no key is too large. Every entry of a rectangle is read in $O(1)$ time: two index lookups and one lookup in a child table, plus the price shifts.
\subsection{Rectangle minima and the true next vertex}\label{sec:pa-delivery}

For each rectangle of Lemma~\ref{lem:pa-rectangles} we use the closest-pair structure described by Karczmarz~\cite[Sections~3.2 and~5]{Kar23}. We verify below that its operations work for our tuple weights. For a full Monge matrix $M$ with rows $u$ and columns $y$, let $M''(u,y)\coloneqq M(u,y)+\alpha(u)+\beta(y)$, where the column offsets $\beta$ are known in advance and the row offset $\alpha(u)$ is revealed when $u$ is \emph{activated}. $M''$ is again Monge, because offsets cancel in every $2\times2$ submatrix.

\begin{lemma}[Closest pairs in a full Monge matrix]\label{lem:pa-heap}
Let $M$ be a full Monge $r\times c$ matrix with entries in a lexicographically ordered group $\mathbb R\times\mathbb Z^{k'}$, each available in $O(1)$ time. A deterministic structure starts with no active row and all columns live, supports the activation of a row with its offset and the deletion of a live column, and after each operation reports a minimum entry of $M''$ over the active rows and live columns, with its row and column, or reports that no such entry exists. Construction and any sequence of at most $r$ activations and $c$ deletions cost $O((r+c)\log^3(2+r+c))$ time in total.
\end{lemma}

\begin{proof}[Source and verification]
This is the structure sketched in the proof of~\cite[Lemma~5.1]{Kar23} (in Section~5 there), a variant of the Monge heap of Fakcharoenphol and Rao~\cite{FR06}. It keeps, in a balanced search tree, a monotone sequence of triples (row, first column, last column) such that each live column lies in exactly one triple whose row attains the minimum of that column, together with the minimum of each such row over the live columns of its triple, and the least of these values. A deletion re-evaluates one triple. An activation finds by binary search, using the Monge property, the interval of columns in which the new row is minimal; this set is an interval whatever the activation order, because for an active row $u$ above (below) the new row $s$, the columns where $s$ is smaller form a suffix (prefix), by the Monge inequality. It inserts one triple, deletes the covered triples (paid by their insertion) and re-evaluates at most two neighbours. The row minima over live columns are answered by the dynamic structure of Mozes, Nussbaum and Weimann~\cite[Lemma~1]{MNW18}, built on the matrix with the column offsets in $O(m\log m)$ time, $m\coloneqq\max(r,c)$: it deactivates a column in $O(\log^3m)$ time and reports the minimum of a row over a range of active columns in $O(\log^2m)$ time; its proof uses only a binary tree of transition breakpoints and binary search. To apply the square-matrix statement, repeat the last row or column to obtain an $m\times m$ matrix, and restrict operations to the original rows and columns. The repeated entries are accessed through the original matrix. An empty set of active rows or live columns is detected by counters. Every activation thus costs $O(\log^2m)$ for the binary search and amortized $O(\log^2m)$ for re-evaluations, every deletion $O(\log^3m)$, which gives the bound. Everything is deterministic: we use the dynamic variant of~\cite[Lemma~1]{MNW18}, not its faster decremental variant, which relies on hashing. Only additions and comparisons of entries are used, so the bound holds for tuples.
\end{proof}

\paragraph{Offers.} Consider one gap at one depth, its midpoint $m$, and the rectangles of the gap. An entry $(u,y)$ of a rectangle is compared by the extended tuple $\bigl(\paVec_\psi(u\to y),\ \text{identifier of }y,\ \varpi(u\to y)\bigr)$; the identifier is a column offset and the tail priority a row offset, so the rectangle stays Monge. When a vertex $x$ is \emph{settled} with key $\delta_m(x)$, its column is deleted in every rectangle that contains it, and its row is activated with offset $\delta_m(x)$ in every rectangle that contains it. After all these updates, and before the next vertex is settled, every rectangle whose reported minimum has changed \emph{offers} it: if the minimum is $\delta_m(u)+\paVec_\psi(u\to y)$ at the entry $(u,y)$, and $y$ is not settled, then the offer replaces the current best offer of $y$ when it is smaller in the order (value, tail priority). The \emph{tentative key} of an unsettled vertex is the value of its best offer, or $+\infty$ if it has received none. A buffer stores the best offer until the vertex enters the heap. The midpoint $m$ is settled first with key $0$ and has no incoming offer.

\begin{lemma}[Rectangle minima deliver the true next vertex]\label{lem:pa-delivery}
Assume that the vertices $x_1=m,x_2,\dots,x_{j-1}$ have been settled, that they are the first $j-1$ vertices of the settlement order of $m$, each with its key $\delta_m(x_i)$, and that all updates and offers caused by their settlement have been made. Then every unsettled vertex $y$ has tentative key $\succeq\delta_m(y)$, and the $j$-th vertex $v^*$ of the settlement order has tentative key exactly $\delta_m(v^*)$. Hence the least tentative key over the unsettled vertices, with ties broken by identifiers, is attained by $v^*$ and equals the least key over all edges from settled to unsettled vertices; the extraction sequence and the keys are those of Dijkstra's algorithm with the fixed tie rule. The best offer $e^*$ of $v^*$ is an edge tight for $m$, and $\epsilon(e^*)=e_m(v^*)$. At one depth with $k$ gaps, the work of all closest-pair structures, including the offers, is $O(kb\log^4(2+\lambda))$.
\end{lemma}

\begin{proof}
Every offer to $y$ is $\delta_m(u)+\paVec_\psi(u\to y)$ for a settled $u$ and an edge $u\to y$ of $\widehat G$, the reduced tuple of a real walk from $m$, so it is $\succeq\delta_m(y)$. Let $u\to v^*$ be the last edge $e_m(v^*)$ of $\pi_m(v^*)$. Its tail satisfies $\delta_m(u)\prec\delta_m(v^*)$, because the edge has positive reduced tuple (Definition~\ref{def:pa-admissible}(i)); so $u$ precedes $v^*$ and is settled. By Lemma~\ref{lem:pa-rectangles}(c) the edge is a retained cell, in some rectangle $Q$, where row $u$ is active and column $v^*$ is live. Let $(u',y)$ be the minimum reported by $Q$ after its last change. Comparing extended tuples, $\bigl(\delta_m(u')+\paVec_\psi(u'\to y),\ y\bigr)$ is at most $\bigl(\delta_m(v^*),\ v^*\bigr)$ in the order (value, identifier). If $y\ne v^*$, then the identifiers differ, so $(\delta_m(y),y)\preceq(\delta_m(u')+\paVec_\psi(u'\to y),y)\prec(\delta_m(v^*),v^*)$ with $y$ unsettled, contradicting the choice of $v^*$. Therefore $y=v^*$ and the minimum of $Q$ has value exactly $\delta_m(v^*)$; it is a tight edge into $v^*$ whose tail priority is at most that of $u\to v^*$. This minimum was offered when it became the reported minimum of $Q$, at the settlement of some $x_i$, $i<j$, and the best offer of $v^*$ can only have improved since. So the tentative key of $v^*$ is $\delta_m(v^*)$, and its best offer $e^*$ is a tight edge (its value equals $\delta_m(v^*)$) whose tail priority is at most that of $e_m(v^*)$, hence equal to it by Definition~\ref{def:pa-admissible}(vi); the same condition gives $\epsilon(e^*)=e_m(v^*)$. Every other unsettled $y$ has $(\text{tentative key},y)\succeq(\delta_m(y),y)\succ(\delta_m(v^*),v^*)$.

For the cost, every row and every column of a rectangle is activated or deleted at most once, because a vertex is settled once; so by Lemma~\ref{lem:pa-heap} a rectangle with $r,c\le\lambda$ costs $O((r+c)\log^3(2+\lambda))$, and it makes at most one offer per operation, each handled in $O(1)$ time. The perimeter bound of Lemma~\ref{lem:pa-rectangles}(b) gives $O(kb\log(2+\lambda)\log^3(2+\lambda))$ per depth.
\end{proof}

The order of the updates matters. If the rectangles were updated lazily, or if a rectangle did not offer again after a column deletion, a vertex could be extracted with a key that is too large: the entry that would deliver its true key may sit in a rectangle whose minimum is still attained at a settled column. The identifier in the extended tuple is equally necessary: a rectangle whose two smallest entries tie in value must report the one whose head comes first in the settlement order, since otherwise its offer goes to a vertex that is not the next one. For the child merge, all tail priorities are zero and $\epsilon$ reads the last boundary predecessor stored in the child summary, or, in the reverse orientation, the first boundary successor obtained from the stored marked forward trees, so the winning offer gives the last primitive edge even when its expansion passes through earlier vertices of $B_R$.
\subsection{Correctness and cost of one merge}\label{sec:pa-merge-cost}

We now sum the search costs over the depths of the bisection and show how to recover the entries of the parent table.

\begin{lemma}[Rows of one merge]\label{lem:pa-rows}
\begin{enumerate}
\item[(a)] For the child merge at an internal node of $\paTr$, in either orientation, and for a disk table with nested connectors (admissible merge instances on $b$ vertices by Lemma~\ref{lem:pa-childmerge} and Lemma~\ref{lem:pb-disk}), with $N_F\le b$ roots on one query face, Algorithm~\ref{alg:pa-mergerows} computes, for every root $o$, the keys $\delta_o(v)$ of all $v\in B$, the settlement order, the last edges $e_o(v)$ for $v\ne o$, and the least-path tree formed by them, in $O(b^2)$ time in addition to the preprocessing that Lemma~\ref{lem:pb-loops} requires for the instance.
\item[(b)] Let $R$ be an internal node of $\paTr$ and $\psi_R$ a price on $B_R$ under which all table edges of $R_1$ and $R_2$ have nonnegative reduced first coordinates. Running Algorithm~\ref{alg:pa-mergerows} on the child merge for every hole of $R$ that carries vertices of $\partial R$, in both orientations, and assembling the results yields items (a)--(e) and (g) of the summary of $R$ (Section~\ref{sec:pa-fans}) in $O(|R|+b_R^2)$ time.
\item[(c)] For the disk table with nested connectors on $q$ vertices of Section~\ref{sec:pb-nested}, given the verification there that it is an admissible merge instance, the time is $O(q^2)$ plus the preprocessing of Lemma~\ref{lem:pb-loops} for that table.
\end{enumerate}
\end{lemma}

\begin{proof}
(a) \emph{Correctness.} Line~\ref{ln:pa-a3-stubs} fixes the data of Definition~\ref{def:pa-admissible}. A direct search (lines~\ref{ln:pa-a3-small} and~\ref{ln:pa-a3-anchors}) is Dijkstra's algorithm with positive reduced tuples (Definition~\ref{def:pa-admissible}(i)); keeping for every vertex other than $o$ its best incoming offer in the order (value, tail priority), the winning edge is tight of least tail priority, so $\epsilon$ of it is $e_o(v)$ by condition~(vi). Assume that the two ends $a,a'$ of a gap processed at line~\ref{ln:pa-a3-gap} have been searched correctly; this holds for $o_1$ and $o_{\lfloor N_F/2\rfloor+1}$ and, by induction over the depths, for every earlier midpoint. Then line~\ref{ln:pa-a3-sectors} computes sectors that contain $e_o(v)$ for every inner root $o$ (Lemma~\ref{lem:pa-sectors}(a)), and lines~\ref{ln:pa-a3-pad} and~\ref{ln:pa-a3-rect} retain, in rectangles of the gap, every edge of every designated walk of the midpoint $m$, and only edges of $\widehat G$ (Lemma~\ref{lem:pa-rectangles}(c)). Line~\ref{ln:pa-a3-loops} computes the lower bounds $\ell(v)\le r_m(v)$ (Lemmas~\ref{lem:pb-rank} and~\ref{lem:pb-loops}). Line~\ref{ln:pa-a3-certified} settles the vertices in the settlement order of $m$ with their keys (Lemma~\ref{lem:pb-queue-correct}, whose proof is the argument of Lemma~\ref{lem:pa-delivery} restricted to the admitted vertices, with the other offers kept in buffers), and line~\ref{ln:pa-a3-record} records $e_m(v)=\epsilon(e^*)$ from the winning offer $e^*$ of each vertex $v\ne m$ (Lemma~\ref{lem:pa-delivery}). Every root is searched exactly once.

\emph{Cost.} Lines~\ref{ln:pa-a3-stubs}--\ref{ln:pa-a3-anchors} cost $O(b^2)$, since $\widehat G$ has $O(b^2)$ edges. The ranks and positions used in line~\ref{ln:pa-a3-sectors} and the successor arrays and band endpoints used in line~\ref{ln:pa-a3-pad} are prepared once in $O(b^2)$ time. At depth $j$ with $k=k_j$ gaps and $\lambda=\lceil b/k\rceil$: line~\ref{ln:pa-a3-sectors} costs $O(kb)$ (Lemma~\ref{lem:pa-sectors}(b)); line~\ref{ln:pa-a3-pad} costs $O(1)$ per gap, target and block, that is $O(kb)$; line~\ref{ln:pa-a3-rect} costs $O(kb\log(2+\lambda))$ (Lemma~\ref{lem:pa-rectangles}(b)); line~\ref{ln:pa-a3-loops} costs $O(b)$ per gap after the preprocessing (Lemmas~\ref{lem:pb-rank} and~\ref{lem:pb-loops}); line~\ref{ln:pa-a3-certified} costs $O(kb\log^4(2+\lambda))$ in the closest-pair structures and offers (Lemma~\ref{lem:pa-delivery}) and $O(kb\log(2+b/k))$ in the heap (Lemma~\ref{lem:pb-queue-cost}); lines~\ref{ln:pa-a3-record} and~\ref{ln:pa-a3-split} cost $O(b)$ per gap. As $\log(2+\lambda)\le\log(3+b/k)=O(\log(2+b/k))$, depth $j$ costs $O(k_jb\log^4(2+b/k_j))$. The bisection has $k_j\le\min(2^j,N_F)$ gaps at depth $j$ and none once $2^j>N_F$, so by the summation of Lemma~\ref{lem:pb-queue-cost}(c) for the fixed exponent $4$, all depths together cost $O(b^2)$. 

(b) \emph{Runs.} By Lemma~\ref{lem:pa-childmerge} each run is on an admissible instance on $b_R$ vertices. $R$ has at most twelve holes, so there are at most $24$ runs, each $O(b_R^2)$ by (a). \emph{Preprocessing.} The preprocessing per merge consists of the fans with their contour orders and the positions (Lemma~\ref{lem:pa-fans}(c)), the ranks, successor arrays and band endpoints, the first boundary successors of all off-diagonal child entries (one traversal of each stored marked forward tree of a child), the parent coordinates of all child entries (Lemma~\ref{lem:pa-cuts}, applied to the at most eleven basis cuts of $R$), and the preprocessing of Lemma~\ref{lem:pb-loops}, all in $O(|R|+b_R^2)$ time. \emph{Items (a) and (b).} The forward runs give, for every $x\in\partial R$, the keys of all $y\in B_R$, hence $d_R(x,y)=\delta_x(y)-(\psi_R(x)-\psi_R(y),0,0)$ for $y\in\partial R$ (item (a)). Along the least-path tree of $x$, summing the parent coordinates of its primitive edges gives the cut coordinates of all entries of row $x$, because $\rho_R(x,y)$ is the concatenation of the expansions of the tree path (item (b)); for $y\ne x$, the last vertex of $\partial R$ before $y$ on the tree path is $\mathrm{pred}_R(x,y)$. Both cost $O(b_R)$ per root. \emph{Items (d), (e) and (g).} The marked trees follow from Lemma~\ref{lem:pa-fans}(c) (item (d)); the sheets of every pair of holes of $R$ are cut coordinates corrected by a gradient (Section~\ref{sec:pa-tables}), and one scan of every row and column gives the band endpoints (item (e)); item (g) is fixed when $\paTr$ is built (Lemma~\ref{lem:pa-hierarchy}(b)).

(c) The table has $O(q^2)$ edges, and (a) applies with $b=q$.
\end{proof}

With Lemma~\ref{lem:pa-hierarchy}(d), the merges of all internal nodes cost $O(\sum_R(|R|+b_R^2))=O(n\log(n+2))$, provided that every merge receives its price $\psi_R$ within the same bound; this is Lemma~\ref{lem:pb-merge}.
\section{The rank certificate and the certified queue}\label{sec:pb-rank}

Algorithm~\ref{alg:pa-mergerows} computes the rows of a merge by bisecting the roots of each query face; the search from a midpoint $m$ of a gap runs on the short Monge matrices of Lemma~\ref{lem:pa-rectangles}, which bound the arcs it reads. We now bound the work of the priority queue by using lower bounds on settlement ranks to delay insertions. The settlement orders and least-path trees of the two anchors of the gap determine, for every target $v$, a lower bound $\ell(v)$ on the rank at which $m$ settles $v$ (Sections~\ref{sec:pb-cells}--\ref{sec:pb-loops}). A Dijkstra search that admits $v$ to its heap only from extraction $\ell(v)$ on still extracts the targets in the right order with their true keys, and the heaps of one depth hold few entries in total (Section~\ref{sec:pb-queue}). Example~\ref{ex:pb-queue} shows the certificate on a small instance.

\subsection{Two-site cells}\label{sec:pb-cells}

\paragraph{Setting.} Throughout this section $\widehat G$ is one of the two admissible merge instances of Section~\ref{sec:pa-anchors}: the child merge at an internal node $R$ of $\mathcal T$, in either orientation (Lemma~\ref{lem:pa-childmerge} and the paragraph after Algorithm~\ref{alg:pa-mergerows}), or a disk table with nested connectors (Lemma~\ref{lem:pb-disk}). Its query face $F$, query circle $\Gamma$, roots $o_1,\dots,o_{N_F}$, feasible price $\psi$, identifiers and tie rule are fixed for the whole sweep of $F$. Distances $d(x,y)$ are tuple distances, the price $\psi$ is extended by zeros on the trailing coordinates, and $d_\psi(x,y)\coloneqq d(x,y)+\psi(x)-\psi(y)$ is the reduced distance between targets. Tuples are added and compared lexicographically; they form an ordered abelian group. The \emph{targets} are the vertices of $\widehat G$, and $b$ denotes their number. In Section~\ref{sec:pa-merge}, $b$ is only an upper bound on this number; the bounds of this section do not decrease as $b$ grows, so they are applied there with that $b$. In both instances all distances between vertices are finite (Lemma~\ref{lem:pa-hierarchy}(e); in a disk table any two vertices are joined by a chord). Every target $v$ carries an identifier $\pbid(v)$, the same in all searches, matrices and heaps. By Definition~\ref{def:pa-admissible}(i), every edge of $\widehat G$, and hence every nonempty walk, has positive reduced tuple; this is the only property of cycle weights that this section uses.

\paragraph{The drawing.} Definition~\ref{def:pa-admissible} asks only that each tree $T^v$ be embeddable; this section uses one common drawing of each instance. In the child merge at a node $R$ of $\mathcal T$, the \emph{points} are the vertices of $R$, distances between points are tuple distances in $R$ (in the reverse orientation, in $R$ with every arc reversed), least paths are paths of the plane graph $R\subseteq G^+$, and a table edge is drawn as the embedded path for which it stands. In the disk table with nested connectors (Section~\ref{sec:pb-nested}), the points are the vertices, which lie on the boundary circle of a closed disk $\Delta_0$. A chord is drawn as a straight segment in $\Delta_0$ and a connector as an arc outside $\Delta_0$. Two chords may cross, but two chords that are tight for one feasible tuple potential do not cross (Lemma~\ref{lem:pb-disk}). In both instances every root $o$ has a private \emph{stub} $\sigma(o)$, an arc in $F$ from the \emph{tip} of $o$ on $\Gamma$ to $o$. The stubs are pairwise disjoint and meet the drawing of $\widehat G$ and $\Gamma$ only at their ends, and $\Gamma$ lies in the open face $F$, so it avoids the drawing of $\widehat G$. The \emph{query disk} $\Delta$ is the closed disk bounded by $\Gamma$ that contains the drawing of $\widehat G$ (Definition~\ref{def:pa-admissible}). We orient $\Gamma$ so that the query disk lies on its left, and number the roots in the order of their tips along $\Gamma$. As in Definition~\ref{def:pa-admissible}, orientations and winding numbers are taken in the plane obtained from the sphere by deleting a point beyond $\Gamma$: for a closed $1$-chain $Z$ and a point $p$ not on $Z$, $\pbwind(Z,p)$ is the winding number of $Z$ about $p$ in that plane. Hence for every closed $1$-chain $Z$ in the query disk, $\pbwind(Z,\cdot)=0$ beyond $\Gamma$, $\pbwind(\Gamma,p)=1$ for every point $p$ of the query disk not on $\Gamma$, and $\pbwind(Z,\cdot)$ changes by $+c$ where a curve of $Z$ of multiplicity $c$ is crossed from its right to its left. When $F$ is a bounded face of the plane drawing of $G^+$, these are not the planar winding numbers of that drawing.

\paragraph{Settlement orders.} For a point $x$ and a target $v$ let $\pbkey_x(v)\coloneqq d(x,v)-\psi(v)$ (the price enters only at $v$, because a point need not lie in $B$, where $\psi$ is defined), with $\pbkey_x(v)\coloneqq+\infty$ if $x$ does not reach $v$. A target $u$ \emph{precedes} a target $v\ne u$ at $x$ if $(\pbkey_x(u),\pbid(u))<(\pbkey_x(v),\pbid(v))$ lexicographically. For each point this is a total order on the targets. For a root $o$ it is the \emph{settlement order} of $o$. Since $d_\psi(o,v)=\pbkey_o(v)+\psi(o)$, it is the order in which Dijkstra's algorithm from $o$ with reduced weights extracts the targets when ties are broken by identifiers. So $(\pbkey_o(v),\pbid(v))$ differs only by the constant $\psi(o)$ in its first component from the key $(\delta_o(v),\pbid(v))$ of Definition~\ref{def:pa-admissible}(i), which is also the key with which $v$ is extracted from the heaps of Section~\ref{sec:pb-queue}; all three order the targets in the same way. We write $r_o(v)\in\{1,\dots,b\}$ for the one-based rank of $v$ in it. A root $o$ has $r_o(o)=1$, because every other target has positive reduced distance from $o$. For a point $x$ and a target $u$, $\rho(x,u)$ denotes the least $x$--$u$ path; it is unique and its subpaths are least paths, by Lemma~\ref{lem:pa-preferred} in the child merge, where $\rho(x,u)=\rho_R(x,u)$ in the forward orientation and $\rho(x,u)$ is the reversal of $\rho_R(u,x)$ in the reverse orientation, and by Lemma~\ref{lem:pb-disk}(a) in a disk table. For a root $o$, the designated walk $\pi_o(u)$ of Definition~\ref{def:pa-admissible}(ii) is $\rho(o,u)$, split at its vertices in $B_R$ in the child merge (condition~(ii) in the proof of Lemma~\ref{lem:pa-childmerge}), and for $u\ne o$ its last edge is $e_o(u)$.

For a plane digraph, such as the piece $R$ of the child merge, the proofs of Sections~\ref{sec:pb-cells} and~\ref{sec:pb-loops-bound} use only a common plane drawing with the query face, the stubs and the query circle, unique least paths whose subpaths are least, and positive reduced tuples of nonempty walks between targets; the disk table uses Lemma~\ref{lem:pb-disk}(b) in place of planarity. They therefore hold for every plane digraph with these properties, also when the targets are only some of the vertices, every root reaches every target, and ranks are counted among the targets. Section~\ref{sec:pb-queue} remains valid in this setting provided that every edge of a designated walk $\pi_m(v)$ to a target $v$ is a cell of a matrix of the gap, an explicit arc counting as a $1\times1$ matrix; that every vertex other than $m$ that is a column of a matrix of the gap is a target; and that a root $m$ that is not a target is settled with key $0$ before the first extraction. Then every vertex other than $m$ of such a walk is a target, and no live column outside the targets can hide the cell that delivers the next target; these are the facts that the proof of Lemma~\ref{lem:pb-queue-correct} uses. The three conditions hold in the child merge, where every edge of $\widehat G$ joins two vertices of $B_R$, the set of targets, and every root lies in $\partial R\subseteq B_R$ (Lemma~\ref{lem:pa-hierarchy}(c)), and in a disk table, where every vertex is a target; in both instances the first condition is Lemma~\ref{lem:pa-rectangles}(c). Example~\ref{ex:pb-queue} is such an instance: its roots are sources only, and its non-targets are the roots, which no arc enters, so with every arc as its own $1\times1$ matrix every column is a target, and its search first settles $m$ with key $0$.

We first compare just two targets. As the root moves around the query circle, we show that their relative order changes at most twice. Summing over target pairs then bounds the total number of reversals.

\begin{lemma}[Two-site cells]\label{lem:pb-cells}
Let $u\ne v$ be targets, let $U$ be the set of points at which $u$ precedes $v$, and let $V$ be the set of the other points.
\begin{enumerate}
\item[(a)] If $x\in U$ reaches $u$, every point of $\rho(x,u)$ lies in $U$. If $x\in V$ reaches $v$, every point of $\rho(x,v)$ lies in $V$.
\item[(b)] For $x\in U$ and $y\in V$, the drawings of $\rho(x,u)$ and $\rho(y,v)$ are disjoint.
\item[(c)] The roots at which $u$ precedes $v$ form a cyclic interval of $o_1,\dots,o_{N_F}$.
\item[(d)] Let $a_1,\dots,a_k$, $k\ge2$, be roots in cyclic order and $a_{k+1}\coloneqq a_1$. Then $\sum_{i=1}^{k}\inv(r_{a_i},r_{a_{i+1}})\le 2\binom b2$, where $\inv(r,r')$ is the number of pairs of targets that $r$ and $r'$ order differently.
\end{enumerate}
\end{lemma}

\begin{proof}
(a) Let $x\in U$ and let $y$ be a point of $\rho(x,u)$. The subpath of $\rho(x,u)$ from $x$ to $y$ is a least path, so $d(x,u)=d(x,y)+d(y,u)$. The triangle inequality gives $d(x,v)\le d(x,y)+d(y,v)$. Hence
\[
\pbkey_y(u)-\pbkey_y(v)\;\le\;\pbkey_x(u)-\pbkey_x(v)\;\le\;0 .
\]
If $\pbkey_y(u)=\pbkey_y(v)$, both inequalities are equalities, so $\pbkey_x(u)=\pbkey_x(v)$, and $x\in U$ forces $\pbid(u)<\pbid(v)$. In either case $u$ precedes $v$ at $y$. The statement for $V$ is symmetric.

(b) By (a), the points of $\rho(x,u)$ lie in $U$ and those of $\rho(y,v)$ lie in $V$, so the two paths have no common point. In the child merge they are paths of the plane graph $R$, so their drawings are disjoint. In the disk table, a connector meets a chord or another connector only at a common end, so it remains to show that no chord of $\rho(x,u)$ crosses a chord of $\rho(y,v)$. Put $\varphi(w)\coloneqq\min\{\pbkey_w(u),\pbkey_w(v)\}$ for every vertex $w$. Every arc $w\to w'$ of tuple weight $c$ satisfies $\varphi(w)\le c+\varphi(w')$. If $w\to w'$ lies on $\rho(x,u)$, then $w,w'\in U$ by (a), so $\varphi(w)=\pbkey_w(u)=c+\pbkey_{w'}(u)=c+\varphi(w')$. The same holds on $\rho(y,v)$ with $v$ in place of $u$. So all arcs of both paths are tight for the feasible tuple potential $-\varphi$, and by Lemma~\ref{lem:pb-disk}(b) no chord of one path crosses a chord of the other.

(c) If roots $o,o',o'',o'''$ alternate between $U$ and $V$ around $\Gamma$, join $o,o''$ through their paths to $u$ and their private stubs, and similarly join $o',o'''$ through $v$. These are connected subsets of the query disk, disjoint by~(b), and each meets $\Gamma$ only at its two tips. The first contains a simple arc between its tips that separates the other two tips. The second cannot connect those tips while avoiding that arc. This contradiction rules out alternation, so the roots in $U$ form a cyclic interval.

(d) Fix two targets. By (c), the anchors $a_i$ at which the first precedes the second form a cyclic interval of $a_1,\dots,a_k$. So the two targets are ordered differently at $a_i$ and $a_{i+1}$ for at most two indices $i$. Summing over the $\binom b2$ pairs gives the bound.
\end{proof}

The sets $U$ and $V$ are the two cells of the additively weighted Voronoi diagram, in the reversed instance, of the sites $u$ and $v$ with weights $-\psi(u)$ and $-\psi(v)$. That such cells are connected is the principle behind \cite[Section~2, Lemma~2.1]{GKMSW}, which assumes unique shortest paths and nonnegative lengths. Part~(a) is the version with the fixed identifiers as the final tie rule, and part~(b) is the form of planarity that the disk table needs.

\subsection{Gap loops and the rank bound}\label{sec:pb-loops-bound}

Fix two distinct roots $a,a'$, the anchors of the gap $(a,a')$, that is, its two ends. In Algorithm~\ref{alg:pa-mergerows} the anchors of a gap are its ends at any depth; the two roots searched first (Section~\ref{sec:pa-anchors}) are the anchors of the gaps of depth~$1$. As in Section~\ref{sec:pa-anchors}, the roots strictly after $a$ and strictly before $a'$ along $\Gamma$ are the \emph{inner roots} of the \emph{gap} $(a,a')$; in set expressions such as $\{a\}\cup(a,a')$ the symbol $(a,a')$ denotes the set of these roots, without $a$ and $a'$. Let $\gamma(a,a')$ be the arc of $\Gamma$ from the tip of $a$ to the tip of $a'$ in the orientation of $\Gamma$; it contains the tips of the inner roots and no other tip besides its two ends.

\paragraph{Loops.} Let $u$ be a target, and let $z_u$ be the first point of $\rho(a,u)$ that lies on $\rho(a',u)$. From $z_u$ on, both paths follow $\rho(z_u,u)$, by subpath consistency. Consequently $z_u$ is also the first point of $\rho(a',u)$ that lies on $\rho(a,u)$. The \emph{arms} are the parts of the two paths before $z_u$; they meet only at $z_u$. In the disk table all their arcs are tight for the feasible tuple potential $-\pbkey_\cdot(u)$, so by Lemma~\ref{lem:pb-disk}(b) no two of their chords cross. The \emph{loop} $\Lambda_u(a,a')$ is the closed curve that follows $\gamma(a,a')$, then $\sigma(a')$ to $a'$, then the arm of $a'$ to $z_u$, then the arm of $a$ backwards to $a$, and finally $\sigma(a)$ backwards to the tip of $a$. It is a simple closed curve in the query disk that meets $\Gamma$ exactly in $\gamma(a,a')$. The points beyond $\Gamma$ form a connected set that avoids $\Lambda_u(a,a')$. The other component of the complement of $\Lambda_u(a,a')$ is the \emph{gap side} $D_u(a,a')$; it lies in the query disk. Because the query disk lies on the left of $\gamma(a,a')$, the winding number of $\Lambda_u(a,a')$ is $1$ at every point of $D_u(a,a')$ and $0$ at every point of the other side. Figure~\ref{fig:pb-queue} in Section~\ref{sec:pb-example} shows the gap sides of the loops of a small instance.

\paragraph{Probes.} A \emph{probe} of a target $v$ is a point $\hat v$ in the interior of the query disk, off the drawing of $\widehat G$, the stubs and $\Gamma$, together with an arc from $\hat v$ to $v$ that meets the drawing, the stubs and $\Gamma$ only at $v$. The probes are fixed once for the whole sweep of $F$; Section~\ref{sec:pb-loops} chooses their positions. For a gap $(a,a')$ and a target $v$ we put
\[
\nu(v)\coloneqq\bigl|\{u:\ \hat v\in D_u(a,a')\}\bigr| ,
\]
where $u$ ranges over all targets, $v$ included.

We next bound the loop counts over an entire depth of the bisection. For a fixed target, each probe lies inside exactly one of the loops from consecutive gaps.

\begin{lemma}[Loops of consecutive gaps]\label{lem:pb-partition}
(a) For every target $u$, the loop $\Lambda_u(a,a')$ equals, as a $1$-chain, $\gamma(a,a')+\sigma(a')+\rho(a',u)-\rho(a,u)-\sigma(a)$.
(b) Let $a_1,\dots,a_k$, $k\ge2$, be roots in cyclic order, $a_{k+1}\coloneqq a_1$, and let $\nu_i$ be the loop counts of the gap $(a_i,a_{i+1})$. For every target $u$, every probe lies in $D_u(a_i,a_{i+1})$ for exactly one $i$. Hence $\sum_{i=1}^{k}\nu_i(v)=b$ for every target $v$, and $\sum_i\sum_v\nu_i(v)=b^2$.
\end{lemma}

\begin{proof}
Fix targets $u$ and $v$ and write $\Lambda_i\coloneqq\Lambda_u(a_i,a_{i+1})$. As a $1$-chain, $\Lambda_i$ equals $\gamma(a_i,a_{i+1})+\sigma(a_{i+1})+\rho(a_{i+1},u)-\rho(a_i,u)-\sigma(a_i)$, because the common suffix of the two paths cancels. Summing over $i$, the stubs and paths telescope and the arcs $\gamma(a_i,a_{i+1})$ add up to $\Gamma$. Winding numbers add, and $\hat v$ lies inside the query disk and on none of the curves, so $\sum_i\pbwind(\Lambda_i,\hat v)=\pbwind(\Gamma,\hat v)=1$. Each term is $0$ or $1$, so $\hat v$ lies in exactly one of the sets $D_u(a_i,a_{i+1})$. Summing over the $b$ targets $u$ gives $\sum_i\nu_i(v)=b$.
\end{proof}

We first show where a target must lie if it overtakes another target between the two anchors.

\begin{lemma}[Gap lemma]\label{lem:pb-gap}
Let $a,a'$ be anchors, let $m$ be an inner root of the gap $(a,a')$, and let $u\ne v$ be targets. If $u$ precedes $v$ in the settlement orders of $a$ and of $a'$ but not in that of $m$, then $\hat v\in D_u(a,a')$.
\end{lemma}

\begin{proof}
Let $U,V$ be the cells of Lemma~\ref{lem:pb-cells}. The anchors lie in $U$ and $m$ in $V$. Also $v\in V$, since $d_\psi(v,u)>0$. By parts~(a),(b) of that lemma, the two arms to $u$ lie in $U$ and their drawings are disjoint from $\rho(m,v)$.

Consequently $K\coloneqq\sigma(m)\cup\rho(m,v)$ meets $\Lambda_u(a,a')$ only at the tip of $m$, in the interior of $\gamma(a,a')$: the stubs are disjoint and otherwise avoid the drawing. The stub enters the query disk on the gap side. Since $K$ minus its tip is connected and avoids the loop, it stays on that side, so $v\in D_u(a,a')$. Finally, the probe arc from $\hat v$ to $v$ avoids the drawing, stubs and $\Gamma$ except at $v$, which is off the loop; hence $\hat v$ lies on the same side.
\end{proof}

We count the possible reversals to obtain a lower bound on the settlement rank of each target.

\begin{lemma}[Rank certificate]\label{lem:pb-rank}
Let $a,a'$ be anchors and let $m$ be an inner root of the gap $(a,a')$. For a target $v$ put $\underline r(v)\coloneqq\min\{r_a(v),r_{a'}(v)\}$, and for $t=1,\dots,b$ put $C(t)\coloneqq|\{x:\ r_a(x)<t\le r_{a'}(x)\}|$. Then
\[
r_m(v)\;\ge\;\ell(v)\coloneqq\max\{1,\ \underline r(v)-C(\underline r(v))-\nu(v)\}\qquad\text{for every target }v .
\]
Moreover $\sum_v\bigl(r_m(v)-\ell(v)\bigr)\le 3\inv(r_a,r_{a'})+\sum_v\nu(v)$. All values $C(t)$ of one gap are computed in $O(b)$ time.
\end{lemma}

\begin{proof}
Fix $v$ and write $t\coloneqq\underline r(v)$. Let $X\coloneqq\{x:\ r_a(x)<t\}$; then $|X|=t-1$ and $v\notin X$. Exactly $C(t)$ targets of $X$ satisfy $r_{a'}(x)\ge t$. Every other target $x$ of $X$ satisfies $r_a(x)<t\le r_a(v)$ and $r_{a'}(x)<t\le r_{a'}(v)$, so it precedes $v$ at both anchors. If such an $x$ does not precede $v$ at $m$, then $\hat v\in D_x(a,a')$ by Lemma~\ref{lem:pb-gap}, and $x$ is counted in $\nu(v)$. Hence at least $t-1-C(t)-\nu(v)$ targets precede $v$ at $m$, and $r_m(v)\ge t-C(t)-\nu(v)$. Together with $r_m(v)\ge1$ this gives $r_m(v)\ge\ell(v)$.

For the sum, $r_m(v)-\ell(v)\le r_m(v)-\underline r(v)+C(\underline r(v))+\nu(v)$. Both $r_m$ and $r_a$ are permutations of $\{1,\dots,b\}$, so $\sum_v r_m(v)=\sum_v r_a(v)$ and
\[
\sum_v\bigl(r_m(v)-\underline r(v)\bigr)=\sum_v\max\{0,\ r_a(v)-r_{a'}(v)\}=\tfrac12\pbfr ,
\]
where $\pbfr\coloneqq\sum_v|r_a(v)-r_{a'}(v)|$ is Spearman's footrule and the last equality holds because $\sum_v(r_a(v)-r_{a'}(v))=0$. Each value $t$ equals $\underline r(v)$ for at most two targets, namely the targets of rank $t$ at $a$ and at $a'$. Hence
\[
\sum_v C(\underline r(v))\;\le\;2\sum_{t}C(t)\;=\;2\sum_x\max\{0,\ r_{a'}(x)-r_a(x)\}\;=\;\pbfr .
\]
Finally $\pbfr\le2\inv(r_a,r_{a'})$: an exchange of two adjacent elements changes $\pbfr$ by at most $2$, and $r_{a'}$ arises from $r_a$ by $\inv(r_a,r_{a'})$ such exchanges. Altogether $\sum_v(r_m(v)-\ell(v))\le\frac32\pbfr+\sum_v\nu(v)\le3\inv(r_a,r_{a'})+\sum_v\nu(v)$.

To compute $C$, start from an array of zeros indexed by $1,\dots,b+1$. For every target $x$ with $r_a(x)<r_{a'}(x)$, add $1$ at index $r_a(x)+1$ and $-1$ at index $r_{a'}(x)+1$. The prefix sums are $C(1),\dots,C(b)$.
\end{proof}

By Lemmas~\ref{lem:pb-cells}(d) and~\ref{lem:pb-partition}(b), the gaps of one depth satisfy $\sum_{\text{gaps}}\sum_v(r_m(v)-\ell(v))\le3b(b-1)+b^2$. The midpoint itself has $\ell(m)\le r_m(m)=1$, so it is admitted at the first extraction.

\subsection{Example: a certified queue}\label{sec:pb-example}

\begin{figure}[htbp]
\centering
\BeginAccSupp{method=escape,Alt={Weighted directed graph with three roots and marked probes. Only the probe at x zero lies inside the region that permits overtaking. See the caption.}}%
\setlength{\unitlength}{0.7cm}
\begin{picture}(11.4,8.2)(-1.6,-2.1)
\put(-1,-1.5){\line(0,1){7.5}}
\put(9,-1.5){\line(0,1){7.5}}
\put(-1,6){\line(1,0){10}}
\put(-1,-1.5){\line(1,0){1}}
\put(8,-1.5){\line(1,0){1}}
{\linethickness{1.4pt}\put(0,-1.5){\line(1,0){8}}}
\put(9.2,2.4){$\Gamma$}
\put(3.2,-1.95){\makebox(0,0)[l]{$\gamma(a,a')$}}
\multiput(0,-0.1)(0,-0.2){7}{\line(0,-1){0.1}}
\multiput(4,-0.1)(0,-0.2){7}{\line(0,-1){0.1}}
\multiput(8,-0.1)(0,-0.2){7}{\line(0,-1){0.1}}
\put(0,0){\circle*{0.16}}
\put(4,0){\circle*{0.16}}
\put(8,0){\circle*{0.16}}
\put(4,1){\circle*{0.16}}
\put(4,2){\circle*{0.16}}
\put(4,3){\circle*{0.16}}
\put(4,4){\circle*{0.16}}
\put(4,5){\circle*{0.16}}
\put(6,2){\circle*{0.16}}
\put(0,0){\line(2,1){4}}
\put(1.1,0.55){\vector(2,1){1}}
\put(8,0){\line(-2,1){4}}
\put(6.9,0.55){\vector(-2,1){1}}
\put(4,0){\vector(0,1){1}}
\put(3.9,1.08){\vector(0,1){0.84}}
\put(4.1,1.92){\vector(0,-1){0.84}}
\put(4,2){\vector(0,1){1}}
\put(4,3){\vector(0,1){1}}
\put(4,4){\vector(0,1){1}}
\put(4,2){\line(1,0){2}}
\put(4.8,2){\vector(1,0){0.4}}
\put(8,0){\line(-1,1){2}}
\put(7.6,0.4){\vector(-1,1){0.8}}
\put(-0.25,0.05){\makebox(0,0)[r]{$a$}}
\put(4.25,-0.3){\makebox(0,0)[l]{$m$}}
\put(8.25,0.05){\makebox(0,0)[l]{$a'$}}
\put(4.25,0.75){\makebox(0,0)[l]{$x_0$}}
\put(4.2,2.3){\makebox(0,0)[l]{$x_1$}}
\put(4.2,3.15){\makebox(0,0)[l]{$x_2$}}
\put(4.2,4.15){\makebox(0,0)[l]{$x_3$}}
\put(4.2,5.15){\makebox(0,0)[l]{$x_4$}}
\put(6.2,2.35){\makebox(0,0)[l]{$z$}}
\put(1.55,1.15){\makebox(0,0)[r]{\small$2$}}
\put(6.4,0.45){\makebox(0,0)[r]{\small$2$}}
\put(4.12,0.45){\makebox(0,0)[l]{\small$1$}}
\put(3.75,1.5){\makebox(0,0)[r]{\small$3$}}
\put(4.25,1.5){\makebox(0,0)[l]{\small$5$}}
\put(4.12,2.65){\makebox(0,0)[l]{\small$1$}}
\put(4.12,3.6){\makebox(0,0)[l]{\small$1$}}
\put(4.12,4.6){\makebox(0,0)[l]{\small$1$}}
\put(5.0,2.25){\makebox(0,0)[l]{\small$4$}}
\put(7.15,1.05){\makebox(0,0)[l]{\small$1$}}
\put(3.75,1){\circle{0.14}}
\put(3.75,2.15){\circle{0.14}}
\put(3.75,3){\circle{0.14}}
\put(3.75,4){\circle{0.14}}
\put(3.75,5){\circle{0.14}}
\put(6,2.3){\circle{0.14}}
\put(3.6,0.95){\makebox(0,0)[r]{\small$\hat x_0$}}
\put(1.6,-0.8){\makebox(0,0)[l]{$\Theta$}}
\put(5.9,1.5){\makebox(0,0){\footnotesize$\Delta_z$}}
\end{picture}\EndAccSupp{}%
\caption{The instance of Example~\ref{ex:pb-queue}. The roots $a,m,a'$ have dashed stubs to the query circle $\Gamma$, drawn as a rectangle whose thick part is $\gamma(a,a')$. Arc weights are written next to the arcs; the edge between $x_0$ and $x_1$ carries weight $3$ upwards and $5$ downwards. The open circles are the probes. For $u\in\{x_0,\dots,x_4\}$ the gap side $D_u(a,a')$ is the region $\Theta$ below the arcs $ax_1$ and $a'x_1$; for $u=z$ it also contains the bounded face $\Delta_z=x_1za'$. Only the probe of $x_0$ lies in $\Theta$, so only $x_0$ may overtake targets that both anchors settle before it.}\label{fig:pb-queue}
\end{figure}
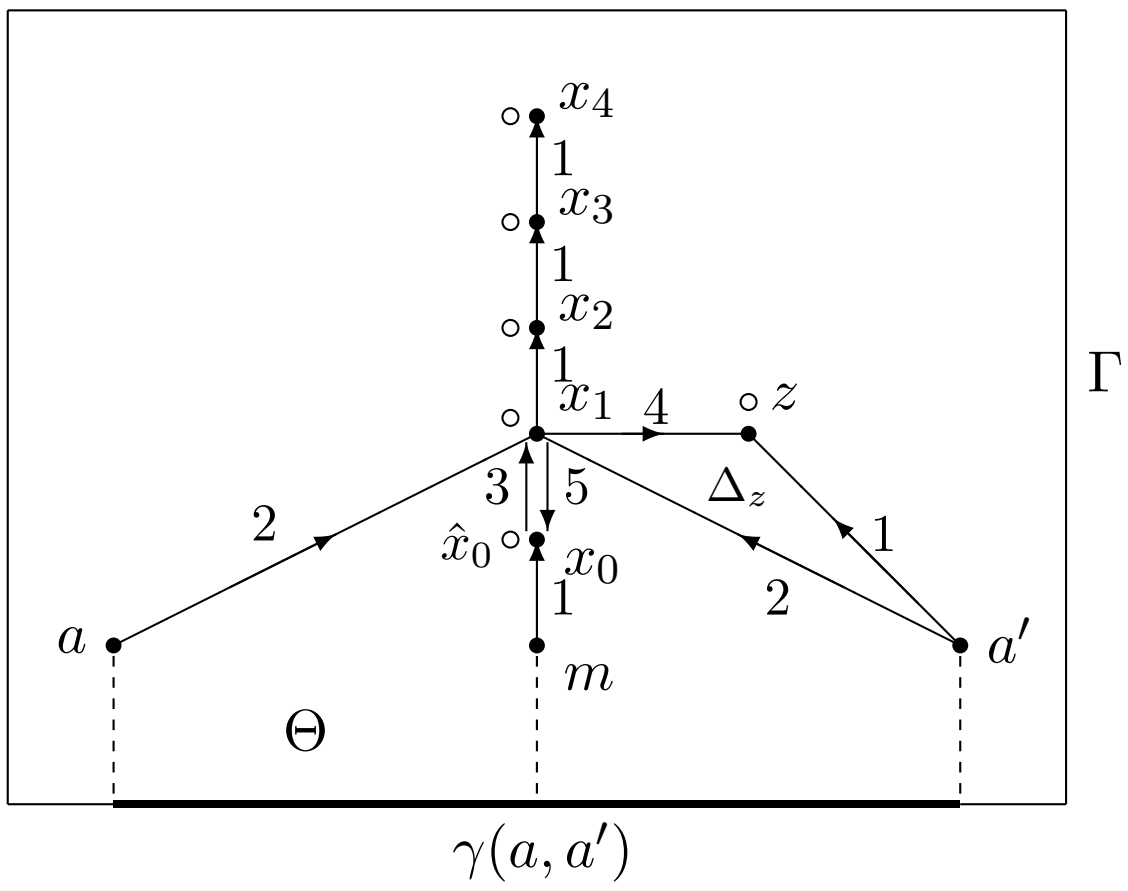

\begin{example}[A certified queue]\label{ex:pb-queue}
The plane digraph of Figure~\ref{fig:pb-queue} has the vertices $a=(0,0)$, $m=(4,0)$, $a'=(8,0)$, $x_i=(4,i+1)$ for $0\le i\le4$ and $z=(6,2)$, and straight arcs with the weights
\[
ax_1\colon2,\quad a'x_1\colon2,\quad mx_0\colon1,\quad x_0x_1\colon3,\quad x_1x_0\colon5,\quad x_1x_2,\ x_2x_3,\ x_3x_4\colon1,\quad x_1z\colon4,\quad a'z\colon1 .
\]
The query face $F$ is the outer face; the roots $a,m,a'$ have vertical stubs down to $\Gamma$, with tips in the order $a,m,a'$. The weights are nonnegative, so $\psi\coloneqq0$ is a feasible price. No arc enters a root, so the targets are the six vertices $x_0,\dots,x_4,z$, which all three roots reach, and ranks are counted among them. No two targets are equally far from a root. We consider the gap $(a,a')$, whose only inner root is $m$.

\emph{Loops and probes.} For $u\in\{x_0,\dots,x_4\}$ both least paths from the anchors pass through $x_1$, the arms are the arcs $ax_1$ and $a'x_1$, and $D_u(a,a')=\Theta$. The least paths to $z$ are $a,x_1,z$ and $a',z$; they meet first at $z$, and $D_z(a,a')$ consists of $\Theta$, $\Delta_z$ and the open arc $a'x_1$ between them. The probes lie just left of each $x_i$, for $x_1$ between the arcs $x_1x_2$ and $ax_1$, and just above $z$. Only $\hat x_0$ lies in $\Theta$, and none lies in $\Delta_z$. So $\nu(x_0)$ equals the number of targets and $\nu(v)=0$ for the other targets.

\emph{First step: without $z$.} Delete $z$ and its two arcs. Both anchors reach $x_1,x_2,x_3,x_4,x_0$ at distances $2,3,4,5,7$ and settle them in this order, while $m$ reaches them at distances $4,5,6,7,1$. So $C\equiv0$ and $\inv(r_a,r_{a'})=0$. The target $x_0$ overtakes $x_1,\dots,x_4$ at $m$; as Lemma~\ref{lem:pb-gap} predicts, its probe lies on the gap side of their loops, and $\nu(x_0)=5$. Lemma~\ref{lem:pb-rank} gives $\ell=(1,1,2,3,4)$ for $(x_0,\dots,x_4)$, against $r_m=(1,2,3,4,5)$. In Algorithm~\ref{alg:pb-certified} the heap holds $2,2,2,2,1$ targets at the five extractions, in total $9=\sum_v(r_m(v)-\ell(v)+1)$, against $15$ if all targets were present from the start.

\emph{Second step: with $z$.} Now $z$ is close to $a'$ and far from $a$, and the anchors disagree on it (Table~\ref{tab:pb-queue}). The inversions between $r_a$ and $r_{a'}$ are the pairs $\{z,x_i\}$, $1\le i\le4$, and $C(1),\dots,C(6)=0,1,1,1,1,0$: for $2\le t\le5$, $C(t)$ counts $x_{t-1}$, which $a$ settles before rank $t$ and $a'$ does not. Now $x_0$ overtakes $x_1,\dots,x_4$ and $z$ at $m$, and $\nu(x_0)=6$. The excess $\sum_v(r_m(v)-\ell(v))=12$ is at most $3\cdot4+6$. Table~\ref{tab:pb-run} follows Algorithm~\ref{alg:pb-certified} from $m$, with every arc as its own $1\times1$ matrix. The roots are not targets here, so the search settles $m$ with key $0$ before the first extraction, and its offer to $x_0$ waits in the buffer until $x_0$ is admitted; in a merge, $m$ is a target and is extracted first, so this offer would enter the heap directly. In general, an offer made at extraction $j$ to a target $v$ with $\ell(v)>j$, which is not yet admitted, waits in the buffer until $v$ is admitted immediately before extraction $\ell(v)$. The heap holds $4,4,4,3,2,1$ targets, in total $18=\sum_v(r_m(v)-\ell(v)+1)$, against $21$ if all targets were present from the start.
\end{example}

\begin{table}[htbp]
\centering
\begin{tabular}{c|ccc|ccc|cccc}
$v$ & $d(a,v)$ & $d(a',v)$ & $d(m,v)$ & $r_a(v)$ & $r_{a'}(v)$ & $r_m(v)$ & $\underline r(v)$ & $C(\underline r(v))$ & $\nu(v)$ & $\ell(v)$\\\hline
$x_1$ & $2$ & $2$ & $4$ & $1$ & $2$ & $2$ & $1$ & $0$ & $0$ & $1$\\
$x_2$ & $3$ & $3$ & $5$ & $2$ & $3$ & $3$ & $2$ & $1$ & $0$ & $1$\\
$x_3$ & $4$ & $4$ & $6$ & $3$ & $4$ & $4$ & $3$ & $1$ & $0$ & $2$\\
$x_4$ & $5$ & $5$ & $7$ & $4$ & $5$ & $5$ & $4$ & $1$ & $0$ & $3$\\
$z$ & $6$ & $1$ & $8$ & $5$ & $1$ & $6$ & $1$ & $0$ & $0$ & $1$\\
$x_0$ & $7$ & $7$ & $1$ & $6$ & $6$ & $1$ & $6$ & $0$ & $6$ & $1$
\end{tabular}
\caption{Distances, settlement ranks and the certificate of Lemma~\ref{lem:pb-rank} for the gap $(a,a')$ in Example~\ref{ex:pb-queue}, second step.}\label{tab:pb-queue}
\end{table}

\begin{table}[htbp]
\centering
\begin{tabular}{c|l|c|c|l}
step & admitted (key) & heap size & extracted (key) & offers made\\\hline
start & --- & --- & $m$ $(0)$ & $x_0\colon1$ (buffered)\\
$1$ & $x_0\,(1)$, $x_1\,(\infty)$, $x_2\,(\infty)$, $z\,(\infty)$ & $4$ & $x_0$ $(1)$ & $x_1\colon4$\\
$2$ & $x_3\,(\infty)$ & $4$ & $x_1$ $(4)$ & $x_2\colon5$, $z\colon8$\\
$3$ & $x_4\,(\infty)$ & $4$ & $x_2$ $(5)$ & $x_3\colon6$\\
$4$ & --- & $3$ & $x_3$ $(6)$ & $x_4\colon7$\\
$5$ & --- & $2$ & $x_4$ $(7)$ & ---\\
$6$ & --- & $1$ & $z$ $(8)$ & ---
\end{tabular}
\caption{The run of Algorithm~\ref{alg:pb-certified} from $m$ in Example~\ref{ex:pb-queue}, second step. A target is admitted immediately before extraction $\ell(v)$ with its buffered key; after step~1 the matrix of the arc $x_1x_0$ has no live column, so it reports nothing when $x_1$ is settled.}\label{tab:pb-run}
\end{table}

\subsection{Computing all loop counts}\label{sec:pb-loops}

Lemma~\ref{lem:pb-rank} needs $\nu(v)$ for every target and every gap. A single loop can contain $\Theta(b)$ primitive edges. We count all $b$ loops of a gap together. Each loop contributes one at a probe inside it and zero outside. Adding signed traversals cancels opposite traversals and gives a closed $1$-chain whose winding number at $\hat v$ is $\nu(v)$. In the child merge, the value at a probe is read in one of three ways, according to where the probe lies (rules (P1)--(P3) below). A probe in the query face $F$ is read off from the order of the stubs along $\Gamma$. A probe in another hole $f$ of $R$ takes one value for the whole hole, obtained by adding up the crossings of this chain with a fixed reference cut that ends in $f$. The remaining targets lie on the separator $\gamma_R$; their probes lie on a contour that runs along $\gamma_R$ inside one of its sides, and one walk along this contour, from a point of known value, reads them all. The properties of the split of $R$ along $\gamma_R$, and the reference cuts, are needed only for these last two readings.

\paragraph{The loops of a gap as one chain.} For an anchor $o$, the least paths from $o$ form a tree. On the targets it is the tree in which the parent of $v\ne o$ is the tail of the last primitive edge $e_o(v)$ of $\rho(o,v)$ (Lemma~\ref{lem:pa-delivery}). Let $\Phi_o(v)$ be the number of targets in the subtree of $v$; it is the number of targets $u$ whose least path $\rho(o,u)$ contains $e_o(v)$. We regard $e_o(v)$ also as the $1$-chain of its path (a path of $R$ in the child merge, a chord or connector arc in the disk table). For a gap $(a,a')$ let $Z\coloneqq\sum_u\Lambda_u(a,a')$, the sum of all its loops as $1$-chains, and put $s_{a'}\coloneqq1$ and $s_a\coloneqq-1$.

\begin{equation}\label{eq:pb-circulation}
Z\;=\;b\cdot\bigl(\gamma(a,a')+\sigma(a')-\sigma(a)\bigr)\;+\sum_{o\in\{a,a'\}}\ \sum_{v\ne o}s_o\,\Phi_o(v)\,e_o(v),
\qquad
\nu(v)=\pbwind(Z,\hat v).
\end{equation}

Indeed, by Lemma~\ref{lem:pb-partition}(a), $\Lambda_u(a,a')=\gamma(a,a')+\sigma(a')+\rho(a',u)-\rho(a,u)-\sigma(a)$ as $1$-chains, and $\sum_u\rho(o,u)=\sum_{v\ne o}\Phi_o(v)\,e_o(v)$, since $\rho(o,u)$ is the sum of the tree edges above $u$. Winding numbers add, and $\pbwind(\Lambda_u(a,a'),\hat v)$ is $1$ if $\hat v\in D_u(a,a')$ and $0$ otherwise. We write $Z(d)$ for the multiplicity of an arc $d$ in $Z$. Throughout, an oriented curve of $Z$ with multiplicity $c$ changes the winding number by $+c$ when it is crossed from its right to its left, and by $-c$ in the other direction. This agrees with the sign convention~\eqref{eq:pa-sign} for crossings, fixed in Section~\ref{sec:pa-tables}. The formula needs only the two trees: the common suffixes of the loops, including suffixes hidden inside primitive edges, cancel as $1$-chains.

\paragraph{The split at $R$.} For the child merge at an internal node $R$ we use three properties of the split of $R$ along the simple closed curve $\gamma_R$. Properties (S1) and (S2) come from Lemma~\ref{lem:pa-hierarchy}(c) and the remark after it, which modify the split of~\cite[Section~3, Algorithm~1, Figure~1, and the proof of Lemma~5]{KMS13} by the inclusive rule for the children. Property (S3) is the inclusion $\partial R_i\subseteq(\partial R\cap V(R_i))\cup V(\gamma_R)$ of Lemma~\ref{lem:pa-hierarchy}(c): a hole of a child either lies within a hole of $R$ or contains the open side of $\gamma_R$ that the child does not contain, in which case its boundary lies on $\gamma_R$ and on holes of $R$.
\begin{itemize}
\item[(S1)] Each child $R_i$ consists of edges in the closed side $i$ of $\gamma_R$. So every vertex of both children lies on $\gamma_R$, and an edge of $R$ that lies on $\gamma_R$ is a natural edge of $\gamma_R$ and belongs to both children.
\item[(S2)] Outside the holes of $R$, $\gamma_R$ follows vertices and natural edges of $R$. It traverses the interior of a hole $h$ of $R$ at most once, along two artificial edges, its \emph{spokes}, from the artificial centre of $h$ to two distinct occurrences of vertices of $h$, possibly of one vertex (Lemma~\ref{lem:pa-hierarchy}(c) and the remark after it).
\item[(S3)] Every target lies on $\gamma_R$ or on a hole of $R$.
\end{itemize}
Call the two sides of $\gamma_R$ $A$ and $B$. If $\gamma_R$ does not traverse $F$, the open face $F$ lies in one side; we call it $A$. Otherwise $B$ is the side of $R_2$. We write $R_A$ and $R_B$ for the children in the closed sides $A$ and $B$. The \emph{$B$-sector} of a vertex $x$ of $R$ on $\gamma_R$ is the open angular sector at $x$ between the two directions in which $\gamma_R$ leaves $x$, on the side $B$. Orient $\gamma_R$ so that $B$ lies on its left. For small $\varepsilon>0$ the \emph{contour} $C_B$ is a closed curve in the open side $B$ within distance $\varepsilon$ of $\gamma_R$, oriented like $\gamma_R$, which runs parallel to $\gamma_R$ and passes each vertex $x$ of $R$ on $\gamma_R$ along a small arc inside the $B$-sector of $x$. The contour never meets $\gamma_R$; in particular it crosses no edge that lies on $\gamma_R$.

\paragraph{Placing the probes.} In the child merge we fix, for the whole sweep of $F$, one probe of every target $v$, by the first rule that applies.
\begin{itemize}
\item[(P1)] If $v$ has a corner in $F$, then $\hat v$ lies in $F$, between the boundary of $F$ and $\Gamma$, at one chosen corner of $v$; for a root, at its chosen corner, next to its stub on the side of the following root. Let $\pbpr(v)$ be the last root whose stub precedes $\hat v$ in the orientation of $\Gamma$, along the thin annulus between $\Gamma$ and the boundary of $F$.
\item[(P2)] Otherwise, if $v$ has a corner in a hole $f\ne F$ of $R$, then $\hat v$ lies in the open face $f$ at that corner.
\item[(P3)] Otherwise $v$ lies on $\gamma_R$ by (S3), and $\hat v$ is the point of $C_B$ at the end of the small arc at $v$.
\end{itemize}
A vertex incident with several faces thus has one probe, used for all depths and gaps; a stub that shares its corner with a spoke is drawn on one fixed side of the spoke. Each rule yields a probe in the sense of Section~\ref{sec:pb-loops-bound}, the arc to $v$ being a short segment inside the corner.

\paragraph{Reference cuts.} For each query face $F$ we fix a constant number of curves, the \emph{reference cuts}. Each starts at a point beyond $\Gamma$, where $\pbwind(Z,\cdot)=0$. It crosses $\Gamma$ once, at a point $q_\kappa$ that is not a tip, meets no stub, and then crosses edges of $R$ transversally at interior points, $O(|R|)$ of them. For every hole $f\ne F$ of $R$ the cut $\kappa_f$ ends at a point $p_f$ of $f$. If $\gamma_R$ traverses no hole of $R$, the cut $\kappa_0$ runs in the open side $A$, crosses $\gamma_R$ once, transversally at an interior point of a natural edge $e_0=\{p,q\}$ of $\gamma_R$, and ends at a point $p_0$ of $C_B$ just beyond $e_0$. Write $q_f=q_{\kappa_f}$ and, when the cut $\kappa_0$ is used, $q_0=q_{\kappa_0}$. Every endpoint of a reference cut lies in a hole of the child to which we restrict the cut: $F$ and $f$ are holes of $R$ and lie in holes of both children, and $p_0$ lies in the face of $R_A$ that contains the open side $B$; this face is a hole, since the open side $B$ is not a single face of $G^+$ (proof of Lemma~\ref{lem:pa-hierarchy}(c), separator vertices). So every endpoint lies in a hole of that child, which is a distinguished face. Lemma~\ref{lem:pa-cuts}, applied to a connected child with periods taken along full face walks, therefore gives the signed crossing number $\pbcr(\kappa,\rho)$ of a reference cut $\kappa$ with the path of every primitive edge $\rho$ of the respective child in $O(1)$ time, after $O(|R|)$ preprocessing per cut.

\begin{table}[htbp]
\centering
\begin{tabular}{p{0.66\textwidth}|c}
$C_B$ crosses, in the order met & change of $\pbwind(Z,\cdot)$\\\hline
an edge $\{x,y\}$ of $R$ leaving the vertex $x$ of $\gamma_R$ into the open $B$-sector, near $x$ & $Z(y\to x)-Z(x\to y)$\\
the stub $\sigma(a')$ near $a'$, if $a'$ lies on $\gamma_R$ and $\sigma(a')$ leaves $a'$ into the open $B$-sector & $+b$\\
the stub $\sigma(a)$ near $a$, if $a$ lies on $\gamma_R$ and $\sigma(a)$ leaves $a$ into the open $B$-sector & $-b$\\
$\Gamma$ at a point of $\gamma(a,a')$, entering the query disk & $+b$\\
$\Gamma$ at a point of $\gamma(a,a')$, leaving the query disk & $-b$\\
$\Gamma$ elsewhere, or any other stub & $0$
\end{tabular}
\caption{Crossing events on the contour $C_B$, which runs strictly inside the side $B$, oriented so that $B$ lies on its left, and never meets $\gamma_R$. Both arcs of a crossed edge count: the arc entering $x$ with sign plus, the arc leaving $x$ with sign minus. Edges on $\gamma_R$, each a single edge shared by the children, and edges in the other sector are never crossed. The rows for $\Gamma$ occur only if $\gamma_R$ traverses $F$. The probe of a target with rule (P3) is the point of $C_B$ at the end of its small arc, so its value is read after all events of that arc. The start value is given by (I1)--(I3).}\label{tab:pb-events}
\end{table}

\paragraph{The walk.} Table~\ref{tab:pb-events} lists every crossing of $C_B$ with $Z$; we verify it in the proof of Lemma~\ref{lem:pb-loops}. A walk along $C_B$ from a point of known winding number therefore yields $\pbwind(Z,\cdot)$ at every probe on $C_B$. The start is chosen as follows.
\begin{itemize}
\item[(I1)] If $\gamma_R$ traverses $F$: a point of $C_B$ beyond $\Gamma$, with value $0$.
\item[(I2)] Otherwise, if $\gamma_R$ traverses a hole $f$ of $R$: a point of $C_B$ inside $f$, with value $\omega_f\coloneqq\pbwind(Z,p_f)$.
\item[(I3)] Otherwise: the end $p_0$ of $\kappa_0$, with the value $\omega_0$ of~\eqref{eq:pb-start} below.
\end{itemize}
In case (I3) the cut $\kappa_0$ meets $R_B$, which lies in the closed side $B$, only where it crosses $e_0$. The endpoints $p,q$ of $e_0$ lie in both children and are targets, so the only primitive edges whose paths use $e_0$ are the primitive edges $p\to q$ and $q\to p$ whose paths consist of $e_0$ alone, the primitive edges \emph{along} $e_0$; such an edge is stored once, by its \emph{owner}, the child fixed for $e_0$ when the two child tables are merged. Hence
\begin{multline}\label{eq:pb-start}
\omega_0\;=\;b\,[q_0\in\gamma(a,a')]\;+\sum_{\substack{o\in\{a,a'\},\ v\ne o\\ e_o(v)\text{ stored by }R_A}}s_o\,\Phi_o(v)\,\pbcr(\kappa_0,e_o(v))\\
+\;[\,e_0\text{ owned by }R_B\,]\sum_{\substack{o\in\{a,a'\},\ v\ne o\\ e_o(v)\text{ along }e_0}}s_o\,\Phi_o(v)\,\pbcr(\kappa_0,e_o(v)),
\end{multline}
where the first sum uses the restriction of $\kappa_0$ to $R_A$. In the last sum $\pbcr(\kappa_0,p\to q)=+1$ if $B$ lies on the left of the arc $p\to q$ and $-1$ otherwise, and $\pbcr(\kappa_0,q\to p)=-\pbcr(\kappa_0,p\to q)$; so the multiplicity of $Z$ along $e_0$ is counted once, with its two arcs crossed in opposite directions.

\paragraph{Preprocessing.} Prepared once per merge, query face and orientation: the order of the vertices of $R$ along $\gamma_R$, and for every dart at such a vertex whether it leaves into the open $B$-sector; the rule of every probe, and $\pbpr(v)$ for probes in $F$; the values $\pbcr(\kappa,\rho)$ for all reference cuts $\kappa$ and all primitive edges $\rho$ of both children (Lemma~\ref{lem:pa-cuts}); the positions along $\Gamma$ of the tips, of the points $q_\kappa$ and, if $\gamma_R$ traverses $F$, of the crossings of $C_B$ with $\Gamma$.

\begin{algorithm}[H]
\caption{\textsc{LoopCounts}: loop counts and lower bounds of one gap}\label{alg:pb-loopcounts}
\fbox{\begin{minipage}{\dimexpr\linewidth-2\fboxsep-2\fboxrule\relax}\small
\begin{algorithmic}[1]
\Require a gap $(a,a')$ of the query face $F$ of the child merge at $R$; for $o\in\{a,a'\}$ the ranks $r_o$ and the last primitive edge $e_o(v)$ of every target $v\ne o$, with the first and last dart of its path (Lemmas~\ref{lem:pa-delivery} and~\ref{lem:pa-fans}(c); owners as in Section~\ref{sec:pa-fans}); the preprocessed data
\Ensure $\nu(v)$ and $\ell(v)$ for every target $v$
\Statex \AlgPhase{Subtree sizes}
\State for $o\in\{a,a'\}$ compute $\Phi_o(v)$ for every target $v$ by one pass from the leaves of the tree of $o$ \label{ln:pb-a4-mass}
\Statex \AlgPhase{Probes in faces}
\State for every target $v$ with rule (P1): $\nu(v)\gets b\cdot[\pbpr(v)\in\{a\}\cup(a,a')]$ \label{ln:pb-a4-face} \Statex \hfill\(\triangleright\) Claim~2 in the proof of Lemma~\ref{lem:pb-loops}
\State for every hole $f\ne F$ of $R$: $\omega_f\gets b\,[q_f\in\gamma(a,a')]+\sum_{o,v}s_o\,\Phi_o(v)\,\pbcr(\kappa_f,e_o(v))$ \label{ln:pb-a4-holes} \Comment{Claim~3}
\State for every target $v$ with rule (P2), its probe in $f$: $\nu(v)\gets\omega_f$ \label{ln:pb-a4-holeprobes}
\Statex \AlgPhase{Separator walk}
\State choose the start of $C_B$ by (I1), (I2) or (I3) and set $\omega$ to its value; in case (I3) evaluate~\eqref{eq:pb-start} \label{ln:pb-a4-start} \Statex \hfill\(\triangleright\) Claim~5; App.~\ref{app:pb-query}, \ref{app:pb-holes}
\State for $o\in\{a,a'\}$ and every target $v\ne o$: if the tail $x$ of $e_o(v)$ lies on $\gamma_R$ and the first dart of $e_o(v)$ leaves $x$ into the open $B$-sector, record $-s_o\,\Phi_o(v)$ at $x$; if $v$ lies on $\gamma_R$ and the last dart of $e_o(v)$ enters $v$ from the open $B$-sector, record $+s_o\,\Phi_o(v)$ at $v$ \label{ln:pb-a4-events} \Comment{Table~\ref{tab:pb-events}; Claim~4}
\State record the stub events and the events on $\Gamma$ of Table~\ref{tab:pb-events} \label{ln:pb-a4-stubs} \Comment{Claim~4}
\State walk along $C_B$ from the start, adding the recorded events in order of position; at the end of the small arc of every target $v$ with rule (P3) set $\nu(v)\gets\omega$ \label{ln:pb-a4-walk} \Comment{Claims~4 and~5}
\Statex \AlgPhase{Lower bounds}
\State compute $C(1),\dots,C(b)$ by the difference array of Lemma~\ref{lem:pb-rank} \label{ln:pb-a4-C}
\State $\ell(v)\gets\max\{1,\ \underline r(v)-C(\underline r(v))-\nu(v)\}$ for every target $v$ \label{ln:pb-a4-ell} \Comment{Lemma~\ref{lem:pb-rank}}
\end{algorithmic}
\end{minipage}}
\end{algorithm}

\paragraph{Correctness and cost.} Line~\ref{ln:pb-a4-mass} computes subtree sizes in $O(b)$ time. Line~\ref{ln:pb-a4-face} is correct by Claim~2 in the proof of Lemma~\ref{lem:pb-loops}, and lines~\ref{ln:pb-a4-holes}--\ref{ln:pb-a4-holeprobes} by Claim~3; each hole costs $O(b)$ with the preprocessed data, and there are at most twelve holes (Lemma~\ref{lem:pa-hierarchy}(b)). Lines~\ref{ln:pb-a4-start}--\ref{ln:pb-a4-walk} are correct by Claims~4 and~5: line~\ref{ln:pb-a4-events} records at most two events per tree edge, line~\ref{ln:pb-a4-stubs} at most four further events, and the events are sorted by bucketing on the precomputed positions along $\gamma_R$: events occur only at the at most $b$ targets on $\gamma_R$ and at the at most two crossings of $C_B$ with $\Gamma$, so the buckets are indexed by $O(b)$ positions, in $O(b)$ time. Lines~\ref{ln:pb-a4-C}--\ref{ln:pb-a4-ell} take $O(b)$ time and are correct by Lemma~\ref{lem:pb-rank}. The total is $O(b)$ per gap. The preprocessing costs $O(|R|+b_R^2)$ per merge, query face and orientation.

\begin{lemma}[Loop counts]\label{lem:pb-loops}
Let $R$ be an internal node of $\mathcal T$ and $F$ a query face of the child merge at $R$. After $O(|R|+b_R^2)$ preprocessing per merge, query face and orientation, Algorithm~\ref{alg:pb-loopcounts} computes $\nu(v)$ and $\ell(v)$ for all targets of a gap in $O(b)$ time (here $b\le b_R$) from the least-path trees of the two anchors. For the disk table with nested connectors on $N$ vertices, the walk of Section~\ref{app:pb-disk} gives $\nu(v)$, and lines~\ref{ln:pb-a4-C}--\ref{ln:pb-a4-ell} of Algorithm~\ref{alg:pb-loopcounts} then give $\ell(v)$, for all targets of a gap in $O(N)$ time, after $O(N)$ preprocessing.
\end{lemma}

\begin{proof}
\emph{Claim~1: $\nu(v)=\pbwind(Z,\hat v)$, with $Z$ as in~\eqref{eq:pb-circulation}.} This was shown above.

\emph{Claim~2: for a probe $\hat v$ in $F$, $\pbwind(Z,\hat v)=b\cdot[\pbpr(v)\in\{a\}\cup(a,a')]$.} The part of $F$ between its boundary and $\Gamma$ is an annulus $\mathcal A$; it contains no point of the drawing. Of the curves of $Z$, only $\sigma(a)$ and $\sigma(a')$ meet the interior of $\mathcal A$, and only $\gamma(a,a')$ lies on its boundary curve $\Gamma$. The two stubs cut $\mathcal A$ into two parts. The part adjacent to $\gamma(a,a')$ is reached from beyond $\Gamma$ by crossing $\gamma(a,a')$ into the query disk, so its winding number is $b$. The other part is adjacent to the rest of $\Gamma$, which is not in $Z$, so its winding number is $0$. A probe in $\mathcal A$ lies in the first part exactly when the last stub before it is that of $a$ or of an inner root of the gap.

\emph{Claim~3: $\pbwind(Z,\cdot)$ is constant on every hole $f\ne F$ of $R$, and line~\ref{ln:pb-a4-holes} computes it.} The curves of $Z$ are darts of $R$, which lie on face boundaries, and stubs and $\Gamma$, which lie in $F$; none meets the open face $f$. The cut $\kappa_f$ starts at winding number $0$, crosses $\gamma(a,a')$ into the query disk if and only if $q_f\in\gamma(a,a')$, and crosses no stub. Its crossings with darts of $R$ contribute $\sum_{o,v}s_o\Phi_o(v)\pbcr(\kappa_f,e_o(v))$ by~\eqref{eq:pb-circulation}, where each term is taken from the child that stores $e_o(v)$; for a primitive edge along an edge on $\gamma_R$ this is its owner, the only child whose copy occurs in the trees.

\emph{Claim~4: Table~\ref{tab:pb-events} lists every crossing of $C_B$ with $Z$, with the correct change.} Edges of $R$ meet $\gamma_R$ only at vertices of $\gamma_R$ or lie on it, so for small $\varepsilon$ the contour meets an edge of $R$ only on the small arc at a vertex $x$ of $\gamma_R$. There it crosses, once each, exactly the edges that leave $x$ into the open $B$-sector. Edges on $\gamma_R$ are never crossed, since $C_B$ does not meet $\gamma_R$. A dart into $x$ points to the right of $C_B$, which runs with $x$ on its right, so it is crossed from its right to its left. A dart out of $x$ is crossed from its left to its right. This gives the first row. The stubs lie in $F$ and meet $\gamma_R$ only at their roots, since the stubs are drawn after $\gamma_R$ and avoid its spokes; so $C_B$ meets a stub only on the small arc at its root, and it crosses it there if the stub leaves into the open $B$-sector. In $Z$ the stub $\sigma(a')$ points into $a'$ with multiplicity $b$ and $\sigma(a)$ points into $a$ with multiplicity $-b$, which gives the next two rows. Finally $C_B$ crosses $\Gamma$ only near points where $\gamma_R$ does. By (S2) this happens only if $\gamma_R$ traverses $F$, and then twice, once along each spoke in $F$. The arc $\gamma(a,a')$ carries multiplicity $b$ and has the query disk on its left, which gives the rows for $\Gamma$.

Line~\ref{ln:pb-a4-events} records the crossings at targets. Every vertex $x$ of $R$ on $\gamma_R$ is a target: if an edge of $\gamma_R$ at $x$ is an edge of $R$, it lies in both children by (S1); otherwise the two edges of $\gamma_R$ at $x$ are spokes at two distinct corners of $x$, and edges of $R$ at $x$ lie on both sides of $\gamma_R$. So $x$ lies in both children, hence in $\partial R_1\cap\partial R_2$ (Lemma~\ref{lem:pa-hierarchy}(c)). Every path of a primitive edge leaves its tail along its first dart and enters its head along its last dart, so line~\ref{ln:pb-a4-events} records exactly the crossings of the first row, with $Z(d)$ split into the contributions of single tree edges.

\emph{Claim~5: the start values are correct.} In case (I3), the value at $p_0$ is the sum of the changes along $\kappa_0$. The cut starts at value $0$. It crosses $\gamma(a,a')$ into the query disk if and only if $q_0\in\gamma(a,a')$, and it meets no stub. In the open side $A$ it crosses only darts of $R_A$; a tree edge stored by $R_A$ contributes $s_o\Phi_o(v)\pbcr(\kappa_0,e_o(v))$, where $\pbcr$ is given by Lemma~\ref{lem:pa-cuts} applied to $R_A$, both ends of $\kappa_0$ lying in holes of $R_A$. The only further crossing is with $e_0$. If $R_A$ owns $e_0$, it is already counted in the first sum. Otherwise the primitive edges along $e_0$ are stored by $R_B$, and the last term of~\eqref{eq:pb-start} adds them; no other primitive edge of $R_B$ meets $\kappa_0$. Cases (I1) and (I2) are proved in Sections~\ref{app:pb-query} and~\ref{app:pb-holes} of Appendix~\ref{app:pb-loops}.

By Claims~1--5, Algorithm~\ref{alg:pb-loopcounts} returns $\nu(v)$ for every target, since every target receives its probe by (P1), (P2) or (P3). The costs were counted after the algorithm. Edges of $R$ on $\gamma_R$ are discussed in Section~\ref{app:pb-shared}, the disk table is treated in Section~\ref{app:pb-disk}, and the reverse orientation in Section~\ref{app:pb-reverse}.
\end{proof}

In Example~\ref{ex:pb-queue}, $b=6$ and
\[
Z=6\bigl(\gamma(a,a')+\sigma(a')-\sigma(a)\bigr)+5\,(a'\to x_1)+(a'\to z)-6\,(a\to x_1)-(x_1\to z);
\]
the darts of the common suffixes cancel. The winding number of $Z$ is $6$ on $\Theta$. It falls to $6-5=1$ across the arc $a'x_1$ into $\Delta_z$, which is crossed from its left to its right, and it is $0$ elsewhere, in agreement with the loop counts found there.

\subsection{The certified queue}\label{sec:pb-queue}

The search from a midpoint $m$ reads the arcs of its gap only through the matrices of Lemma~\ref{lem:pa-rectangles}. After each change, a matrix with an active row and a live column reports a minimum as an offer to its head (Lemma~\ref{lem:pa-delivery}). Algorithm~\ref{alg:pb-certified} adds one rule: a target $v$ enters the heap only immediately before extraction $\ell(v)$, and offers that arrive earlier are kept in a buffer.

\paragraph{Data structures.} A Fibonacci heap \cite{FT87} stores entries with keys, here pairs $(\text{tuple},\pbid)$ compared lexicographically. Insert and decrease-key take $O(1)$ amortized time, and extract-min takes $O(\log(2+s))$ amortized time, where $s$ is the current number of entries. The heap starts empty, so its total actual cost is at most its total amortized cost. Every matrix $M$ of the gap carries the closest-pair structure of Lemma~\ref{lem:pa-heap}; an explicit arc of the instance counts as a $1\times1$ matrix. It activates a row $u$ with an offset, deletes a column, and whenever an active row and a live column remain after a change, reports a cell $(u,y)$, with $u$ an active row and $y$ a live column, that minimizes the triple $(\text{offset}(u)+M(u,y),\ \pbid(y),\ \varpi(u\to y))$, where $\varpi$ is the tail priority of Definition~\ref{def:pa-admissible}(vi) (Section~\ref{sec:pa-delivery}). An offer $(M,u,y)$ of value $c$ \emph{improves} on the recorded offer of $y$ if $y$ has none, or if $(c,\varpi(u\to y))$ precedes the value and the tail priority of the recorded offer. We also write $\text{key}(y)$ for the first component of the key of $y$.

\begin{algorithm}[H]
\caption{\textsc{CertifiedDijkstra}: the search from one midpoint}\label{alg:pb-certified}
\fbox{\begin{minipage}{\dimexpr\linewidth-2\fboxsep-2\fboxrule\relax}\small
\begin{algorithmic}[1]
\Require a gap $(a,a')$ with midpoint $m$; the matrices of the gap (Lemma~\ref{lem:pa-rectangles}) with their closest-pair structures, all rows inactive and all columns live; $\ell(v)$ for every target $v$ (Algorithm~\ref{alg:pb-loopcounts}); the price $\psi$
\Ensure the targets in the settlement order of $m$, each with its reduced distance from $m$ and, except for $m$, its winning offer
\Statex \AlgPhase{Start}
\State $\buf(v)\gets\infty$ for every target $v\ne m$, and $\buf(m)\gets0$ \label{ln:pb-a5-init}
\State put every target $v$ into the bucket of $\ell(v)$ \label{ln:pb-a5-buckets}
\Statex \AlgPhase{Extractions}
\For{$j=1,\dots,b$}
\State insert every target $v$ of bucket $j$ into the heap with key $(\buf(v),\pbid(v))$ \label{ln:pb-a5-admit} \Comment{Lemma~\ref{lem:pb-queue-correct}}
\State extract the entry $x$ of least key; output $x$, its key and, if $x\ne m$, its winning offer \label{ln:pb-a5-extract} \Statex \hfill\(\triangleright\) Lemma~\ref{lem:pb-queue-correct}
\State delete the column $x$, and activate the row $x$ with offset $\text{key}(x)$, in every matrix that has them \label{ln:pb-a5-update} \Comment{Lemma~\ref{lem:pa-delivery}}
\For{every matrix $M$ changed in line~\ref{ln:pb-a5-update}, with reported cell $(u,y)$ and value $c<\infty$}
\If{$y$ is in the heap and $(M,u,y)$ improves on its recorded offer} \label{ln:pb-a5-offer} \Comment{Lemma~\ref{lem:pb-queue-correct}}
\State record $(M,u,y)$ as its winning offer, and if $c<\text{key}(y)$ decrease the key of $y$ to $c$
\ElsIf{$y$ is not yet inserted and $(M,u,y)$ improves on its recorded offer}
\State $\buf(y)\gets c$ and record $(M,u,y)$ as its winning offer \label{ln:pb-a5-buffer} \Comment{buffered; Lemma~\ref{lem:pb-queue-correct}}
\EndIf
\EndFor
\EndFor
\end{algorithmic}
\end{minipage}}
\end{algorithm}

\paragraph{Correctness and cost.} Lines~\ref{ln:pb-a5-init}--\ref{ln:pb-a5-buckets} take $O(b)$ time; the buckets are an array indexed by $1,\dots,b$. By Lemma~\ref{lem:pb-queue-correct}, line~\ref{ln:pb-a5-admit} admits every target at the extraction $\ell(v)$ with its tentative key ($0$ for $m$), and line~\ref{ln:pb-a5-extract} extracts the targets in the settlement order of $m$ with their reduced distances. Line~\ref{ln:pb-a5-update} makes the updates of Lemma~\ref{lem:pa-delivery}, and each change produces at most one offer in lines~\ref{ln:pb-a5-offer}--\ref{ln:pb-a5-buffer}, which costs $O(1)$ amortized time; these updates and offers are charged to the matrix work of Lemma~\ref{lem:pa-delivery}. Offers to settled heads are ignored. In the child merge all tail priorities are $0$, so only values decide; in a disk table the tail priority is the priority of the arc (Section~\ref{sec:pb-nested}), and the comparison makes the winning offer the last arc of the least walk (Lemma~\ref{lem:pa-delivery}). The heap work is bounded in Lemma~\ref{lem:pb-queue-cost}. The search starts at $m$, a target with $\ell(m)=1$ (Lemma~\ref{lem:pb-rank}); if the root is not a target, as in Example~\ref{ex:pb-queue}, lines~\ref{ln:pb-a5-update}--\ref{ln:pb-a5-buffer} are first executed for $x=m$ with key $0$, before the loop.

\begin{lemma}[Certified queue: correctness]\label{lem:pb-queue-correct}
Let $m$ be an inner root of a gap $(a,a')$, and let $\ell$ be the lower bounds of Lemma~\ref{lem:pb-rank} for this gap. In Algorithm~\ref{alg:pb-certified} every target $v$ is inserted into the heap immediately before extraction $\ell(v)$, with key $0$ for $v=m$ and otherwise with its current tentative key. For $j=1,\dots,b$, the target $v$ extracted at step $j$ is the $j$-th target of the settlement order of $m$, and the first component $\text{key}(v)$ of its key is its reduced distance $d_\psi(m,v)=\delta_m(v)$ from $m$. For $v\ne m$, the winning cell with its row offset has this value.
\end{lemma}

\begin{proof}
The buckets admit $v$ immediately before extraction $\ell(v)$, with the key stored in its buffer. Let $v_1,\dots,v_b$ be the settlement order of $m$. Initially $v_1=m$ has key $0$ and $\ell(m)=1$, so it is extracted first. For $j\ge2$, suppose exactly $v_1,\dots,v_{j-1}$ have been extracted with their true keys and all their matrix updates and offers are complete. Lemma~\ref{lem:pa-delivery} gives the true key to $v_j$ and no key below the true key to any unsettled target. The target $v_j$ is already admitted, since $\ell(v_j)\le r_m(v_j)=j$; whether its winning offer arrived before or after admission, buffering preserves it. Every other heap entry follows $v_j$ in the order (distance, identifier), so the heap extracts $v_j$. Updating its matrices restores the induction hypothesis.

If $m$ is not a target, as in Example~\ref{ex:pb-queue}, it is settled with key $0$ and its updates are completed before extraction~1. The same delivery argument applies: every live matrix column is a target and every designated predecessor other than $m$ is an earlier target, by the conditions stated in Section~\ref{sec:pb-cells}. Explicit arcs are $1\times1$ matrices. Thus no non-target column can hide the next target's offer.
\end{proof}

The next lemma bounds heap occupancy, then the heap work at one depth, and finally the sum over depths. Section~\ref{sec:pa-merge-cost} applies its last part to the heap and matrix costs together.

\begin{lemma}[Certified queue: cost]\label{lem:pb-queue-cost}
\begin{enumerate}
\item[(a)] In Algorithm~\ref{alg:pb-certified} every target $v$ is in the heap during exactly $r_m(v)-\ell(v)+1$ extraction steps.
\item[(b)] Let $k$ gaps of one depth be processed by one run of Algorithm~\ref{alg:pb-certified} each. Apart from $O(1)$ amortized time per offer, all their heap operations take $O(kb\log(2+b/k))$ time in total.
\item[(c)] Let $k_j$ gaps be processed at depth $j=1,2,\dots$, where $k_j\le\min\{2^j,b\}$, and $k_j=0$ whenever $2^{j-1}>b$; balanced bisection of the roots has these properties. Then for every fixed $c\ge1$,
\[
\sum_{j}k_j\,b\,\log^{c}(2+b/k_j)\;=\;O(b^2),
\]
where the sum is over the depths with $k_j\ge1$ and the constant depends only on $c$.
\end{enumerate}
\end{lemma}

\begin{proof}
(a) The target $v$ is inserted immediately before extraction $\ell(v)$ and, by Lemma~\ref{lem:pb-queue-correct}, extracted at step $r_m(v)\ge\ell(v)$.

(b) Let $s_j$ be the number of entries at extraction $j$ of one run. By (a) and Lemma~\ref{lem:pb-rank}, $\sum_js_j=\sum_v(r_m(v)-\ell(v)+1)\le b+3\inv(r_a,r_{a'})+\sum_v\nu(v)$. The $k$ gaps are consecutive pairs of the cyclic list of anchors of their depth. By Lemma~\ref{lem:pb-cells}(d) their inversions add up to at most $b(b-1)$, and by Lemma~\ref{lem:pb-partition}(b) their loop counts add up to at most $b^2$. So the $kb$ extractions of the depth see heaps of total size $\Sigma\le kb+3b(b-1)+b^2\le kb+4b^2$. The logarithm is concave, so
\[
\sum\log(2+s_j)\;\le\;kb\log\bigl(2+\Sigma/(kb)\bigr)\;\le\;kb\log(3+4b/k)\;\le\;3\,kb\log(2+b/k),
\]
using $3+4b/k\le4(2+b/k)$ and $\log4\le2\log(2+b/k)$. Insertions and the buckets cost $O(b)$ per run, and decrease-key and buffering $O(1)$ per offer.

(c) For each fixed $c\ge1$ there is a constant $C_c$ such that $\log^c(2+t)\le C_c\sqrt t$ for $t\ge1$, since the ratio tends to zero as $t\to\infty$. Hence
\[
k_j\log^c(2+b/k_j)\le C_c\sqrt{b k_j}.
\]
Let $J\coloneqq\lfloor\log_2 b\rfloor$. The hypotheses give $k_j\le2^j$ for $j\le J$ and at most one further active depth, with $k_j\le b$. Therefore
\[
\sum_j\sqrt{k_j}\le\sum_{j=0}^{J}2^{j/2}+\sqrt b=O(\sqrt b).
\]
Summing the first displayed inequality over $j$ and multiplying by $b$ proves the claim.
\end{proof}

\section{A common price for a merge, and the global price}\label{sec:pb-price}

The searches of a merge at a node $R$ of $\mathcal T$ (Sections~\ref{sec:pa-merge} and~\ref{sec:pb-rank}) run on the union of the tables of the two children $R_1$ and $R_2$, with nonnegative reduced weights. Here $d_R$ and $d_{R_i}$ denote the first coordinates of tuple distances. We need a price function $\psi$ on $B_R=\partial R_1\cup\partial R_2$ that is feasible for both child tables at once:
\begin{equation}\label{eq:pb-common}
d_{R_i}(x,y)+\psi(x)-\psi(y)\ \ge\ 0\qquad\text{for }i\in\{1,2\}\text{ and all }x,y\in\partial R_i .
\end{equation}
We call $\psi$ a \emph{common price}. It is feasible for the union of the child tables, and exists exactly when that union, equivalently $R$, has no negative cycle~\cite[Section~2 and Section~4.1, fact~(1)]{KS21}. The framework of Fakcharoenphol and Rao~\cite{FR06}, as presented in~\cite[Section~4.1]{KS21}, computes it by Bellman--Ford on this union, with $O(b_R\alpha(n))$ time per round~\cite[Lemma~18]{KS21} and $O(b_R^2\alpha(n))$ time in all~\cite[proof of Lemma~23]{KS21}, where $\alpha$ is the inverse Ackermann function. We instead compute it from the child tables in $O(b_R^2)$ time, before calling Algorithm~\ref{alg:pa-mergerows}. The child prices cannot generally be aligned by shifts at more than one separator vertex. We draw the children apart along the separator and join each pair of copies of a separator vertex by two opposite zero-weight arcs, a \emph{connector}. After the first connector (Section~\ref{sec:pb-collar}), the remaining pairs are nested around one face and can be priced recursively (Section~\ref{sec:pb-nested}). Section~\ref{sec:pb-merge} completes the merge, and Section~\ref{sec:pb-global} assembles the global price.

Throughout this section the hypotheses of Theorem~\ref{thm:sp-price} hold. Thus every piece has finite internal distances and no negative cycle, including when some cycles have weight zero (Lemma~\ref{lem:pa-hierarchy}).

\subsection{Two children, a collar and one connector}\label{sec:pb-collar}

Let $R$ be an internal node of $\mathcal T$ with children $R_1$ inside $\gamma_R$ and $R_2$ outside. Let $S\coloneqq V(R_1)\cap V(R_2)$ be the set of separator vertices of $R$ (Section~\ref{sec:pa-hierarchy}). By Lemma~\ref{lem:pa-hierarchy}(c), $S$ lies on $\gamma_R$ and $S\subseteq\partial R_1\cap\partial R_2$, so $S=\partial R_1\cap\partial R_2$, and both child tables contain all distances between separator vertices. We number $S$ as $s_0,s_1,\dots,s_{|S|-1}$ in the cyclic order of $\gamma_R$.

\paragraph{The collar drawing.} Let $\Sigma_1$ and $\Sigma_2$ be the closed inside and outside of $\gamma_R$; by Lemma~\ref{lem:pa-hierarchy}(c), $R_i$ lies in $\Sigma_i$. To join corresponding copies of the separator vertices without crossings, we draw the children on opposite sides of an empty annulus, with corresponding vertices on the same radius. By the Jordan--Schoenflies theorem there are homeomorphisms $h_1$ of $\Sigma_1$ onto the closed disk bounded by a circle $c_1$, and $h_2$ of $\Sigma_2$ onto the closed outside of a larger concentric circle $c_2$, which map $\gamma_R$ onto $c_1$ and $c_2$ such that $h_1(g)$ and $h_2(g)$ lie on one ray from the centre for every $g\in\gamma_R$. Drawing $R_1$ by $h_1$ and $R_2$ by $h_2$ gives a drawing of the disjoint union of the two children. In it every $s\in S$ has two copies, $s'\in c_1$ in $R_1$ and $s''\in c_2$ in $R_2$, on one ray, and an edge on $\gamma_R$ has two copies, one on each circle. The open annulus between $c_1$ and $c_2$, the \emph{collar}, contains no point of the drawing, also where $\gamma_R$ runs through holes of $R$. A \emph{connector} at $s\in S$ consists of two opposite arcs of weight $0$ between $s'$ and $s''$, drawn as the radial segment in the collar. This drawing serves only to compute a common price. The merge itself works in the embedding of $R$ inherited from $G^+$, in which an edge on $\gamma_R$ is one edge shared by the two children (Section~\ref{sec:pb-loops}). A list of vertices is \emph{accessible in a cyclic order} from an open disk $\mathcal D$ if some point $o\in\mathcal D$ is joined to them by arcs that are pairwise disjoint except at $o$, lie in $\mathcal D$ except for their ends, and leave $o$ in this cyclic order.

We start by joining just one pair of copies. This opens the annulus into a disk and lets us compute all distances between separator copies directly from the two child tables.

\begin{lemma}[One connector]\label{lem:pb-connector}
Assume the hypotheses of Theorem~\ref{thm:sp-price}. Let $R$ be an internal node of $\mathcal T$ with $S\ne\emptyset$, let $z\coloneqq s_0$, and let $\mathcal N_1$ consist of the collar drawing of the two children, with the weights $w^+$, and the connector at $z$.
\begin{enumerate}
\item[(a)] For vertices $u,v$ of $R_1$, $d_{\mathcal N_1}(u',v')=d_{R_1}(u,v)$; for $u$ in $R_1$ and $v$ in $R_2$, $d_{\mathcal N_1}(u',v'')=d_{R_1}(u,z)+d_{R_2}(z,v)$; and symmetrically with the roles of the children exchanged. The network $\mathcal N_1$ is strongly connected.
\item[(b)] Adding connectors at any further separator vertices creates no directed cycle of negative weight.
\item[(c)] The collar minus the connector at $z$ is an open disk $\mathcal D$ that avoids the drawing of $\mathcal N_1$, from which the copies $s_1',\dots,s_{|S|-1}',s_{|S|-1}'',\dots,s_1''$ are accessible in this cyclic order.
\item[(d)] The table of $\mathcal N_1$ on the copies of the separator vertices is computed from the two child tables in $O(|S|^2)$ time.
\end{enumerate}
\end{lemma}

\begin{proof}
(a) Any excursion from $z'$ into $R_2$ and back is a nonnegative closed walk, so deleting all such excursions from a $u'$--$v'$ walk proves $d_{\mathcal N_1}(u',v')\ge d_{R_1}(u,v)$; the reverse inequality is immediate. A walk between different children must cross the connector. Splitting at its first crossing and using the same-child equality bounds its weight below by $d_{R_1}(u,z)+d_{R_2}(z,v)$, attained by concatenating shortest paths. Exchange the children for the symmetric formulas. Each child is strongly connected by Lemma~\ref{lem:pa-hierarchy}(e), and the connector joins them in both directions.

(b) Identify $s'$ with $s''$ for every $s\in S$ and delete the connectors. Every closed walk of $\mathcal N_1$ plus connectors becomes a closed walk of $R$ of the same weight, which is nonnegative.

(c) In the collar drawing, the collar contains only the connector at $z$. In polar coordinates, removing the connector leaves the open rectangle $\mathcal D$ of all points with radius strictly between the radii of $c_1$ and $c_2$ and angle different from the angle of $z$. The copies $s_i'$ lie on its side on $c_1$ and the copies $s_i''$ on its side on $c_2$, both in the order of $\gamma_R$. Segments that are straight in these coordinates, from the centre of the rectangle to the copies, are pairwise disjoint, and they leave the centre in the order $s_1',\dots,s_{|S|-1}',s_{|S|-1}'',\dots,s_1''$.

(d) By (a), each entry is one entry of a child table or a sum of two, so the table costs $O(1)$ per entry.
\end{proof}

\subsection{Nested identifications}\label{sec:pb-nested}

After the first connector, the remaining identifications pair up vertices that are accessible from one open disk in the order $x_1,\dots,x_g,y_g,\dots,y_1$, where $x_i\coloneqq s_i'$, $y_i\coloneqq s_i''$ and $g\coloneqq|S|-1$. The pairs are \emph{nested}: no two pairs alternate in this order. We price them by recursion on $g$. A recursive call needs the distances among the ends of one half of the pairs after the connectors of the other half are installed. We obtain them with Algorithm~\ref{alg:pa-mergerows}, run on an abstract instance that keeps only the cyclic order.

\paragraph{Disk tables.} A \emph{disk table} on $N\ge2$ vertices is a real function $D$ on ordered pairs of distinct vertices, together with a placement of the vertices on the boundary circle of a closed disk $\Delta_0$ in a fixed cyclic order, such that
\begin{equation}\label{eq:pb-uncross}
D(x,y)+D(x',y')\ \ge\ D(x,y')+D(x',y)\qquad\text{whenever the chords }xy\text{ and }x'y'\text{ cross},
\end{equation}
that is, whenever their four ends are distinct and alternate around the circle. We put $D(x,x)\coloneqq0$.

We verify the required inequality by exchanging suffixes at an intersection of two shortest paths.

\begin{lemma}[Realized tables]\label{lem:pb-realized}
Let $\mathcal N$ be a network drawn without crossings, with real arc weights, and without directed cycles of negative weight. If vertices $q_1,\dots,q_k$ of $\mathcal N$ are accessible in this cyclic order from an open disk that avoids the drawing, then the restriction of $d_{\mathcal N}$ to $q_1,\dots,q_k$, placed in this cyclic order, satisfies~\eqref{eq:pb-uncross}.
\end{lemma}

\begin{proof}
If the left side of~\eqref{eq:pb-uncross} is infinite, the inequality is immediate. Otherwise take shortest paths $P$ from $x$ to $y$ and $P'$ from $x'$ to $y'$. They must meet: if disjoint, the access arcs from $o$ to $x,y$ and $P$ form a simple closed curve, and the alternating access arcs put $x',y'$ on opposite sides. The path $P'$ cannot cross an access arc, whose interior avoids the network, so it must meet $P$, a contradiction. At a common vertex of $P$ and $P'$ exchange the two suffixes. The resulting walks have the same total weight, and deleting nonnegative closed subwalks yields the asserted distance inequality. The other alternating orientation is identical.
\end{proof}

\paragraph{Disk tables with nested connectors.} Let $D$ be a disk table on $N$ vertices, and let some pairs of vertices that are nested in the cyclic order be joined by connectors, drawn as disjoint arcs outside $\Delta_0$. Let $F$ be a face outside $\Delta_0$ of the drawing formed by the circle and the connectors, and let the roots be vertices on the boundary of $F$. They are joined by pairwise disjoint private stubs in $F$ to a query circle $\Gamma\subset F$, each stub meeting $\Gamma$ only at its tip, and $p$ is a price on the vertices that is feasible for the chords, with weights $D$, and for the connectors. The chord from $x$ to $y$ gets the tuple $(D(x,y),\mu(j))$, where $j$ is the number of steps from $x$ to $y$ around the circle and $\mu(j)\coloneqq j(N-j)$; each connector arc gets the tuple $(0,1)$.

\paragraph{Tie rule.} Walks with the same endpoints are ordered by their tuple. Two such walks with equal tuples are compared backward-lexicographically at the last position where they differ, by a fixed priority of the arcs entering a vertex. We number the vertices $1,\dots,N$ counterclockwise around the circle from a fixed vertex and write $\iota(x)$ for the number of $x$. The priority of an arc is $0$ for a connector arc and $\iota(x)$ for a chord from $x$, and an arc of smaller priority comes first. We call $D$ with the data of the preceding paragraph and this tie rule a \emph{disk table with nested connectors}. Each recursive call restarts the second coordinate, with its own $N$, and returns only first coordinates. Thus the tie rule of Lemma~\ref{lem:pa-preferred} is used in the child merges, the tie rule above only inside one call of Algorithm~\ref{alg:pa-mergerows} on a disk table, and the two meet only through prices, which are real numbers.

\paragraph{The disk table as a merge instance.} Draw the chords as straight segments in $\Delta_0$, and the connector arcs and the stubs outside $\Delta_0$. The edges form three \emph{blocks}: the chords $x\to y$ with $\iota(x)<\iota(y)$, the chords with $\iota(x)>\iota(y)$, and the connector arcs. In a chord block the rows are ordered by increasing and the columns by decreasing $\iota$; the block is one band, and the entries of every column form one interval of rows, whose endpoints are monotone along the columns. In the connector block, for the installed pairs $(x_1,y_1),\dots,(x_a,y_a)$, the rows are $x_1,\dots,x_a,y_1,\dots,y_a$, the columns are $y_1,\dots,y_a,x_1,\dots,x_a$, and every column has one entry. Every edge is primitive, $\epsilon(e)\coloneqq e$, and the tail priority $\varpi(e)$ is the priority of $e$ defined above: $0$ for a connector arc and $\iota(x)$ for a chord $x\to y$. The set $\Fan(v)$ consists of the chords into $v$, the connector arc into $v$ if one is installed, and the stub of $v$ if $v$ is a root, in the counterclockwise order of their directions at $v$. In this order the chords into $v$ follow the counterclockwise order of their tails, starting after $v$, and the connector arc and the stub lie between the chords from the two neighbours of $v$. The position of an arc leaving $v$ is the place immediately after its reversal.

The chords themselves can cross. We show that the chords used by any one least-path tree cannot cross, which gives the plane drawing needed for the row computation.

\begin{lemma}[Disk tables are admissible]\label{lem:pb-disk}
In a disk table with nested connectors the following hold.
\begin{enumerate}
\item[(a)] Every nonempty walk has positive reduced tuple, least walks are unique and are paths, and subpaths of least walks are least walks.
\item[(b)] If the chords $x\to y$ and $x'\to y'$ cross, their tuples satisfy $w(x\to y)+w(x'\to y')>w(x\to y')+w(x'\to y)$. In particular, two chords that are tight for one feasible tuple potential do not cross.
\item[(c)] For every vertex $v$ the least paths from all roots to $v$ form a tree, which is drawn without crossings, with its stubs, and meets $\Gamma$ in the order of the roots.
\end{enumerate}
Consequently, with the data of the preceding paragraph and the price $p$ extended by zeros, it is an admissible merge instance (Definition~\ref{def:pa-admissible}) in which every edge is primitive.
\end{lemma}

\begin{proof}
(a) Chords have nonnegative reduced first coordinate and second coordinate $\mu(j)\ge N-1\ge1$. Connector endpoints have equal prices, so their reduced tuple is $(0,1)$. Every nonempty walk is therefore positive. Deleting a closed subwalk strictly improves its tuple, so a least walk is a path. The backward-lexicographic order uniquely selects among the finitely many paths of least tuple. This order, like tuple order, is preserved under concatenating a common prefix or suffix. Replacing any subpath by a better walk would thus improve the whole path, proving subpath consistency.

(b) Let the four ends lie on the circle with $\alpha_1,\alpha_2,\alpha_3,\alpha_4\ge1$ steps between consecutive ends, $\alpha_1+\alpha_2+\alpha_3+\alpha_4=N$, so that the crossing chords span $\alpha_1+\alpha_2$ and $\alpha_2+\alpha_3$ steps; $\mu$ does not depend on the direction of a chord, since $\mu(j)=\mu(N-j)$. The chords $x\to y'$ and $x'\to y$ form one of the two noncrossing matchings of the four ends, which span $\alpha_1,\alpha_3$ and $\alpha_2,\alpha_4$ steps. A direct computation gives
\begin{align*}
\mu(\alpha_1+\alpha_2)+\mu(\alpha_2+\alpha_3)-\mu(\alpha_1)-\mu(\alpha_3)&=2\alpha_2\alpha_4,\\
\mu(\alpha_1+\alpha_2)+\mu(\alpha_2+\alpha_3)-\mu(\alpha_2)-\mu(\alpha_4)&=2\alpha_1\alpha_3,
\end{align*}
both positive. Together with~\eqref{eq:pb-uncross} for the first coordinate this gives the strict inequality. If both chords were tight for a feasible tuple potential $\pi$, then $w(x\to y)+w(x'\to y')=\pi(y)-\pi(x)+\pi(y')-\pi(x')\le w(x\to y')+w(x'\to y)$, by feasibility on the other two chords, which contradicts the strict inequality.

(c) By (a), two least paths to $v$ that meet continue together, so they form a tree. Every arc on a least path to $v$ is tight for the feasible tuple potential $\pi(w)\coloneqq-d(w,v)$, so by (b) no two chords of the tree cross. Connectors lie outside $\Delta_0$ and are disjoint, and they meet chords only at vertices. The stubs lie in $F$, which is outside $\Delta_0$ and avoids the connectors. So the tree and its stubs are drawn without crossings, and the tips occur on $\Gamma$ in the order of the roots.

We check Definition~\ref{def:pa-admissible}. Condition~(i) is~(a). For~(ii), every vertex is reachable by a chord; the unique least walks have least prefixes and coalescing suffixes by~(a). For~(iii), use the plane trees and stubs of~(c), with all points except the tips inside the query disk. Their rotations agree with the fan order, and a tree cannot contain both $y\to x$ and $x\to y$, so the leaving arc occupies its position.

For~(iv), the increasing chord block has $\iota(u)<\iota(u')<\iota(y')<\iota(y)$, and the decreasing block has $\iota(y')<\iota(y)<\iota(u)<\iota(u')$. In either case $u\to y'$ and $u'\to y$ cross; (b), with price shifts cancelling, gives the required strict Monge inequality. The connector block has no four-entry rectangle, and no edge has equal ends. For~(v), each chord block traverses its tails in increasing $\iota$ along one circular arc; the connector block has at most one edge into each vertex.

For~(vi), $\epsilon$ is the identity and incoming priorities are distinct. Each tight arc $u\to v$ extends $\pi_o(u)$ to a least-tuple walk. The backward-lexicographic rule selects the tight last arc of least priority, as required. Chords have no interior vertices. Although chords of the table may cross, chords in one $T^v$ do not; the common-drawing facts needed later are recorded in Section~\ref{sec:pa-anchors}.
\end{proof}

\paragraph{Last arcs in a disk table.} In a disk table the last arc of a least path from $o$ to $v\ne o$ is the tight arc into $v$ of least priority (condition~(vi) in the proof of Lemma~\ref{lem:pb-disk}). Several tight arcs may enter $v$, so the searches of Algorithm~\ref{alg:pa-mergerows} compare offers of equal value to one head by their tail priority $\varpi$, which is this priority (Section~\ref{sec:pa-delivery} and Algorithm~\ref{alg:pb-certified}). Inside a matrix this is one more trailing comparison by a row offset, which keeps every inequality of~\eqref{eq:pb-uncross} and Lemma~\ref{lem:pb-disk}(b). By Lemma~\ref{lem:pa-delivery}, the winning offer of each $v\ne o$ is the tight arc into it of least priority. The connector block has one entry in each row and each column, so its rectangles have one cell each.

\paragraph{The recursion.} In Algorithm~\ref{alg:pb-priceseam}, the procedure \textsc{Match} prices the first half $Q_1$ of the pairs in nesting order recursively and installs its connectors. Then the ends of the second half $Q_2$ lie on one face, and their distances form a table of the same kind. If the installed pairs came from the middle of the nesting order, the remaining ends would lie on two different faces.

\begin{algorithm}[H]
\caption{\textsc{CommonPrice}: a common price for the merge at $R$}\label{alg:pb-priceseam}
\fbox{\begin{minipage}{\dimexpr\linewidth-2\fboxsep-2\fboxrule\relax}\small
\begin{algorithmic}[1]
\Require the tables $d_{R_1}$, $d_{R_2}$ of the children of $R$; the separator vertices $s_0,\dots,s_{|S|-1}$ in the cyclic order of $\gamma_R$
\Ensure a common price $\psi$ on $\partial R_1\cup\partial R_2$
\Procedure{CommonPrice}{$d_{R_1},d_{R_2},S$}
\If{$S=\emptyset$} \label{ln:pb-a6-empty}
\State fix $x_i\in\partial R_i$ and \Return $\psi(v)\coloneqq d_{R_i}(x_i,v)$ for $v\in\partial R_i$, $i=1,2$
\EndIf
\Statex \AlgPhase{First connector}
\State $z\gets s_0$; compute the table $d_1$ of $\mathcal N_1$ on the copies of $S$ \label{ln:pb-a6-first} \Comment{Lemma~\ref{lem:pb-connector}}
\If{$|S|=1$}
\State $\varphi(z')\gets0$ and $\varphi(z'')\gets0$
\Else
\State $\varphi\gets$ \Call{Match}{$d_1$ restricted to the copies $s_i',s_i''$, $i\ge1$; $(s_1',s_1''),\dots,(s_{|S|-1}',s_{|S|-1}'')$} \label{ln:pb-a6-match} \Statex \hfill\(\triangleright\) Lemma~\ref{lem:pb-nested}
\State $\varphi(c)\gets\min_v[\varphi(v)+d_1(v,c)]$ for $c\in\{z',z''\}$, over the copies $v\notin\{z',z''\}$ \label{ln:pb-a6-bridge} \Statex \hfill\(\triangleright\) proof of Lemma~\ref{lem:pb-merge}
\EndIf
\Statex \AlgPhase{Separator and private vertices}
\State $\psi(s)\gets\varphi(s')$ for every $s\in S$ \label{ln:pb-a6-shared}
\State $\psi(v)\gets\min_{s\in S}[\psi(s)+d_{R_i}(s,v)]$ for $v\in\partial R_i\setminus S$, $i=1,2$ \label{ln:pb-a6-private} \Comment{Lemma~\ref{lem:pb-merge}}
\State \Return $\psi$
\EndProcedure
\Statex
\Procedure{Match}{$D$; $(x_1,y_1),\dots,(x_g,y_g)$} \Comment{vertices $x_1,\dots,x_g,y_g,\dots,y_1$; returns a price equal on each pair and feasible for $D$ (Lemma~\ref{lem:pb-nested})}
\If{$g=1$} \label{ln:pb-a6-base}
\State \Return $\varphi(x_1)\coloneqq0$, $\varphi(y_1)\coloneqq0$
\EndIf
\State $Q_1\gets$ the pairs $1,\dots,\lfloor g/2\rfloor$, $Q_2\gets$ the other pairs; $V_1,V_2\gets$ the ends of $Q_1,Q_2$ \label{ln:pb-a6-split}
\State $\varphi_{V_1}\gets$ \Call{Match}{$D[V_1,V_1]$; $Q_1$} \label{ln:pb-a6-half1}
\State $\varphi_0(v)\gets\min_{u\in V_1}[\varphi_{V_1}(u)+D(u,v)]$ for every vertex $v$ \label{ln:pb-a6-extend} \Comment{feasible for the chords and the connectors of $Q_1$}
\State $D'\gets$ the first coordinates of the distances among $V_2$ in the disk table with nested connectors formed by $D$, the connectors of $Q_1$, the roots $V_2$ and the price $\varphi_0$, by Algorithm~\ref{alg:pa-mergerows} \label{ln:pb-a6-rows} \Statex \hfill\(\triangleright\) Lemmas~\ref{lem:pb-disk}, \ref{lem:pa-rows}
\State $\varphi_{V_2}\gets$ \Call{Match}{$D'$; $Q_2$} \label{ln:pb-a6-half2}
\State $\varphi(v)\gets\min_{b\in V_2}[\varphi_{V_2}(b)+d^{Q_1}(b,v)]$ for every vertex $v$, where $d^{Q_1}$ is the distance by chords and the connectors of $Q_1$, computed by Dijkstra's algorithm with weights reduced by $\varphi_0$ \label{ln:pb-a6-seeded} \Statex \hfill\(\triangleright\) proof of Lemma~\ref{lem:pb-nested}
\State \Return $\varphi$
\EndProcedure
\end{algorithmic}
\end{minipage}}
\end{algorithm}

\paragraph{Correctness and cost.} Line~\ref{ln:pb-a6-empty} is correct because a row of a table without negative cycles satisfies the triangle inequality, and it takes $O(b_R)$ time. Line~\ref{ln:pb-a6-first} takes $O(|S|^2)$ time (Lemma~\ref{lem:pb-connector}(d)). Line~\ref{ln:pb-a6-match} returns a price that is feasible for $d_1$ on the copies $s_i',s_i''$, $i\ge1$, and equal on each pair, in $O(|S|^2)$ time (Lemma~\ref{lem:pb-nested}). Line~\ref{ln:pb-a6-bridge} extends it to the two copies of $z$ with equal values (Lemma~\ref{lem:pb-merge}). Lines~\ref{ln:pb-a6-shared}--\ref{ln:pb-a6-private} take $O(b_R|S|)$ time and yield a common price (Lemma~\ref{lem:pb-merge}). Inside \textsc{Match}, line~\ref{ln:pb-a6-base} is correct by (N2) below, line~\ref{ln:pb-a6-extend} takes $O(g^2)$ time and yields a price that is feasible for the chords and for the connectors of $Q_1$, line~\ref{ln:pb-a6-rows} takes $O(g^2)$ time by Lemma~\ref{lem:pa-rows}, and line~\ref{ln:pb-a6-seeded} runs Dijkstra's algorithm with an array on $2g$ vertices and $O(g^2)$ arcs, with nonnegative reduced weights and initial keys $\varphi_{V_2}(b)-\varphi_0(b)$ of either sign, in $O(g^2)$ time.

\paragraph{Order of the calls.} For $g\ge2$, both recursive calls of \textsc{Match} have fewer than $g$ pairs. The first returns $\varphi_{V_1}$ before line~\ref{ln:pb-a6-extend} computes $\varphi_0$; therefore $\varphi_0$ is available to the sole call of Algorithm~\ref{alg:pa-mergerows}, in line~\ref{ln:pb-a6-rows}. The resulting table $D'$ is then passed to the second recursive call, and both returned prices are available to line~\ref{ln:pb-a6-seeded}. The base case needs no price, and \textsc{MergeRows} never calls \textsc{Match}. At the hierarchy level, the child tables precede \textsc{CommonPrice}, which precedes the parent rows.

We now prove that the recursion assigns equal prices to the two members of every pair while preserving feasibility. The main cost is the row computation at each recursive call.

\begin{lemma}[Nested identifications]\label{lem:pb-nested}
Let $g\ge1$, and let $D$ be a real table on the vertices $x_1,\dots,x_g,y_g,\dots,y_1$ with the following properties.
\begin{enumerate}
\item[(N1)] $D$ is the restriction to the vertices of the distance function of a strongly connected network $\mathcal N$ drawn without crossings, and the vertices are accessible in this cyclic order from an open disk $\mathcal D$ that avoids the drawing.
\item[(N2)] Adding connectors between $x_i$ and $y_i$ for all $i$, drawn as disjoint arcs in $\mathcal D$, creates no directed cycle of negative weight.
\end{enumerate}
Then \textnormal{\textsc{Match}}$(D;(x_1,y_1),\dots,(x_g,y_g))$ returns a price $\varphi$ on the vertices with $\varphi(x_i)=\varphi(y_i)$ for all $i$ and $D(u,v)+\varphi(u)-\varphi(v)\ge0$ for all vertices $u\ne v$. Every call of Algorithm~\ref{alg:pa-mergerows} made by it runs on an admissible disk table with nested connectors and with a feasible price computed before the call. Its running time satisfies
\[
T(g)\ \le\ T(\lfloor g/2\rfloor)+T(\lceil g/2\rceil)+O(g^2)+W(2g),
\]
where $W(q)$ is the time of Algorithm~\ref{alg:pa-mergerows} on a disk table with nested connectors on $q$ vertices. Since $W(q)=O(q^2)$ by Lemma~\ref{lem:pa-rows}, $T(g)=O(g^2)$.
\end{lemma}

\begin{proof}
We use the following extension observation. If $d$ is a finite-valued directed distance function on a finite vertex set satisfying the triangle inequality and $d(v,v)=0$, and $p$ is feasible on a nonempty set $A$, then
\[
\bar p(v)\coloneqq\min_{a\in A}\{p(a)+d(a,v)\}
\]
extends $p$ and is feasible everywhere. Indeed, feasibility and the term $a=v$ give equality on $A$, while the triangle inequality gives $\bar p(v)\le\bar p(u)+d(u,v)$. The function $d$ may be asymmetric or negative.

By (N2), $\mathcal N$ has no negative cycle, so $D$ is such a distance function. We induct on $g$. For $g=1$, each directed path between the pair ends closes with the opposite zero connector; (N2) gives $D(x_1,y_1),D(y_1,x_1)\ge0$, so zero labels work.

Let $g\ge2$, $a\coloneqq\lfloor g/2\rfloor$, and let $V_1,V_2$ be as in line~\ref{ln:pb-a6-split}. The first-half table satisfies (N1) in the induced order on the same network and disk, and (N2) because it uses a subset of the connectors. Induction gives a feasible $\varphi_{V_1}$ equal on those pairs. The extension observation with $d=D$ gives precisely $\varphi_0$ in line~\ref{ln:pb-a6-extend}; it preserves these labels, so it is feasible for all chords and the connectors of $Q_1$.

\emph{Rows.} By (N1) and Lemma~\ref{lem:pb-realized}, $D$ is a disk table for the cyclic order of the vertices. Draw the connectors of $Q_1$ outside $\Delta_0$. The face $F_1$ bounded by the connector of $(x_a,y_a)$ and by the arc of the circle through $x_{a+1},\dots,x_g,y_g,\dots,y_{a+1}$ carries all vertices of $V_2$, the roots. With $\varphi_0$, Lemma~\ref{lem:pb-disk} shows that this is an admissible merge instance, so line~\ref{ln:pb-a6-rows} computes its distances. Every walk by chords and connectors expands into a walk of $\mathcal N$ plus the connectors of $Q_1$ with the same first coordinate; conversely, every walk of $\mathcal N$ plus these connectors between vertices splits at its vertices into connector arcs and subwalks of $\mathcal N$, each subwalk at least as heavy as the chord between its ends. Hence $D'$ is the restriction to $V_2$ of the distance function of $\mathcal N'\coloneqq\mathcal N$ plus the connectors of $Q_1$, drawn in $\mathcal D$.

\emph{Second half.} Draw the connector of $(x_i,y_i)$, $i\le a$, in $\mathcal D$ along the access arcs of $x_i$ and $y_i$ and around $o$ at distance $\varepsilon_i$, on the side of the outer pairs, with $\varepsilon_1>\dots>\varepsilon_a$; these arcs are disjoint and avoid the access arcs of $V_2$. Then the network $\mathcal N'$ is strongly connected and drawn without crossings. The part of $\mathcal D$ beyond the connector of $(x_a,y_a)$, on the side of $V_2$, is an open disk that avoids $\mathcal N'$, from which the vertices of $V_2$ are accessible in the order $x_{a+1},\dots,x_g,y_g,\dots,y_{a+1}$. So $D'$ satisfies (N1). It satisfies (N2), since $\mathcal N'$ plus the connectors of $Q_2$ is $\mathcal N$ plus all connectors. By induction, $\varphi_{V_2}$ is feasible for $D'$ and equal on the pairs of $Q_2$.

\emph{Final extension.} Apply the extension observation to $d=d^{Q_1}$, $A=V_2$ and $p=\varphi_{V_2}$. Since $d^{Q_1}|_{V_2\times V_2}=D'$, it gives the price $\varphi$ of line~\ref{ln:pb-a6-seeded}, preserves $\varphi_{V_2}$ and is feasible for all chords and installed connectors. Thus the pairs of $Q_2$ stay equal, and the zero connectors force equality on $Q_1$ as well. Line~\ref{ln:pb-a6-seeded} computes this extension by Dijkstra with nonnegative weights reduced by $\varphi_0$ and initial offsets $\varphi_{V_2}-\varphi_0$, which may be negative. Values on $V_1$ may change; only pairwise equality is required.

\emph{Time.} Besides the two recursive calls, a call copies $D[V_1,V_1]$, computes $\varphi_0$ and runs Dijkstra's algorithm, each in $O(g^2)$ time, and makes one call of Algorithm~\ref{alg:pa-mergerows} on $2g$ vertices. This gives the recurrence. If its additive term is at most $c\,g^2$ and $T(1)\le c$, then $T(g)\le C g^2$ for $C\ge 8c/3$, because $\lfloor g/2\rfloor^2+\lceil g/2\rceil^2\le(g^2+1)/2\le5g^2/8$ for $g\ge2$.
\end{proof}

\subsection{One priced merge}\label{sec:pb-merge}

We combine the common price construction with the row computation to prove the merge bound used in Algorithm~\ref{alg:fr-price}.

\begin{lemma}[One priced merge]\label{lem:pb-merge}
Assume the hypotheses of Theorem~\ref{thm:sp-price}. Let $R$ be an internal node of $\mathcal T$ with children $R_1,R_2$ whose summaries are given. Algorithm~\ref{alg:pb-priceseam} computes a common price $\psi_R$ on $\partial R_1\cup\partial R_2$ in $O(b_R^2)$ time. With $\psi_R$, Algorithm~\ref{alg:pa-mergerows}, run on every query face of $R$ in both orientations, computes the summary of $R$. The total time is $O(|R|+b_R^2)$.
\end{lemma}

\begin{proof}
If $S=\emptyset$, the two tables share no vertex, and each row $d_{R_i}(x_i,\cdot)$ is feasible for $d_{R_i}$ by the triangle inequality. Let $S\ne\emptyset$.

\emph{The copies.} For $|S|\ge2$, Lemma~\ref{lem:pb-connector}(a)--(c) gives (N1),(N2) for $d_1$ on the copies $s_i',s_i''$ with $i\ge1$ (the \emph{pending copies}). Lemma~\ref{lem:pb-nested} returns a feasible price equal on each pending pair. Extend it to all copies using $d_1$, by the extension observation in that lemma's proof. This is line~\ref{ln:pb-a6-bridge}; it preserves the pending labels, and $d_1(v,z')=d_1(v,z'')$ forces equal new labels at $z',z''$. Hence the price is feasible on all copies and equal on every pair. For $|S|=1$, zero labels have these properties.

\emph{Separator vertices.} For $s,t\in S$, Lemma~\ref{lem:pb-connector}(a) gives $d_{R_1}(s,t)=d_1(s',t')\ge\varphi(t')-\varphi(s')=\psi(t)-\psi(s)$, and in the same way $d_{R_2}(s,t)=d_1(s'',t'')\ge\psi(t)-\psi(s)$.

\emph{Private vertices.} In each child apply the same extension observation to $d_{R_i}$ and the feasible labels on $S$. It gives line~\ref{ln:pb-a6-private}, preserves the labels on $S$ and satisfies every child-table inequality, including those directed back into $S$. Outside $S$ each boundary vertex belongs to only one child, so the two extensions agree wherever both are defined. They form the common price $\psi_R$, computed in $O(b_R^2)$ time by Lemma~\ref{lem:pb-nested} and the costs listed after Algorithm~\ref{alg:pb-priceseam}.

\emph{The summary.} With $\psi_R$ extended by zeros, the child merge at $R$ is an admissible merge instance in both orientations (Lemma~\ref{lem:pa-childmerge} and the paragraph after Algorithm~\ref{alg:pa-mergerows}); in the reverse orientation the price is $-\psi_R$. Since $\psi_R$ is a common price, Lemma~\ref{lem:pa-rows}(b) applies with $\psi_R$ and yields items (a)--(e) and (g) of the summary of $R$ in $O(|R|+b_R^2)$ time; $\psi_R$ is item~(f) (Definition~\ref{def:fr-summary}).
\end{proof}

\subsection{The global price}\label{sec:pb-global}

Each $\psi_R$ is feasible for the two child tables at $R$, but prices computed at different nodes need not agree. We show how to extend the values already fixed at a parent to both child boundaries. Repeating this step from the root down gives one feasible price on the whole graph.

\begin{lemma}[Downward extension]\label{lem:pb-extend}
Assume the hypotheses of Theorem~\ref{thm:sp-price}. Let $R$ be an internal node of $\mathcal T$ with common price $\psi_R$ (Lemma~\ref{lem:pb-merge}), and let $\varphi$ be prescribed on $\partial R$ with $\varphi(y)\le\varphi(x)+d_R(x,y)$ for all $x,y\in\partial R$. If $\partial R\ne\emptyset$, run Dijkstra's algorithm on the union of the two child tables with weights reduced by $\psi_R$, seeding only $x\in\partial R$ with key $\varphi(x)-\psi_R(x)$, and add $\psi_R$ to the results. If $\partial R=\emptyset$, set $\varphi'=\psi_R$. The resulting function $\varphi'$ on $B_R$ extends $\varphi$ and satisfies $\varphi'(y)\le\varphi'(x)+d_{R_i}(x,y)$ for $i\in\{1,2\}$ and all $x,y\in\partial R_i$. At a leaf use $R$ itself and any feasible price of $R$ in place of the table union and $\psi_R$; the result is feasible on all leaf arcs and extends $\varphi$. Over all nodes these computations take $O(\sum_R(|R|+b_R^2))$ time.
\end{lemma}

\begin{proof}
Distances on $B_R$ in the union of the child tables are finite and equal to $d_R$: table walks expand into walks of $R$, and paths of $R$ split into child paths at their separator vertices (Lemma~\ref{lem:pa-childmerge}). For nonempty $\partial R$, apply the extension observation in the proof of Lemma~\ref{lem:pb-nested} to this distance function and the prescribed labels. It gives
\[
\varphi'(v)=\min_{x\in\partial R}\{\varphi(x)+d_R(x,v)\},
\]
which preserves those labels and satisfies every child-table inequality. Reduced edges are nonnegative, so the stated Dijkstra computation evaluates this minimum after adding back $\psi_R$; the initial offsets may be negative. For empty boundary, the common price itself suffices.

At a leaf the same observation applies to its finite distance function, with a feasible price found by Bellman--Ford. Dense Dijkstra costs $O(b_R^2)$ at an internal node; leaves have constant size and cost $O(1)$ each.
\end{proof}

The seeding by prescribed offsets is the super-source device used, for the pieces of an $r$-division, in \cite[Section~5, Lemma~5.4]{Kar23}.

\paragraph{One label per vertex.} Apply Lemma~\ref{lem:pb-extend} in preorder from the empty root boundary, passing the values on $\partial R_i\subseteq B_R$ to each child. Its table inequalities make these valid prescribed labels. By Lemma~\ref{lem:pa-hierarchy}(c), a vertex of $\partial R$ or $B_R$ that lies in a child is on that child's boundary; hence an assigned value is inherited unchanged by every descendant containing the vertex. If two containing pieces are incomparable, the vertex lies in both children of their lowest common ancestor, thus in both boundaries and in $B_R$ there. It was therefore assigned at that ancestor or earlier. All assignments are consistent, giving one value per vertex of $G^+$.

\begin{proof}[Proof of Theorem~\ref{thm:sp-price}]
Construct the augmented plane graph $G^+$ and its hierarchy by Lemma~\ref{lem:pa-hierarchy}. Its piece distances are finite: pieces are strongly connected, cycles using added arcs have positive weight, and all other cycles come from $G$. With the tie rule of Lemma~\ref{lem:pa-preferred}, compute the constant-size leaf summaries directly and the internal summaries in postorder by Lemma~\ref{lem:pb-merge}. Apply Lemma~\ref{lem:pb-extend} in preorder. The preceding consistency argument gives one label per vertex. Every arc belongs to a leaf, where its price inequality holds, so the labels are feasible throughout $G^+$ and restrict to a feasible price on $G$ by Lemma~\ref{lem:pa-hierarchy}(a). The hierarchy and the two passes of Algorithm~\ref{alg:fr-price} take $O(n\log(n+2))$ time by Lemma~\ref{lem:pa-hierarchy}(d). Storing all summaries uses $O(n\log(n+2))$ words as counted in Section~\ref{sec:sp-algorithm}.
\end{proof}

\begin{proof}[Proof of Corollary~\ref{cor:fr-sssp}]
Compute a feasible price $\varphi$ by Theorem~\ref{thm:sp-price}. After the degree and reachability reductions of Section~\ref{sec:sp-conventions}, applied to the nonnegative weights $w_\varphi$, one linear-time single-source computation~\cite[Corollary~3.24]{HKRS} gives the reduced distances $\delta(v)$ from $s$. For each reachable $v$, telescoping gives $d_G(s,v)=\delta(v)-\varphi(s)+\varphi(v)$, and unreachable vertices have distance $+\infty$. Every reachable vertex has a shortest path of tight arcs. A search from $s$ following arcs $uv$ with $\delta(u)+w_\varphi(uv)=\delta(v)$ therefore spans precisely those vertices in $O(n)$ time. Its discovery edges form a shortest-path tree even when the tight arcs contain a zero-weight cycle.
\end{proof}

\section{Recognizing a negative cycle}\label{sec:sp-negcycle}

Theorem~\ref{thm:sp-price} is a promise statement, like \cite[Theorem~1]{MW}: if some directed cycle has negative total weight, its output is not specified. We now show how to recognize a violation of this promise within the same asymptotic time bound.

\begin{proposition}[Recognizing a negative cycle]\label{prop:sp-negcycle}
Let $G$ and $w$ be as in Theorem~\ref{thm:sp-price}, except that directed cycles of negative total weight are allowed. With the bounded execution and final verification described below, Algorithm~\ref{alg:fr-price} decides in $O(n\log(n+2))$ time whether $G$ has a directed cycle of negative total weight, without exhibiting one, and otherwise returns a feasible price function for $w$.
\end{proposition}

\begin{proof}
Fix an implementation of Algorithm~\ref{alg:fr-price} and a constant $C$ for which its proved running time, on every promised input, is at most $C n\lceil\log_2(n+2)\rceil$. Simulate at most that many steps. Reject a missing or malformed output, an out-of-range index or a word operation outside the implementation's stated bounds. Reject also if another step would exceed the budget. If it returns one real label $\varphi(v)$ for each vertex, accept precisely when
\[
w(uv)+\varphi(u)-\varphi(v)\ge0\qquad\text{for every arc }uv.
\]
The counter and guards cost constant time per operation and use $O(\log(n+2))$-bit integers. The final scan takes $O(n)$ time.

If $G$ has no negative cycle, Theorem~\ref{thm:sp-price} guarantees valid execution within the budget and a feasible returned price, so the test accepts. Conversely, any accepted labels are a feasible price; summing their inequalities around a directed cycle cancels the labels and proves that its weight is nonnegative. Thus acceptance is equivalent to absence of a negative cycle, regardless of the algorithm's behavior off the promise. On acceptance return $\varphi$; on rejection report that a negative cycle exists. No cycle is exhibited.
\end{proof}

\appendix
\renewcommand{\thesection}{S\Alph{section}}
\renewcommand{\theHsection}{supplement.appendix.\Alph{section}}

\section{The hierarchy sum, winding bands and primitive fans}\label{app:pa-geometry}

This appendix proves the bound on the hierarchy sum $\sum_x(n_x+b_x^2)$ used in the proof of Lemma~\ref{lem:pa-hierarchy}, and Lemmas~\ref{lem:pa-bands} and~\ref{lem:pa-fans}. The bound of Lemma~\ref{lem:pa-sum} is asserted for decompositions of this kind in~\cite[Section~4.1]{KS21}. We include a proof because our decomposition modifies~\cite[Algorithm~1]{KMS13} and the proof uses only the recurrences~\eqref{eq:pa-rec}; the grouping into blocks of three levels follows~\cite[proof of Lemma~8]{KMS13}.

\subsection{The hierarchy sum}

We prove the bound on the total merge cost by summing the sizes of the pieces and the squares of their boundary sizes over the decomposition tree.

\begin{lemma}\label{lem:pa-sum}
Let $\paTr$ be a binary tree, rooted at a node of depth $0$, whose nodes $x$ carry integers $n_x\ge1$ and $b_x\ge0$ with $n_{x_i}\le n_x$ for the children $x_i$ of $x$, $b_x\le n_x$, $b_x=0$ at the root, and the recurrences~\eqref{eq:pa-rec} with a constant $c\ge1$ at every internal node, where $\ell(x)$ is the depth. That is, for every internal node $x$ with children $x_1,x_2$: (R1) $n_{x_1}+n_{x_2}\le n_x+c\sqrt{n_x}$; (R2) $b_{x_1}+b_{x_2}\le b_x+2c\sqrt{n_x}$; (R3) $\max_in_{x_i}\le\frac34n_x+c\sqrt{n_x}$ if $\ell(x)\equiv0\pmod3$; (R4) $\max_ib_{x_i}\le\frac34b_x+2c\sqrt{n_x}$ if $\ell(x)\equiv1\pmod3$. Let $s\ge400c^2$, and let the leaves be exactly the nodes with $n_x\le s$. Then $\sum_x(n_x+b_x^2)\le AN\log_2N+DN$ for $N$ the value of $n$ at the root and constants $A,D$ that depend only on $c$ and $s$.
\end{lemma}

\begin{proof}
Group three levels at a time. At every internal node of depth $0\bmod 3$, (R3) and $s\ge400c^2$ give $n_{x_i}\le4n_x/5$; sizes never increase between these levels. For any fixed $n_0\ge s$, every subtree starting with $n_x\le n_0$ therefore has bounded depth and, since $b_z\le n_z$, bounded total cost.

Call a node of depth $0\bmod3$ with $n_x>n_0$ a block root. Unless the whole tree is small, the block roots form a tree: the parent is the ancestor three levels higher. Fix a block root and put $n=n_x$, $b=b_x$. Up to the next block roots there are at most seven nodes at relative depths $0,1,2$, each with $n_z\le n$ and $b_z\le b+4c\sqrt n$ by (R2). Small subtrees first met within three levels add only bounded cost. Thus the block costs $O(n+b^2)$, including incomplete blocks.

For its block children $J$, (R1)--(R4) give
\[
 n_y\le4n/5,\quad \sum_J n_y\le n+7c\sqrt n,\quad
 b_y\le3b/4+6c\sqrt n,\quad \sum_J b_y\le b+14c\sqrt n .
\]
The sums allow one error per internal node in the three levels; the bound on an individual $b_y$ uses (R4) at relative depth one. Multiplying the last two bounds and absorbing the mixed term by Young's inequality gives $\sum_J b_y^2\le(7/8)b^2+K_c n$. For $g(n)=n\log_2 n$, choose $n_0$ large enough, depending only on $c,s$, that
\[
 \sum_J g(n_y)\le(n+7c\sqrt n)\log_2(4n/5)\le g(n)-n/5 .
\]
Sum the last inequality over block roots. Every nonroot term cancels with its occurrence as a child, giving $\sum_x n_x\le5g(N)$, where $x$ ranges over the block roots. The same cancellation for $b^2$, with root boundary zero, gives $\sum_x b_x^2\le8K_c\sum_x n_x$, with both sums again over the block roots. Summing the block costs proves the claim; the bounded small-root case is absorbed by $DN$.
\end{proof}

For $\paTr$, Lemma~\ref{lem:pa-hierarchy} verifies these hypotheses with $N=n^+$, including separators through hole centres and boundary vertices incident with several holes, each counted once.

\subsection{Proof of Lemma~\ref{lem:pa-bands}}

\emph{Stubs.} Draw in every hole $f$ of $R$ a circle $\Gamma_f$ close to its boundary and pairwise disjoint stubs from the chosen corners on $f$ to $\Gamma_f$, with the tips in the walk order of $f$. A stub meets $R$ only at its corner, so stubs separate repeated occurrences of a vertex.

\emph{(a)} The closed disk $\Delta_f$ bounded by $\Gamma_f$ that contains $R$ contains every preferred path with its two stubs. Let $x<x'<y<y'$ in the order of $f$. The paths $\rho_R(x,y)$ and $\rho_R(x',y')$, each with its two stubs, join interleaved points of $\partial\Delta_f$, so they meet; as stubs are disjoint and meet $R$ only at their corners, they meet in a vertex $z$ of $R$. The walks $\rho_R(x,z)\rho_R(z,y')$ and $\rho_R(x',z)\rho_R(z,y)$ show $d_R(x,y)+d_R(x',y')\succeq d_R(x,y')+d_R(x',y)$, the Monge inequality after the columns are reversed. The entries with $x$ after $y$ are treated in the same way.

\emph{(b)} Capping the other holes, $R$ and the stubs of $f$ and $f'$ lie in the closed annulus $\mathcal A$ between $\Gamma_f$ and $\Gamma_{f'}$. Fix a curve $\kappa$ in $\mathcal A$ from $\Gamma_f$ to $\Gamma_{f'}$ that avoids the stubs and whose ends lie just before the tips of the first chosen occurrences of $f$ and $f'$ in walk order, and let $\widetilde{\mathcal A}$ be the universal cover, a strip whose two boundary lines cover $\Gamma_f$ and $\Gamma_{f'}$, with deck translation $\tau$ by one turn in the direction in which a path crossing $\kappa$ from its left to its right moves. Let $f$ and $f'$ carry $a$ and $c'$ chosen occurrences. Number the sources $x_1,\dots,x_a$ on $f$ and the targets $y_1,\dots,y_{c'}$ on $f'$ in the directions in which $\tau$ moves the two lines forward, starting at $\kappa$; these are the reverse walk order on $f$ and the walk order on $f'$. Lift the source tips to positions $i$ on the lower line and the target tips to positions $j+c'k$ on the upper line, $k\in\mathbb Z$. The path $\rho_R(x_i,y_j)$ with its stubs lifts from the source at position $i$ to a target at position $j+c'k(i,j)$, and $k(i,j)$ is its algebraic crossing number with $\kappa$, that is $z_\kappa(\rho_R(x_i,y_j))$ for the cut of $R$ traced by $\kappa$; by the remark after Lemma~\ref{lem:pa-cuts} it is a combination of stored cut coordinates plus a gradient computed in $O(|R|)$ time.

Fix $i$. The preferred paths from $x_i$ to all $y_j$ form an out-tree (Lemma~\ref{lem:pa-preferred}); with the stubs it is a tree $U$ in $\mathcal A$. Its lift $\widetilde U$ through the source at position $i$ is disjoint from all translates $\tau^q\widetilde U$, $q\ne0$, because $U$ is simply connected. Suppose that the upper leaves of $\widetilde U$ at positions $p<p'$ satisfy $p'-p\ge c'$. Equality would place one target twice in $\widetilde U$. If $p'-p>c'$, the path of $\widetilde U$ from position $i$ below to $p'$ above and the path of $\tau\widetilde U$ from position $i+a$ below to $p+c'<p'$ above join interleaved boundary points of the strip, so $\widetilde U$ and $\tau\widetilde U$ meet, a contradiction. Hence the positions $j+c'k(i,j)$ span less than $c'$, and for $j<j'$ we get $k(i,j')-k(i,j)\in\{-1,0\}$. The in-trees at the targets give in the same way $k(i',j)-k(i,j)\in\{0,1\}$ for $i<i'$. So $k$ differs from $k(1,1)$ by $-1$, $0$ or $1$ everywhere, $\{j:k(i,j)\ge\sigma\}$ is a prefix of every row that grows with $i$, and every band meets every row and every column in an interval with nondecreasing endpoints.

Let $i<i'$, $j<j'$ with all four entries in the band of sheet $\sigma$. The lifts of $\rho_R(x_i,y_{j'})$ and $\rho_R(x_{i'},y_j)$ end at $j'+c'\sigma>j+c'\sigma$ and start at $i<i'$, so they meet in the lift of a vertex $z$. Exchanging the suffixes at $z$ and projecting gives walks of $R$ from $x_i$ to $y_j$ and from $x_{i'}$ to $y_{j'}$, so $d_R(x_i,y_j)+d_R(x_{i'},y_{j'})\preceq d_R(x_i,y_{j'})+d_R(x_{i'},y_j)$, the Monge inequality in these orders.
\subsection{Proof of Lemma~\ref{lem:pa-fans}}

\emph{(a)} Split $\rho_R(x,y)$ at its vertices of $B_R$. Every inner vertex of a resulting segment belongs to only one child, since $V(R_1)\cap V(R_2)\subseteq B_R$. Consecutive edges therefore lie in the same child; otherwise their common vertex would belong to both children. Thus each segment lies in one child $R_i$ (a one-edge segment may lie in both). Subpath consistency makes it the preferred path of $R_i$ between its ends, and it has no inner vertex of $B_R$, so it is a primitive expansion. Conversely, a least expansion equals $\rho_R(x,y)$ by uniqueness. Its primitive edges must split this path at exactly its vertices of $B_R$, and hence are uniquely determined; a separator dart stored by both children is identified.

\emph{(b)} The union of the preferred paths from the given sources to $v$ is an in-tree, by uniqueness and subpath consistency (Lemma~\ref{lem:pa-preferred}), and it is a plane tree because $R$ is plane. Let $x\in B_R$ lie on it and let $e_1,\dots,e_t$ be the primitive edges into $x$ used by it. Their expansions are branches of the truncated tree of their child at $x$. Expansions from different children meet only at $x$: an inner vertex or edge in common would put a vertex of both children, hence of $B_R$, inside a primitive edge, unless both are the same separator dart, which is identified. So the expansions of $e_1,\dots,e_t$ form a subtree of the fan tree of $x$, and the part of the union tree beyond the tail of $e_s$ meets the rest of the tree only at that tail. Walking around this subtree from $x$ meets the attachment points in the contour order of $e_1,\dots,e_t$, and the subtrees attached there appear around $x$ in the same order.

\emph{(c) Fans.} For a child $R_i$ and $x\in\partial R_i$, the vertices of $B_R$ in $R_i$ are exactly those of $\partial R_i$, all of which are kept in the marked reverse tree $Y^{(i)}_x$ of $R_i$. The primitive edges of $R_i$ into $x$ are therefore the paths of $Y^{(i)}_x$ from $x$ to the first vertex of $\partial R_i$ on each branch. A depth-first search of $Y^{(i)}_x$ from $x$ that visits the edges at every vertex in their stored rotation order and stops at vertices of $\partial R_i$ lists them in contour order, with their first and last darts taken from the stored end darts; it costs $O(|\partial R_i|)$. The fan of $x$ is obtained by merging the lists of the two children by the rotation rank of their last darts at $x$, keeping the order within each group of equal last darts; the rotation ranks of all darts at all vertices of $B_R$ are computed by one scan of the rotations of $R$, in $O(|R|)$ time. The positions of the primitive edges leaving $x$ are found in the same way from the forward trees. Over all $x\in B_R$ this is $O(|R|+b_R^2)$.

\emph{(c) Marked trees of $R$.} Fix $v\in\partial R$. The reverse run of Algorithm~\ref{alg:pa-mergerows} from $v$ gives, for every $u\in B_R$, the first primitive edge of $\rho_R(u,v)$, hence the in-tree to $v$ on $B_R$ whose edges are primitive. Keep its part spanned by $\partial R$. For each of its vertices $x$ and each child $R_i$, let $U$ be the set of tree vertices whose edge to $x$ is a primitive edge of $R_i$. The union of their expansions is the subtree of $Y^{(i)}_x$ spanned by $x$ and $U$, which is built as a compressed tree in $O(1+|U|)$ time from the preorder of $U$ by lowest common ancestor and level ancestor queries in $Y^{(i)}_x$, after linear preprocessing of $Y^{(i)}_x$; each of its edges inherits its end darts, the dart at the upper end being found by one level ancestor query. These subtrees have interiors that are disjoint outside $B_R$ for different $x$, because a vertex of the tree of $v$ outside $B_R$ has a unique nearest vertex of $B_R$ towards $v$, and for one $x$ the two children meet only at $x$. Their union is therefore the tree of preferred paths to $v$ with all vertices of $B_R$ and all branch points kept. At every vertex of $B_R$, the entering and leaving compressed edges are ordered by the rotation ranks of their end darts. Sorting the vertex sets $U$ of all $x$ together by stable counting passes on keys (child, $x$, preorder rank), each of range $O(b_R)$, costs $O(b_R)$ per target. Finally remove the leaves outside $\partial R$ and suppress the vertices of degree two outside $\partial R$, concatenating edges and keeping their outer end darts. This gives $Y_v$ in $O(b_R)$ time per target after $O(|R|+b_R^2)$ preprocessing for all trees $Y^{(i)}_x$; the forward trees are obtained in the same way from the forward runs. In total the cost is $O(|R|+b_R^2)$. \hfill$\square$

\section{Loop counts on separators, holes and the query face}\label{app:pb-loops}

This appendix completes the proof of Lemma~\ref{lem:pb-loops}. Section~\ref{sec:pb-loops} proved Claims~1--4 and the start value in case (I3). Here we treat the separator through the query face (case (I1)), separators through other holes (case (I2)), edges shared by the two children, the disk table with nested connectors, and the reverse orientation. Throughout, $Z$, $\Phi_o$, $b$, the contour $C_B$, the probes and Table~\ref{tab:pb-events} are as in Section~\ref{sec:pb-loops}.

\subsection{The separator traverses the query face}\label{app:pb-query}

Suppose $\gamma_R$ traverses $F$. By (S2) it enters the interior of $F$ along a spoke from a vertex $u$ of $F$ to the artificial centre $x_F$, and leaves along a spoke from $x_F$ to a vertex $u'$ of $F$ at a different corner, possibly $u'=u$; it meets the interior of $F$ nowhere else. The query circle $\Gamma$ and the stubs are drawn after $\gamma_R$. The circle runs in a thin annulus along the boundary of $F$, so it crosses each spoke exactly once, transversally, and $x_F$ lies beyond $\Gamma$. The stubs are short arcs across the same annulus; they avoid the spokes, except that a stub at $u$ or $u'$ starts in the same corner as a spoke and is drawn on one fixed side of it.

\emph{Start value.} The points beyond $\Gamma$ form a connected set that avoids $Z$, on which $\pbwind(Z,\cdot)=0$. The part of $C_B$ near $x_F$ lies there, so (I1) starts with the correct value $0$.

\emph{Events.} By Claim~4, $C_B$ crosses $\Gamma$ exactly twice, near the two points where the spokes cross $\Gamma$: once from outside into the query disk and once back. The only part of $\Gamma$ in $Z$ is $\gamma(a,a')$, with multiplicity $b$ and with the query disk on its left. So a crossing at a point of $\gamma(a,a')$ changes the winding number by $+b$ when entering and by $-b$ when leaving, and a crossing elsewhere on $\Gamma$ changes nothing. Whether a crossing point lies on $\gamma(a,a')$ is decided in $O(1)$ time from its precomputed position among the tips. The $B$-sector of $u$, and of $u'$ if $u'\ne u$, is bounded by a spoke. A stub at $u$ or $u'$ that lies on the $B$-side of the spoke is crossed on the small arc, as in the second and third rows of Table~\ref{tab:pb-events}, and otherwise not. These are the only events besides those of the first row.

\emph{One passage.} Because the separator passes through the interior of $F$ only once \cite[proof of Lemma~5]{KMS13}, there are only two events on $\Gamma$ per gap, so the walk still costs $O(b)$. Claim~2 applies unchanged to probes in $F$, since $Z$ contains no spoke.

\subsection{The separator traverses other holes}\label{app:pb-holes}

Suppose $\gamma_R$ traverses a hole $f\ne F$ of $R$, along two spokes from the centre of $f$. The part of $C_B$ along these spokes runs in the open face $f$, which $Z$ does not meet (Claim~3). So $\pbwind(Z,\cdot)=\omega_f$ there, the value computed in line~\ref{ln:pb-a4-holes} by the cut $\kappa_f$, whose ends lie in holes of both children; hence (I2) starts with the correct value. The corners of $f$ in the $B$-sectors of the two spoke ends contain nothing of $Z$. So the targets of a hole of $R$ split by $\gamma_R$ are probed in its open face by (P2), with the value $\omega_f$.

\subsection{Edges shared by the two children}\label{app:pb-shared}

An edge $e=\{p,q\}$ on $\gamma_R$ belongs to both children but has one fixed owner. Its ends are targets, so any primitive expansion using it consists of $e$ alone. The contour $C_B$ avoids $\gamma_R$ and never crosses $e$. Reference cuts count it by its owner's formula: $\kappa_f$ uses that copy, and~\eqref{eq:pb-start} counts $e_0$ once for $\kappa_0$. The doubled drawing in the collar of Section~\ref{sec:pb-collar} is used only for pricing, not for these counts.

\subsection{The disk table with nested connectors}\label{app:pb-disk}

Let the instance be a disk table with nested connectors on $N$ vertices (Section~\ref{sec:pb-nested}), with query face $F$ and roots on $F$. By Lemma~\ref{lem:pb-disk}, Lemmas~\ref{lem:pb-cells}--\ref{lem:pb-rank} hold, and~\eqref{eq:pb-circulation} holds with the chords and connector arcs as arcs. The chords lie inside $\Delta_0$; the connectors and the stubs lie outside.

\emph{Contour and probes.} Let $C_\partial$ be a closed curve outside $\Delta_0$, within distance $\varepsilon$ of its boundary circle, oriented so that the outside of $\Delta_0$ lies on its left. At each vertex $x$ it follows a small arc around $x$ outside $\Delta_0$. The probe of every vertex $v$ is the point of $C_\partial$ at the end of the small arc at $v$. A short segment to $v$ inside the corner meets nothing else, so this is a probe in the sense of Section~\ref{sec:pb-loops-bound}.

\emph{Events.} The contour crosses no chord, since chords lie inside $\Delta_0$, and it does not cross $\Gamma$, which runs at a positive distance from the circle. On the small arc at a vertex $x$ it crosses the connector at $x$, if one is installed, once, with change $Z(y\to x)-Z(x\to y)$ for the other end $y$. It crosses $\sigma(a')$ at $a'$ with change $+b$ and $\sigma(a)$ at $a$ with change $-b$. These are the rows of Table~\ref{tab:pb-events}, with the outside of $\Delta_0$ in the role of $B$, and the proof of Claim~4 applies verbatim.

\emph{Start.} Choose a point $r_0$ of $C_\partial$ in $F$, between two consecutive vertices. By Claim~2, applied to the annulus between the boundary of $F$ and $\Gamma$, $\pbwind(Z,r_0)=b$ if the last stub before $r_0$, in the orientation of $\Gamma$, is that of $a$ or of an inner root of the gap, and $0$ otherwise.

\emph{Cost.} The events are recorded from the tree edges that are connector arcs, two per arc, and from the two anchor stubs. One pass around the $N$ vertices yields all $\nu(v)$ in $O(N)$ time per gap, after $O(N)$ preprocessing for the cyclic positions of the vertices, connectors and stubs.

\emph{The first connector.} Algorithm~\ref{alg:pb-priceseam} installs the connector at $z$ before \textsc{Match} is called. Every instance passed to Algorithm~\ref{alg:pa-mergerows} in Section~\ref{sec:pb-price} is therefore a single disk table with nested connectors, as above.

\subsection{The reverse orientation}\label{app:pb-reverse}

For the child merge, Algorithm~\ref{alg:pa-mergerows} also computes the rows into each root, on the reverse orientation defined after Algorithm~\ref{alg:pa-mergerows}: every arc is reversed and keeps its tuple, the price is $-\psi$, and the drawing, the numbering of the roots and the orientation of $\Gamma$ are unchanged. Least paths of the reversed instance are the reversed least paths (Lemma~\ref{lem:pa-preferred}). All definitions and proofs of Section~\ref{sec:pb-rank} and of this appendix apply to it without change. The trees of the anchors become the trees of least paths into them, and the darts in Table~\ref{tab:pb-events} are reversed. Algorithm~\ref{alg:pb-priceseam} uses only forward rows of disk tables.

\section{The height system and the end gadgets}\label{app:ra-heights}

This and the next appendix use the article's routing notation (Sections~\extref{sec:ra-supports}--\extref{sec:ra-gates}) and refer to its statements by their numbers, without the prefix S. Their proofs are independent of the pricing construction.

We first prove Lemma~\extref{lem:ra-faces} by counting source and sink corners. We then prove Lemma~\extref{lem:ra-gadgets}(a) and~(b), complete the proof of Lemma~\extref{lem:ra-heights} and establish the properties of the ordinary constraint graph needed for Lemmas~\extref{lem:ra-window} and~\extref{lem:ra-buckets}. Finally we prove Lemma~\extref{lem:ra-window}.

\begin{proof}[Proof of Lemma~\extref{lem:ra-faces} of the article (facial chains and gates)]
Let $\Phi(E)$ be the set of faces of $E$; Euler's formula gives $|V(E)|-|A(E)|+|\Phi(E)|=2$. At a vertex $v$ with $k_v$ maximal cyclic runs of entering darts in its rotation, the number of source corners plus sink corners at $v$ is $\deg(v)-2k_v\le\deg(v)-2$ if $v$ has both entering and leaving darts, and $\deg(v)$ at the source and at the sink. Summing, the total number of source and sink corners is at most $2|A(E)|-2(|V(E)|-2)=2|\Phi(E)|$.

On the other hand, every face has at least one source corner and one sink corner. Walk around its boundary and mark each dart $+$ if it is traversed in its own direction and $-$ otherwise. Not all marks are equal, because a closed walk along darts in their own direction, or all against it, would contain a directed cycle. A corner between a $-$ dart and a following $+$ dart is a source corner, and one between a $+$ dart and a following $-$ dart is a sink corner. Hence the total is at least $2|\Phi(E)|$.

So equality holds throughout: every vertex other than the source and the sink has $k_v=1$, and every face $f$ has exactly one source corner and one sink corner. The marks around $f$ therefore form one block of $+$ and one block of $-$. The $+$ block is a directed walk from $\alpha_f$ to $\beta_f$, and the $-$ block, read backwards, is another; both are paths, since $E$ is acyclic. Each starts at $\alpha_f$ and ends at $\beta_f$, so these two vertices occur only at the two extreme corners, and $\alpha_f\ne\beta_f$.

Let $z\ne\alpha_f,\beta_f$ occur on both chains. Its two occurrences are different corners of $f$. A closed curve that runs inside $f$ from one of these corners to the other and returns through $z$ meets $E$ only in $z$. On each of its sides lies at least one dart at $z$, and hence a vertex other than $z$; any path between two such vertices must cross the curve, so it passes through $z$, and $z$ is a cut vertex. In an acyclic digraph with a single source and a single sink, every vertex is reachable from the source and reaches the sink. Take a component of $E-z$ that does not contain the source, and a vertex $x$ in it. A directed path from the source to $x$ passes through $z$. If the sink were not in this component, a directed path from $x$ to the sink would also pass through $z$, giving a directed closed walk through $z$ and $x$. So the sink lies in every such component, and $z$ separates the source from the sink. Finally, if the gates $z,z'$ occurred as $z$ before $z'$ on one chain and $z'$ before $z$ on the other, then $z$ and $z'$ would reach each other, which is impossible in an acyclic digraph.
\end{proof}

\subsection{Disjoint end disks}\label{app:ra-disks}

Work on the sphere with the drawing of $\widetilde G$. Let $N^-$ and $N^+$ be disjoint closed regular neighborhoods of the drawings of $E^-$ and $E^+$, thin enough to meet no other vertex and to meet every other arc of $\widetilde G$ only in a segment at an end of the arc that lies in $E^\pm$. Each $N^\pm$ is a closed disk with holes, and its boundary circles run inside the faces of $E^\pm$, one circle along each face. By Lemma~\extref{lem:ra-endgraphs}(b) the connected graph $\widetilde G-V(E^-)$ lies in the active face $f^\star$ of $E^-$, so it lies in one component $\Sigma^-$ of the complement of $N^-$, namely the one bounded by the circle along $f^\star$. Put $\Delta^-\coloneqq S^2\setminus\Sigma^-$. It is a closed disk, being the complement of an open disk bounded by a simple closed curve, and it contains $N^-$; it consists of $N^-$ and the regions of all other faces of $E^-$, which contain no vertex of $\widetilde G-V(E^-)$. Define $\Sigma^+$ and $\Delta^+$ in the same way. The set $N^+$ is connected and avoids $N^-$, and it lies in $\Sigma^-$, because $E^+$ is part of $\widetilde G-V(E^-)$. Now $\Delta^-$ is connected, contains $N^-\subseteq\Sigma^+$ and avoids $N^+$, so it lies in the component $\Sigma^+$ of the complement of $N^+$, and hence misses $\Delta^+=S^2\setminus\Sigma^+$. So the two disks are disjoint, also when both end graphs see the rest of the instance from the same face of $\widetilde G$. No vertex of $V^\circ$ lies in either disk. A position of $C^-$ meets $N^-$ in one segment at its attachment, which lies in $f^\star$ at the corner where the position leaves; so it crosses $\partial\Delta^-$ once, and the crossings follow the corners in the order of the boundary walk of $f^\star$, positions at one corner in their rotation order. A position joining $E^-$ and $E^+$ directly crosses both circles and keeps a middle segment outside both disks. The positions of $C^-$, which form the first cut $\rbC_0$ of Section~\extref{sec:rb-sweep}, therefore cross $\partial\Delta^-$ in the cyclic order in which they cross the curve $\gamma_0$ of Lemma~\extref{lem:rb-cuts}(b), up to orientation. Indeed, contracting the connected sets $V_1^-$ and $V_2^-$ changes the drawing only near these sets and keeps the cyclic order in which the arcs leaving $V^-\cup V(D^-)$ meet a closed curve around this set; both curves bound closed disks that contain $V^-\cup V(D^-)$ and meet every position in one initial segment and no other arc; and when the neighborhood $N_0$ of the proof of Lemma~\extref{lem:rb-cuts}(b) in Appendix~\ref{app:rb-cuts-proof} is chosen in the interior of $\Delta^-$, the positions are pairwise disjoint crosscuts of the annulus between the two curves, so they cross both curves in the same cyclic order. At the last end, where $\gamma_N$ has the past on its left and $\Delta^+$ on its right, the same argument shows that the positions of $C^+$, which form the last cut $\rbC_N$, cross $\partial\Delta^+$, read with $\Delta^+$ on its left, in the reverse of their cyclic order along $\gamma_N$, since the annulus between the two curves lies on the right of both; so the two ends of every interval of ports exchange their roles on $\rbC_N$.

\subsection{The gadgets}\label{app:ra-draw}

Inside $\Delta^-$, draw the rim parallel to $\partial\Delta^-$. By Section~\ref{app:ra-disks}, in a gadget with two rails the ports of the corners on $Z_j$ occupy one arc of $\partial\Delta^-$ from the ports at $\alpha$ to those at $\beta$, and the ports of the corners on $Z_k$ the complementary arc. Place the copy of each corner on its rail opposite its ports, in chain order; the stubs are then disjoint radial segments. The arrival and departure of a split gate copy are consecutive points of the rail, and all stubs of the copy leave the departure consecutively in its rotation, since they leave one corner. The spokes divide the inside of the rim into the two faces of $S$. With one shared rail, the closing path takes the place of the second rail. For choices $A$, $B$ and $AB$, the ports at $\alpha$, and those at $\beta$, form contiguous blocks of $\partial\Delta^-$, because each of $\alpha,\beta$ has one corner on $f^\star$. Each of these gadgets joins one vertex to the ports of one block, $\rahat\alpha$ in $A$ and $\rahat\beta$ in $B$ and $AB$, and the other vertex, $\varpi$ in $A$ and $B$ and $\rahat\alpha$ in $AB$, to the ports on the complementary arc of $\partial\Delta^-$; draw the two fans by disjoint curves on the two sides of a chord of $\Delta^-$ that separates the block from the complementary arc, with $S$ on the chord and one spoke on each side. All gadgets are plane, and in each the darts with permission $\{i\}$ form a tree directed away from $S$.

The gadget of the last end is the mirror construction, so it is plane as well. The whole instance $\raO_c$ is plane, because the gadgets are drawn inside disjoint disks whose boundaries meet the rest of the drawing only at the ports. It is connected: every vertex of a gadget, its ports included, is joined inside its disk to its pole; every vertex of $V^\circ$ lies on a path of $U$ of its own pair from a position of $C^-$ to one of $C^+$; and the part of an $s_1$--$t_1$ path of $H_1$ between its positions of $C^-$ and $C^+$ is such a path, joining $S$ to $T$. Its size is $O(n)$, because each chain is a path of $E^\pm$, each corner and each position appears once, and the middle is part of $U$. In $\raO_c$ the darts with permission $\{i\}$ form an acyclic digraph: in the gadgets they form trees directed from $S$ and towards $T$, outside the disks they are arcs of $U$ of pair~$i$ between the cuts, which go forward in the signed order, and no dart leads back into the first disk or out of the last. Finally $S$ has exactly its two spokes and $T$ its two spokes.

\subsection{Proof of Lemma~\extref{lem:ra-heights}}\label{app:ra-heightproof}

We use a standard fact about a connected plane graph: an integer function on its darts with zero net flow at every vertex has the form $e\mapsto h(f_R(e))-h(f_L(e))$ for integer heights $h$, unique up to an additive constant. To see this, integrate along a spanning tree of the dual graph. For a dual edge outside the tree, the dual cycle it closes encloses a set of vertices, and the change of $h$ around that cycle is the net flow of the function out of this set, which is zero. Conversely, every such difference has zero net flow at every vertex, because the differences around a vertex telescope.

Write $\hat h_\sigma\coloneqq h(f_\sigma)+\epsilon_\sigma$ for the corrected height of a corner (Section~\extref{sec:ra-heights}). If $e_i$ enters $v$, counterclockwise passage from $\sigma_i$ to $\sigma_{i+1}$ crosses $e_i$ from its left to its right, so $h(f_{\sigma_{i+1}})-h(f_{\sigma_i})=x_{e_i}-\tau_{e_i}$ by~(\extref{eq:ra-flow}), and $\hat h_{\sigma_{i+1}}-\hat h_{\sigma_i}=x_{e_i}$. If $e_i$ leaves $v$, the passage crosses $e_i$ from its right to its left, and $\hat h_{\sigma_{i+1}}-\hat h_{\sigma_i}=-x_{e_i}$. In both cases the corner on the left of $e_i$ is the one with the smaller corrected height when $x_{e_i}=1$. The offsets are consistent around $v$, because $\sum_{e\text{ enters }v}\tau_e-\sum_{e\text{ leaves }v}\tau_e=0$.

(a) Let $x$ be the indicator of the darts of $P_1\cup P_2$. Both $x$ and $\tau$ have net flow $2$ out of $S$, $2$ into $T$, and zero elsewhere, so $x-\tau$ has zero net flow everywhere, and integration gives $h$ with~(\extref{eq:ra-flow}); (H1) holds. Since $\tau$ is even, $h(f_R(e))-h(f_L(e))\equiv x_e\pmod2$. The two paths form a simple closed curve $J$. Two faces on the same side of $J$ are joined by a curve inside that side that avoids the vertices and crosses only darts with $x_e=0$, so their heights have equal parity; crossing one dart of $J$ changes the parity. Traversing $J$ along $P_1$ from $S$ to $T$ and back along $P_2$, the left side of $P_1$ is the right side of $P_2$. So the left heights along $P_1$ have one parity and those along $P_2$ the other; adding $1$ to all heights if necessary makes the first even, and (H2) holds because the darts of $P_i$ have permission $\{i\}$. At an inner vertex off both paths all $x_e$ vanish and the corrected heights are constant. At a vertex of $P_i$ exactly one entering and one leaving dart have $x_e=1$, so the corrected heights take two consecutive values. Put $y_v$ equal to the smallest of them; (H3) holds.

(b) Let $(h,y)$ satisfy (H1)--(H3), and define $x$ by~(\extref{eq:ra-flow}). Then $x\in\{0,1\}$, and $x-\tau$ has zero net flow at every vertex, so $x$ has net flow $2$ out of $S$, $2$ into $T$ and zero elsewhere. Hence both darts at $S$ and both darts at $T$ have $x_e=1$. Call a dart with $x_e=1$ \emph{of pair~1} if its left height is even and \emph{of pair~2} if odd; by (H2) it has the permission of its pair, so the dart of $S$ with permission $\{1\}$ is of pair~1, and so on. At an inner vertex $v$, (H3) leaves two possible corrected heights, $y_v$ and $y_v+1$, so every dart with $x_e=1$ at $v$ has its left corner at height $y_v$, and its left height is congruent to $y_v$ modulo $2$ because the offsets are even. Thus all used darts at $v$ belong to one pair, and zero net flow at $v$ holds for each pair separately. For each $i$, the darts of pair~$i$ therefore form a flow of value one from $S$ to $T$ with values $0$ and $1$, inside the acyclic digraph of darts with permission $\{i\}$. Such a flow is the indicator of a single directed path from $S$ to $T$. The two paths share no inner vertex, so they form a solution.

(c) Each condition of the height system has the form $b\le\Psi(a)$, where $a$ and $b$ are variables and $\Psi\colon\mathbb Z\to\mathbb Z$ is nondecreasing with $\Psi(z+2)=\Psi(z)+2$:
\begin{itemize}
\item $x_e\ge0$ is $h(f_L(e))\le h(f_R(e))+\tau_e$;
\item $x_e\le1$ together with (H2) is $h(f_R(e))\le\Psi_e(h(f_L(e)))$ with $\Psi_e(z)\coloneqq z-\tau_e+\iota_e(z)$, where $\iota_e(z)=1$ if the dart $e$ has permission $\{1\}$ and $z$ is even or $e$ has permission $\{2\}$ and $z$ is odd, and $\iota_e(z)=0$ otherwise;
\item (H3) is $y_v\le h(f_\sigma)+\epsilon_\sigma$ and $h(f_\sigma)\le y_v+1-\epsilon_\sigma$.
\end{itemize}
For $p\in\{0,1\}$ let $j_p$ be the least integer with $\Psi(j_p)\ge p$, and write $j_p=2k_p+r_p$ with $r_p\in\{0,1\}$. Then $b\le\Psi(a)$ if and only if $b^{(p)}\le a^{(r_p)}-k_p$ for $p=0,1$. Indeed, $b\le\Psi(a)$ holds if and only if $b\ge2z+p$ implies $\Psi(a)\ge2z+p$ for all integers $z$ and $p\in\{0,1\}$. Here $b\ge2z+p$ means $b^{(p)}\ge z$, and $\Psi(a)\ge2z+p$ means $\Psi(a-2z)\ge p$, that is, $a\ge2(z+k_p)+r_p$, that is, $a^{(r_p)}\ge z+k_p$; and the implication holds for all $z$ exactly when $a^{(r_p)}\ge b^{(p)}+k_p$. In the three cases, $j_p$ lies in $\{p-2,p,p+2\}$, in $\{p+\tau_e-1,p+\tau_e\}$, and in $\{p-2,p,p+2\}$ or $\{p-3,p-1,p+1\}$ respectively. Since $|\tau_e|\le2$ and $|\epsilon_\sigma|\le2$, we get $|k_p|\le2$. Together with $a^{(0)}-1\le a^{(1)}\le a^{(0)}$ for every variable, this gives one difference constraint per pair of a condition and a value of $p$, so $O(|\raO|)$ constraints in all, built in linear time.

\subsection{The ordinary constraint graph}\label{app:ra-constraint}

The weights of $\raC_c$ are the constants $-k_p$ above, $0$ and $1$ from the coordinate pairs, and $\pm1$ from the anchor constraints, so all lie in $\{-2,\dots,2\}$. The graph is strongly connected. The two coordinates of each variable are joined by arcs in both directions. For every dart $e$, the bound $x_e\ge0$ gives arcs from the coordinates of $h(f_R(e))$ to those of $h(f_L(e))$, and $x_e\le1$ gives arcs back. Since the dual graph of the connected plane graph $\raO_c$ is connected, all height coordinates are mutually reachable, and every $y_v$ is joined in both directions to the heights of its corners by (H3).
\subsection{Proof of Lemma~\extref{lem:ra-window}}\label{app:ra-window-proof}

\begin{proof}
All distances are finite: $\raC_c$ is strongly connected (Appendix~\ref{app:ra-constraint}), and it has no negative cycle, since a solution of $\raO_c$ gives an ordinary solution (Lemma~\extref{lem:ra-heights}(a)).

(a) Marker pairs occur only in a gadget with two rails. Consider the first end. The rim is a simple closed curve around $S$, and the two pairs traverse their rails in the same direction around it (Definition~\extref{def:ra-opened} and the paragraph after it). Hence the inside of the rim lies on the same side of every marker dart in its permitted direction, say on the right. The inside consists of the two faces at $S$, whose heights are $h(\omega^-)=2X_S$ and $2X_S+1-\tau_e$ for the spoke $e$ of pair~1, since that spoke has $x_e=1$. So a marker dart $m$ with outside face $f_m$ has $x_m=2X_S+j_m-h(f_m)$, with an integer $j_m$ that does not depend on the heights, and by (H1) $h(f_m)\in\{2X_S+j_m-1,\,2X_S+j_m\}$. Choose $p_m\in\{0,1\}$ with $p_m\equiv j_m\pmod2$ and let $X_{u(m)}\coloneqq h^{(p_m)}(f_m)$. Then $X_{u(m)}\in\{X_S+j_m'-1,\,X_S+j_m'\}$ with $j_m'\coloneqq(j_m-p_m)/2$, and $x_m=X_S+j_m'-X_{u(m)}$. A marker pair $\{m,m'\}$ is respected if and only if $x_m+x_{m'}\le1$, that is, $X_{u(m)}+X_{u(m')}-2X_S\ge j_m'+j_{m'}'-1$: a gate constraint of lower type. If the inside is on the left, then $x_m=h(f_m)-2X_S-\tilde\jmath_m$ with $\tilde\jmath_m\coloneqq h(\mathrm{inside})-2X_S-\tau_m$, which does not depend on the heights; with $p_m\equiv\tilde\jmath_m+1\pmod 2$, $X_{u(m)}\coloneqq h^{(p_m)}(f_m)$ and now $j_m'\coloneqq(\tilde\jmath_m+1-p_m)/2$ we get $X_{u(m)}\in\{X_S+j_m'-1,X_S+j_m'\}$ and $x_m=X_{u(m)}-X_S-j_m'+1$, so the pair is respected if and only if $X_{u(m)}+X_{u(m')}-2X_S\le j_m'+j_{m'}'-1$: a gate constraint of upper type. Since $X_S=0$, the gate constraints have the stated form, with $c_{mm'}\coloneqq j_m'+j_{m'}'-1$ in both cases. At the last end the same argument applies with $T$, $\omega^+$ and $X_T=\kappa$. For a fixed gauge the two possible values of $X_{u(m)}$ are fixed, which proves the last assertion.

(b) Summing the constraints along shortest paths between $i$ and $S$, $T$ gives $-d(i,S)\le X_i\le d(S,i)$ and $\kappa-d(i,T)\le X_i\le\kappa+d(T,i)$ for every ordinary solution $X$ with gauge $\kappa$; with $i=S,T$ this bounds $\kappa$. Conversely, by the triangle inequality each of $-d(\cdot,S)$, $\kappa-d(\cdot,T)$, $d(S,\cdot)$ and $\kappa+d(T,\cdot)$ satisfies all constraints, and solutions of difference constraints are closed under coordinatewise maximum and minimum; so $\raXlo(\kappa)$ and $\raXhi(\kappa)$ are solutions, with $X_S=0$ and $X_T=\kappa$ when $\kappa$ lies in the interval.

(c) Let both ends be of upper type. Every gate constraint bounds a sum of coordinates from above, with $\kappa$ fixed, so if some ordinary solution with gauge $\kappa$ satisfies the gate constraints, then so does the coordinatewise least one, $\raXlo(\kappa)$. By~(\extref{eq:ra-extremal}), $\raXlo_u(\kappa)+\raXlo_v(\kappa)$ is the maximum of four affine functions of $\kappa$ with slopes $0,1,1,2$. So a gate constraint of the first end holds for exactly the $\kappa$ that satisfy four affine inequalities, and a gate constraint of the last end, which subtracts $2\kappa$, likewise. Each inequality is a lower or upper bound on $\kappa$ after integer rounding, or is constant; intersecting all of them with $[-d(T,S),d(S,T)]$ gives an interval. The case of lower type is symmetric, with $\raXhi$.

(d) Let the first end be of upper type and the last of lower type; the other case is symmetric, with $\kappa_0=d(S,T)$ and the operations below interchanged. Let $X$ be an ordinary solution with gauge $\kappa$ satisfying all gate constraints, let $Y$ be any ordinary solution with gauge $\kappa_0$, and put $\delta\coloneqq\kappa-\kappa_0\ge0$ and $X'\coloneqq\max\{X-\delta,\min\{Y,X\}\}$, coordinatewise. Translation by a constant and coordinatewise minimum and maximum preserve the difference constraints, and $X'_S=\max\{-\delta,0\}=0$ and $X'_T=\max\{\kappa_0,\min\{\kappa_0,\kappa\}\}=\kappa_0$; so $X'$ is an ordinary solution with gauge $\kappa_0$. Moreover $X-\delta\le X'\le X$. The gate constraints of the first end bound sums from above and hold for $X'$ because $X'\le X$; the gate constraints of the last end bound $X_u+X_v-2\kappa$ from below and hold because $X'_u+X'_v-2\kappa_0\ge X_u+X_v-2\delta-2\kappa_0=X_u+X_v-2\kappa$.

Now fix the gauge $\kappa_0$, an ordinary solution $Z$ with this gauge, and an ordinary solution $X$ with this gauge satisfying all gate constraints. Put $X''\coloneqq\max\{Z-1,\min\{X,Z+1\}\}$. Again $X''$ satisfies the difference constraints, and $X''_S=X_S$, $X''_T=X_T$ because $X$ and $Z$ agree there. By (a), every coordinate occurring in a gate constraint takes one of two consecutive values in both $X$ and $Z$, so $|X_u-Z_u|\le1$ and $X''_u=X_u$; hence $X''$ satisfies all gate constraints, and $Z-1\le X''\le Z+1$. This proves the window property.

On the window, encode each coordinate $i$ by two Boolean variables, $[X_i\ge Z_i]$ and $[X_i\ge Z_i+1]$, with the clause $[X_i\ge Z_i+1]\Rightarrow[X_i\ge Z_i]$; the coordinates of the anchors are constants. A constraint $X_v-X_u\le c_{uv}$ holds if and only if $[X_v\ge\ell]\Rightarrow[X_u\ge\ell-c_{uv}]$ for $\ell=Z_v-1,Z_v,Z_v+1$, where a literal $[X_u\ge\ell']$ is constantly true if $\ell'\le Z_u-1$ and constantly false if $\ell'>Z_u+1$. A gate constraint bounding $X_u+X_v$ from above is violated by a set of value pairs closed upwards, so it holds if and only if $\neg[X_u\ge\ell_u]\vee\neg[X_v\ge\ell_v]$ for each of the at most nine minimal violating pairs $(\ell_u,\ell_v)$ of window values; a gate constraint bounding the sum from below is treated symmetrically. This gives a 2-SAT instance with $O(|\raC_c|)$ clauses.

Cost: the gate constraints, the extremal vectors and the interval of (c) take time linear in the number of coordinates and gate constraints, and the 2-SAT instance is solved in linear time~\cite{APT79}. Lemma~\extref{lem:ra-heights}(b) turns the resulting heights into a solution of $\raO_c$, which respects the markers because every gate constraint holds.
\end{proof}

\section{Proofs and implementation of the sweep}\label{app:rb-frontier}

This appendix supplies the full proofs and implementation details for the sweep: circular cuts, the frontier relation, the local projection, union--find maintenance and route recovery, followed by the computation of orders, ranks and the initial rows, and by the sector, reach, transition and monotone-system proofs.

\subsection{Proof of Lemma~\extref{lem:rb-cuts}}\label{app:rb-cuts-proof}

\begin{proof}
(a) Every vertex lies on a route from $s_1$ or $t_2$ to $t_1$ or $s_2$ (Definition~\extref{def:fr-support}). A route prefix to a past vertex stays in the past, so every past vertex is connected there to $s_1$ or $t_2$; a shared vertex of $D^-$ connects those two. Suffixes and $D^+$ give the symmetric argument for the future.

(b) Take a thin closed regular neighbourhood $N_k$ of the past, meeting each cut position in one initial segment. The connected future lies in one complementary component $W_k$. Its boundary $\gamma_k$ is a boundary circle of $N_k$, and $\Delta_k\coloneqq S^2\setminus W_k$ is a closed disk. Each cut position leaves $N_k$ towards its head in $W_k$ and crosses $\gamma_k$ once. Arcs internal to the past lie inside $N_k$ and arcs internal to the future lie in $W_k$, so neither meets the curve.

(c) Contract the connected past before the event and future after it to $X^-$ and $X^+$. The remaining vertices are those of $D_k$; the arcs are $I:X^-\to D_k$, $O:D_k\to X^+$, the bypass arcs $I^\circ:X^-\to X^+$, and the arcs inside $D_k$. The old cut order is counterclockwise at $X^-$ and the new one clockwise at $X^+$, since the past is on the left. If there is no bypass arc, both blocks are whole cuts. Otherwise the bypass arcs have those same cyclic orders at their ends and divide the sphere into regions. The connected graph $D_k$ lies in one region, as do all arcs attaching it to $X^\pm$. Thus $I$ and $O$ fill the corresponding angles and replace one another without changing the order of the bypass arcs.
\end{proof}

\subsection{Proof of Lemma~\extref{lem:rb-frontier}}\label{app:rb-frontier-proof}

\begin{proof}
The proof draws disjoint middle routes as disjoint crosscuts of an annulus between $\gamma_0$ and $\gamma_k$ and lifts them to the universal cover, a strip. There the east envelopes of the routes of two realizing pairs realize the coordinatewise maximum of the two lifted pairs, and the west envelopes the minimum; lattice-closedness of $\rbF_0$ is used only for the first arcs.

\emph{The annulus and strip.} Choose the neighbourhoods in the proof of Lemma~\extref{lem:rb-cuts}(b) with $N_0\subset\operatorname{int}N_k$. Then $A\coloneqq\Delta_k\setminus\operatorname{int}\Delta_0$ is an annulus bounded by $\gamma_0,\gamma_k$. A middle route has all internal vertices between the two cuts and crosses each cut once, so its portion in $A$ is a simple crosscut from $\gamma_0$ to $\gamma_k$. Disjoint middle routes give disjoint crosscuts.

Identify $A$ with $(\mathbb R/\mathbb Z)\times[0,1]$, increasing in both cut-reading directions, and use the cover $\tilde A=\mathbb R\times[0,1]$ with $T(s,t)=(s+1,t)$. A lifted crosscut separates the strip into west and east components. Denote their closures by $\rbwest(\tilde c),\rbeast(\tilde c)$ and the open sides by $\rbwest^\circ(\tilde c),\rbeast^\circ(\tilde c)$. The following facts will also control translated intersections.
\begin{enumerate}
\item[(F1)] If disjoint $\tilde c,\tilde d$ have $\tilde d$ east of $\tilde c$, then $\rbwest(\tilde c)\subseteq\rbwest^\circ(\tilde d)$ and $\rbeast(\tilde d)\subseteq\rbeast^\circ(\tilde c)$. Each closed side is connected, avoids the other crosscut and reaches the corresponding end of the strip. In particular, this order is transitive.
\item[(F2)] $T\tilde c$ lies east of $\tilde c$: the lifts of a simple crosscut are disjoint, and its translated bottom endpoint is one unit to the right.
\item[(F3)] If $c,d$ are disjoint annular crosscuts, exactly one lift of $d$ lies between $\tilde c$ and $T\tilde c$, because this open strip region maps bijectively onto $A\setminus c$ and $d$ is connected.
\end{enumerate}
For a realizing pair $R_1,R_2$, choose $\tilde R_2$ between $\tilde R_1$ and $T\tilde R_1$. Disjoint strip crosscuts have the same order at both boundaries, so their endpoints satisfy $\tilde x<\tilde y<\tilde x+1$ and $\tilde x_0<\tilde y_0<\tilde x_0+1$. Every lifted pair arises this way.

\emph{Envelopes.} Two lifted routes $\tilde c,\tilde c'$ of one pair lie in an acyclic digraph: a directed cycle would project to a closed directed walk of $H_1$ or $\rev{H_2}$, which are acyclic by Lemma~\extref{lem:fr-support}(a). Their common vertices therefore occur in the same order. Cut there, also treating coincident boundary endpoints as cutting points. Disjoint curves are already ordered east--west. Otherwise, initial and final pieces are ordered by their boundary endpoints: each piece avoids the other curve until its common endpoint, so connectedness keeps it on that side.

Between consecutive interior common vertices, distinct pieces $\alpha\subseteq\tilde c$ and $\alpha'\subseteq\tilde c'$ bound a Jordan disk. The remaining portions of both curves avoid its boundary and reach the strip boundary, hence stay outside that disk. Consequently $\alpha\subseteq\rbeast(\tilde c')$ and $\alpha'\subseteq\rbwest(\tilde c)$, or $\alpha\subseteq\rbwest(\tilde c')$ and $\alpha'\subseteq\rbeast(\tilde c)$, according to the orientation of the disk. The same reasoning applies when a common endpoint is on a strip boundary, where the absent initial or final portion requires no check. Arcs that the two curves share belong to both closed sides. Thus every pair of corresponding pieces has a consistent east and west choice.

The \emph{east envelope} $\tilde c\vee\tilde c'$ follows the arcs that the two curves share and, between consecutive cutting points, the piece lying in the closed east side of the other curve; the \emph{west envelope} $\tilde c\wedge\tilde c'$ follows the other pieces. Each envelope is the concatenation of directed pieces at common vertices in their common order, hence a directed walk in an acyclic graph, hence a directed path. Its projection is a middle route of pair~$i$: it starts with the first arc of the curve whose bottom end lies further east (for $\vee$) or further west (for $\wedge$), ends with the last arc of the curve whose top end lies further east (west), and its other vertices lie in $D_1\cup\dots\cup D_k$. Moreover
\begin{equation}\label{eq:rb-envelope}
\tilde c\vee\tilde c'\subseteq\tilde c\cup\tilde c',\qquad(\tilde c\vee\tilde c')\cap\bigl(\rbwest^\circ(\tilde c)\cup\rbwest^\circ(\tilde c')\bigr)=\emptyset,
\end{equation}
since a piece of $\tilde c$ chosen for $\tilde c\vee\tilde c'$ lies on $\tilde c$ and in $\rbeast(\tilde c')$; symmetrically $\tilde c\wedge\tilde c'$ meets neither $\rbeast^\circ(\tilde c)$ nor $\rbeast^\circ(\tilde c')$.

\emph{The maximum.} Let $(\tilde x,\tilde y),(\tilde x',\tilde y')\in\tilde\rbF_k$ be realized as above by $\tilde R_1,\tilde R_2$ and $\tilde R_1',\tilde R_2'$, and put $\tilde Q_1\coloneqq\tilde R_1\vee\tilde R_1'$ and $\tilde Q_2\coloneqq\tilde R_2\vee\tilde R_2'$. We show that $\tilde Q_1\cap T^j\tilde Q_2=\emptyset$ for every $j\in\mathbb Z$, that is, that the projections $Q_1,Q_2$ are disjoint. Suppose that a point $p$ lies on $\tilde Q_1$ and on $T^j\tilde Q_2$. By symmetry between the primed and the unprimed routes we may assume $p\in\tilde R_1$. If $p\in T^j\tilde R_2$, then $R_1$ and $R_2$ meet, which is impossible; so $p\in T^j\tilde R_2'$. Since $\tilde R_2$ lies east of $\tilde R_1$, (F1) gives $p\in\rbwest^\circ(\tilde R_2)$. By~\eqref{eq:rb-envelope}, applied to $T^j\tilde Q_2$, $p\notin\rbwest^\circ(T^j\tilde R_2)$. For $j\ge0$ this contradicts $\rbwest^\circ(\tilde R_2)\subseteq\rbwest^\circ(T^j\tilde R_2)$, which follows from~(F1) and~(F2). For $j\le-1$: the curve $\tilde R_2'$ lies west of $T\tilde R_1'$, so $T^{-1}\tilde R_2'$ lies west of $\tilde R_1'$, and $T^j\tilde R_2'$ equals $T^{-1}\tilde R_2'$ or lies west of it by~(F2). By~(F1), $p\in T^j\tilde R_2'\subseteq\rbwest(T^{-1}\tilde R_2')\subseteq\rbwest^\circ(\tilde R_1')$, which contradicts~\eqref{eq:rb-envelope} for $\tilde Q_1$. Hence $Q_1$ and $Q_2$ are disjoint middle routes. Their first arcs have the lifts $\max(\tilde x_0,\tilde x_0')$ and $\max(\tilde y_0,\tilde y_0')$, and this pair lies in $\tilde\rbF_0$ because $\rbF_0$ is lattice-closed. Their last arcs have the lifts $\max(\tilde x,\tilde x')$ and $\max(\tilde y,\tilde y')$, so this pair lies in $\tilde\rbF_k$. The minimum is obtained in the same way from the west envelopes.

The row and column descriptions, monotonicity and periodicity now follow by the min/max argument in the final paragraph of the article's proof of Lemma~\extref{lem:rb-frontier}.
\end{proof}

\subsection{Lattice-closedness of the initial relation}\label{app:rb-initial-lattice}

\paragraph{The initial relation.} Lemma~\extref{lem:rb-frontier} requires a lattice-closed initial relation. By Lemma~\extref{lem:ra-gadgets}(c) and the paragraph on relaxed relations in Section~\extref{sec:ra-gadgets}, for each end choice the relation $\rbF_0=\mathcal R^-_{c^-}$ supplied by the first gadget has one of two forms: (i) in the choices $G_{jk}$ with $j\ne k$, $A$, $B$ and $AB$, the product $A_0\times B_0$ of the set $A_0$ of permitted 1-positions and the set $B_0$ of permitted 2-positions; (ii) in the choice $G_{jj}$, the set of pairs $(x,y)\in A_0\times B_0$ such that the attachment of $x$ strictly precedes the attachment of $y$ on the chain $Z_j$. Both forms are lattice-closed. In form~(i), $\tilde\rbF_0$ is the intersection of the strip $\tilde x<\tilde y<\tilde x+1$ with the product of the set of lifts of $A_0$ and the set of lifts of $B_0$, and both are closed under coordinatewise minimum and maximum. In form~(ii), the positions of $A_0\cup B_0$ are met along $\gamma_0$ in the order, or in the reverse order, of their attachments along $Z_j$: by Lemma~\extref{lem:ra-gadgets}(a) this holds for their ports on $\partial\Delta^-$, and the positions cross $\partial\Delta^-$ and $\gamma_0$ in the same cyclic order up to orientation, because both curves bound disks that contain the past and avoid the future, every position is a simple arc that crosses each of them once, and contracting the connected sets $V_1^-$ and $V_2^-$ does not change the cyclic order of these arcs around the past. Choose $\eta$ such that the parameters of these positions lie in $(\eta,\eta+1)$ and appear there in that order or in its reverse, and let $\phi(z)$ be the index along $Z_j$ of the attachment of $z$; then $\phi$ is monotone on $(\eta,\eta+1)$. If $\phi$ is nondecreasing, every lifted pair of the relation is $(a+\ell,b+\ell)$ with $a<b$ in $(\eta,\eta+1)$ and $\ell\in\mathbb Z$; if it is nonincreasing, every one is $(a+\ell,b+1+\ell)$ with $b<a$. Of two lifted pairs with different $\ell$, the one with the smaller $\ell$ is smaller in both coordinates. For equal $\ell$, with first entries $a,a'$ and second entries $b,b'$, the entries of the minimum have the $\phi$-values $\min(\phi(a),\phi(a'))<\min(\phi(b),\phi(b'))$ if $\phi$ is nondecreasing and $\max(\phi(a),\phi(a'))<\max(\phi(b),\phi(b'))$ if it is nonincreasing. So the minimum belongs to the relation, and the maximum is symmetric.

\subsection{The local projection computation}\label{app:rb-projection-details}

\paragraph{Both pairs through the component.} Let $D$ be a common DAG. Let $X$ and $Y$ be the sets of lifts of the live 1-positions and of the live 2-positions of $I$, and let $X'$ and $Y'$ be the sets of lifts of the 1-positions and of the 2-positions of $O$; all four are restricted to the copies $-3,\dots,4$. For a lift $\tilde z$ let $s(\tilde z)$ and $e(\tilde z)$ be the first and the last lift, in the same copy, of a position at $\rbver(z)$. For an integer $u$ let $u^{\uparrow}$ be the least odd integer $\ge u$ and $u^{\downarrow}$ the greatest odd integer $\le u$; then $u\rbPrec v$ holds if and only if $v\ge u^{\uparrow}$, and $v\rbPrec u$ if and only if $v\le u^{\downarrow}$. Consider the following bounds on $(\tilde x,\tilde y,\tilde x',\tilde y')\in X\times Y\times X'\times Y'$:
\begin{align}
&\lo(\tilde x)\le\tilde y\le\hi(\tilde x),\label{eq:rb-b1}\\
&\theta_1^-(\tilde x)\le\tilde x'\le\theta_1^+(\tilde x),\qquad\theta_2^-(\tilde y)\le\tilde y'\le\theta_2^+(\tilde y),\label{eq:rb-b2}\\
&e(\tilde x)<\tilde y<s(\tilde x+1),\qquad e(\tilde x')<\tilde y'<s(\tilde x'+1),\label{eq:rb-b3}\\
&\tilde\omega(\tilde x)^{\uparrow}\le\tilde\omega(\tilde y')\le(\tilde\omega(\tilde x)+2m)^{\downarrow},\qquad\tilde\omega(\tilde x')^{\uparrow}\le\tilde\omega(\tilde y)\le(\tilde\omega(\tilde x')+2m)^{\downarrow}.\label{eq:rb-b4}
\end{align}
Each bound compares two of the four variables through a nondecreasing function: $\lo$ and $\hi$ by Lemma~\extref{lem:rb-frontier}, $\theta_i^\pm$ by Lemma~\extref{lem:rb-reach}, $s$ and $e$ because the positions at one vertex are consecutive, and $u\mapsto u^{\uparrow}$, $u\mapsto u^{\downarrow}$ because they are nondecreasing and $\tilde\omega$ is nondecreasing. A bound such as $\tilde\omega(\tilde y')\ge g(\tilde x)$ is the bound $\tilde y'\ge g^\sharp(\tilde x)$, where $g^\sharp(\tilde x)$ is the least element of $Y'$ with code at least $g(\tilde x)$; this is again nondecreasing.

\begin{lemma}[Both pairs through the component]\label{lem:rb-both}
Let $D$ be a common DAG. A 1-position $x'$ and a 2-position $y'$ of $O$ form a pair of $\rbF'$ if and only if, for the lift $\tilde x'$ of $x'$ in copy~$0$ and the lift $\tilde y'$ of $y'$ in $(\tilde x',\tilde x'+1)$, the pair $(\tilde x',\tilde y')$ consists of the last two coordinates of a solution of~\eqref{eq:rb-b1}--\eqref{eq:rb-b4}.
\end{lemma}

\begin{proof}
For $\tilde x\in X$ and $\tilde y\in Y$, \eqref{eq:rb-b1} says that $(\tilde x,\tilde y)\in\tilde\rbF$ (Lemma~\extref{lem:rb-frontier}); given this, the first half of~\eqref{eq:rb-b3} says $\rbver(x)\ne\rbver(y)$, because the lifts at $\rbver(x)$ in $(\tilde x,\tilde x+1)$ form the two possibly empty blocks $(\tilde x,e(\tilde x)]$ and $[s(\tilde x+1),\tilde x+1)$. By Lemma~\extref{lem:rb-reach},~\eqref{eq:rb-b2} says that both pairs of lifts are transitions; the second half of~\eqref{eq:rb-b3} is (i) and (ii) for the new positions; and~\eqref{eq:rb-b4} is~(iii). With Lemmas~\extref{lem:rb-cases}(d) and~\extref{lem:rb-transition}, and because every solution with $\tilde x'$ or $\tilde y'$ in copy~$c$ has all its coordinates in the copies $c-2,\dots,c+2$ (a transition changes the code by at most $2<2m$, hence the copy by at most one, and the interval $(\tilde z,\tilde z+1)$ of a lift $\tilde z$ meets only its own copy and the next), the lemma follows.
\end{proof}

To find the extreme partners without enumerating all solutions, we use the following fact about monotone bounds. We give its proof in Section~\ref{sec:rb-app-monotone}.

\begin{lemma}[Monotone systems]\label{lem:rb-monotone}
Let $z_1,\dots,z_r$ be variables with finite totally ordered domains, constrained by bounds of the forms $z_u\ge f(z_v)$ and $z_u\le f(z_v)$ with nondecreasing $f$.
\begin{enumerate}
\item[(a)] The solutions are closed under coordinatewise minimum and maximum.
\item[(b)] Start with a vector $z^0$ and repeat: choose a violated bound; if it is $z_u\ge f(z_v)$, raise $z_u$ to the least value $\ge f(z_v)$ of its domain; if it is $z_u\le f(z_v)$, raise $z_v$ to the least value $w$ of its domain with $f(w)\ge z_u$. If some solution is $\ge z^0$, this stops at the least solution $\ge z^0$; otherwise some variable is pushed beyond its domain.
\item[(c)] If $z^0\le z^1$, continuing from the coordinatewise maximum of $z^1$ and the final vector for $z^0$ yields the least solution $\ge z^1$. Hence for $z^0\le z^1\le z^2\le\dots$ all least solutions are found with at most the sum of the domain sizes of raises in total.
\end{enumerate}
The same holds for greatest solutions, with all directions reversed.
\end{lemma}

Part~(a) says that the solutions form a lattice, and the invariant behind~(b) is that every solution $\ge z^0$ dominates the current vector.

When only one pair passes through $D$, the partners in $I^\circ$ of the positions of $O$ are read off the old rows and columns (Lemma~\ref{lem:rb-wait}).

\begin{lemma}[One pair through the component]\label{lem:rb-wait}
Let $x'\in O$ be a 1-position with a lift $\tilde x'$, and let $\mathcal A(\tilde x')$ be the set of lifts of live 1-positions of $I$ that have a transition to $\tilde x'$. If $\mathcal A(\tilde x')$ is empty, $x'$ has no partner in $I^\circ$ under $\rbF'$. Otherwise let $\alpha_1\le\alpha_2$ be its least and greatest elements. Then the 2-positions $y'\in I^\circ$ with $(x',y')\in\rbF'$ are exactly the live 2-positions of $I^\circ$ whose lift in $(\tilde x',\tilde x'+1)$ lies in $[\lo(\alpha_1),\hi(\alpha_2)]$. The columns of the 2-positions of $O$ are described in the same way, with the pairs exchanged.
\end{lemma}

\begin{proof}
By Lemma~\extref{lem:rb-reach}, $\mathcal A(\tilde x')$ consists of all lifts of live 1-positions of $I$ between $\alpha_1$ and $\alpha_2$; these lie in one copy of $I$, which is followed by the copy of $I^\circ$ that lies in $(\tilde x',\tilde x'+1)$. (If $I^\circ=\emptyset$ there is nothing to prove; otherwise no transition changes the copy, by definition for a single vertex and, for a common DAG, because the sector $\sigma_{m-1}$ contains no arc of $D$.) By Lemma~\extref{lem:rb-cases}(b), $y'\in I^\circ$ is a partner of $x'$ if and only if $(\alpha,\tilde y')\in\tilde\rbF$ for some $\alpha\in\mathcal A(\tilde x')$, where $\tilde y'$ is this lift of $y'$. Such $\tilde y'$ lies in $[\lo(\alpha),\hi(\alpha)]\subseteq[\lo(\alpha_1),\hi(\alpha_2)]$. Conversely, let $y'\in I^\circ$ be live with $\tilde y'\in[\lo(\alpha_1),\hi(\alpha_2)]$, and let $(\tilde w,\tilde y')\in\tilde\rbF$. If $\tilde w\le\alpha_1$, the maximum of $(\tilde w,\tilde y')$ and $(\alpha_1,\lo(\alpha_1))$ is $(\alpha_1,\tilde y')$; if $\tilde w\ge\alpha_2$, the minimum of $(\tilde w,\tilde y')$ and $(\alpha_2,\hi(\alpha_2))$ is $(\alpha_2,\tilde y')$; otherwise $\tilde w$ lies between $\alpha_1$ and $\alpha_2$, hence in $\mathcal A(\tilde x')$. In each case $y'$ has a partner in $\mathcal A(\tilde x')$.
\end{proof}

\begin{algorithm}[H]
\caption{\textsc{Project}: the new rows and columns of one event}\label{alg:rb-project}
\fbox{\begin{minipage}{\dimexpr\linewidth-2\fboxsep-2\fboxrule\relax}\small
\begin{algorithmic}[1]
\Require event $k$ with component $D$ and blocks $I,O,I^\circ$; for a common DAG its poles, sectors and chains (Lemma~\extref{lem:rb-sectors}); the ends of the rows and columns under $\rbF_{k-1}$ of the live positions of $I$; if $I^\circ\ne\emptyset$, the first and last live position of each pair in $I^\circ$
\Ensure for every position of $O$: whether it is live under $\rbF_k$, the ends of its row or column, a witness for each end, and, when such partners exist, its least and greatest partners within $O$ in the interval $(\tilde z,\tilde z+1)$ of its lift $\tilde z$ in copy~$0$, with a witness for each
\Statex \AlgPhase{Coordinates}
\State compute the lifts and sector codes of $I\cup O$ and the maps $\theta_1^\pm,\theta_2^\pm$ \label{ln:rb-project-coords} \Comment{Lemma~\extref{lem:rb-reach}}
\Statex \AlgPhase{Both pairs through $D$}
\If{$D$ is a common DAG} \label{ln:rb-project-if}
\State tabulate the bounds \eqref{eq:rb-b1}--\eqref{eq:rb-b4} on the copies $-3,\dots,4$, with the inverse tables for the upper bounds \label{ln:rb-project-tables}
\For{the 1-positions $x'\in O$, in increasing order of their lifts $\tilde x'$ in copy $0$} \label{ln:rb-project-rowmin}
\State continue towards the least solution with third coordinate $\ge\tilde x'$ \Comment{Lemma~\ref{lem:rb-monotone}}
\State if its third coordinate is $\tilde x'$, store its fourth coordinate as the least partner of $x'$ in $O$, with the solution as witness \label{ln:rb-project-store} \Comment{Lemma~\ref{lem:rb-both}}
\EndFor
\State in the same way, greatest solutions, for the 1-positions $x'\in O$ in decreasing order, give the greatest partners in $O$, and the same two runs with the fourth coordinate in place of the third give the least and greatest partners in $O$ of the 2-positions of $O$ \label{ln:rb-project-others}
\EndIf
\Statex \AlgPhase{One pair through $D$}
\For{each 1-position $x'\in O$, in increasing order of $\tilde x'$} \label{ln:rb-project-wait}
\State $\alpha_1,\alpha_2\gets$ least and greatest lifts of live 1-positions of $I$ with a transition to $\tilde x'$ \Comment{two pointers}
\State clip $[\lo(\alpha_1),\hi(\alpha_2)]$ to the live 2-positions of $I^\circ$ in $(\tilde x',\tilde x'+1)$ \label{ln:rb-project-clip} \Comment{Lemma~\ref{lem:rb-wait}}
\EndFor
\State the same for the 2-positions of $O$, with the pairs exchanged \label{ln:rb-project-waitcol}
\Statex \AlgPhase{Combine}
\For{each $z\in O$} \label{ln:rb-project-combine}
\State the ends of its row or column are the least and the greatest of its partners found in lines~\ref{ln:rb-project-rowmin}--\ref{ln:rb-project-waitcol}, compared in $(\tilde z,\tilde z+1)$; $z$ is live if some partner was found \Comment{Lemma~\extref{lem:rb-frontier}}
\EndFor
\end{algorithmic}
\end{minipage}}
\end{algorithm}

\paragraph{Correctness and cost of Algorithm~\ref{alg:rb-project} (proof of Lemma~\extref{lem:rb-projection}).} By Lemma~\extref{lem:rb-cases}, the partners of a position $z\in O$ under $\rbF'$ lie in $I^\circ$ (cases (b), (c)) or in $O$ (case (d)), and the second kind exists only for a common DAG, since two transits through a single vertex meet. Line~\ref{ln:rb-project-coords} is Lemma~\extref{lem:rb-reach}. Lines~\ref{ln:rb-project-tables}--\ref{ln:rb-project-others} find the partners in $O$: by Lemma~\ref{lem:rb-both}, the partners in $O$ of $x'$ are the fourth coordinates of the solutions of \eqref{eq:rb-b1}--\eqref{eq:rb-b4} with third coordinate $\tilde x'$, so by Lemma~\ref{lem:rb-monotone}(b) the least solution with third coordinate $\ge\tilde x'$ has third coordinate $\tilde x'$ exactly when such partners exist, and then its fourth coordinate is the least of them; the other three cases are symmetric. The tables cover the copies $-3,\dots,4$, one copy more than needed on each side. By Lemma~\ref{lem:rb-monotone}(b), each run moves every coordinate monotonically from the end of its table towards the least solution (in the runs for greatest partners, the greatest); this solution lies inside the tables whenever its fixed coordinate, the third or the fourth, lies in one of the copies $-1$, $0$, $1$. So a variable leaves its table only when no solution has its fixed coordinate at or after the current lift in copy~$0$ (at or before it, for greatest partners), and no partner is missed. Lines~\ref{ln:rb-project-wait}--\ref{ln:rb-project-waitcol} find the partners in $I^\circ$ by Lemma~\ref{lem:rb-wait}; the clipping in line~\ref{ln:rb-project-clip} uses the given first and last live position of pair~2 in $I^\circ$, because in $(\tilde x',\tilde x'+1)$ the positions of $I^\circ$ form one run. By Lemma~\extref{lem:rb-frontier} applied to $\rbC_k$, the row of $x'$ consists of all live 2-positions between the least and the greatest partner, so line~\ref{ln:rb-project-combine} determines it. For the cost, line~\ref{ln:rb-project-coords} takes $O(|I|+|O|+|D|)$ time. The four domains have $O(|I|+|O|)$ elements, every bound and every inverse table is filled by one scan, since all functions involved are nondecreasing, and every variable occurs in a constant number of bounds; so by Lemma~\ref{lem:rb-monotone}(c) each of the four runs of lines~\ref{ln:rb-project-rowmin}--\ref{ln:rb-project-others} costs $O(|I|+|O|)$. Since $\alpha_1$ and $\alpha_2$ are nondecreasing in $\tilde x'$, lines~\ref{ln:rb-project-wait}--\ref{ln:rb-project-combine} take $O(|I|+|O|)$ time. \qed

\subsection{Proof of Lemma~\extref{lem:rb-hosts}}\label{app:rb-union-proof}

\begin{proof}
(a) Every edge joins an older retiring position $j$ to a newly created $\theta_i^\delta(j)$, and each position retires at most once. A cycle's earliest-created vertex would have two edges to newer vertices, impossible. This also excludes loops and parallel edges. Orienting towards the newer endpoint gives the parent map; roots are exactly the vertices in no input block, and there are no isolated vertices by definition.

(b) Lemma~\extref{lem:rb-reach} computes all parent maps independently of the frontier relation in $O(\sum_k(|I_k|+|O_k|+|D_k|))=O(n)$ time. There are at most $\sum_k|I_k|$ edges and at most twice as many incident vertices.

(c) A link uses the parent edge of $j$ exactly when $j$ retires, joining distinct sets because its parent is still unretired. Inductively each set is a subtree. Between events, a vertex's parent belongs to its set exactly when that vertex has retired; hence its topmost vertex is the unique unretired name. The $i$-positions outside $\Phi_i^\delta$ never retire and stay singleton sets. Each forest edge is linked once. A nonempty forest has fewer edges than vertices; an empty forest needs no links.

(d) Each input position causes only constantly many finds, for resolving/archiving its ends and naming links; the final test causes $O(|\rbC_N|)$ more. Recovery uses archived positions and no finds.
\end{proof}

\subsection{Application of static tree set union}\label{app:rb-treeunion-application}

For each $\rbU_i^\delta$, use all positions as nodes and add a dummy root. An $i$-position $j$ in an input block has parent $\theta_i^\delta(j)$; every other position is a child of the dummy root. All parents are known before the sweep. No dummy-root child is linked; every other position is linked once, at retirement. Lemma~\extref{lem:rb-hosts}(c) identifies each find's topmost node with the unique unretired name required by~(H), so no separate name array is needed.

There is at most one link per $i$-position and at most one find charged to each position of the other pair: input positions are queried when archived, and the final test queries only positions of $\rbC_N$. The latter never belong to an input block. Initialization and recovery use no finds. Thus $M<N$, where $N$ is the number of positions plus one, including the unused nodes of the other pair. Theorem~\extref{thm:rb-treeunion} gives $O(n)$ time with $O(\log(n+2))$-bit words.

Alternatively, Gustedt's graphical union--find theorem~\cite[Main Theorem~(iii), p.~124; Problem~2.2, pp.~126--127]{Gustedt98} applies whenever the predetermined planar forest $\Phi_i^\delta$ is nonempty: all unions follow its edges, all sets stay connected, and there are fewer unions than vertices. For an empty forest every find returns the queried position. Add dummy finds up to its vertex count to meet the theorem's lower bound on finds; all work remains $O(n)$. Classical union by rank and path compression~\cite{Tarjan75} instead gives $O(n\,\alpha(n))$, with the separate name array. No union--find structure requires restarting at whole-cut events, because every input reaches an output, so that every union on $\rbU_i^\delta$, at a whole-cut event as at any other, follows an edge of the predetermined forest $\Phi_i^\delta$.

\subsection{Recovery of the middle routes}\label{app:rb-recovery}

\paragraph{Recovering the routes.} At event $k$, before the unions, the sweep archives the ends of the rows and columns of the live positions of $I_k$, resolved to positions by finds, together with the witnesses of Lemma~\extref{lem:rb-projection}. A union--find handle is never archived, because its meaning changes later. Given $(x_N,y_N)\in\rbF_N$, the recovery runs through the events backwards and maintains a pair $(x_k,y_k)\in\rbF_k$ together with disjoint middle routes from $x_k$ and $y_k$ to $x_N$ and $y_N$. At event $k$ it computes $(x_{k-1},y_{k-1})\in\rbF_{k-1}$ and the transits of the pairs that move:
\begin{itemize}
\item if $x_k,y_k\in I^\circ_k$, then $(x_{k-1},y_{k-1})=(x_k,y_k)$;
\item if $x_k\in O_k$ and $y_k\in I^\circ_k$, it scans the live 1-positions of $I_k$ with a transition to $x_k$ and takes one whose archived row contains $y_k$; one exists by Lemma~\extref{lem:rb-cases}(b). The test is a comparison of static ranks, because $y_k$ is live at $\rbC_{k-1}$ (Lemma~\extref{lem:rb-cases}(f)) and a row consists of all live positions between its ends. A transit from its head to the tail of $x_k$ in the sector of the transition is found by one search in $D_k$;
\item the case $x_k\in I^\circ_k$, $y_k\in O_k$ is symmetric;
\item if $x_k,y_k\in O_k$, let $\mathsf A$ and $\mathsf B$ be the witnesses of the least and the greatest partner of $x_k$ in $O_k$, and let $\mathsf W$ be the witness of the least partner of $y_k$ in $O_k$, translated so that its fourth coordinate is the lift $\tilde y_k$ of $y_k$ in $(\tilde x_k,\tilde x_k+1)$. The coordinatewise vector $\max(\mathsf A,\min(\mathsf W,\mathsf B))$ is a solution of~\eqref{eq:rb-b1}--\eqref{eq:rb-b4} by Lemma~\ref{lem:rb-monotone}(a), its third coordinate is $\tilde x_k$, and its fourth is $\tilde y_k$ because the fourth coordinates of $\mathsf A$ and $\mathsf B$ are the least and the greatest partner of $x_k$ in $O_k$. Its first two coordinates give $(x_{k-1},y_{k-1})$. By Lemma~\extref{lem:rb-transition}(a), any transits of the two pairs in the lifted sectors of the solution are disjoint, so one search in each sector finds them.
\end{itemize}
The new transits of one step are disjoint from each other (by Lemma~\extref{lem:rb-transition}(a), or because a route that bypasses $D_k$ has no vertex in $D_k$), and the parts added at different events lie in different components; so the invariant holds at every step, at the end $(x_0,y_0)\in\rbF_0$, and concatenating the arcs and transits gives the routes. Each event costs $O(|I_k|+|O_k|+|D_k|)$ in the recovery.

\subsection{Orders, ranks and the initial rows}\label{sec:rb-app-orders}

\paragraph{The first cut.} The cyclic order of $\rbC_0$ is obtained by one traversal of the boundary of the face that contains $V^+_0$ of the plane graph formed by the arcs of $U$ with an end in $V^-_0$, each position being cut off near its tail. The traversal keeps $V^-_0$ on its left and lists the positions in the order in which it meets them, in $O(n)$ time.

\paragraph{Output blocks.} For a single vertex $v$, the blocks $I$ and $O$ are two runs of the rotation at $v$ (Lemma~\extref{lem:rb-cuts}(c)); counterclockwise around $v$ one meets $O$ in its order on $\rbC_k$ and $I$ in the reverse of its order on $\rbC_{k-1}$. For a common DAG, the order of the poles is the order of their spokes in $I$, and by Lemma~\extref{lem:rb-sectors}(e) the order of $O$ is: the positions at $\pi_0$, the positions at the other vertices of $Z^+_{\sigma_0}$ along $Z^+_{\sigma_0}$ from $\pi_0$, the positions at $\pi_1$, and so on, the positions at one vertex in the order of its rotation. One traversal of the boundary of each $D_\sigma$ gives this order in $O(|D|+|O|)$ time. In total this costs $O(n)$.

\paragraph{Static ranks.} Keep a circular list of positions, initially $\rbC_0$ in cyclic order. At event $k$ insert the positions of $O_k$, in their order, immediately after the first position of $I_k$, and keep the positions of $I_k$ in the list. By induction on $k$ the positions of $\rbC_k$ appear in this list in their cyclic order, because $I_k$ is a run of $\rbC_{k-1}$ (Lemma~\extref{lem:rb-cuts}(c)) and the positions inserted later lie between retired ones. After the last event the list is numbered once. Then the cyclic order of any three positions of a common cut is decided by comparing their ranks, and the interval $(\tilde z,\tilde z+1)$ of a position is the cyclic interval of ranks after $z$. The list has $O(n)$ entries.

\paragraph{The initial rows.} For the two forms of $\rbF_0$ in Section~\extref{sec:rb-frontier}, the row of a 1-position $x\in A_0$ consists of the positions of $B_0$ (form~(i)), or of the positions of $B_0$ whose attachments strictly follow the attachment of $x$ on $Z_j$ (form~(ii)); columns are symmetric. One scan of $\rbC_0$ in cyclic order computes all ends and the live flags in $O(|\rbC_0|)$ time.

\subsection{Proof of Lemma~\extref{lem:rb-sectors}}\label{sec:rb-app-sectors}

(a) By Lemma~\extref{lem:ra-signed} $D$ is acyclic, and it has an arc, so it has a source and a sink, and they differ. Let $p$ be a source. No terminal lies in a middle component, since $s_1$ and $t_2$ lie in $D^-$ or in an earlier component, and $t_1$ and $s_2$ lie in $D^+$ or in a later component (Lemma~\extref{lem:ra-endgraphs}(a) and its version at the last end). As $p$ is a vertex of $H_1$, it lies on a shortest $s_1$--$t_1$ path, whose arc into $p$ is an arc $up$ of $H_1$. If $u$ were in $D$, then $up$ would be an arc of $D$, because $H_1$ induces $D$ on the vertices of $D$ (Lemma~\extref{lem:ra-signed}); this contradicts the choice of $p$. So $u$ lies in an earlier component, and $up$ is a 1-position of $I$. In the same way $p$ lies on a shortest $s_2$--$t_2$ path, whose arc $ap$ into $p$ is an arc of $H_2$ with $a\notin D$; its reversal $pa$ is an arc of $U$ that leaves $D$, so $pa$ is a 2-position of $O$. The statement for sinks follows by reversing all arcs.

(b) The spokes are distinct arcs of $\Gamma$ joining $X^-$ and $X^+$ to the $m$ poles, so they form a plane $K_{2,m}$; for $m\ge2$ its $m$ faces are bounded by the cycles $X^-\pi_jX^+\pi_{j+1}$. An arc of $D$ is not a spoke and does not pass through $X^\pm$, so its interior lies in one face. A vertex of $D$ other than a pole lies on no spoke, so it lies in the interior of one sector; hence a vertex in two sectors is a pole.

(c) Let $e$ be an arc of $D$ in $\sigma$, and extend it to a maximal directed path $Z$ of $D$; its first vertex is a source and its last vertex is a sink, and its internal vertices are not poles. Consecutive arcs of $Z$ share a vertex in the interior of $\sigma$, so all arcs of $Z$ lie in $\sigma$, and its two ends lie on the boundary of $\sigma$. Hence the two poles of $\sigma$ are a source $s_\sigma$ and a sink $t_\sigma$, and every arc of $D_\sigma$ lies on a directed $s_\sigma$--$t_\sigma$ path of $D_\sigma$. So $D_\sigma$ is connected, every vertex other than $s_\sigma$ has an incoming arc and every vertex other than $t_\sigma$ an outgoing arc in $D_\sigma$. By Lemma~\extref{lem:ra-faces}, the boundary of the face of $D_\sigma$ that contains the spokes consists of two directed paths from its source corner, which is at $s_\sigma$, to its sink corner, which is at $t_\sigma$. A directed $s_\sigma$--$t_\sigma$ path of $D_\sigma$ is a crosscut of the closed disk $\sigma$ between its boundary points $s_\sigma$ and $t_\sigma$, so it separates the side of $\sigma$ through $X^-$ from the side through $X^+$. Therefore the part of that face lying in $\sigma$ consists of a region $\Omega^-_\sigma$ next to the side through $X^-$ and a region $\Omega^+_\sigma$ next to the side through $X^+$, and the two boundary paths are $Z^-_\sigma=\partial\Omega^-_\sigma\cap D_\sigma$ and $Z^+_\sigma=\partial\Omega^+_\sigma\cap D_\sigma$. A position of $I$ with head $v$ in the interior of $\sigma$ is an arc of $\Gamma$ from $X^-$ to $v$ that avoids $D_\sigma$ and the spokes; near $X^-$ it lies in $\Omega^-_\sigma$, so it lies in $\Omega^-_\sigma$ and $v\in Z^-_\sigma$. The statement for $O$ is symmetric.

(d) Consider the graph on $\Pi_D$ whose edges join the two poles of each sector that contains an arc of $D$; it is a subgraph of the cycle $\pi_0\pi_1\cdots\pi_{m-1}$. Every arc of $D$ lies in such a sector, and every vertex of $D$ lies in the closure of such a sector, so this graph is connected because $D$ is. A cycle with two edges removed is disconnected, so at most one sector contains no arc of $D$. A position of $I^\circ$ is an arc of $\Gamma$ from $X^-$ to $X^+$ that meets no vertex of $D$; it lies in one sector $\sigma$. If $\sigma$ contained an arc of $D$, then by~(c) a directed path of $D_\sigma$ would separate $X^-$ from $X^+$ inside $\sigma$, which is impossible.

(e) In $\Gamma$ the $m$ paths $X^-\pi_jX^+$ are internally disjoint, so the counterclockwise order of the spokes at $X^-$ equals the clockwise order of the spokes at $X^+$; by the proof of Lemma~\extref{lem:rb-cuts}(c), the sectors therefore appear in the same cyclic order on both cuts. A position of $I$ with head in the interior of $\sigma_j$ lies in $\Omega^-_{\sigma_j}$, which meets the circle around $X^-$ in the angle between the spokes of $\pi_j$ and $\pi_{j+1}$. The positions of $I$ with heads on $Z^-_{\sigma_j}$ are pairwise non-crossing arcs from the boundary point $X^-$ of the closed disk $\overline{\Omega^-_{\sigma_j}}$ to boundary points on $Z^-_{\sigma_j}$; hence their order around $X^-$ is the order of their heads along $Z^-_{\sigma_j}$, starting at the end $\pi_j$, and arcs to one vertex are consecutive. A position of $I$ at a pole $\pi_j$ lies in $\sigma_{j-1}$ or in $\sigma_j$, next to the spoke of $\pi_j$, because inside $\Omega^-_{\sigma_j}$ its head is an end of $Z^-_{\sigma_j}$. The same arguments apply at $X^+$. Finally, in an empty sector $\sigma_e$ every position of $I^\circ$ separates $\sigma_e$ into a part containing $\pi_e$ and a part containing $\pi_{e+1}$, so the arcs to $\pi_e$, the positions of $I^\circ$ and the arcs to $\pi_{e+1}$ appear in this order.
\qed

\subsection{Proof of Lemma~\extref{lem:rb-reach}}\label{sec:rb-app-reach}

For a single vertex, every $i$-position of $I$ reaches every $i$-position of $O$ through the transit of length zero, and $O$ contains an $i$-position by Lemma~\extref{lem:rb-cases}(e); so the statement holds with the first and the last $i$-position of $O$ in the copy. Let $D$ be a common DAG and $i=1$. The case $i=2$ follows by applying the argument to the reversal of $D$, in which transits of pair~2 become transits of pair~1, sources and sinks are exchanged, and $Z^-$ and $Z^+$ keep their sides. Let $\tilde z$ be a lift of a 1-position $z\in I$ and $v\coloneqq\rbver(z)$.

\emph{$v$ is a vertex of $\sigma_j$ other than a pole.} Every transit from $v$ lies in $D_{\sigma_j}$, and $v$ lies on $Z^-=Z^-_{\sigma_j}$. Let $T(v)$ be the first vertex of $Z^+=Z^+_{\sigma_j}$ reachable from $v$; it exists, since $v$ reaches the sink pole, the last vertex of $Z^+$. As $Z^+$ is a directed path, $v$ reaches exactly the vertices of $Z^+$ from $T(v)$ to the sink pole. All tails of 1-positions of $O$ in $\sigma_j$ lie on $Z^+$ (Lemma~\extref{lem:rb-sectors}(c)), so the transitions from $\tilde z$ go to the lifts, in the code range of $\sigma_j$ at $\tilde z$, of the 1-positions of $O$ at the vertices from $T(v)$ to the sink pole. By Lemma~\extref{lem:rb-sectors}(e) these lifts are consecutive among all lifts of 1-positions of $O$. If $\pi_{j+1}$ is the sink they run from the first one at $T(v)$ to the last one at $\pi_{j+1}$; if $\pi_j$ is the sink they run from the first one at $\pi_j$ to the last one at $T(v)$. The sink pole is the tail of a 1-position of $O$ (Lemma~\extref{lem:rb-sectors}(a)), so there is at least one.

\emph{$v=\pi_j$ is a source.} The chains $Z^+$ of the sectors at $\pi_j$ that contain arcs of $D$ start at $\pi_j$, so $v$ reaches all their vertices. The transitions from $\tilde z$ go to all lifts of 1-positions of $O$ with codes from $2j-2$ to $2j+2$ relative to $\tilde z$, or from $2j$ to $2j+2$ (from $2j-2$ to $2j$) if $\sigma_{j-1}$ ($\sigma_j$) contains no arc of $D$; these lifts are consecutive.

\emph{$v=\pi_j$ is a sink.} Only the transit of length zero starts at $v$; the transitions go to the lifts with code $2j$ of the 1-positions of $O$ at $\pi_j$, and there is one.

\emph{Monotonicity.} By Lemma~\extref{lem:rb-sectors}(e), the lifts of the positions of $I$ are ordered by their codes, and inside $\sigma_j$ along $Z^-_{\sigma_j}$ from the end at $\pi_j$. Consider two lifts $\tilde z<\tilde z'$ of 1-positions of $I$ at vertices $v,v'$ of $\sigma_j$ other than poles, in the same copy. If $\pi_j$ is the source of $\sigma_j$, then $v$ reaches $v'$ along $Z^-$, so $v$ reaches everything $v'$ reaches and $T(v)$ does not follow $T(v')$ on $Z^+$: the lower ends satisfy $\theta^-(\tilde z)\le\theta^-(\tilde z')$ and the upper ends coincide. If $\pi_j$ is the sink of $\sigma_j$, then $v'$ reaches $v$, $T(v')$ does not follow $T(v)$ on $Z^+$, and since the cut order runs against the chain, the lower ends coincide and $\theta^+(\tilde z)\le\theta^+(\tilde z')$. At a pole $\pi_j$, the lifts of the positions at $\pi_j$ lie between those in $\sigma_{j-1}$ and those in $\sigma_j$. If $\pi_j$ is a source, the intervals of the positions in $\sigma_{j-1}$ start at the first lift at $\pi_{j-1}$ and end at most at the last lift at $\pi_j$, the interval of the positions at $\pi_j$ runs from the first lift at $\pi_{j-1}$ to the last at $\pi_{j+1}$, and those of the positions in $\sigma_j$ start at the first lift at $\pi_j$ or later and end at the last lift at $\pi_{j+1}$. If $\pi_j$ is a sink, the intervals in $\sigma_{j-1}$ end at the last lift at $\pi_j$, the interval at $\pi_j$ consists of the lifts at $\pi_j$, and those in $\sigma_j$ start at the first lift at $\pi_j$. (If $\sigma_{j-1}$ or $\sigma_j$ contains no arc of $D$, the corresponding part is missing.) In all cases both ends are nondecreasing, and periodicity is clear.

\emph{Computation.} For each sector $\sigma$ with arcs, one pass over $D_\sigma$ in reverse topological order computes, for every vertex, the least index along $Z^+_\sigma$ of a vertex reachable from it; for pair~2, one pass in topological order computes the greatest index along $Z^+_\sigma$ of a vertex from which it is reachable. Every arc of $D$ lies in one sector, so these passes take $O(|D|)$ time. The ends $\theta_i^\pm$ are then read off along the orders of $I$ and $O$ in $O(|I|+|O|)$ time. \qed

\subsection{Proof of Lemma~\extref{lem:rb-transition}}\label{sec:rb-app-transition}

(a) Write $c\coloneqq\tilde\omega(\tilde x)$, $c'\coloneqq\tilde\omega(\tilde x')$, $d\coloneqq\tilde\omega(\tilde y)$, $d'\coloneqq\tilde\omega(\tilde y')$, and $p_1\coloneqq\rbver(x)$, $q_1\coloneqq\rbver(x')$, $p_2\coloneqq\rbver(y)$, $q_2\coloneqq\rbver(y')$. Then $c,c'\in[2a,2a+2]$ and $d,d'\in[2b,2b+2]$. As $\tilde\omega$ is nondecreasing and $\tilde x<\tilde y<\tilde x+1$, we have $c\le d\le c+2m$, so $a-1\le b\le a+m+1$. Recall that $m\ge2$, that $\tilde\omega(\tilde u)<\tilde\omega(\tilde w)$ implies $\tilde u<\tilde w$, that a transit contains poles only as ends, and that two sectors share only poles.

\emph{Case $b=a-1$ or $b=a+m+1$.} Then $c=d$ is even ($c=d=2a$, respectively $c=2a+2$ and $d=c+2m$), so $p_1=p_2$ is a pole: (i) fails and every two transits meet.

\emph{Case $b=a$.} Both transits lie in $D_\sigma$ with $\sigma\coloneqq\sigma_{a\bmod m}$, and the four lifts lie in the code range $[2a,2a+2]$ of one copy of $\sigma$. In this range the cut order runs along $Z^-_\sigma$ and $Z^+_\sigma$ from the end at $\pi_a$ to the end at $\pi_{a+1}$ (Lemma~\extref{lem:rb-sectors}(e)); this is the direction of the chains if $\pi_a$ is the source of $\sigma$ and the opposite one otherwise. Since $d\le 2a+2<c+2m$, the inequality $\tilde y<\tilde x+1$ is automatic, and likewise (ii) reduces to $\tilde x'<\tilde y'$. If $p_1=p_2$ or $q_1=q_2$, (i) fails and the transits meet; so assume $p_1\ne p_2$ and $q_1\ne q_2$; with $\tilde x<\tilde y$, the first means that $p_1$ comes before $p_2$ in the cut order.
If $\pi_a$ is the source, $p_1$ precedes $p_2$ on $Z^-_\sigma$, and by Lemma~\extref{lem:rb-transits} disjoint transits exist if and only if $q_1\neq q_2$ and $q_1$ precedes $q_2$ on $Z^+_\sigma$, that is, if and only if (i) and (ii) hold; then every two transits are disjoint.
If $\pi_a$ is the sink, $p_2$ precedes $p_1$ on $Z^-_\sigma$; by Lemma~\extref{lem:rb-transits}(a) every two transits are disjoint, and since the two conditions of Lemma~\extref{lem:rb-transits}(a) never hold together, $q_2$ precedes $q_1$ on $Z^+_\sigma$, which means that $q_1$ comes before $q_2$ in the cut order. So (i) and (ii) hold.
It remains to show that (i) and (ii) imply (iii) here. Since $p_1$ comes before $p_2$ in the cut order, $p_1\ne\pi_{a+1}$ and $p_2\ne\pi_a$, so $c\le2a+1\le d$; likewise $c'\le 2a+1\le d'$. Hence $c\rbPrec d'$ and $c'\rbPrec d$, with equality only at the odd code $2a+1$; and $d,d'\le2a+2<\min(c,c')+2m$.

\emph{Case $b=a+m$.} Exchange the pairs, reverse $D$, and replace the four lifts by
\[
 (\tilde x,\tilde y,\tilde x',\tilde y')
 \longmapsto(\tilde y-1,\tilde x,\tilde y'-1,\tilde x').
\]
The input lifts are again in their required order, both transitions now run in lifted sector $a$, and sources and sinks exchange roles. Exchanging the two supports and reversing their arcs preserves their signed union, hence its cuts and cyclic sector order. Thus the preceding case $b=a$ applies. Conditions (i) and (ii) are unchanged. For (iii), the new codes are $(d-2m,c,d'-2m,c')$, so its inequalities are
\[
 d-2m\rbPrec c'\rbPrec d,\qquad
 d'-2m\rbPrec c\rbPrec d',
\]
which are exactly the original two inequalities in reversed order, translated by $2m$ where needed. Translation by the even integer $2m$ preserves $\rbPrec$, including its odd-equality convention. Hence existence and the assertion about every two transits follow from the preceding case.

\emph{Case $a<b<a+m$.} The sectors $\sigma_{a\bmod m}$ and $\sigma_{b\bmod m}$ differ, so two transits meet if and only if an end of one equals an end of the other, and such a common end is a pole. Here $c,c'\le 2a+2\le 2b\le d,d'$ and $d,d'\le 2b+2\le 2a+2m\le c+2m,c'+2m$. A common pole can only be $\pi_{a+1}$, with code $2a+2=2b$ on both sides (if $b=a+1$), or $\pi_a$, with code $2a$ for pair~1 and $2a+2m=2b+2$ for pair~2 (if $b=a+m-1$). The equalities $p_1=p_2$ and $q_1=q_2$ are excluded by~(i). The equality $p_1=q_2$ holds if and only if $c=d'$ (both $2a+2$) or $d'=c+2m$ (both $\pi_a$), which is exactly the failure of $c\rbPrec d'\rbPrec c+2m$ under the inequalities above; likewise $q_1=p_2$ is exactly the failure of $c'\rbPrec d\rbPrec c'+2m$. So disjointness is equivalent to (i) and (iii). Moreover (i) implies (ii): $c'\le d'$, with equality only if $q_1=q_2=\pi_{a+1}$, and $d'\le c'+2m$, with equality only if $q_1=q_2=\pi_a$.

In every case the condition does not depend on the chosen transits, so when two disjoint transits exist, every two transits in these sectors are disjoint.

(b) Let $P_1$ from $p_1$ to $q_1$ and $P_2$ from $q_2$ to $p_2$ be disjoint transits that realize Lemma~\extref{lem:rb-cases}(d), and let $\sigma$ be a sector containing $P_1$. Since $p_1$ lies in the closure of $\sigma$, there is an integer $a\equiv$ (index of $\sigma$) modulo $m$ with $c\in[2a,2a+2]$; and since $q_1$ also lies there, exactly one lift $\tilde x'$ of $x'$ has its code in $[2a,2a+2]$, because the codes of the lifts of $x'$ differ by multiples of $2m\ge4$. Then $(\tilde x,\tilde x')$ is a transition running in the lifted sector $a$. Define $\tilde y'$ from $P_2$ and $\tilde y$ in the same way. By~(a), conditions (i)--(iii) hold; in particular $\tilde x'<\tilde y'<\tilde x'+1$, so $(\tilde x',\tilde y')$ is a lifted pair of $(x',y')$. \qed

\subsection{Proof of Lemma~\ref{lem:rb-monotone}}\label{sec:rb-app-monotone}

(a) For solutions $\zeta,\zeta'$ and a bound $z_u\ge f(z_v)$, we have $\min(\zeta_u,\zeta'_u)\ge\min(f(\zeta_v),f(\zeta'_v))=f(\min(\zeta_v,\zeta'_v))$, and likewise for maxima and for upper bounds. (b) Every raise keeps the following invariant: every solution $\zeta\ge z^0$ satisfies $\zeta\ge z$. If $z_u$ is raised because $z_u<f(z_v)$, then $\zeta_u\ge f(\zeta_v)\ge f(z_v)$; if $z_v$ is raised because $z_u>f(z_v)$, then $f(\zeta_v)\ge\zeta_u\ge z_u$, so $\zeta_v$ is at least the new value. There are finitely many raises. When none applies, $z$ is a solution and by the invariant the least one $\ge z^0$; if no solution is $\ge z^0$, the procedure can stop only by leaving a domain. (c) The least solution $\ge z^1$ is $\ge z^0$, so by the invariant it dominates the final vector for $z^0$; the invariant therefore holds at the start of the continuation, and the vectors only increase.
\qed

\end{document}